\documentclass[12pt]{article}
\usepackage[utf8]{inputenc}

\usepackage[sectionbib]{natbib}
\usepackage{array,epsfig,rotating}
\usepackage{color}
\usepackage[dvipsnames]{xcolor}
\usepackage[ruled,linesnumbered]{algorithm2e}

\SetKwComment{Comment}{/* }{ */}
\usepackage{pdflscape}
\usepackage[hyperfootnotes=false,hypertexnames=false]{hyperref}
\hypersetup{hidelinks}

\usepackage{titlesec}
\titlespacing*{\section}{0pt}{2pt}{1pt}
\titlespacing*{\subsection}{0pt}{1pt}{1pt}
\titlespacing*{\paragraph}{0pt}{*1}{*0}

\usepackage{tabularx}
\usepackage{multirow}
\usepackage{amsmath}
\usepackage{amssymb}
\usepackage{amsfonts}
\usepackage{amsthm}
\usepackage{float}
\usepackage{verbatim}
\usepackage{setspace}
\usepackage{caption}
\usepackage{placeins}

\usepackage{booktabs}
\usepackage{bbm}
\usepackage{subfigure}

\newtheoremstyle{compactplain}
  {3pt plus 1pt minus 1pt}
  {3pt plus 1pt minus 1pt}
  {\itshape}
  {}
  {\bfseries}
  {.}
  {.5em}
  {}
\theoremstyle{compactplain}
\newtheorem{theorem}{Theorem}
\newtheorem{assumption}{Assumption}
\newtheorem{lemma}{Lemma}

\newtheorem{corollary}{Corollary}
\newtheorem{proposition}{Proposition}
\newtheorem{definition}{Definition}

\newtheorem{remark}{Remark}

\newcommand{\norm}[1]{\left\lVert#1\right\rVert}
\newcommand{\bignorm}[1]{\big\lVert#1\big\rVert}
\def\bb{\mathbb }
\def\ti{_{2,\infty}}
\def\A{\mathbf A}
\def\S{\mathbf S}
\def\t{^{\top}}
\def\ti{_{2,\infty}}

\newcommand{\I}{\mathbf I}

\newcommand{\R}{\mathbf R}

\newcommand{\U}{\mathbf U}
\newcommand{\V}{\mathbf V}

\newcommand{\E}{\mathbf E}

\newcommand{\bTheta}{\boldsymbol\Theta}
\newcommand{\btheta}{\boldsymbol\theta}

\newcommand{\ME}{\mathbb{E}}

\newcommand{\bo}{\boldsymbol }

\newcommand{\dd}{\mathbf d}

\newcommand{\ee}{\mathbf e}

\newcommand{\zero}{\mathbf 0}
\newcommand{\mc}{\mathcal }

\newcommand{\diag}{\text{\normalfont{diag}}}

\newcommand{\mb}{\mathbf }
\def\hat{\widehat}
\def\tilde{\widetilde}

\newcommand{\eq}[1]{\begin{equation} #1\end{equation}}

\allowdisplaybreaks

\usepackage[margin=1in]{geometry}

\newcommand\blfootnote[1]{%
  \begingroup
  \renewcommand\thefootnote{}\footnote{#1}%
  \addtocounter{footnote}{-1}%
  \endgroup
}

\usepackage{tikz}
\usetikzlibrary{shapes, calc, shapes, arrows, positioning}
\tikzstyle{qedge}=[->,thick,black]

\definecolor{myblue}{rgb}{0.0265,    0.6137,    0.8135}
\definecolor{myyellow}{rgb}{0.9290,    0.6940,    0.1250}

\tikzstyle{neuron}=[draw,circle,minimum size=25pt,inner sep=0pt, fill=black!10]

\tikzstyle{hidden}=[draw,circle,minimum size=25pt,inner sep=0pt, fill=white]

\newcommand*{\rom}[1]{\expandafter\@slowromancap\romannumeral #1@}

\usetikzlibrary{arrows.meta}
\tikzset{>={Latex[width=3mm,length=2mm]}}

\tikzstyle{arr}=[->, thick, black]

\usetikzlibrary{decorations.text}

\usetikzlibrary{shadows,shadings,shapes.symbols}
\tikzset{
    double color fill/.code 2 args={
        \pgfdeclareverticalshading[%
            tikz@axis@top,tikz@axis@middle,tikz@axis@bottom%
        ]{diagonalfill}{100bp}{%
            color(0bp)=(tikz@axis@bottom);
            color(50bp)=(tikz@axis@bottom);
            color(50bp)=(tikz@axis@middle);
            color(50bp)=(tikz@axis@top);
            color(100bp)=(tikz@axis@top)
        }
        \tikzset{shade, left color=#1, right color=#2, shading=diagonalfill}
    }
}
\usepackage{soul}
\usepackage{mathtools}
\mathtoolsset{showonlyrefs}

\def\spacingset#1{\renewcommand{\baselinestretch}%
{#1}\small\normalsize}
\spacingset{1}

\usepackage{etoolbox}
\appto\normalsize{%
  \setlength{\abovedisplayskip}{6pt plus 2pt minus 2pt}%
  \setlength{\belowdisplayskip}{6pt plus 2pt minus 2pt}%
  \setlength{\abovedisplayshortskip}{2pt plus 1pt}%
  \setlength{\belowdisplayshortskip}{6pt plus 2pt minus 2pt}%
}

\newcommand*{\parallelogramm}{%
  \rlap{\rotatebox{-30}{\rule[.05ex]{.4pt}{.77em}}}%
  \kern.04em%
  \rlap{\kern.36em\raisebox{0.649519052835em}{\rule{.6em}{.4pt}}}%
  \rule{.6em}{.4pt}\kern-.04em%
  \rotatebox{-30}{\rule[.05ex]{.4pt}{.77em}}}

\usepackage[normalem]{ulem}
\usepackage{microtype}
\makeatletter
\patchcmd{\@maketitle}{\vskip 2em}{\vskip 1em}{}{\PackageError{crystal}{Title spacing patch failed}{Check the article class title definition.}}
\makeatother
\begin{document}
\title{CRYSTAL: \textbf{C}luster-geomet\textbf{ry}-inspired \textbf{S}pec\textbf{t}ral \textbf{Al}gorithm for Binary Latent Feature Models
}

\author{Yuqi Gu\and Chengzhu Huang \and Zhiyu Xu}
\date{Department of Statistics, Columbia University}
\maketitle
\blfootnote{The authors' names are ordered alphabetically. Emails: \texttt{\{yuqi.gu, ch3786, zx2488\}@columbia.edu}.}

\begin{abstract}
Binary latent feature models arise in many statistical settings, including educational cognitive diagnosis, recommendation systems, ecology, and overlapping community detection. Each observational unit may simultaneously possess multiple latent features, leading to up to $2^K$ distinct latent profiles given $K$ binary features. This combinatorial structure creates prohibitive computational and statistical challenges, and existing likelihood-based or Bayesian methods struggle with even moderate latent dimensions. We propose \textsc{CRYSTAL} (Cluster-geometry-inspired Spectral Algorithm), a scalable and provable spectral method that exploits an interesting geometry: the population singular subspace embeddings of the exponentially many latent profiles form a highly structured ``crystal'' shape of a parallelotope, a higher-dimensional analogue of a parallelogram. Exploiting this geometry, we reduce the recovery of latent profiles to identifying a small number of geometrically distinguished directions in a low-dimensional space. Theoretically, we establish identifiability for models with and without intercepts. In high-dimensional regimes, we prove that \textsc{CRYSTAL} exactly recovers the latent feature matrix with high probability, and we derive nonasymptotic error bounds for parameter estimation. We further prove asymptotic normality of the spectral estimators and develop plug-in covariance estimators for statistical inference. Extensive simulations corroborate the theory, and applications to educational assessment and ecology data illustrate the method's interpretability and scalability.
\end{abstract}


\spacingset{1.7}

\section{Introduction}

\paragraph{Binary Latent Feature Models and Overlapping Clustering.}~
Binary latent features arise in a wide range of statistical problems in which each observational unit may simultaneously possess multiple latent attributes or belong to multiple latent groups. Examples include cognitive diagnosis models in educational assessment \citep{chen2015statistical, xu2018identifying}, where each student test-taker has a mastery/deficiency profile of multiple latent skills; recommendation systems with overlapping user preferences \citep{heller2007nonparabayes}; ecological studies in which species exhibit multiple habitat affinities \citep{scherting2024inferring, zhou2025covariate}; and network and text analysis with overlapping clustering structures \citep{latouche2011osbm, zhang2020detecting}.
Statistically, these problems can be naturally described by \emph{binary latent feature models}, in which each observational unit carries a binary latent vector $\mathbf{a}_i = (a_{i1},\ldots,a_{iK}) \in \{0,1\}^K$ and the observed measurements depend on the active latent features. In these settings, the number of distinct latent profiles grows exponentially with the latent dimension $K$.

Let $\mb R \in \mathbb{R}^{N\times J}$ denote a data matrix with rows indexing observational units $i\in [N]$ and columns indexing measurements $j\in[J]$. We consider binary latent feature models in which
$\mathbb{E}(R_{ij}) \equiv R^*_{ij} = d_j + \mathbf{a}_i^\top \bo\theta_j,$
where $\mb A = (\mathbf{a}_1^{*\top},\ldots,\mathbf{a}_N^{*\top})^\top \in \{0,1\}^{N\times K}$ is an unknown binary membership matrix, $\bo\Theta = (\bo\theta_1^{*\top},\ldots,\bo\theta_J^{*\top})^\top \in \mathbb{R}^{J\times K}$ is an unknown loading parameter matrix, and $\mb{d}^*\in\mathbb{R}^J$ is an intercept vector. The intercept-free case corresponds to $\mb{d}^* \equiv \zero$, which characterizes an interesting special case of \emph{overlapping clustering}. We allow $R_{ij}$ to follow general observation models with expectation specified above, including Bernoulli and Poisson responses, and more generally independent noise models with mild tail control.

{ The intercept $\mathbf d$ represents the measurement-specific baseline mean for an observational unit with no latent features. It is needed whenever such units may nevertheless have a nonzero expected response; for example, a nonzero probability of answering an item correctly through guessing even when none of the measured skills have been mastered. Omitting the intercept would incorrectly attribute baseline variation to the latent variables. Thus, the intercept-free model is appropriate when a zero baseline is scientifically justified, whereas the intercept model accommodates the more general setting of a nonzero baseline. }

\paragraph{Challenges of Existing Methods and Gaps in the Literature.}~
Despite its seemingly simple appearance, learning the binary latent features from data presents fundamental statistical and computational challenges. The rows of $\mb A$ contain up to $|\{0,1\}^K|=2^K$ distinct latent profiles, rendering likelihood-based estimation combinatorial in nature.
Classical marginal maximum likelihood via EM algorithms and Bayesian inference methods \citep{heller2007nonparabayes, doshi2009correlated, frank2012multi, chen2015statistical, xu2018identifying, ni2020double,gu2023bayesian} become computationally prohibitive or unstable even for moderate $K$.
Moreover, theoretical guarantees for these methods are typically limited to consistency or identifiability in low-dimensional regimes \citep[e.g.,][]{gu2020partial, chen2020sparse}, with little understanding of finite-sample behavior or uncertainty quantification in high dimensions.

It is worth highlighting one particular application area of binary latent feature models that motivates this study: educational cognitive diagnosis modeling \citep[CDM;][]{rupp2008unique, chen2017regularized, von2019handbook}. In this application, each observation is a student's multivariate correct or incorrect responses to many test questions in an educational assessment, and the binary latent features are each student's latent skill profile $\mathbf{a}_i \in\{0,1\}^K$ that characterizes their mastery or deficiency statuses on $K$ latent skills. In this context, accurately estimating students' skill profiles is of great practical importance, as this can provide fine-grained diagnoses of students' strengths and weaknesses to facilitate personalized instructions. However, most existing methods for estimating CDMs suffer from the issue of exponential and combinatorial complexity with respect to $K$ \citep[e.g.,][]{chen2015statistical, chen2017regularized, xu2018identifying, gu2019learning, chen2020sparse, zhang2023statistical}. Furthermore, existing methods do not come with theoretical guarantees for accurate skill profile estimation or statistical inference on parameters in high dimensions, which are highly desirable features to enable trustworthy educational measurement and intervention.

On the other hand, spectral methods \citep[e.g.,][]{chen2021spectral} have emerged as powerful tools for estimating latent variable models.
However, existing spectral methods are primarily developed for non-overlapping clustering \citep{loffler2021optimality, zhang2024leave, lyu2025degree} or mixed-membership models with simplex constraints \citep{zhang2020detecting, jin2024mixed, mao2021mm, ke2024topic}. Their extension to binary latent feature models with intercepts remains theoretically underexplored.

\begin{figure}[h!]
    \centering
    \includegraphics[width=0.46\linewidth]{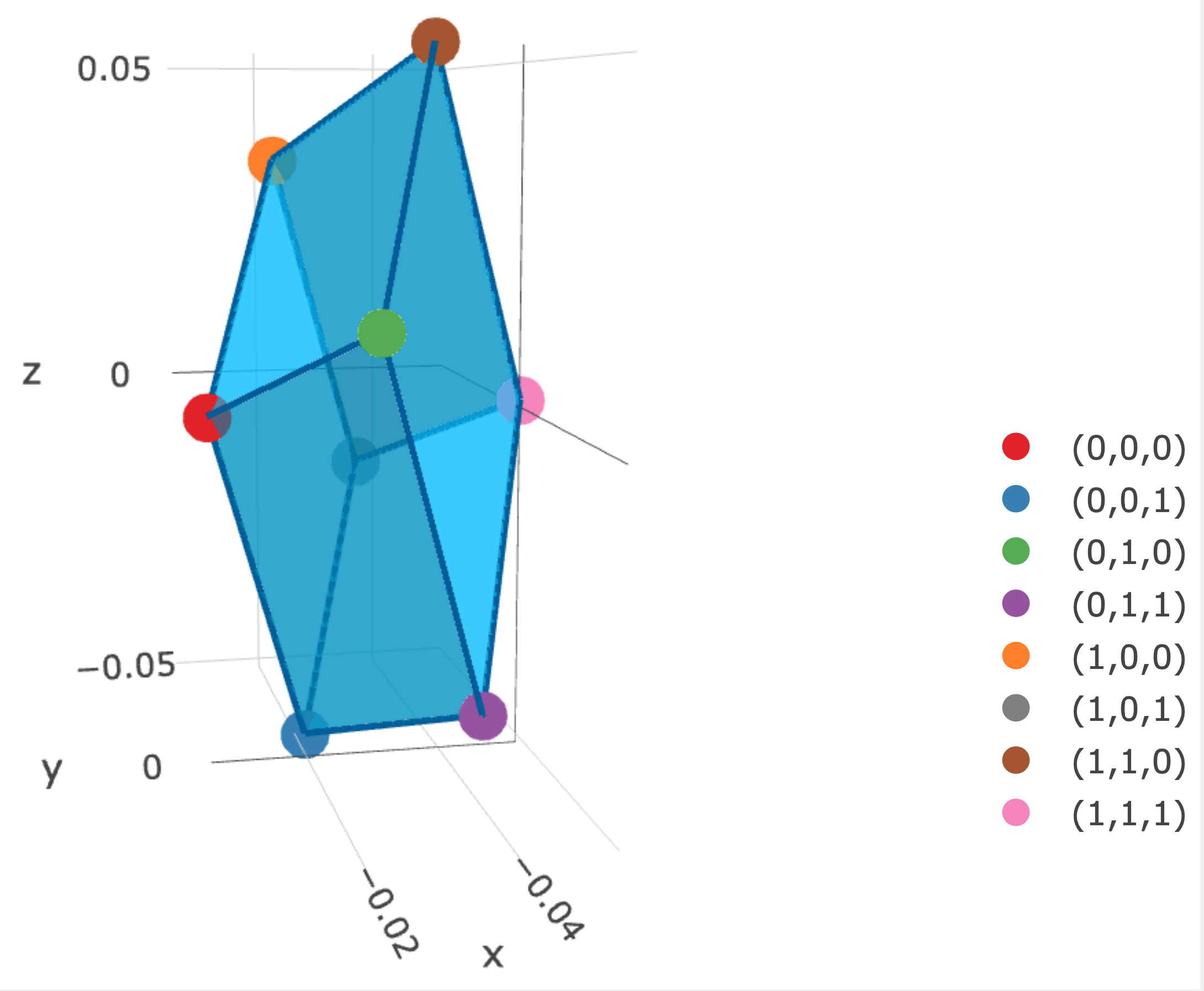}
    \includegraphics[width=0.46\linewidth]{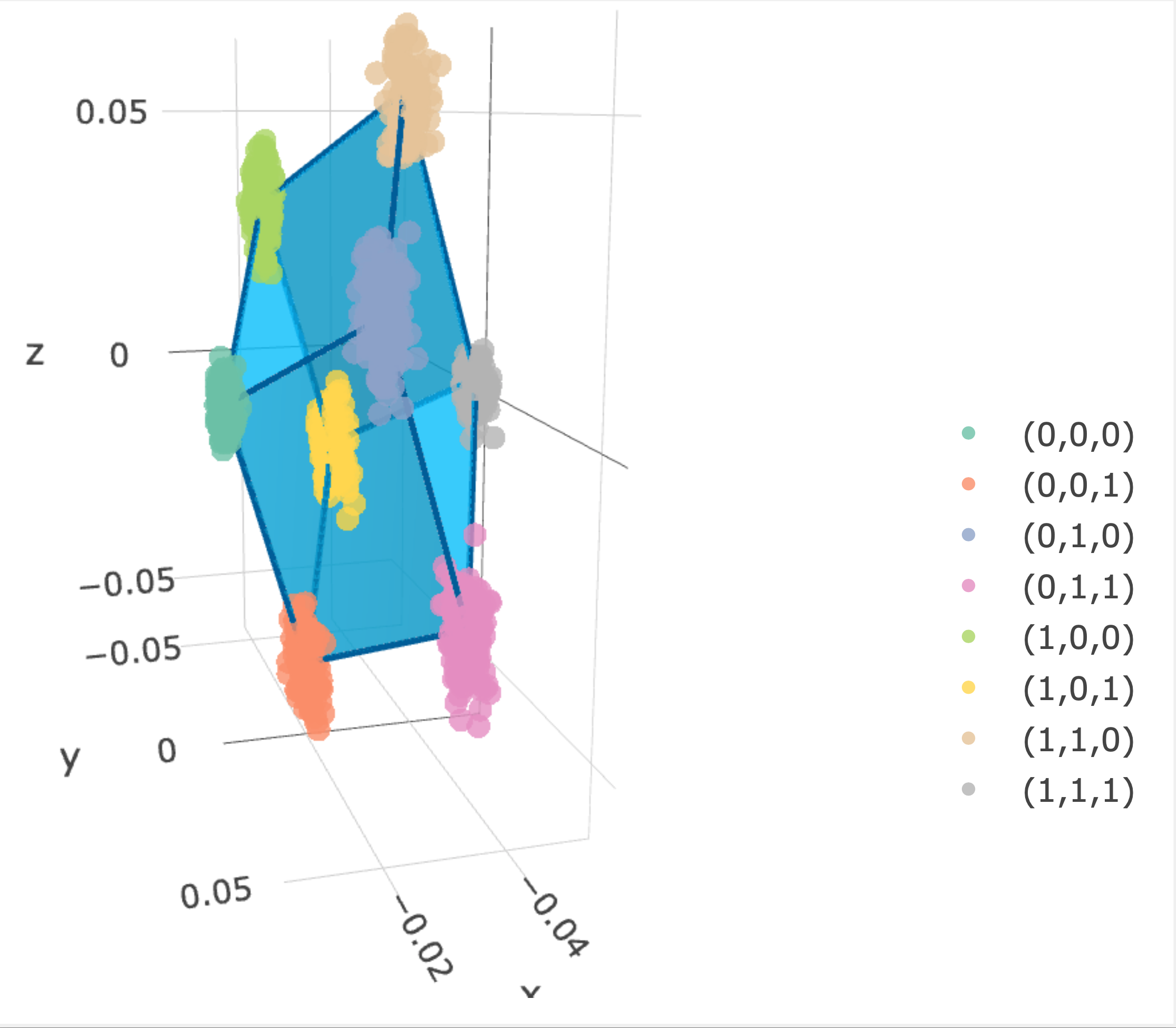}
    \caption{``Crystal'' geometry of the left singular subspace embeddings, in the noiseless population case (left panel) and the noisy sample case (right panel).}
    \label{fig:crystal}
\end{figure}

\paragraph{New Geometric Insight into a Parallelotope in the Spectral Domain.}~
We uncover a new geometric insight for binary latent feature models that transforms the combinatorial recovery problem into a structured \emph{spectral estimation} task. At the population level, we show that the leading $K$ \emph{singular subspace} of the data matrix $\mb R$ exhibits a striking geometry: the spectral embeddings of the exponentially many binary vector configurations lie on the vertices of a highly structured \emph{parallelotope}, which is a higher-dimensional analogue of a parallelogram.
In particular, the $K$ principal edges of this parallelotope correspond to pure latent patterns (i.e., data points with latent binary vectors $\mb a_i$ equal to the canonical basis vectors), and all other multi-attribute patterns arise as sums along the principal edges; see Figure~\ref{fig:crystal}.
This geometry is distinct from the simplex structure leveraged in mixed-membership models \citep[e.g.,][]{jin2024mixed, ke2024topic, mao2021mm, zhang2020detecting, chen2024generalized}: overlap produces a parallelotope rather than a simplex.

The ``crystal'' geometry implies that recovering exponentially many latent attribute profiles does not require searching over $2^K$ configurations. Instead, we show that it suffices to identify the origin of the parallelotope together with $K$ geometrically distinguished directions in the $K$-dimensional singular subspace. This insight motivates our estimation procedure.

\paragraph{Methodological Contribution: CRYSTAL.}~
Building on the above geometry, we propose CRYSTAL (\textbf{C}luster-geomet{ry}-inspired \textbf{S}pec\textbf{t}ral \textbf{Al}gorithm), a scalable and provable spectral method for estimating binary latent feature models.
We develop different versions of the algorithm for models with and without intercepts.
For models \emph{without intercepts}, we first extract the leading singular vectors of the observed data matrix that expose the approximate parallelotope geometry under noise. Then, we identify pure latent patterns via a successive projection algorithm \citep{gillis2013fast}, and recover the full binary latent feature matrix by solving a linear system followed by hard thresholding.
For models \emph{with intercepts}, we develop an augmented procedure that first identifies rows corresponding to the pure-intercept latent patterns and then prunes their effect before applying the same geometric recovery strategy to the remaining subspace.
Importantly, CRYSTAL avoids likelihood maximization, combinatorial optimization, and MCMC sampling-based inference. Its computation uses a truncated SVD and polynomial-cost matrix operations, avoiding enumeration of the $2^K$ possible profiles. This makes it scalable in regimes where likelihood procedures that enumerate all profiles become computationally demanding.

\paragraph{Theoretical Contributions.}~
We provide a unified and comprehensive statistical theory for recovery, estimation, and inference in binary latent feature models.
First, we establish identifiability of the models both with and without intercept terms, under interpretable conditions. Second, in high-dimensional regimes where both $N$ and $J$ go to infinity, we derive nonasymptotic exact recovery guarantees for individuals' latent attribute profiles $\A^*$, showing that CRYSTAL recovers the true $\A^*$ with high probability under explicit signal-to-noise-ratio and spectral gap conditions.
Third, we derive convergence rates for estimating loading parameters $\bo\Theta^*$ (and $\mb{d}^*$ when intercepts are present) under general noise models, including Bernoulli and Poisson data.
Finally, we prove asymptotic normality of the spectral estimators for $\bo\Theta^*$ and provide plug-in covariance estimators that enable entrywise and joint hypothesis tests; e.g., testing whether a specific loading is zero.
Applied to cognitive diagnostic models in particular, these entrywise and joint loading-support tests provide a principled, data-driven route to estimating the Q-matrix \citep[the key binary matrix describing which items load on which latent skills,][]{tatsuoka1983rule} under the exact-recovery regime, addressing a practical challenge in the CDM literature without requiring a pre-specified oracle Q-matrix or restrictive sparsity assumptions on the Q-matrix.
Together, these results support scalable estimation and principled uncertainty quantification in high dimensions, where existing approaches are computationally intractable and lack comparable guarantees.

\paragraph{Simulations and applications.}~
Extensive simulation studies demonstrate that \textsc{CRYSTAL} scales favorably with $K$ and achieves accurate recovery across Bernoulli and Poisson settings, including regimes beyond the practical computational limits of EM-based MMLE implementations. We demonstrate the method on an educational assessment dataset for cognitive diagnosis and an ecological abundance dataset for overlapping clustering, where the recovered latent structures are interpretable and align with substantive domain knowledge.

\paragraph{Organization.}~
Section~\ref{sec-geometry} establishes identifiability and reveals the parallelotope geometry. Section~\ref{sec-method} proposes the CRYSTAL methods for models with and without intercepts. Section~\ref{sec:theory} proves exact recovery guarantees and finite-sample error bounds for parameter estimation. Section~\ref{sec-inference} develops distributional theory and inference procedures. Section~\ref{sec-simulation} conducts extensive simulation studies, and Section~\ref{sec-data} presents two real data applications.
Finally, Section~\ref{sec-discussion} gives concluding remarks. The proofs are included in the Supplementary Material.

\section{Identifiability and Parallelotope Geometry}
\label{sec-geometry}

We first formalize identifiability for the population expectation matrix and clarify how it connects to the noisy recovery guarantees presented later.
We observe a data matrix $\mb R\in\mathbb{R}^{N\times J}$ with expectation
\begin{equation}\label{eq-model}
\mathbb E[\R] = \R^*  = \A^* \cdot {\bo\Theta}^{*\top} + \mb 1_{N\times 1} \mb{d}^{*\top}.
\end{equation}
where $\mb A^*\in\{0,1\}^{N\times K}$ encodes $N$ individuals' $K$ binary latent features, and $\bo\Theta^*\in\mathbb{R}^{J\times K}$ is a loading parameter matrix.
{For Bernoulli observations, the admissible parameter class is
$\mathcal P_{\mathsf{Bern}}=\big\{(\mb A,\bo\Theta,\mb d):\allowbreak\ \mb A\in\{0,1\}^{N\times K},\allowbreak\ 0\leq d_j+\mb A_{i,:}\bo\Theta_{j,:}^{\top}\leq1\text{ for all }i\in[N],\ j\in[J]\big\}$,
intersected with the structural conditions stated in each result. These probability constraints apply to the profiles present in the fixed membership matrix $\mb A$. If a generative model assigns positive probability to additional profiles, the same constraints apply to those profiles as well. In the monotone model, $\mb d\geq0$, $\bo\Theta\geq0$, and $d_j+\sum_{k=1}^K\theta_{jk}\leq1$ ensure valid probabilities for every binary profile. For Poisson observations, the corresponding requirement is $d_j+\mb A_{i,:}\bo\Theta_{j,:}^{\top}\geq0$.}
This model is invariant to a simultaneous permutation of latent features: for any permutation matrix $\bo\Pi\in\mathbb{R}^{K\times K}$,
$\mb A \bo\Theta^{\top} = (\mb A \bo\Pi)(\bo\Theta \bo\Pi)^\top$.
Accordingly, identifiability can at best hold {up to a permutation of the $K$ latent dimensions}.

\begin{definition}[Identifiability up to permutation]\label{def:ident}
Consider a parameter class $\mathcal{P}$ of triples $(\A,\bo\Theta,\dd)$ satisfying structural constraints (e.g., $\A\in\{0,1\}^{N\times K}$ and anchor/pure rows exist). We say the model \eqref{eq-model} is identifiable over $\mathcal{P}$ up to permutation if, for any $(\A,\bo\Theta,\dd), (\bar \A,\bar{\bo\Theta},\bar\dd)\in\mathcal{P}$, the equality $\A\bo\Theta^\top + \mathbf{1}\dd^\top = \bar \A \bar{\bo\Theta}^\top + \mathbf{1}\bar\dd^\top$ implies $\bar \dd=\dd$, $\bar \A = \A\bo\Pi$, and $\bar{\bo\Theta} = \bo\Theta\bo\Pi$ for some permutation matrix $\bo\Pi$.
\end{definition}

We emphasize that the above identifiability notion differs from both the population identifiability considered in \cite{chen2015statistical}, \cite{xu2018identifying} and  \cite{gu2023bayesian} for low-dimensional latent trait models, and the structural identifiability considered in \cite{chen2020structured} and \cite{gu2023joint} in the asymptotic sense.
Our identifiability notion focuses on the ``expectation identifiability'', which is a suitable notion and useful prerequisite for consistent spectral estimation in the double-asymptotic regime with both $N$ and $J$ going to infinity. This identifiability notion is similar to those considered in mixed membership network models or topic models \citep{jin2024mixed,ke2024topic,mao2021mm}.

\subsection{Identifiability of the Model Without Intercepts}
We first consider the intercept-free model with expectation $\mathbb E[\R]=\mb R^* = \A^*{\bo\Theta}^{*\top}$.

\begin{proposition}[Noiseless Identifiability of the Intercept-free Model]\label{prop-id-nointercept}
    Suppose $\bo\Theta^*$ has full column rank $K$, and the row vectors of $\A^*$ contain $\{\mb e_1,\ldots,\mb e_K\}$. Then in the noiseless setting, from $\R^*=\A^*\bo\Theta^{*\top}$, all parameters $(\A^*,\bo\Theta^*)$ are identifiable.
\end{proposition}

Proposition~\ref{prop-id-nointercept} is a population-level uniqueness statement: it rules out multiple alternative factorizations $\A^*\bTheta^{*\top}$ of the same $\ME[\R]$ within the model class, except for column permutation of $\A^*$ and $\bTheta^*$. It does \emph{not} by itself imply that $(\A^*,\bTheta^*)$ can be recovered from a noisy realization $\R$. Recovery guarantees given noisy data require additional signal-to-noise and singular-value separation conditions, which we impose and explain in Section~\ref{sec-method}.

\subsection{Identifiability of the Model With Intercepts}
For binary latent feature models with intercepts, the extra parametrization flexibility introduces additional ambiguity.
The parameterization is not unique under the conditions in Proposition~\ref{prop-id-nointercept}; to see this, note that for any $i,j,k$, the transformation
$\bar a_{ik}=1-a_{ik}$, $\bar\theta_{jk}=-\theta_{jk}$, and $\bar d_j=d_j+\theta_{jk}$
leaves the expectation $\mathbb E[R_{ij}]$ unchanged and gives $d_j + a_{ik}\theta_{jk} = \bar d_j + \bar a_{ik}\bar\theta_{jk}$, hence $\A\bo\Theta^\top + \mathbf{1}\dd^\top = \bar \A \bar{\bo\Theta}^\top + \mathbf{1}\bar\dd^\top$. Therefore, without sign restrictions on $\bTheta$, the model admits equivalent parameterizations that are \emph{not} mere column permutations of $\A$ and $\bTheta$.

To remove this ambiguity, we adopt the following convention, which is very natural and interpretable for Bernoulli and Poisson models: the intercept represents the baseline level and each latent feature has a nonnegative additive effect. In the application of educational cognitive diagnoses, $R_{ij}=1$ or 0 denotes whether student $i$ responds to question $j$ correctly,  $a_{ik}=1$ or 0 indicates whether the student possesses the $k$th latent skill. In this context, $\theta_{jk}$ represents the change of the correct response probability to item $j$ of students possessing skill $k$ versus students lacking it. So, imposing nonnegative $\theta_{jk}$ is highly interpretable and aligns with the intuition that possessing a skill should not decrease the correct response probability. This condition is indeed widely adopted across many existing studies as a ``monotonicity'' constraint \citep[e.g.,][]{gu2019learning}.

\begin{proposition}[Noiseless Identifiability With Intercepts]\label{prop-identifiability}
Assume (i)
$\bo\Theta^*$ has nonnegative entries with full column rank $K$; (ii) the rows of $\A^*$ contain $\{\zero, \mb e_1,\ldots,\mb e_K\}$; and (iii) $\dd^* > \zero$ componentwise. Then $(\A^*,\dd^*,\bo\Theta^*)$ are identifiable.
\end{proposition}

Under the conditions of Proposition~\ref{prop-identifiability}, the intercept is identifiable at the population level via the componentwise minimum:
$
 d_j^* = \min_{i\in[N]} R^*_{ij} =  \min_{i\in[N]} \left( d_j^* + \sum_{k=1}^K a_{ik}^* \theta_{jk}^* \right),
$
since $\theta^*_{jk} \geq 0$ and there exists $i\in[N]$ such that $\mathbf a^*_i=\zero$.
However, this noiseless argument does not directly yield a consistent estimator of $\mb d^*$ in discrete noisy models (e.g., Bernoulli data or Poisson data), motivating our spectral identification strategy developed in Section~\ref{sec-method} and analyzed in Section~\ref{sec:theory}.

\subsection{Parallelotope Geometry of the Population Singular Subspace}
We now reveal the population geometry that motivates the \textsc{CRYSTAL} method.
Consider first the intercept-free case $\R^* = \A^* {\bTheta}^{*\top}$ and its rank-$K$ SVD denoted by $\R^* = \U^*{\bo\Lambda^*}{\V^*}^\top$.
For a positive integer $m$, write $[m]=\{1,\ldots,m\}$.
Let $S = \{S_1,\ldots,S_K\}\subseteq [N]$ be indices of a set of pure latent profiles such that $\A^*_{S,:}=\mb I_K$.

Focusing on the rows of $\R^* = \A^* {\bTheta}^{*\top}$ indexed by $S$, we obtain  $\bTheta^{*\top} = \U_{S}^*{\bo\Lambda^*}{\V^*}^\top$. This implies $\btheta_k^{*\top} = \U_{S_k}^* {\bo\Lambda^*}{\V^*}^\top$ for each $k=1,\ldots,K$.
We can further write the left singular subspace $\U$ as
\begin{equation}\label{eq-U-population}
\U^* = \A^* {\bTheta}^{*\top} \V^* {\bo\Lambda^*}^{-1} = \A^*  (\U^*_{S}{\bo\Lambda^*}{\V^*}^\top) \V^* {\bo\Lambda^*}^{-1} = \A^* \U^*_{S}.
\end{equation}
{ The condition $\mb A^*_{S,:}=\mb I_K$ is a row-separability condition,
analogous to anchor conditions in topic modeling and separable NMF
\citep{gillis2013fast,ke2024topic} and to pure-node conditions in
mixed-membership models \citep{mao2021mm,jin2024mixed}.  }

Now we consider the population left-singular-subspace embedding of the $i$th observational unit, $\U_i^*$, which is the $i$th row of $\U^*$.
Writing out each row of \eqref{eq-U-population} and plugging in the form of $\btheta_k^{*\top} = \U^*_{S_k} {\bo\Lambda^*}{\V^*}^\top$ gives
\begin{align}\label{eq-parallelotope}
    \U_i^* = \mb a_i^* \U^*_{S}
    = \sum_{k=1}^K a^*_{ik} \U^*_{S_k}
    = \sum_{k=1}^K a^*_{ik} {\btheta_k^*}^\top \V^* {\bo\Lambda^*}^{-1}.
\end{align}
The above expression reveals a highly structured \emph{parallelotope} geometry of the embeddings of the up to $2^K$ latent profiles of $\mb a_i\in\{0,1\}^K$. Specifically, the row embeddings $\{\U^*_{i,:}:i\in[N]\}$ lies on the vertex set of a $K$-dimensional parallelotope spanned by the $K$ ``edge'' vectors $\{\U^*_{S_k,:}\}_{k=1}^K$.
There are $K$ principal vertices of this parallelotope corresponding to the ``pure profiles'' with $\mb a_i^*$ equal to some canonical basis vector $\ee_1,\ldots,\ee_K$; see Figure~\ref{fig:crystal}.
The distance between each of these $K$ vertices $\U^*_{S_k}$ to the origin $\zero_K$ is $\norm{\btheta_k^{*\top} \V^* {\bo\Lambda^*}^{-1}}$.
The above ``crystal'' geometry reduces the combinatorial search over $2^K$ membership patterns to a geometric problem of identifying the $K$ principal edges, which we operationalize in Section~\ref{sec-method}.

We remark that \eqref{eq-U-population} bears resemblance to the spectral representations in mixed membership models \citep{ke2024topic, jin2024mixed, mao2021mm}, but differs in the specific geometry and the implication for estimation procedures. In those works, the population eigenspace embedding $\U^*_i$ of node $i$ can be written as $\U_i^* = \sum_{k=1}^K \pi_{ik} \U_{S_k}^* $, where $(\pi_{i1}, \ldots, \pi_{iK})$ is the $i$th node's mixed membership vector living in the simplex, with continuous scores $\pi_{ik}  \geq 0$ and $\sum_{k=1}^K \pi_{ik} =1$.
In contrast, in binary latent feature models, the singular subspace geometry differs from the mixed membership geometry with simplex constraints. Instead of obtaining a simplex in $\mathbb R^K$, we reveal that the up to $2^K$ latent attribute patterns take the shape of a structured parallelotope in $\mathbb R^K$. This geometry is crucial in inspiring our estimation procedure for the binary latent feature matrix $\A^*$ with exact recovery guarantees.

\section{CRYSTAL Method}\label{sec-method}
Building on the population-level understanding of $\ME[\R]=\mb R^*$, we turn to its empirical counterpart $\mb R$, i.e., the data matrix. We aim to extract information from the leading left singular subspace of $\mb R$ to recover the binary latent profiles.
Different procedures will be developed for cases with and without intercepts, under the respective identifiability conditions.
\paragraph{Computational cost.}~{
Let $T_{\mathsf{SVD}}(N,J,r)$ denote the cost of computing the leading $r$ singular components, including the numerical solver's iteration count. With $r=K$ or $K_0\leq K+1$, homogeneous SPA uses $K$ projection steps and costs $O(NK^2)$. Membership reconstruction costs $O(NK^2+K^3)$, and least-squares estimation of all $J$ loading vectors costs $O(NJK+NK^2+K^3)$. Thus the reference algorithms have total cost
$T_{\mathsf{SVD}}(N,J,r)+O\bigl(NJK+(N+J)K^2+K^3\bigr)$.
The computational advantage is the use of low-rank matrix operations in place of enumeration over the $2^K$ binary profiles.}

\subsection{Algorithm for Intercept-Free Models}

For models without intercepts with $\mathbb E[\R] = \R^*  = \A^* {\bo\Theta}^{*\top}$, we propose a two-step estimation procedure inspired by the parallelotope geometry: (i) first identifying the pure latent profiles or the $K$ geometrically distinct directions in the singular subspace, and (ii) then recovering all rows of $\A$ based on the preceding pure latent profile estimates. {Different from the with-intercept model, we do not allow $\A^*$ to contain any full-zero profile in the intercept-free model. If a full-zero profile exists, and the noise distribution is Bernoulli or Poisson, there will be a full-zero row in the observed data matrix $\mb R$, which we can easily identify and remove before applying the proposed algorithm.}

\begin{figure}[h!]
    \centering
    \includegraphics[width=0.8\textwidth]{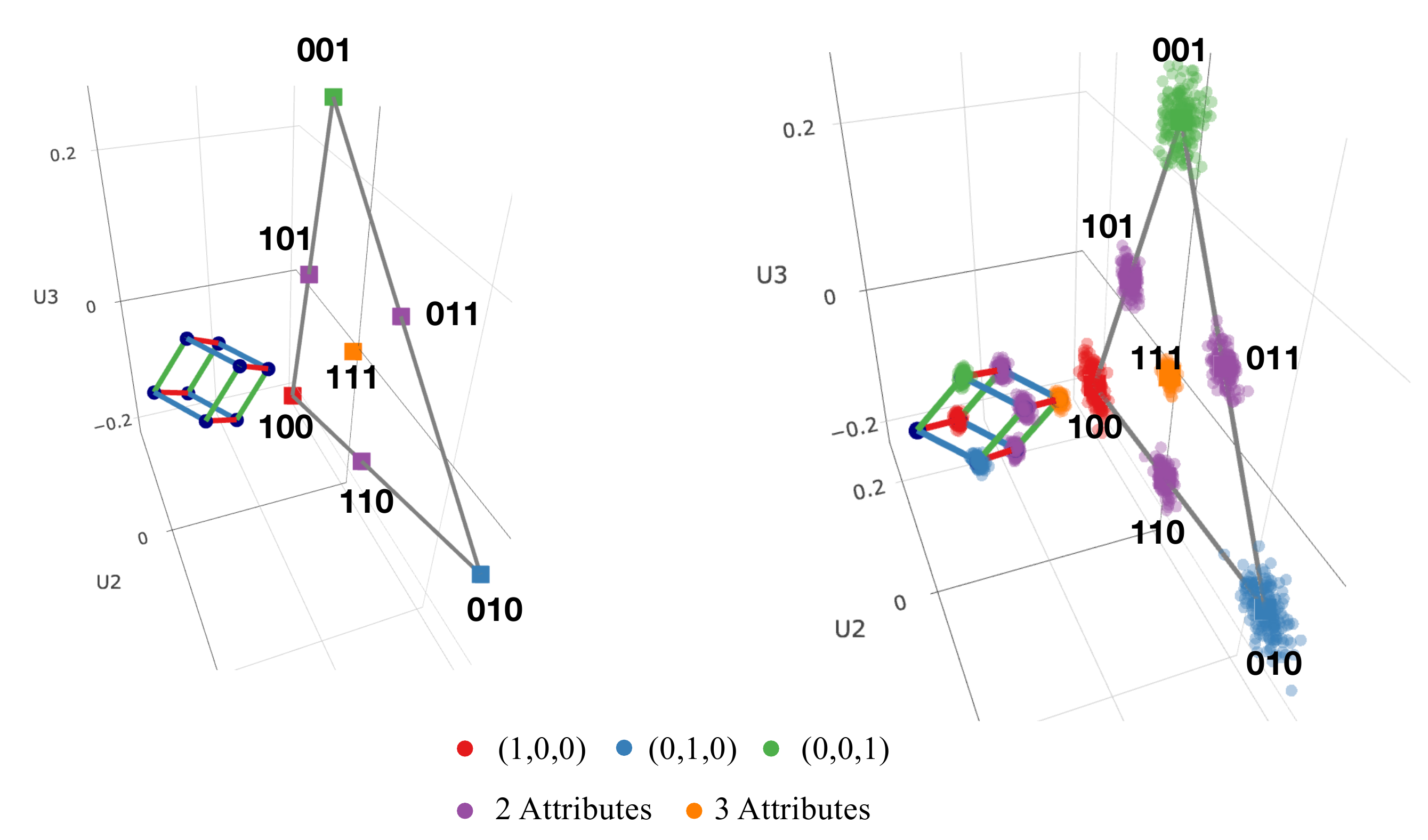}
    \caption{SCORE-normalized geometry of the singular subspace when $K=3$. Left: the noiseless population case, where pure profiles are mapped to simplex vertices and overlapping profiles to structured interior or edge points. Right: the sample-based noisy case, with the corresponding noisy embeddings around the population truths.}
    \label{fig:score_projection}
\end{figure}

{Figure~\ref{fig:score_projection} illustrates the geometric properties of the overlapping clustering structure following SCORE normalization \citep{jin2015score} of the singular subspace, in the case of three latent attributes. The role of SCORE normalization in CRYSTAL is to convert the additive parallelotope geometry into a separable convex-hull problem. To see this, define the SCORE-normalized pure-profile embedding
$\mb g_k \coloneqq \frac{\U^*_{S_k,2:K}}{U^*_{S_k,1}}$ for $k\in[K].$
Using the identity $\U_i^*=\sum_{k=1}^K a^*_{ik}\U^*_{S_k}$, any row with at least one active feature satisfies}
\[
{
\tilde{\U}_i^*
=
\frac{\U^*_{i,2:K}}{U^*_{i,1}}
=
\sum_{k:a^*_{ik}=1}
\frac{a^*_{ik}U^*_{S_k,1}}
{\sum_{\ell=1}^K a^*_{i\ell}U^*_{S_\ell,1}}
\frac{\U^*_{S_k,2:K}}{U^*_{S_k,1}}
=
\sum_{k:a^*_{ik}=1}\omega_{ik}\mb g_k ,
\qquad
\omega_{ik}
=
\frac{a^*_{ik}U^*_{S_k,1}}
{\sum_{\ell=1}^K a^*_{i\ell}U^*_{S_\ell,1}} .
}
\]
{Under the positivity condition on the leading singular coordinate, the weights $\omega_{ik}$ are nonnegative and sum to one over the active feature set. Thus, at the population level, SCORE normalization maps the vertices of the pre-projection parallelotope onto an affine simplex: pure latent profiles map exactly to the simplex vertices, while overlapping profiles map to the \emph{face} spanned by their active pure features. When $K=3$, subjects possessing two latent features lie on the corresponding simplex edge and subjects with all three features lie in the interior.
Consequently, identifying these simplex vertices enables the recovery of the pure latent profiles, which paves the way for the estimation of the complete overlapping structure. This vertex hunting can be achieved using the Successive Projection Algorithm \citep[SPA;][]{gillis2013fast}. At the sample level, although empirical noise causes the projected data to deviate from the exact oracle vertices, we specify reasonable conditions under which the projected singular subspace remains well-separated, so that applying SPA to the empirical data successfully recovers the underlying pure latent profiles as the first step.}

{While previous literature on mixed membership and degree-corrected mixed membership models has similarly identified and leveraged simplex geometry for estimation \citep{jin2015score, jin2024mixed, ke2024topic}, the role of the simplex is different in CRYSTAL. In degree-corrected mixed membership models, SCORE normalization removes node-level degree heterogeneity, and the resulting simplex coordinates are used to directly estimate continuous membership weights. In contrast, prior to projection, our overlapping clustering model admits an exact parallelotope structure, representing each subject as $\mathbf{U}^*_i=\sum_{k=1}^K a^*_{ik}\mathbf{U}^*_{S_k}$, with binary assignments $a_{ik}\in\{0,1\}$ for all $(i,k)\in[N]\times [K]$. The barycentric weights created by SCORE are therefore not the target model parameters; they are induced by the first singular coordinate and are used only to expose the $K$ principal edge directions of the underlying parallelotope.
After these pure directions are identified, CRYSTAL returns to the unnormalized singular subspace and recovers the discrete matrix $\mb A$ through the linear reconstruction $\mb U\mb U_{\hat S,:}^{-1}$ followed by hard thresholding, a step that has no direct analogue in continuous mixed membership estimation.}

We next describe the specific estimation procedure. For any matrix $\mb M$, let $\mb M^\dagger$ denote its Moore--Penrose pseudoinverse.
First, we apply the top-$K$ SVD to the data matrix $\mb R$ to obtain the top-$K$ left singular vectors $\U \in\mathbb R^{N\times K}$, which approximate the population singular subspace $\mb U^*$.
{Next, we perform the SCORE normalization by dividing each row of $\U$ by its first coordinate, forming $\tilde{\mathbf{U}}$, and then apply the standard successive projection algorithm \citep[SPA,][]{gillis2013fast} to the columns of $[\mb 1_N,\tilde{\mathbf{U}}]^\top\in\mathbb R^{K\times N}$ to identify a set of $K$ indices corresponding to the $K$ pure latent profiles.}
Given the estimated index set $\hat S = (\hat S_1,\ldots,\hat S_K)$ of $K$ single-attribute profiles,
we estimate the binary latent features by first obtaining $\tilde{\mathbf{A}} = \mathbf{U} \mb U_{\hat S, :}^{-1}$ and then thresholding each entry of $\tilde{\mathbf{A}}$ at 0.5 to obtain the binary matrix $\hat\A$. Finally, we estimate $\boldsymbol{\Theta}^*$ by least squares, equivalently, $\hat{\boldsymbol{\Theta}}^\top=\hat{\mb A}^{\dagger}\mb R$.

\begin{algorithm}
    \caption{CRYSTAL for models without intercepts}
    \label{alg: score+spa without intercept}
    \textbf{Input: }Data matrix $\mb R$, number of latent features $K$\;
    Perform top-$K$ SVD to $\mb R$ and obtain $(\mb U, \bo \Lambda, \mb V)$\;
    Compute the SCORE-normalized left singular vector matrix $\tilde{\mb U} \coloneqq \diag(\mb u_1)^{-1}\mb U_{:,2:K} \in \mathbb R^{N \times (K-1)}$\;
    {Apply the SPA to the columns of $[\mb 1_N, \tilde{\mb U}]^\top\in \bb R^{K \times N}$ with target rank $K$} to obtain an estimate $\hat S$ for the single-attribute indices\;
    Latent feature estimation: $\tilde{\mb A} \coloneqq \mb U \mb U_{\hat S,:}^{-1}$\;
    Binarize $\tilde{\mb A}$ to obtain $\hat{\mb A}$ with entries $\hat{A}_{ij} = \mathbbm{1}(\tilde{A}_{ij} > 0.5)$.

    Estimate loading parameters $\bo \Theta^*$ by $\hat{\bo \Theta}^\top \coloneqq \hat{\mb A}^{\dagger}\mb R$\;

\end{algorithm}

\subsection{Algorithm for Models with Intercepts}
Compared with the cases without intercepts, the inclusion of intercepts introduces some additional complexity.
When the intercept is present, the rank of the expectation matrix is $K+1$ in general, but it can be $K$. Under the pure-zero and pure-profile conditions, $[\mb 1_N,\mb A^*]$ has full column rank, so this distinction is determined by the rank of $[\mb d^*,\bo\Theta^*]$: for example, the rank is $K$ when $\mb d^*$ lies in the column span of the full-rank loading matrix $\bo\Theta^*$. Thus, the retained rank is not determined solely by the degree of overlap. We use the following criterion, with $K$ denoting the number of latent features and $K_0$ the retained spectral dimension:
If $\sigma_{K} - \sigma_{K+1} > \frac{1}{2} \sigma_{ K}$, then we retain the top \(K\) singular components. If $\sigma_{K} - \sigma_{K+1} \leq \frac{1}{2} \sigma_{ K}$, we retain the top \(K+1\) components. { Under the signal and perturbation conditions used in Section~S.3.2, the corresponding population eigengap permits consistent estimation of the selected singular subspace by Wedin's theorem. }

The procedure is summarized in Algorithm~\ref{alg: score+spa with intercept}. After computing the truncated SVD with the selected rank $K_0$, we first estimate the pure-intercept rows of $\mb A^*$ by examining the absolute values of the entries of the leading left singular vector $\mb u_1$. This step is reliable for two reasons: first, we impose an eigengap condition between the largest and second-largest singular values of $\mb R^*$, which guarantees the stability of the leading singular direction; second, Proposition~\ref{prop-identifiability} ensures that the pure-intercept rows are identifiable at the population level. Let $\hat S_0 \subseteq [N]$ denote the resulting estimate of the pure-intercept index set. {We then subtract the estimated intercept-profile embedding from the remaining rows of $\mb U$, yielding a pruned matrix}
$
\mb U^{\mathsf{prune}} \in \mathbb{R}^{(N-|\hat S_0|)\times K_0}.
$
{This pruning step recenters the singular-subspace embedding by removing the intercept contribution; after this centering, the nonzero latent-feature rows retain the same additive edge geometry as in the intercept-free case. We then apply SCORE normalization to the pruned rows, forming $\tilde{\mb U}^{\mathsf{prune}}$, and use the homogeneous embedding $[\mb 1_{N-|\hat S_0|},\tilde{\mb U}^{\mathsf{prune}}]$ for the standard SPA step.}

Regarding the choice of $\psi_0$ in Algorithm~\ref{alg: score+spa with intercept},  we suggest using
$\psi_0 = C \frac{\sigma \sqrt{ \log (N\vee J)}}{\sigma_1}$ to identify all the pure-intercept, zero-attribute rows in $\A$.
The rationale is that $\psi_0$ should be calibrated to the scale of the estimation error along the leading singular-coordinate direction. Specifically, by the singular subspace perturbation theory of \cite{chen2021spectral}, and {under suitable regularity conditions}, the entrywise error $U_{i,1} \mathrm{sign}(\mb U_{:,1}\t \mb U^*_{:,1})-U^*_{i,1}$\footnote{Here, $\mb U^*$ denotes the matrix of the top $(K+1)$ left singular vectors of $\mb R^*$.} admits an asymptotically linear approximation and is therefore asymptotically normal. Consequently, $U_{i,1}$ concentrates around its population counterpart $U^*_{i,1}$. A diagnostic illustration of this concentration phenomenon is provided in Figure~S.1 of the Supplementary Material.
Thus, $\psi_0$ may be interpreted as a data-driven estimate of the standard deviation of $U_{i,1} \mathrm{sign}(\mb U_{:,1}\t \mb U^*_{:,1})-U^*_{i,1}$, inflated by the logarithmic factor $C\sqrt{\log (N\vee J)}$ to ensure the desired high-probability control. This choice of threshold is in the same spirit as \cite{bhattacharya2023inferences}, and is further justified by Remark~S.3. The numerical implementation uses empirical calibration of the threshold; the Poisson intercept experiment in Section~\ref{sec-simulation} uses the setting described there. The sufficient theoretical choice of $C$ need not coincide with these empirical settings. {The recovery proof also explains threshold stability. Let $u_0^*$ be the common leading coordinate of the zero-profile rows, let $g_0=\min_{i\notin S_0^*}(U_{i,1}^*-u_0^*)$, and suppose the oriented empirical leading vector has maximum entrywise error at most $\varepsilon$. If $i_0\in S_0^*$ and $g_0>4\varepsilon$, every threshold $2\varepsilon\leq\psi_0<g_0-2\varepsilon$ selects exactly the same zero-profile set. Thus stable pruning depends on a separation margin between within-baseline variation and the nearest nonzero profile.}

\begin{algorithm}[h!]

    \caption{CRYSTAL for models with intercepts}
    \label{alg: score+spa with intercept}

    \textbf{Input: }Data matrix $\mb R$, number of latent features $K$, thresholding level $\psi_0$\;
    \textbf{Output: } Latent feature matrix estimate $\hat{\mb A}$, intercept estimate $\hat{\mb d}$, and item parameter estimate $\hat{\bo \Theta}$. \;
    Compute the top $K+1$ singular values of $\mb R$ and denote them by $\sigma_1 \geq \sigma_2 \geq \cdots \geq \sigma_{K+1}$\;
    \If{$\sigma_{K} - \sigma_{K+1} \leq \frac{1}{2} \sigma_{ K}$}{
        Set $K_0 = K+1$\;
    }
    \Else{
        Set $K_0 = K$\;
    }
    Perform the top-$K_0$ SVD to $\mb R$ and obtain $(\mb U, \bo\Lambda, \mb V)$\;
    $i_0 \coloneqq \arg\min_{i \in[N]} |(\mb u_1)_i|$\;
    $\hat S_0 \coloneqq \big\{
    i\in[N]: |{ U_{i,1} -  U_{i_0,1}}| \leq \psi_0
    \big\}$\;
    { Let $\hat{\mathcal I}_0 \coloneqq [N]\setminus \hat S_0$ and $n_0 \coloneqq |\hat S_0|$\;
    Define the estimated pure-intercept embedding
    $\hat{\bo\mu}_0^{\top} \coloneqq n_0^{-1}\sum_{i\in \hat S_0}\mb U_{i,:} \in \mathbb R^{1\times K_0}$\;
    $\mb U^{\sf{prune}} \coloneqq \mb U_{\hat{\mathcal I}_0,:} - \mb 1_{N-n_0}\hat{\bo\mu}_0^{\top} \in \mathbb R^{(N-n_0)\times K_0}$\;}
    $\tilde{\mb U}^{\sf{prune}} = \diag\big((\mb U^{\sf{prune}})_{:,1} \big)^{-1} (\mb U^{\sf{prune}})_{:,2:{K_0}} $\;
    {Apply the SPA to the columns of $[\mb 1_{N - |\hat S_0|},\tilde{\mb U}^{\sf{prune}}]^\top \in \bb R^{K_0\times (N-|\hat S_0|)}$ with target rank $K$} to obtain an estimate $\hat S$ for the single-attribute pattern indices\;
    Latent feature estimation: $\tilde{\mb A} \coloneqq \mb U^{\sf{prune}} {\mb U^{\mathsf{prune}}_{\hat S,:}}^{\dagger}$\;
    Binarize $\tilde{\mb A}$ to obtain $\check{A}_{ij} = \mathbbm{1}(\tilde{A}_{ij} > 0.5)$. \\
    Let $\hat{\mb A}\in \{0,1\}^{N\times K}$ with $\hat{\mb A}_{\hat{\mc I}_0} = \check{\mb A}$, and $\hat{\mb A}_{\hat S_0}=\mb{0}_{|\hat S_0|\times K}$. \\
    We define $\hat{\mb A}^{\mathsf{app}}=[\mb 1_N\mid \hat{\mb A}]$.
    $\begin{pmatrix}\hat{\mb d}^{\top}\\ \hat{\bo\Theta}^{\top}\end{pmatrix} \coloneqq (\hat{\mb A}^{\mathsf{app}})^{\dagger}\mb R$\;

\end{algorithm}

{\paragraph{Relation to the numerical implementations.}~
The intercept implementations share three steps: identify the zero-profile baseline, recover the binary memberships through centered spectral geometry and homogeneous SPA, and jointly estimate intercepts and loadings from the original responses. Algorithm~\ref{alg: score+spa with intercept} specifies the procedure analyzed below, with all $K_0$ retained coordinates centered and unthresholded joint least squares as the final estimator. Section~S.6.4 records the numerical choices used in the experiments: first-$K$ centering in the Poisson study, response centering and a second SVD in the local-dependence study, and loading sparsification in the sparse settings.}

\section{Theoretical Guarantees for Recovery and Estimation}
\label{sec:theory}
{
Next, we introduce notation and assumptions shared by both models, and then present the recovery and estimation guarantees for the technically more involved model with an intercept. To streamline the main text, the corresponding intercept-free results and their proofs are collected in Section~S.3.1 of the Supplementary Material. We leverage singular-subspace perturbation theory to characterize the fine-grained row-wise fluctuation of $\mb U$ as well as its linear approximation form.
}

Before proceeding, we recap and further introduce the notations needed below.
For the intercept-free model, let
$\mb R^* = \mb U^* {\bo\Lambda^*} {\mb V^*}^\top$
denote its rank-$K$ singular value decomposition, where
${\bo\Lambda^*} = \mathrm{diag}(\sigma_1^*, \ldots, \sigma_K^*)$
with $\sigma_1^* \ge \cdots \ge \sigma_K^* > 0$.
We define the row and column coherence parameters as
$
\mu_1 := \frac{N}{K}\max_{i\in[N]} \|\mb U^*_{i,:}\|_2^2,$  $
\mu_2 := \frac{J}{K}\max_{j\in[J]} \|\mb V^*_{j,:}\|_2^2,
$
so that
$\max_{i}\|\mb U^*_{i,:}\|_2 \le \sqrt{\mu_1 K/N}$
and
$\max_{j}\|\mb V^*_{j,:}\|_2 \le \sqrt{\mu_2 K/J}$.
For the model with intercept, the leading singular subspace is defined slightly differently: if $\sigma_{K+1}^* \neq 0$, then $(\mb U^*, {\bo\Lambda^*}, \mb V^*)$ is taken to be the top-$(K+1)$ SVD of $\mb R^*$; otherwise, it is taken to be the top-$K$ SVD of $\mb R^*$. The incoherence degrees $\mu_1$ and $\mu_2$ are then defined through $\mb U^*$ and $\mb V^*$, respectively.

{We use the following notation throughout the theoretical statements. For a matrix $\mb M$, let $\sigma_k(\mb M)$ denote its $k$th largest singular value, let $\sigma_{\min}(\mb M)$ denote its smallest nonzero singular value, and define $\kappa(\mb M)=\sigma_1(\mb M)/\sigma_{\min}(\mb M)$. In particular, for the population signal matrix $\mb R^*$, write $\kappa^*=\sigma_1^*/\sigma_K^*$. We use $\|\mb M\|$ for the spectral norm, $\|\mb M\|_\infty$ for the entrywise maximum norm, and $\|\mb M\|_{2,\infty}=\max_i\|\mb M_{i,:}\|_2$ for the row-wise two-to-infinity norm. Let $\sf{perm}([K])$ denote the set of $K\times K$ permutation matrices. {
{
Writing $\mb R=\mb R^*+\mb E$, we define the uniform noise-variance scale as
$
    \sigma^2
    \coloneqq
    \max_{i\in[N],\,j\in[J]}
    \operatorname{Var}(E_{i,j})$.
This definition allows the variances to differ across entries. For Bernoulli observations,
$\operatorname{Var}(E_{i,j})=R^*_{i,j}(1-R^*_{i,j})$, so $\sigma^2\leq 1/4$.
For Poisson observations, $\operatorname{Var}(E_{i,j})=R^*_{i,j}$, so
$\sigma^2=\max_{i,j}R^*_{i,j}$; consequently, $\sigma^2$ may vary with the
largest Poisson mean and is explicitly reflected in our theoretical conditions.
}
}Finally, $a(N,J)\lesssim b(N,J)$ (resp. $a(N,J) \gtrsim b(N,J)$) means $a(N,J)\le Cb(N,J)$ (resp. $C a(N,J) \ge b(N,J)$) for a universal constant $C>0$, $a(N,J)\asymp b(N,J)$ means both $a(N,J)\lesssim b(N,J)$ and $b(N,J)\lesssim a(N,J)$, and $a(N,J)\ll b(N,J)$ (resp.~$a(N,J) \gg b(N,J)$) means there exists some sufficiently small (resp.~large) constant $c$ such that $a(N,J) \leq c b(N,J)$ (resp. $a(N,J) \geq c b(N,J)$) for all sufficiently large $N$ and $J$. }

We impose the following assumptions, common to both models with and without intercepts, to control the noise level, guarantee sufficient signal strength, and ensure a nontrivial eigengap between the largest and second-largest singular values of the population matrix $\mb R^*$.

    \begin{assumption}
        \label{assumption: signal strength}
       We assume that $K \ll \min \{N, J\}$, and
       \[
       \sigma_K(\mb A^*)\sigma_K(\mathbf\Theta^*)\gg
       \sigma\mu_1(\kappa^*)^2{K^3}\kappa^2(\mb A^*)\sqrt{(N\vee J)\log(N\vee J)}.
       \]
       \end{assumption}
    \begin{assumption}\label{assumption: eigen-gap}
         Assume that $\triangle\coloneqq\sigma_1(\mb R^*)-\sigma_2(\mb R^*)$ {satisfies}
         $\triangle\gg\sigma\mu_1{K^3}\kappa^2(\mb A^*)\sqrt{N\vee J}$.
    \end{assumption}

\begin{assumption}
    \label{assumption: noise}
    Assume that the noise matrix $\E$ satisfies (a) $\mb E$ is entrywise independent, (b) Either $\norm{E_{i,j}}_\infty \leq B$ for all $i\in[N]$, $ j\in[J]$, or there exists a random matrix $\E'=(E_{i,j}') \in\mathbb{R}^{N\times J}$, such that for any $i\in[N], j\in[J]$, it holds that $\norm{E'_{i,j}}_\infty\leq B$, $\mathbb E[E'_{i,j}] = 0$, and $\Pr(E_{i,j} = E'_{i,j}) \ge 1 - O((N\vee J)^{-22})$. Also, we assume that $ B\log^2 (N\vee J) \max\big\{ \sqrt{\frac{\mu_1 K}{N}},\sqrt{\frac{\mu_2 K}{J}} \big\} \max\big\{1, \frac{J^2}{N^2} \big\} \lesssim  \sigma$ and $(\log(N\vee J))^4 \ll N \wedge J$.
    \end{assumption}

{
We elaborate on the signal requirements in Assumptions~\ref{assumption: signal strength}~and~\ref{assumption: eigen-gap}. In essence, Assumption~\ref{assumption: signal strength} matches the minimum requirement to recover a low-rank structure up to $\kappa^*$, $\kappa(\mb A^*)$, $K$, $\mu_1$, and logarithmic factors. It can be made more concrete under the simulation design in Section~S.7.1. Let the latent dimension $K$ be a constant, and $L$ denote the common row sum of the nonzero loading coefficients ($L=0.8$ in the Bernoulli simulations). For the Bernoulli membership design with cyclically balanced single-, two-, and three-feature loading templates, Supplementary Proposition~S.1 gives
$\sigma_K(\mb A^*)\gtrsim\sqrt N$, $\sigma_K(\bo\Theta^*)\gtrsim L\sqrt{J}$, $\kappa^2(\mb A^*),\kappa^{*2},\mu_1=O(1)$. Therefore, when $J=O(N)$, Assumption~\ref{assumption: signal strength} is satisfied if $J L^2 \gtrsim \sigma^2 \log (N \vee J)$ with a sufficiently large implied constant.

Assumption~\ref{assumption: eigen-gap} has a different, algorithmic role. CRYSTAL singles out the leading left singular vector both as the denominator in the SCORE ratios and, in the intercept model, as the statistic used to identify zero-profile rows. The first direction must therefore be stable under noise, which motivates separating $\sigma_1(\mb R^*)$ from $\sigma_2(\mb R^*)$. Related SCORE-ratio analyses impose spectral separation sufficient to stabilize this singled-out denominator direction \citep{jin2015score,jin2024mixed,ke2024topic}. Accordingly, we regard this gap not as necessary for population identifiability or intrinsic to the information-theoretic structure of the latent-feature model, but rather as a sufficient condition for our proposed methodology.
In empirical work, the normalized sample gap $\widehat g=\{\sigma_1(\mb R)-\sigma_2(\mb R)\}/\sigma_1(\mb R)$ measures separation of the direction used for SCORE normalization. The sample gap, the smallest leading-coordinate magnitudes, and the SCORE scatterplot provide complementary diagnostics of directional separation, denominator stability, and anchor geometry. These observable diagnostics guide application of the method; the population assumptions quantify the corresponding requirements relative to the noise level.
}

Assumption~\ref{assumption: noise} covers a broad class of noise models. In particular, assuming $\frac{J}{N}, \mu_1, \mu_2 = O(1)$, it includes \emph{all sub-Gaussian and sub-exponential distributions} where the corresponding norms are within a constant factor of their standard deviations. It also encompasses sparse Bernoulli distributions with means at least the magnitude of $\frac{1}{N\wedge J}$ up to logarithmic factors.

{For the intercept-free model, we additionally impose the following condition on the pure-profile coordinates to ensure the stability of SCORE normalization.
\begin{assumption}\label{assumption: positivity}
Suppose the top eigenvector of ${\bo \Theta^*}\t \bo \Theta^* {\mb A^*}\t \mb A^*$ is positive, or equivalently, the entries of the leading left singular vector satisfy $\min_{i\in[N]} U_{i,1}^*>0$. Further, suppose the ratio among the entries of the top eigenvector of ${\bo \Theta^*}\t \bo \Theta^* {\mb A^*}\t \mb A^*$ is constantly bounded.
\end{assumption}
Supplementary Section~S.3.1 discusses sufficient conditions for positivity and balance of these coordinates; Section~S.6.3 provides a simulation diagnostic.

We now focus on the intercept model, whose analysis additionally requires identifying the zero-profile rows and propagating the error from estimating the intercept.
}

    \subsection{Models with Intercepts}
    \label{subsec: estimation error with intercept}
    To handle models with intercepts, we augment the parameters by introducing their appended versions, denoted by $\mb A^{*,\sf{app}}$ and $\bo \Theta^{*,\sf{app}}$, respectively:
$\mb A^{*,\mathsf{app}} = (\mb 1_N, \mb A^*), \qquad \bo \Theta^{*,\mathsf{app}} = (\mb d^*, \bo \Theta^{*}).
$
    To align with the identifiability condition in Proposition~\ref{prop-identifiability}, we impose the following assumption analogous to Assumption~\ref{assumption: positivity}. Denote $S_0^*:=\{i\in[N]:\mb A^*_{i,:}=\mb 0\}$.
    \begin{assumption}
        \label{assumption: intercept}
        We assume that the top eigenvector of ${\bo \Theta^{*,\sf{app}}}\t \bo \Theta^{*,\sf{app}} {\mb A^{*,\sf{app}}}\t \mb A^{*,\sf{app}}$ is positive, and orient the leading left singular vector of $\mb R^*$ so that $\min_{i\in[N]}U_{i,1}^*>0$. {Further, we assume $\max_{i\in[N]}U_{i,1}^*/\min_{i\in[N]}U_{i,1}^*\lesssim1$ and $\max_{i\in[N]}U_{i,1}^*/\big(\min_{i\notin S_0^*}U_{i,1}^*-\max_{i\in S_0^*}U_{i,1}^*\big)\lesssim1$. We also assume $\sigma_K\big((\mb I_N-N^{-1}\mb 1_N\mb 1_N^\top)\mb U^*_{:,1:K}\big)\gtrsim1$ and $\kappa\big((\mb I_N-N^{-1}\mb 1_N\mb 1_N^\top)\mb A^*\big)\lesssim\kappa(\mb A^*)$.}
\end{assumption}

We have the following recovery and estimation guarantees for Algorithm~\ref{alg: score+spa with intercept}.

    \begin{theorem}
        \label{thm: recovery guarantee for A with intercept}
        For Algorithm~\ref{alg: score+spa with intercept}, suppose that the conditions in Proposition~\ref{prop-identifiability} are satisfied, and Assumptions~\ref{assumption: signal strength},~\ref{assumption: eigen-gap},~\ref{assumption: noise},~and \ref{assumption: intercept} hold and $S_0^*$ is non-empty.
        Then for a suitably chosen threshold $\psi_0$, we have $
            \bb P\big[ \exists \bo \Pi \in \mathsf{perm}([K]) \text{~s.t.~} \hat{\mb A} \bo \Pi = \mb A^*\big] = 1 - O((N\vee J)^{-10}).
        $
    \end{theorem}

    \begin{theorem}
    \label{theorem: estimation error of Theta^* with intercepts}
        {Let $\mb H\coloneqq\mb I_N-N^{-1}\mb 1_N\mb 1_N\t$.} Under the assumptions in Theorem~\ref{thm: recovery guarantee for A with intercept}, with probability at least $1 - O((N\vee J)^{-10})$:
        \begin{align}
            & \norm{\hat{\mb d} - \mb d^*}_2 \lesssim  \frac{\sigma \sqrt{J}}{\sqrt{|S_0^*|}} ,\qquad
            \norm{\hat{\mb d} - \mb d^*}_\infty \lesssim \frac{\sigma \sqrt{|S_0^*|\log (N\vee J)} + B \log (N\vee J) }{|S_0^*|}, \\[1mm]
            &\min_{\bo \Pi \in \sf{perm}([K])} \norm{\hat{\bo\Theta}\bo \Pi - \bo \Theta^*}
            \lesssim {\frac{\sigma\sqrt{J}}{\sigma_K(\mb H\mb A^*)}},
            \qquad \min_{\bo \Pi \in \sf{perm}([K])}\norm{\hat{\bo\Theta}\bo \Pi - \bo \Theta^*}\ti
            \lesssim {\frac{\sigma\sqrt{K\log(N\vee J)}}{\sigma_K(\mb H\mb A^*)}}.
        \end{align}
    \end{theorem}

    {The bounds for $\hat{\mb d}$ improve with $|S_0^*|$, while the bounds for $\hat{\bo\Theta}$ are governed by the smallest singular value of the centered membership matrix $\mb H\mb A^*$.} {These bounds imply entrywise consistency of the continuous-parameter estimators in suitably high-dimensional regimes.}

{

\subsection{Selecting the Latent Dimension $K$}
\label{subsec: selecting K}
The preceding algorithms assume a known $K$, but the same spectral
structure yields a simple selector. Let
$
\mb M$ be $
\mb R$ in the intercept-free case, and be
$(\mb I_N-N^{-1}\mb 1_N\mb 1_N^{\top})\mb R$ when an intercept exists. Given a spectral-noise threshold $\eta_{N,J}>0$, define
$\hat K
=\#\big\{k\leq N\wedge J:\sigma_k(\mb M)>2\eta_{N,J}\big\}.$
The estimate $\widehat K$ can replace $K$ in
Algorithm~\ref{alg: score+spa without intercept}
or~\ref{alg: score+spa with intercept}.
Calibrate $\eta_{N,J}$ using a high-probability bound on
$\|\mathbf E\|$: for Bernoulli data, $\sigma\leq1/2$ gives
a conservative choice; other heteroscedastic models may use
a suitable pilot bound.

\begin{proposition}[Consistency of spectral dimension and embedding-rank selection]
\label{prop: spectral K selection}
Let $\mb M^*$ be defined analogously to $\mb M$, with $\mb R$ replaced by $\mb R^*$. Suppose that the conditions of Proposition~\ref{prop-id-nointercept} hold in the intercept-free model, or that the conditions of Proposition~\ref{prop-identifiability} hold in the model with an intercept. Suppose that, for some $\eta_{N,J}>0$ and $\delta_{N,J}\in(0,1)$,
$
\Pr\big[\|\mb E\|\leq\eta_{N,J}\big]\geq1-\delta_{N,J}$.
If $\sigma_K(\mb M^*)>3\eta_{N,J}$, then
$\Pr(\widehat K=K)\geq1-\delta_{N,J}$. In particular, under Assumption~\ref{assumption: noise}, one may take $\eta_{N,J}=C_0\sigma\sqrt{N\vee J}$ for a sufficiently large universal constant $C_0$, giving
$\Pr(\widehat K=K)=1-O((N\vee J)^{-10})$ whenever
$\sigma_K(\mb M^*)>3C_0\sigma\sqrt{N\vee J}$.
\end{proposition}
}

\section{Statistical Inference}\label{sec-inference}
This section develops statistical inference procedures, along with accompanying theoretical guarantees, for the population parameters $\mb d^*$ and $\bo \Theta^*$. As discussed in Section~\ref{sec:theory}, our assumptions already ensure exact recovery of $\mb A^*$ with high probability, so separate inference for $\mb A^*$ is unnecessary.
{The binary structure yields an oracle regression representation. Once $\widehat{\mb A}\widehat{\bo\Pi}=\mb A^*$, the aligned intercept-free least-squares estimator satisfies
$\widehat{\bo\Theta}\widehat{\bo\Pi}-\bo\Theta^*=\mb E^\top(\mb A^{*\dagger})^\top$.
For the intercept model, the analogous coefficient map is the loading block of $[\mb1_N,\mb A^*]^\dagger$. Thus, after exact recovery, the loading estimator has the same error as regression with the true membership design observed. The distributional approximation accounts for recovery failure.}

To perform statistical inference for $\bo \Theta^*$, we estimate the limiting covariance of $\hat{\bo \Theta}_{j,:}$ from Algorithm~\ref{alg: score+spa without intercept} or Algorithm~\ref{alg: score+spa with intercept}. We focus on settings in which the covariance of each entry $E_{i,j}$ can be expressed as a function $g$ of its corresponding expectation. { Specifically, the function $g$ can be specified as $g(x)=x(1-x)$ for Bernoulli observations and $g(x)=x$ for Poisson
observations. Thus, the diagonal matrices $\mb D_j^*$ defined below explicitly
accommodate heteroskedasticity across entries.
}
{
Let $\hat{\mb R}$ denote the rank-$K$ (without an intercept) or rank-$(K+1)$ (with an intercept) SVD approximation of $\mb R$. For each $j\in[J]$, define $
\mb D_j^*
=
\diag\bigl(g(R_{i,j}^*)\bigr)_{i\in[N]}$ and $
\hat{\mb D}_j
=
\diag\bigl(g(\hat R_{i,j})\bigr)_{i\in[N]}$.
Let $
\mb A^{*,\mathsf{app}}=[\mb 1_N, \mb A^*]$ and $
\hat{\mb A}^{\mathsf{app}}=[\mb 1_N\mid\hat{\mb A}]$.
The population covariance matrices and their plug-in estimators are
\begin{equation}
\label{eq:population-and-estimated-covariances}
\begin{aligned}
\text{Intercept-free:}\quad
\bo\Sigma_j
=&
(\mb A^*)^\dagger
\mb D_j^*
(\mb A^*)^{\dagger\top},\qquad
\hat{\bo\Sigma}_j
=
\hat{\mb A}^{\dagger}
\hat{\mb D}_j
\hat{\mb A}^{\dagger\top};\\
\text{With intercept:}\quad
\bo\Sigma_j
= &
\bigl((\mb A^{*,\mathsf{app}})^\dagger\bigr)_{2:K+1,:}
\mb D_j^*
\bigl((\mb A^{*,\mathsf{app}})^\dagger\bigr)_{2:K+1,:}^{\top},\\
\hat{\bo\Sigma}_j
=&
\bigl((\hat{\mb A}^{\mathsf{app}})^\dagger\bigr)_{2:K+1,:}
\hat{\mb D}_j
\bigl((\hat{\mb A}^{\mathsf{app}})^\dagger\bigr)_{2:K+1,:}^{\top}.
\end{aligned}
\end{equation}
}
The next theorem shows the asymptotic normality of the item parameters estimator $\hat{\bo \Theta}$.
\begin{theorem}
    \label{thm: asymptotic normality for theta^* with/without intercept}
    Suppose that the assumptions of {Supplementary Theorem~S.3} hold for the intercept-free model, or the assumptions of Theorem~\ref{thm: recovery guarantee for A with intercept} and $\sigma_{K+1}^* / \sigma_K^* \gtrsim 1$ hold for the model with an intercept. Additionally, assume that the variance of each entry $R_{i,j}$ satisfies $\mathrm{Var}(R_{i,j}) = g(R_{i,j}^*)$, where $g$ is a fixed Lipschitz function.
    {For the same deterministic envelope $B$ as in Assumption~\ref{assumption: noise}, assume additionally that
    $\mathbb E|E_{i,j}|^3\leq C_{\mathsf{mom}} B\,\operatorname{Var}(E_{i,j})$ for all $i\in[N]$, $j\in[J]$,
    where $C_{\mathsf{mom}}>0$ is a fixed constant independent of $N,J,K,i,j$. This condition concerns the original noise entries, including when Assumption~\ref{assumption: noise} is satisfied through bounded approximants. Assume further that the noise variance satisfies}
    {\small\begin{align*}
        & \max\Big\{ \frac{K^{\frac72} \mu_1 B^2 }{N},   \frac{\kappa^* {\sigma} \kappa^2(\mb A^*) K^2  \log(N\vee J) \sqrt{\mu_1 \mu_2}}{ \sqrt{N \wedge J}}  \Big\} = o( \min_{i\in[N], j\in[J]} \mathrm{Var}(E_{i,j}) ), ~ \text{(without intercept)} ,\\
        & \max\Big\{ \frac{K^{\frac72}\mu_1 B^2 }{|S_0^*|},    \frac{\kappa^* {\sigma} \kappa(\mb A^*)^2 K^2  \log(N\vee J) \sqrt{\mu_1 \mu_2} N}{\sqrt{N \wedge J} {|S_0^*|}}  \Big\} = o( \min_{i\in[N], j\in[J]} \mathrm{Var}(E_{i,j}) ),~\text{(with intercept)}.
    \end{align*}}
    {Let $\hat{\bo\Pi}$ align $\hat{\mb A}$ with $\mb A^*$ on exact recovery, defined arbitrarily otherwise. Write $\hat{\bo\Sigma}_j^{\mathsf{al}}\coloneqq\hat{\bo\Pi}\t\hat{\bo\Sigma}_j\hat{\bo\Pi}$ for the covariance estimator in the same feature order.}
    {Then, for each $j\in[J]$,}
    \begin{equation}
        \sup_{\mb z \in \mathbb R^{K}}\Big|\bb P\big[ \big(\hat{\bo \Theta}_{j,:} \hat{\bo \Pi} - \bo \Theta_{j,:}^* \big) {(\hat{\bo\Sigma}_j^{\mathsf{al}})^{-\frac12}} \leq \mb z\big] -  \Phi(\mb z)\Big| = o(1),\footnote{The statistic is defined arbitrarily when the covariance estimate is not positive definite.}
    \end{equation}
    {where $\Phi$ is the distribution function of $\mathcal N(\mb 0,\mb I_K)$.}

\end{theorem}

{
Section~S.4 of the Supplementary Material verifies the third-moment condition for bounded, Bernoulli, and Poisson noise under the stated envelope conditions and shows that the normal-approximation rates are unchanged.
}

We next explain the conditions under which Theorem~\ref{thm: asymptotic normality for theta^* with/without intercept} ensures asymptotically valid type-I error control. In addition to the exact-recovery assumptions and the third-moment condition, distributional convergence requires the displayed lower bounds on the minimum variance of the entries. Assuming $\kappa^*$, $\kappa(\mb A^*)$, $K$, $\mu_1$, $\mu_2$, $N / {|S_0^*|}$, and $|\log(N/J)|$ are all $O(1)$, asymptotic normality holds for both settings if ${\max\{B,\sigma\}}\leq C_1 (\log (N \vee J))^{C_2}$ and $\min_{i\in[N], j\in[J]} \mathrm{Var}(E_{i,j}) \geq C_3$ for some constants $C_1, C_2, C_3 > 0$. This, in turn, guarantees valid type-I error control.

{
The intercept-free inference experiments use an alternative spectral covariance estimator: they average empirical singular-vector rows within each estimated pure-profile group, collect these averages in $\bar{\mb U}_{\mathsf{pure}}$, and form $\hat{\mb M}=\mb U\bar{\mb U}_{\mathsf{pure}}^\top$ and $\hat{\bo\Sigma}_j^{\mathsf{sp}}=\hat{\mb M}^\top\hat{\mb D}_j\hat{\mb M}$. Their loading estimates remain unthresholded least-squares estimates. Section~S.4.2 proves a covariance-comparison lemma and a fixed-$K$, tested-item corollary, and verifies its conditions for the asymptotic designs underlying the reported inference studies. This justifies that implementation in those regimes; the covariance formula in Theorem~\ref{thm: asymptotic normality for theta^* with/without intercept} remains the regression-based formula.
}

\section{Simulation Studies}\label{sec-simulation}
We evaluate CRYSTAL with and without intercepts using Bernoulli and Poisson observations, two common settings for overlapping clustering \citep{Ma2020GDINA,zhou2025covariate}. {The theory accommodates broader observation models under the mean, noise, and inference conditions stated in Sections~\ref{sec-geometry}, \ref{sec:theory}, and~\ref{sec-inference}.}

{For Bernoulli observations, the parameter class in Section~\ref{sec-geometry} ensures valid population probabilities. The reported simulations use the unprojected least-squares estimates analyzed in Section~\ref{sec-inference}. Consistency controls their distance to the feasible mean space. When fitted probabilities are required to lie in $[0,1]$ exactly, one can fix $\widehat{\mb A}$ and project the intercept and loading estimates onto the convex set defined by $0\leq d_j+\widehat{\mb A}_{i,:}\bo\Theta_{j,:}^{\top}\leq1$ for all observed rows. This enforces finite-sample feasibility, including at boundary means.}

\subsection{Simulation to Assess Parameter Estimation}
\label{sec:sim_est}
We compare CRYSTAL with EM-based marginal maximum likelihood estimation (MMLE) for the intercept-free Additive Cognitive Diagnostic Model (ACDM) \citep{dela2011generalized}, using the MMLE implementation in the \texttt{R} package \texttt{GDINA} \citep{Ma2020GDINA}. The simulation uses a sparse loading support $\mb Q$, with $q_{jk}=0$ implying $\theta_{jk}=0$. This structure reflects the design of educational assessment items, which typically measure only a subset of skills \citep{templin2006measurement}, and plays an important role in identifiability for cognitive diagnosis models \citep{xu2018identifying}. Although our identifiability results (Propositions~\ref{prop-id-nointercept}--\ref{prop-identifiability}) do not require item-level sparsity, we adopt this setting to facilitate comparison with the CDM literature.

Both methods fit the same model, but MMLE receives the oracle Q-matrix, whereas CRYSTAL estimates it by thresholding its fitted loadings. CRYSTAL therefore undertakes the additional task of recovering loading support. This support-estimation step, related to existing Q-matrix estimation methods \citep{liu2012data, chen2015statistical}, is distinct from the loading tests developed in Section~\ref{sec-inference}. Following established simulation settings \citep{gu2023joint}, we use $N=3000$, $J=1000$, and $K\in\{10,12,14,16\}$, with 100 independent replicates per setting. Section~S.7.1 provides the data-generation details. Additional CRYSTAL runs at $K\in\{20,25,30\}$ assess performance beyond the dimensions included in the paired MMLE comparison.

Table~\ref{tab:sim_com} reports the results. In the paired comparison, both methods recover the binary latent features exactly in every replicate, while CRYSTAL is substantially faster. Its computational advantage comes from avoiding enumeration over binary profiles; Section~\ref{sec-method} gives its matrix-operation costs. CRYSTAL has slightly larger loading-estimation errors than MMLE, reflecting a comparison between estimated, thresholded support and oracle support. Nevertheless, it achieves competitive accuracy with substantially shorter fit times and maintains low estimation error in the additional large-$K$ runs.

The simulation designs are compatible with the signal-strength conditions in Section~\ref{sec:theory}, and the observed exact recovery agrees with the theoretical guarantees under these regimes.

\begin{table}[!h]
\centering
\renewcommand{\arraystretch}{1}

\begin{tabular}{c|c|ccccccc}
\hline
 & $K$ & 10 & 12 & 14 & 16 & 20 & 25 & 30 \\ \hline
\multirow{2}{*}{Time (s)}
 & CRYSTAL & 0.729 & 0.865 & 1.01 & 1.15 & 1.47 & 1.85 & 2.27 \\
 & MMLE    & 9.43  & 20.3  & 68.6 & 277  & --   & --   & --   \\ \hline
\multirow{2}{*}{$\mathbf A/10^{-5}$}
 & CRYSTAL & 0 & 0 & 0 & 0 & 0.167 & 1.19 & 5.27 \\
 & MMLE    & 0 & 0 & 0 & 0 & --      & --      & --      \\ \hline
\multirow{2}{*}{$\mathbf\Theta/10^{-3}$}
 & CRYSTAL & 2.11 & 1.81 & 1.59 & 1.45 & 1.30 & 1.20 & 1.20 \\
 & MMLE    & 1.87 & 1.57 & 1.34 & 1.17 & --   & --   & --   \\ \hline
\end{tabular}
\caption{
{Comparison of MMLE and CRYSTAL across different values of $K$ under
the two-identity-matrix setting. Metrics for $\mathbf A$ and
$\mathbf\Theta$ are mean absolute errors, and entries are averaged
over 100 independent replicates. Dashes indicate that MMLE was not
run. Runtime is the mean elapsed time of the estimator. Each simulation is performed on Intel Xeon Gold 6226 2.9 Ghz CPU using a single core for each replicate.}
}
\label{tab:sim_com}
\end{table}
\color{black}

To assess CRYSTAL beyond the computational limits of MMLE, we also consider larger latent dimensions $K \in \{20, 25, 30\}$ for both Bernoulli and Poisson data.
For the Bernoulli case, $\mathbf{A}$, $\mathbf{Q}$, and $\mathbf{\Theta}$ are generated as in the previous simulation. We vary the ratio $N/J \in \{1/5, 1, 5\}$, with $\min\{N,J\}$ ranging across $\{500, 1000, 1500, 2000\}$. Representative results for the balanced case $N=J$ are presented in Supplementary Figure~\ref{fig:sim_sp_bern}. Additional aspect-ratio settings and diagnostics on the diversity of generated overlapping structures are reported in Section~S.8 of the Supplementary Material.
For the Poisson case, we evaluate the performance of CRYSTAL under both sparse and non-sparse specifications of the item parameters $\mb \Theta$. Imposing a sparse structure on $\mb \Theta$ is a standard approach to enhance interpretability when modeling sparse responses, like in environmental studies \citep{zhou2025covariate}.
The sparse and dense Poisson data-generation details are provided in Section~S.7.2 of the Supplementary Material. The ($N, J$) and replication counts are the same as in the Bernoulli case.

As $N$ and $J$ increase, the estimation error empirically decreases, consistent with the theoretical pattern in Section \ref{sec:theory}. Even with limited sample sizes and large $K$, the error remains well-controlled. Notably, the estimation error for $\mathbf{\Theta}$ actually decreases as $K$ increases. This counterintuitive trend is attributable to sparsity: as $K$ grows, the proportion of nonzero entries in $\mathbf{\Theta}$ diminishes. Consequently, once $N$ and $J$ are sufficient to recover the sparsity structure accurately, the estimation error drops more rapidly for higher $K$. Furthermore, at a moderate sample size of $N=2000$, CRYSTAL achieves exact recovery in nearly all scenarios, even for the challenging case of $K=30$. Additional Poisson sparse and dense loading results are reported in Section~S.8 of the Supplementary Material.

Figure \ref{fig:sim_int} presents
simulation results for the Poisson case with the intercept. The intercept $\mathbf{d}$ is fixed at $0.5$ for all entries. The data-generation details for $\mathbf A$, $\mathbf Q$, and $\mathbf\Theta$ are provided in Section~S.7.3 of the Supplementary Material. We set $N=J$ ranging from $\{500, 1000, 1500, 2000\}$, with $K$ varying among $\{10, 12, 15\}$. Each experiment condition is replicated 100 times. For this experiment, the implementation uses the empirical cutoff $\widehat s_{i_0}\log(N\vee J)$, where $\widehat s_{i_0}$ is the estimated standard deviation of the leading singular coordinate at the row with the smallest leading-coordinate value. The multiplier is one. Section~S.6.4 gives the working-variance formula and the study-specific numerical settings.

This experiment uses the Poisson implementation described in Section~S.6.4: membership recovery centers the first $K$ singular coordinates even when $K_0=K+1$, and the reported loading estimates are thresholded after joint least squares. The estimation error for all parameters decreases as the sample size $N$ increases, and at $N=2000$, the implementation achieves exact recovery in all simulated cases. These results demonstrate accurate membership recovery and parameter estimation in the sparse Poisson intercept setting.

\begin{figure}[h!]
    \centering
    \includegraphics[width=0.65\linewidth]{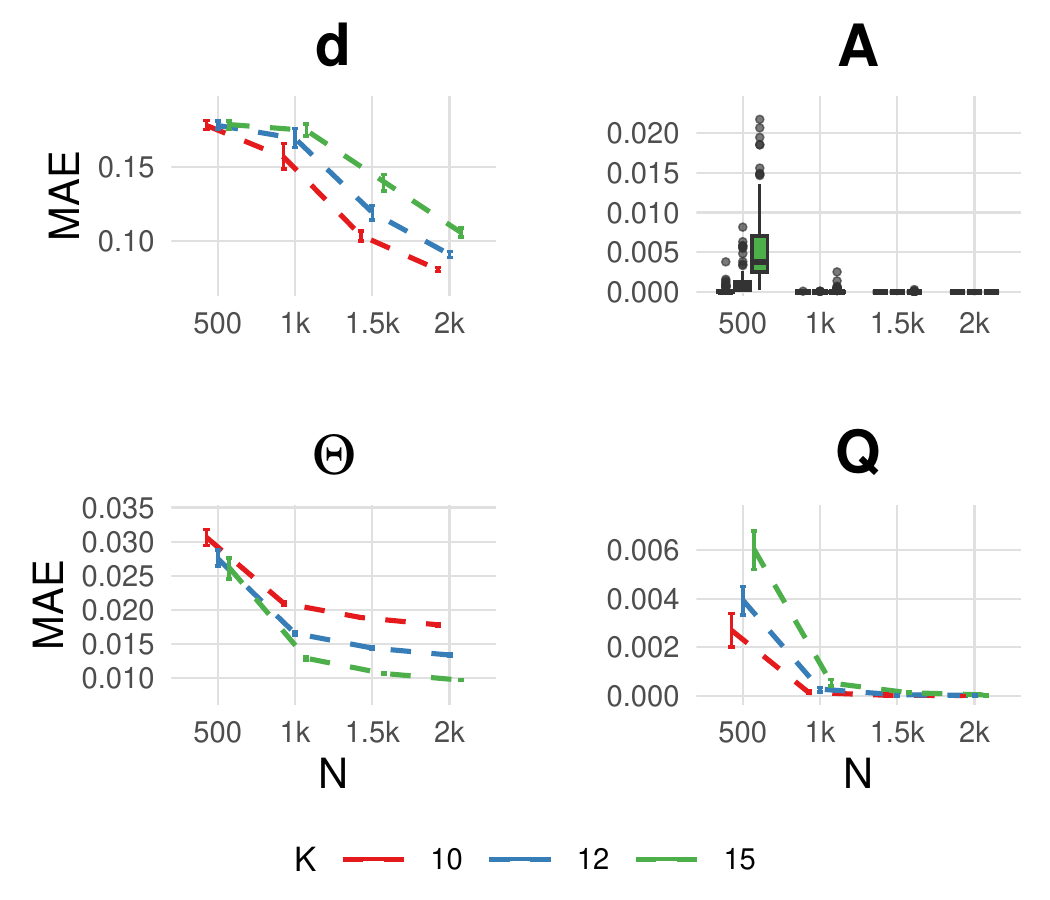}
    \caption{Poisson simulations with an intercept and $N=J$. Panels report mean absolute error versus $N$; curves denote $K$, and error bars span the 25th--75th percentiles across replicates.
    }
    \label{fig:sim_int}
\end{figure}

\subsection{Simulation to Assess Statistical Inference}
\label{sec:inference}
We next present simulations to assess our inference results.
We conduct simulations for both Bernoulli and Poisson data. The data-generation details are provided in Section~S.7.4 of the Supplementary Material. The implemented spectral covariance and its fixed-$K$ justification are described in Section~S.4.2.

We test the null hypothesis that specific entries in the target row equal to certain value, that is $H_0:\theta_{j,\mathcal{I}}=0.4\mb 1$, and $H_1:\theta_{j,\mathcal{I}}\neq 0.4\mb 1$, where $\mathcal{I}\subseteq [K]$.
Further, we evaluate the power of such tests under two scenarios. For both tests, we set the null hypothesis to be $H_0: \btheta_{j,2:3}=0.4\mathbf{1}_2 $. The alternative hypotheses for the two cases are $H_1:\btheta_{j,2:3}=(0.3,0.3) $, and $H_1:\btheta_{j,2:3}=(0.3,0.4) $, respectively. For all simulations, we set $K=3$ and vary $N=J$ across $\{500, 1000, 2000, 4000\}$. The significance level is $\alpha = 0.05$. In each simulation setting, we perform 1000 independent replicates and calculate the empirical rejection rates.

The average rejection rates for Bernoulli and Poisson data are in Table~\ref{tab:inf_ber} and Supplementary Table~\ref{tab:inf_pois}, respectively. {For the Bernoulli case, the empirical type-I error for single-entry tests converges fast to the nominal level, and is well-controlled at $N=2000$. Joint tests for multiple entries are more challenging due to the estimation of the covariance matrix. However, with the increase of $N$, the rejection rate converges to the nominal level.} Furthermore, as $N$ increases, the power of both single and joint tests progressively approaches 1. {Similarly, the Poisson case benefits from a stronger signal-to-noise ratio, allowing for empirical type-I error converges well to the nominal level at $N=500$ for both single and multiple entry tests.}

\begin{table}[h!]
\centering

\resizebox{0.65\textwidth}{!}{%
\begin{tabular}{ccccccc}
\toprule
\multirow{2}{*}{Setting}
& \multirow{2}{*}{$H_0$}
& \multirow{2}{*}{$H_1$}
& \multicolumn{4}{c}{Sample Size ($N=J$)} \\
\cmidrule(lr){4-7}
& & & 500 & 1000 & 2000 & 4000 \\
\midrule
\multirow{2}{*}{$H_0$ is true}
& $0.4$ & $\neq 0.4$ & 0.075 & 0.058 & 0.049 & 0.042 \\
& $(0.4,0.4)$ & $\neq(0.4,0.4)$ & 0.070 & 0.064 & 0.059 & 0.042 \\
\addlinespace
\multirow{2}{*}{$H_1$ is true}
& $(0.4,0.4)$ & $(0.3,0.3)$ & 1.000 & 1.000 & 1.000 & 1.000 \\
& $(0.4,0.4)$ & $(0.3,0.4)$ & 0.880 & 0.986 & 1.000 & 1.000 \\
\bottomrule
\end{tabular}%
}
\caption{{Average rejection rates over 1000 independent replications for Bernoulli data at significance level $\alpha=0.05$. The top half reports type-I error under the null, and the bottom block reports empirical power under the listed alternatives.}}
\label{tab:inf_ber}
\end{table}

Supplementary Section~S.8 provides additional Q-Q plots for both noise models, consistent with the rejection rates in Table~\ref{tab:inf_ber} and Supplementary Table~\ref{tab:inf_pois}.

\section{Real Data Applications}\label{sec-data}

\subsection{Cognitive Diagnosis from Educational Assessment Data}

In this section, we apply the CRYSTAL method to the Trends in International Mathematics and Science Study (TIMSS) 2011 dataset, available from the \href{https://timssandpirls.bc.edu/timss2011/international-database.html}{TIMSS International Database}. The dataset assesses 4th and 8th grade students across a variety of countries, recording their responses to mathematics and science items. For our analysis, we select a subset of 8th grade students from England, USA, Finland, Israel, and Singapore, focusing on a subset of 26 mathematics questions. Responses from students are binary, with 1 denoting a correct response and 0 denoting an incorrect response. After removing observations with missing values, we obtain a final sample with dimensions $(N,J)=(2070, 26)$.

For the TIMSS analysis, we use the application-adapted CRYSTAL algorithm. Details are provided in Section~S.9.1 of the Supplementary Material. We leverage the reference Q-matrix provided by TIMSS in the dataset for estimation, which is constructed by the domain knowledge measured by each question item. First, we estimate the binary latent feature matrix via Algorithm S.1. Subsequently, given the Q-matrix support, we jointly estimate the intercept and permitted loading coefficients by a separate regression for each item, as described in Algorithm S.2 of the Supplement. The joint parameter-estimation step in Algorithm~\ref{alg: score+spa with intercept} corresponds to the fully dense case $\mb Q=\mb 1_{J\times K}$.

\begin{figure}[h!]
    \centering
    \includegraphics[width=0.5\linewidth]{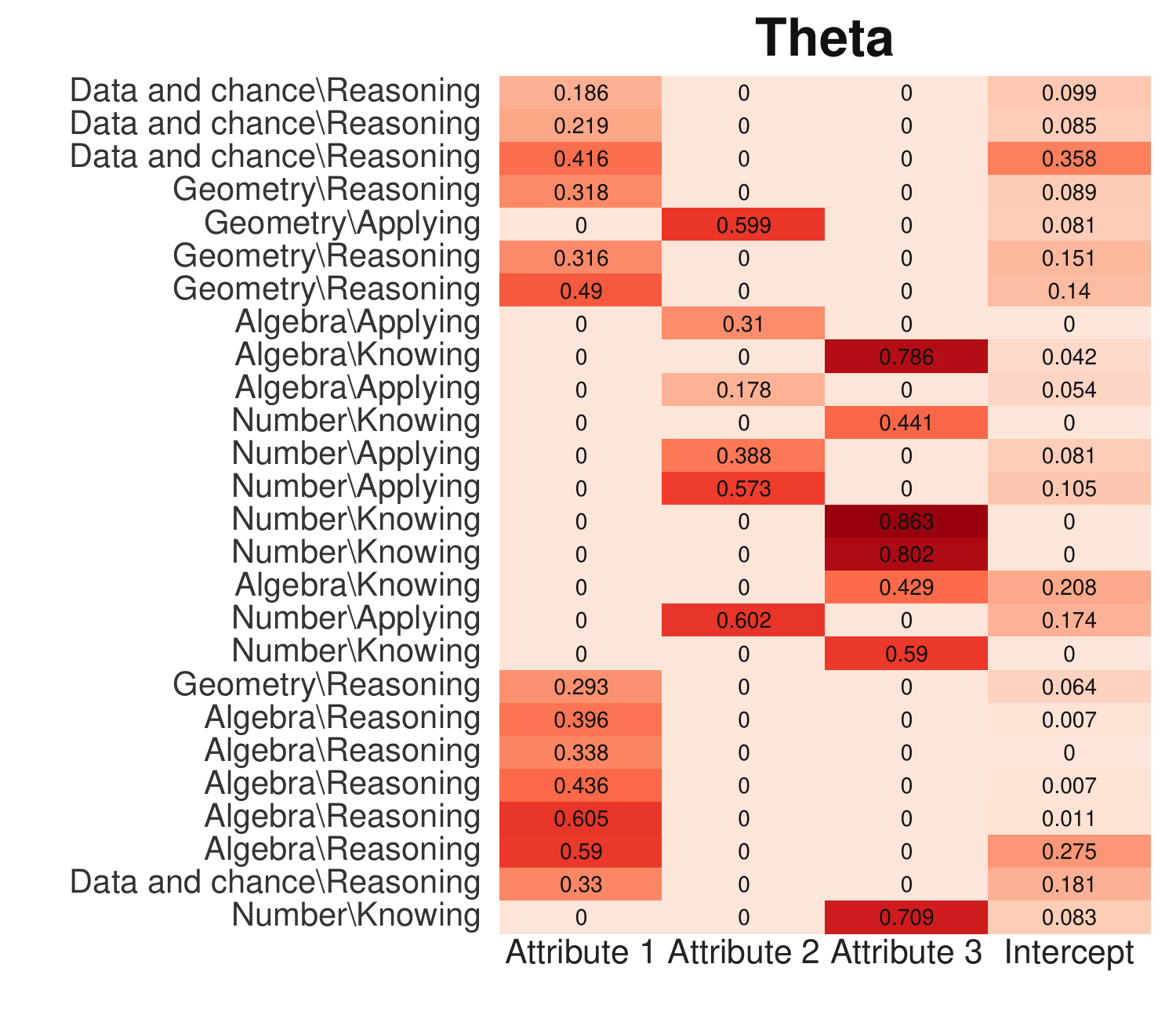}
    \caption{Estimated TIMSS item-parameter $\hat{\bo\Theta}$ heatmap. Each entry reports the fitted item-response loading (item parameter) before calibration, with darker colors indicating larger fitted values. The estimated sparsity patterns indicate that we can interpret latent skill attribute 1 as ``Reasoning''; attribute 2 as ``Applying'', and attribute 3 as ``Knowing''.}
    \label{fig:timss_theta}
\end{figure}

Figure~\ref{fig:timss_theta} shows the estimated item-parameter heatmap. The fitted pattern is broadly consistent with the TIMSS cognitive-domain labels used to name the latent attributes as \emph{Reasoning}, \emph{Applying}, and \emph{Knowing}.
Under the fitted model, the intercept represents the baseline probability of answering an item correctly for a student who possesses none of the measured latent abilities. The larger fitted loadings for Knowing are consistent with its role as a basic competency relative to Reasoning and Applying.

\subsection{Overlapping Habitat Discovery from Ecology Data}
Next, we demonstrate CRYSTAL in an ecology dataset. Birds serve as an important instrument for monitoring environmental changes. Here, we analyze a \href{https://datadryad.org/dataset/doi:10.5061/dryad.bzkh189br}{Scandinavian bird dataset} \citep{piirainen2023species}, a widely used benchmark in environmental research \citep{ovaskainen2020joint}.
While this problem has traditionally been approached using continuous latent variable models \citep{norberg2019comprehensive}, recent work has adopted discrete latent variable models with overlapping clustering structures to improve interpretability while maintaining model expressivity \citep{scherting2024inferring, zhou2025covariate}.

The original data record species abundance across various locations annually from 1975 to 2016. To avoid temporal dependence, we select data exclusively from the year 2008. After removing rare species following the recommendations of \citet{piirainen2023species}, the final dimension of the dataset is $(N,J)=(122,1283)$, where $N$ is the number of species and $J$ the number of observation sites. We apply bi-cross-validation \citep{owen2009bi, owen2016bi} on the dataset and determine the number of latent features as $K=4$.

\begin{figure}[h!]
    \centering
    \includegraphics[width=0.36\linewidth]{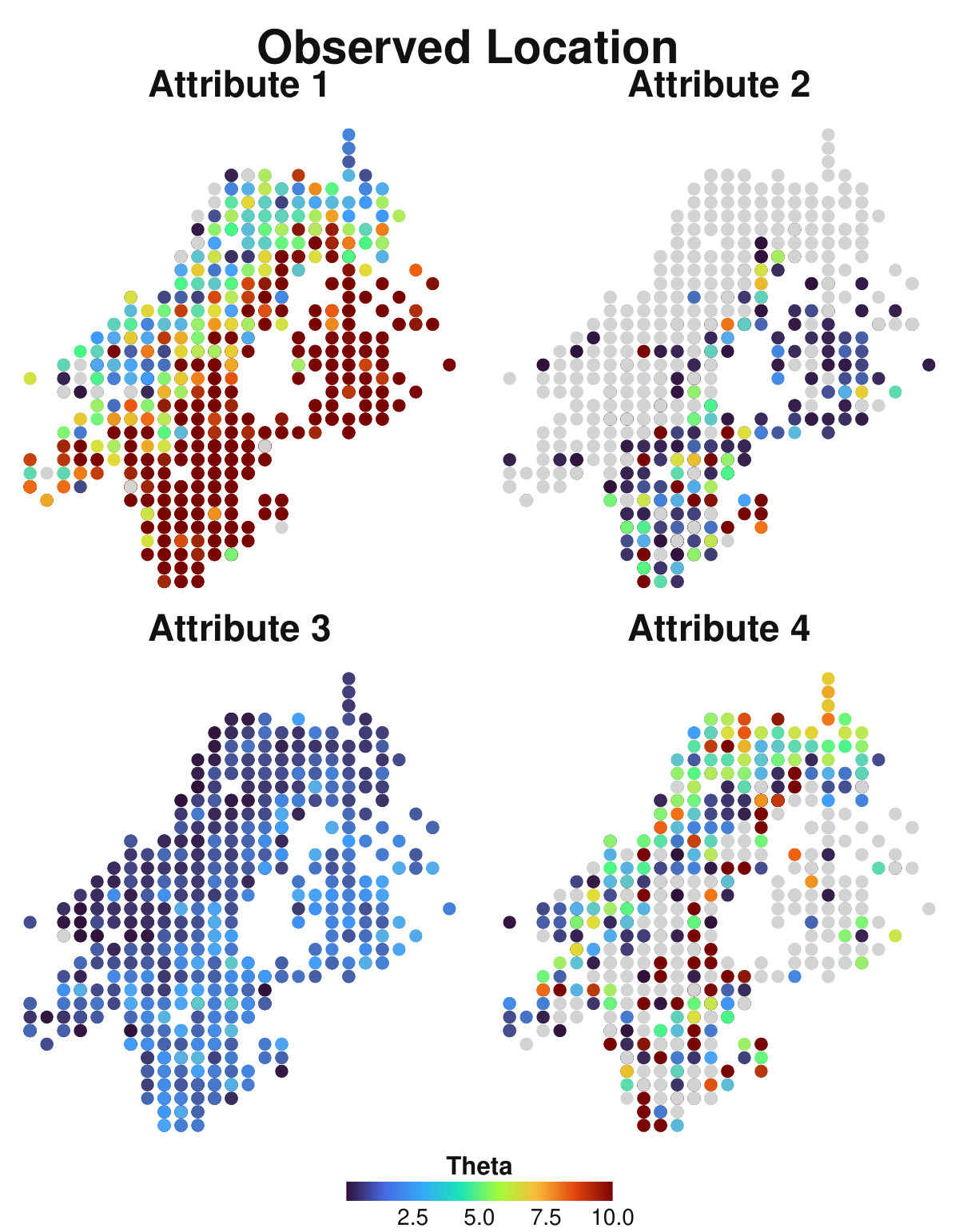}
    \caption{Spatial support of the estimated item parameters for the four recovered ecological attributes. Red points indicate locations with nonzero estimated support for the corresponding attribute; grey points indicate zero support.}
    \label{fig:eco_loc}
\end{figure}

To obtain interpretable spatial support, we first estimate the loadings by least squares and then apply a variance-scaled threshold using the Poisson mean--variance relation. Section~S.9.4 gives the threshold formula and the residual-dependence diagnostic. Supplementary Figure~\ref{fig:eco_A} shows the full species-by-feature assignment matrix; Figure~\ref{fig:eco_loc} displays the spatial map of the estimated item-parameter support. Next, we summarize the dominant taxonomic and spatial patterns associated with each recovered feature.

From Supplementary Figure~\ref{fig:eco_A}, we observe that the estimated binary feature matrix assigns an all-zero profile to 18 species. Although the population formulation of the without-intercept model precludes all-zero latent profiles, such profiles emerge in finite samples from the entrywise thresholding step in Algorithm 1. Prior to thresholding, each entry acts as a continuous score reflecting a species' affinity for the corresponding latent attribute. When a species occurs very rarely across observation sites, these continuous scores fall below the 0.5 threshold across all $K$ attributes, so the algorithm automatically assigns an all-zero discrete profile. Crucially, 17 of these 18 species are independently classified as critically endangered, endangered, vulnerable, or near threatened \citep{piirainen2023species}. This finding aligns closely with the ecological interpretation that rare or threatened species have sparse occurrences and do not associate strongly with any of the predominant community assemblages.
\color{black}

In the fitted model, the remaining species-by-feature assignments align closely with known species characteristics. To form a basis for interpretation, we compare the estimated binary latent features with species background information, focusing on phenotypic traits and migratory status. Regarding the specific attributes,
Attribute 1 is enriched for resident birds of the order Passeriformes, whereas Attribute 2 is enriched for species from the orders Anseriformes and Charadriiformes. Attribute 3 is composed predominantly of Passeriformes. Finally, Attribute 4 is enriched for birds outside the Passeriformes order, despite Passeriformes comprising the majority of species in the data.

The estimated support of the item-parameter matrix aligns with the species interpretations above and with prior literature.
Attribute 1 has support across much of Scandinavia, consistent with resident birds. Attribute 2 has support concentrated in southern coastal regions, consistent with the distributions of Anseriformes (waterfowl) and Charadriiformes (shorebirds). While the spatial pattern for Attribute 3 resembles that of Attribute 1, the associated parameter values are smaller, consistent with the overlap between resident birds and Passeriformes. Finally, Attribute 4 has support concentrated in northern Scandinavia, suggesting a borderline arctic-tundra pattern consistent with results in \citet{zhou2025covariate}.

\section{Discussion}\label{sec-discussion}
CRYSTAL turns the combinatorial problem of recovering overlapping binary profiles into a geometric problem in a low-dimensional singular subspace. The parallelotope structure makes this reduction possible and supports scalable estimation and statistical inference for models with and without intercepts.

One contribution of this work worth mentioning in the context of cognitive diagnostic modeling is the connection between the asymptotic inference theory and Q-matrix assessment.
Existing Q-matrix estimation methods \citep{liu2012data, chen2015statistical, xu2018identifying} typically rely on likelihood-based procedures whose computational cost scales exponentially with the number of attributes $K$, and formal type-I error guarantees are largely unavailable in the high-dimensional regime.
By contrast, the asymptotic normality established in Theorem~\ref{thm: asymptotic normality for theta^* with/without intercept} supports entrywise and joint loading-support tests on an item-by-item basis: for any fixed item $j$ and subset of attributes $\mathcal{I}\subseteq[K]$, one can test $H_0:\theta_{j,\mathcal{I}}=\mathbf{0}$ at a controlled type-I error level, {under the signal and variance conditions of that theorem, with the recovery-failure probability accounted for}.
These item-level tests provide a computationally scalable route to data-driven Q-matrix estimation.
We note, however, that the current theory does not provide simultaneous error control over the full $J\times K$ Q-matrix; extending the inference framework to cover multiplicity-adjusted guarantees such as FWER or FDR control across all item-attribute pairs remains an important direction for future work.

Proposition~\ref{prop-id-nointercept} establishes intercept-free identifiability without a nonnegativity restriction on the loadings. Proposition~\ref{prop-identifiability} uses nonnegative loadings to establish identifiability with an intercept. Although we use Bernoulli observations as a primary motivating example, CRYSTAL is not limited to Bernoulli models or their associated parameter-space constraints. We further extend the framework to relax the nonnegativity assumptions on item parameters and accommodate nonlinear link functions. Sections~S.10 and~S.11 of the Supplementary Material present these extensions, together with new identifiability guarantees, corresponding algorithmic extensions, and supporting numerical simulations.
\color{black}

Several additional future extensions are of interest. First, the current methods and theoretical results are developed under independent noise and linear mean structure. It would be valuable to extend the theory to more general dependence structures and to the nonlinear algorithms studied empirically in the supplement. Second, Section~\ref{subsec: selecting K} provides a consistent spectral selector of the latent dimension under a suitable noise bound. Developing practical calibration procedures for this bound and evaluating sensitivity to dimension-selection errors remain useful directions. Third, although the interaction experiment in Section~S.12.1 of the Supplementary Material provides empirical evidence on robustness to a structured departure from additivity, the current theory does not quantify misspecification error. Establishing recovery and inference guarantees under broader departures from the assumed latent feature model remains an important direction. {Fourth, assessing the pure profile assumption for the overlapping clustering structure remains an open problem. Recent work by \citet{freyaldenhoven2025testability} develops a test for the anchor-word assumption in topic models. Adapting this framework to overlapping clustering can provide a principled diagnostic for the pure-profile assumption underlying our method and represents an important direction for future research.}

\singlespacing
{\small
\paragraph{Supplementary Material.}~ The Supplementary Material contains the proofs of all theoretical results and additional numerical results.

}

{\small
\bibliographystyle{apalike}
\bibliography{ref}}

@article{bandeira2016sharp,
  title={Sharp nonasymptotic bounds on the norm of random matrices with independent entries},
  author={Bandeira, Afonso S and Van Handel, Ramon},
  journal={The Annals of Probability},
  volume={44},
  number={4},
  pages={2479--2506},
  year={2016},
  publisher={Institute of Mathematical Statistics}
}

@article{tatsuoka1983rule,
  title={Rule space: An approach for dealing with misconceptions based on item response theory},
  author={Tatsuoka, Kikumi K},
  journal={Journal of Educational Measurement},
  pages={345--354},
  year={1983},
  publisher={JSTOR}
}

@article{loffler2021optimality,
  title={Optimality of spectral clustering in the {G}aussian mixture model},
  author={L{\"o}ffler, Matthias and Zhang, Anderson Y and Zhou, Harrison H},
  journal={The Annals of Statistics},
  volume={49},
  number={5},
  pages={2506--2530},
  year={2021},
  publisher={Institute of Mathematical Statistics}
}

@article{zhang2024leave,
  title={Leave-one-out singular subspace perturbation analysis for spectral clustering},
  author={Zhang, Anderson Y and Zhou, Harrison Y},
  journal={The Annals of Statistics},
  volume={52},
  number={5},
  pages={2004--2033},
  year={2024},
  publisher={Institute of Mathematical Statistics}
}

@article{mao2021mm,
  title={Estimating mixed memberships with sharp eigenvector deviations},
  author={Mao, Xueyu and Sarkar, Purnamrita and Chakrabarti, Deepayan},
  journal={Journal of the American Statistical Association},
  volume={116},
  number={536},
  pages={1928--1940},
  year={2021},
  publisher={Taylor \& Francis}
}

@article{devroye2018total,
  title={The total variation distance between high-dimensional Gaussians with the same mean},
  author={Devroye, Luc and Mehrabian, Abbas and Reddad, Tommy},
  journal={arXiv preprint arXiv:1810.08693},
  year={2018}
}

@article{chen2024generalized,
  title={Generalized grade-of-membership estimation for high-dimensional locally dependent data},
  author={Chen, Ling and Huang, Chengzhu and Gu, Yuqi},
  journal={Journal of the American Statistical Association},
  pages={1--15},
  year={2026},
  publisher={Taylor \& Francis}
}

@article{brailovskaya2024universality,
  title={Universality and sharp matrix concentration inequalities},
  author={Brailovskaya, Tatiana and van Handel, Ramon},
  journal={Geometric and Functional Analysis},
  volume={34},
  number={6},
  pages={1734--1838},
  year={2024},
  publisher={Springer}
}

@article{bhattacharya2023inferences,
  title={Inferences on mixing probabilities and ranking in mixed-membership models},
  author={Bhattacharya, Sohom and Fan, Jianqing and Hou, Jikai},
  journal={Journal of the American Statistical Association},
  pages={1--12},
  year={2026},
  publisher={Taylor \& Francis}
}

@article{chen2020sparse,
  title={A sparse latent class model for cognitive diagnosis},
  author={Chen, Yinyin and Culpepper, Steven and Liang, Feng},
  journal={Psychometrika},
  volume={85},
  number={1},
  pages={121--153},
  year={2020},
  publisher={Springer}
}

@article{jin2015score,
  title={Fast community detection by score},
  author={Jin, Jiashun},
  journal={The Annals of Statistics},
  volume={43},
  number={1},
  pages={57--89},
  year={2015},
  publisher={Institute of Mathematical Statistics}
}

@article{chen2021spectral,
  title={Spectral methods for data science: A statistical perspective},
  author={Chen, Yuxin and Chi, Yuejie and Fan, Jianqing and Ma, Cong and others},
  journal={Foundations and Trends{\textregistered} in Machine Learning},
  volume={14},
  number={5},
  pages={566--806},
  year={2021},
  publisher={Now Publishers, Inc.}
}

@article{gu2020partial,
  title={Partial identifiability of restricted latent class models},
  author={Gu, Yuqi and Xu, Gongjun},
  journal={The Annals of Statistics},
  volume={48},
  number={4},
  pages={2082--2107},
  year={2020},
  publisher={JSTOR}
}

@article{gu2019learning,
  title={Learning attribute patterns in high-dimensional structured latent attribute models},
  author={Gu, Yuqi and Xu, Gongjun},
  journal={Journal of Machine Learning Research},
  volume={20},
  number={115},
  pages={1--58},
  year={2019}
}

@inproceedings{heller2007nonparabayes,
  title={A nonparametric {B}ayesian approach to modeling overlapping clusters},
  author={Heller, Katherine A and Ghahramani, Zoubin},
  booktitle={Artificial Intelligence and Statistics},
  pages={187--194},
  year={2007},
  organization={PMLR}
}

@article{doshi2009correlated,
  title={Correlated non-parametric latent feature models},
  author={Doshi-Velez, Finale and Ghahramani, Zoubin},
  journal={Uncertainty in Artificial Intelligence},
  year={2009}
}

@article{frank2012multi,
  title={Multi-assignment clustering for {B}oolean data},
  author={Frank, Mario and Streich, Andreas P and Basin, David and Buhmann, Joachim M},
  journal={Journal of Machine Learning Research},
  volume={13},
  pages={459--489},
  year={2012},
  publisher={JMLR. org}
}

@article{chen2020structured,
  title={Structured latent factor analysis for large-scale data: Identifiability, estimability, and their implications},
  author={Chen, Yunxiao and Li, Xiaoou and Zhang, Siliang},
  journal={Journal of the American Statistical Association},
  volume={115},
  number={532},
  pages={1756--1770},
  year={2020},
  publisher={Taylor \& Francis}
}

@article{zhang2023statistical,
  title={Statistical applications to cognitive diagnostic testing},
  author={Zhang, Susu and Liu, Jingchen and Ying, Zhiliang},
  journal={Annual Review of Statistics and Its Application},
  volume={10},
  number={1},
  pages={651--675},
  year={2023},
  publisher={Annual Reviews}
}

@article{ni2020double,
  title={Bayesian double feature allocation for phenotyping with electronic health records},
  author={Ni, Yang and M{\"u}ller, Peter and Ji, Yuan},
  journal={Journal of the American Statistical Association},
  volume={115},
  number={532},
  pages={1620--1634},
  year={2020},
  publisher={Taylor \& Francis}
}

@Article{Ma2020GDINA,
  title = {{GDINA}: An {R} Package for Cognitive Diagnosis Modeling},
  author = {Wenchao Ma and Jimmy {de la Torre}},
  journal = {Journal of Statistical Software},
  year = {2020},
  volume = {93},
  number = {14},
  pages = {1--26},
  doi = {10.18637/jss.v093.i14},
}

@article{piirainen2023species,
  title={Species distributions models may predict accurately future distributions but poorly how distributions change: A critical perspective on model validation},
  author={Piirainen, Sirke and Lehikoinen, Aleksi and Husby, Magne and K{\aa}l{\aa}s, John Atle and Lindstr{\"o}m, {\AA}ke and Ovaskainen, Otso},
  journal={Diversity and Distributions},
  volume={29},
  number={5},
  pages={654--665},
  year={2023},
  publisher={Wiley Online Library}
}

@article{owen2016bi,
author = {Art B. Owen and Jingshu Wang},
title = {{Bi-Cross-Validation for Factor Analysis}},
volume = {31},
journal = {Statistical Science},
number = {1},
publisher = {Institute of Mathematical Statistics},
pages = {119 -- 139},
year = {2016},
doi = {10.1214/15-STS539},
URL = {https://doi.org/10.1214/15-STS539}
}

@article{owen2009bi,
author = {Art B. Owen and Patrick O. Perry},
title = {{Bi-cross-validation of the SVD and the nonnegative matrix factorization}},
volume = {3},
journal = {The Annals of Applied Statistics},
number = {2},
publisher = {Institute of Mathematical Statistics},
pages = {564 -- 594},
year = {2009},
doi = {10.1214/08-AOAS227},
URL = {https://doi.org/10.1214/08-AOAS227}
}

@article{jin2024mixed,
  title={Mixed membership estimation for social networks},
  author={Jin, Jiashun and Ke, Zheng Tracy and Luo, Shengming},
  journal={Journal of Econometrics},
  volume={239},
  number={2},
  pages={105369},
  year={2024},
  publisher={Elsevier}
}

@book{chen2010normal,
  title={Normal approximation by Stein’s method},
  author={Chen, Louis HY and Goldstein, Larry and Shao, Qi-Man},
  year={2010},
  publisher={Springer Science \& Business Media}
}

@article{raivc2019multivariate,
  title={A multivariate {B}erry--{E}sseen theorem with explicit constants},
  author={Rai{\v{c}}, Martin},
  journal={Bernoulli},
  volume={25},
  number={4A},
  pages={2824--2853},
  year={2019},
  publisher={JSTOR}
}

@article{lyu2025degree,
  title={Degree-heterogeneous Latent Class Analysis for high-dimensional discrete data},
  author={Lyu, Zhongyuan and Chen, Ling and Gu, Yuqi},
  journal={Journal of the American Statistical Association},
  volume={120},
  number={552},
  pages={2435--2448},
  year={2025},
  publisher={Taylor \& Francis}
}

@article{latouche2011osbm,
  title={OVERLAPPING STOCHASTIC BLOCK MODELS WITH APPLICATION TO THE FRENCH POLITICAL BLOGOSPHERE},
  author={Latouche, Pierre and Birmel{\'e}, Etienne and Ambroise, Christophe},
  journal={Annals of Applied Statistics},
  volume={5},
  number={1},
  pages={309--336},
  year={2011}
}

@article{chen2017regularized,
  title={Regularized latent class analysis with application in cognitive diagnosis},
  author={Chen, Yunxiao and Li, Xiaoou and Liu, Jingchen and Ying, Zhiliang},
  journal={Psychometrika},
  volume={82},
  number={3},
  pages={660--692},
  year={2017},
  publisher={Springer}
}

@article{zhang2020detecting,
  title={Detecting overlapping communities in networks using spectral methods},
  author={Zhang, Yuan and Levina, Elizaveta and Zhu, Ji},
  journal={SIAM Journal on Mathematics of Data Science},
  volume={2},
  number={2},
  pages={265--283},
  year={2020},
  publisher={SIAM}
}

@article{rupp2008unique,
  title={Unique characteristics of diagnostic classification models: A comprehensive review of the current state-of-the-art},
  author={Rupp, Andr{\'e} A and Templin, Jonathan L},
  journal={Measurement},
  volume={6},
  number={4},
  pages={219--262},
  year={2008},
  publisher={Taylor \& Francis}
}

@article{templin2006measurement,
  title={Measurement of psychological disorders using cognitive diagnosis models.},
  author={Templin, Jonathan L and Henson, Robert A},
  journal={Psychological methods},
  volume={11},
  number={3},
  pages={287},
  year={2006},
  publisher={American Psychological Association}
}

@article{von2019handbook,
  title={Handbook of diagnostic classification models},
  author={von Davier, Matthias and Lee, Young-Sun},
  journal={Cham: Springer International Publishing},
  year={2019},
  publisher={Springer}
}

@article{ke2024topic,
  title={Using {SVD} for topic modeling},
  author={Ke, Zheng Tracy and Wang, Minzhe},
  journal={Journal of the American Statistical Association},
  volume={119},
  number={545},
  pages={434--449},
  year={2024},
  publisher={Taylor \& Francis}
}

@article{gu2023joint,
  title={A joint {MLE} approach to large-scale structured latent attribute analysis},
  author={Gu, Yuqi and Xu, Gongjun},
  journal={Journal of the American Statistical Association},
  volume={118},
  number={541},
  pages={746--760},
  year={2023},
  publisher={Taylor \& Francis}
}

@article{chen2015statistical,
  title={Statistical analysis of {Q}-matrix based diagnostic classification models},
  author={Chen, Yunxiao and Liu, Jingchen and Xu, Gongjun and Ying, Zhiliang},
  journal={Journal of the American Statistical Association},
  volume={110},
  number={510},
  pages={850--866},
  year={2015},
  publisher={Taylor \& Francis}
}

@article{xu2018identifying,
  title={Identifying latent structures in restricted latent class models},
  author={Xu, Gongjun and Shang, Zhuoran},
  journal={Journal of the American Statistical Association},
  volume={113},
  number={523},
  pages={1284--1295},
  year={2018},
  publisher={Taylor \& Francis}
}

@article{scherting2024inferring,
  title={Inferring latent structure in ecological communities via barcodes},
  author={Scherting, Braden and Dunson, David B},
  journal={arXiv preprint arXiv:2412.08793},
  year={2024}
}

@article{gillis2013fast,
  title={Fast and robust recursive algorithms for separable nonnegative matrix factorization},
  author={Gillis, Nicolas and Vavasis, Stephen A},
  journal={IEEE Transactions on Pattern Analysis and Machine Intelligence},
  volume={36},
  number={4},
  pages={698--714},
  year={2013},
  publisher={IEEE}
}

@article{dela2011generalized,
  title={The generalized {DINA} model framework},
  author={de la Torre, Jimmy},
  journal={Psychometrika},
  volume={76},
  number={2},
  pages={179--199},
  year={2011},
  publisher={Springer-Verlag}
}

@article{zhou2025covariate,
  title={Bayesian Deep Latent Class Regression },
  author={Zhou, Yuren and Gu, Yuqi and Dunson, David B},
  journal={arXiv preprint arXiv:2503.17531},
  year={2025}
}

@article{gu2023bayesian,
  title={Bayesian pyramids: Identifiable multilayer discrete latent structure models for discrete data},
  author={Gu, Yuqi and Dunson, David B},
  journal={Journal of the Royal Statistical Society Series B: Statistical Methodology},
  volume={85},
  number={2},
  pages={399--426},
  year={2023},
  publisher={Oxford University Press US}
}

@book{ovaskainen2020joint,
  title={Joint species distribution modelling: With applications in R},
  author={Ovaskainen, Otso and Abrego, Nerea},
  year={2020},
  publisher={Cambridge University Press}
}

@article{norberg2019comprehensive,
  title={A comprehensive evaluation of predictive performance of 33 species distribution models at species and community levels},
  author={Norberg, Anna and Abrego, Nerea and Blanchet, F Guillaume and Adler, Frederick R and Anderson, Barbara J and Anttila, Jani and Ara{\'u}jo, Miguel B and Dallas, Tad and Dunson, David and Elith, Jane and others},
  journal={Ecological monographs},
  volume={89},
  number={3},
  pages={e01370},
  year={2019},
  publisher={Wiley Online Library}
}

@article{condat2016fast,
  title={Fast projection onto the simplex and the l 1 ball},
  author={Condat, Laurent},
  journal={Mathematical Programming},
  volume={158},
  number={1},
  pages={575--585},
  year={2016},
  publisher={Springer}
}

@book{OECD2023pisa,
  author    = {OECD},
  title     = {PISA 2022 Results (Volume I): The State of Learning and Equity in Education},
  series    = {PISA},
  year      = {2023},
  publisher = {OECD Publishing},
  address   = {Paris},
  doi       = {10.1787/53f23881-en},
  url       = {https://doi.org/10.1787/53f23881-en}
}

@article{liu2012data,
  title={Data-driven learning of {Q}-matrix},
  author={Liu, Jingchen and Xu, Gongjun and Ying, Zhiliang},
  journal={Applied psychological measurement},
  volume={36},
  number={7},
  pages={548--564},
  year={2012},
  publisher={Sage Publications Sage CA: Los Angeles, CA}
}

@article{zhang2020note,
  title={A note on exploratory item factor analysis by singular value decomposition},
  author={Zhang, Haoran and Chen, Yunxiao and Li, Xiaoou},
  journal={Psychometrika},
  volume={85},
  number={2},
  pages={358--372},
  year={2020},
  publisher={Cambridge University Press \& Assessment}
}

@article{ghahramani2005infinite,
  title={Infinite latent feature models and the Indian buffet process},
  author={Ghahramani, Zoubin and Griffiths, Thomas},
  journal={Advances in neural information processing systems},
  volume={18},
  year={2005}
}

@article{valera2020general,
  title={General latent feature models for heterogeneous datasets},
  author={Valera, Isabel and Pradier, Melanie F and Lomeli, Maria and Ghahramani, Zoubin},
  journal={Journal of Machine Learning Research},
  volume={21},
  number={100},
  pages={1--49},
  year={2020}
}

@inproceedings{campello2013density,
  title={Density-based clustering based on hierarchical density estimates},
  author={Campello, Ricardo JGB and Moulavi, Davoud and Sander, J{\"o}rg},
  booktitle={Pacific-Asia conference on knowledge discovery and data mining},
  pages={160--172},
  year={2013},
  organization={Springer}
}

@article{campello2015hierarchical,
  title={Hierarchical density estimates for data clustering, visualization, and outlier detection},
  author={Campello, Ricardo JGB and Moulavi, Davoud and Zimek, Arthur and Sander, J{\"o}rg},
  journal={ACM Transactions on Knowledge Discovery from Data (TKDD)},
  volume={10},
  number={1},
  pages={1--51},
  year={2015},
  publisher={ACM New York, NY, USA}
}

@techreport{freyaldenhoven2025testability,
  title       = {On the Testability of the Anchor-Words Assumption in Topic Models},
  author      = {Freyaldenhoven, Simon and Ke, Shikun and Li, Dingyi and Montiel Olea, Jos{\'e} Luis},
  institution = {Federal Reserve Bank of Philadelphia},
  number      = {25-14},
  year        = {2025},
  doi         = {10.21799/frbp.wp.2025.14}
}

\clearpage
\titlespacing*{\paragraph}{0pt}{*1}{0.5em}
\section*{Supplementary Material}
\addcontentsline{toc}{section}{Supplementary Material}

\spacingset{1.7}
\renewcommand{\thesection}{S.\arabic{section}}
\renewcommand{\thesubsection}{S.\arabic{section}.\arabic{subsection}}
\renewcommand{\theequation}{S.\arabic{equation}}
\renewcommand{\thefigure}{S.\arabic{figure}}
\renewcommand{\thetable}{S.\arabic{table}}
\renewcommand{\thealgocf}{S.\arabic{algocf}}
\renewcommand{\thetheorem}{S.\arabic{theorem}}
\renewcommand{\thelemma}{S.\arabic{lemma}}
\renewcommand{\theproposition}{S.\arabic{proposition}}
\renewcommand{\thecorollary}{S.\arabic{corollary}}
\renewcommand{\thedefinition}{S.\arabic{definition}}
\renewcommand{\theremark}{S.\arabic{remark}}
\setcounter{section}{0}
\setcounter{equation}{0}
\setcounter{figure}{0}
\setcounter{table}{0}
\setcounter{algocf}{0}
\setcounter{theorem}{0}
\setcounter{lemma}{0}
\setcounter{proposition}{0}
\setcounter{corollary}{0}
\setcounter{definition}{0}
\setcounter{remark}{0}

{
This supplement is organized as follows. Section~\ref{sec: identifiability proofs} proves the population identifiability results stated in the main paper. Section~\ref{sec: perturbation theory} collects the singular-subspace perturbation results used in the latent feature recovery analysis. Section~\ref{sec: algorithm theory} gives the estimation guarantees for the proposed algorithms, treating the without-intercept and with-intercept models separately. Section~\ref{sec: distributional guarantees} proves the distributional guarantees for the loading estimators, and Section~\ref{sec: auxiliary lemmas} records auxiliary concentration and comparison lemmas. Section~\ref{sec: additional method diagnostics} provides method diagnostics for the SCORE geometry, intercept threshold, and bounded-ratio condition, and documents the intercept implementation variants. Section~\ref{sec: simulation settings} details the data-generation procedures used in the main paper. Section~\ref{sec: additional simulation results} reports additional simulation results and diagnostic plots of the simulation in the main text, but not presented in the main paper. Section~\ref{sec: application details} gives application-specific algorithmic details and additional TIMSS and ecology data analysis results. Section~\ref{sec:general theta} presents identifiability and algorithms for general signed loadings and nonlinear links. Section~\ref{sec: extension simulations} reports the corresponding linear and nonlinear simulation studies for algorithms proposed in Section~\ref{sec:general theta}. Section~\ref{sec: robustness simulations} examines the robustness of our proposed algorithm against misspecification, including interaction misspecification and blockwise local dependence. Section~\ref{sec: signal and loading simulations} assesses performance under weak loadings and dense, correlated loadings, which represent two scenarios of weak signals. Section~\ref{sec: additional inference simulations} evaluates inference under imperfect overlapping-clustering recovery and simultaneous testing with larger latent dimension. Section~\ref{sec: ibp comparison} compares CRYSTAL with an Indian Buffet Process latent-feature model in a linear Gaussian setting.
}

\section{Proofs of Identifiability Results}
\label{sec: identifiability proofs}
\begin{proof}[Proof of Proposition \ref{prop-id-nointercept}]
Suppose $\R^*=\A^*{\bTheta^*}^\top = \bar\A\bar\bTheta^\top$, where $\bTheta^*$, $\bar\bTheta$ are full rank and $\A^*_{\S} = \bar{\A}_{\bar \S}=\I_K$.
We next show that there exists a $K\times K$ permutation matrix $\bo\Pi$ such that $\bar\A = \A^* \bo\Pi$ and $\bar\bTheta = \bTheta^*\bo\Pi$. Denote the rank-$K$ SVD of $\A^*{\bTheta^*}^\top = \bar\A\bar\bTheta^\top$ by $\U^*\bo\Lambda^*{\V^*}^\top$. Then
\begin{align}\label{eq-thetabar}
   {\bTheta^*}^\top= \A^*_{\S}{\bTheta^*}^\top = \U^*_{\S}\bo\Lambda^*{\V^*}^\top,
\end{align}
so $\A^*{\bTheta^*}^\top = \A^*\U^*_{\S}\bo\Lambda^*{\V^*}^\top = \U^*\bo\Lambda^*{\V^*}^\top$, which gives
$$
(\A^*\U^*_{\S} - \U^*)\bo\Lambda^*{\V^*}^\top = \zero,\quad\Longrightarrow\quad \A^*\U^*_{\S} - \U^*=\zero.
$$
Similarly, $\bar\bTheta^\top= \U_{\bar\S}^*\bo\Lambda^*{\V^*}^\top$ and $\bar\A\U^*_{\bar\S} - \U^* = \zero$ holds by symmetry. Therefore,
\begin{equation}\label{eq-zzbar}
    \bar\A\U^*_{\bar\S} = \A^*\U^*_{\S}.
\end{equation}
Furthermore, if we look at the rows of this equation indexed by $S$, we get $\bar\A_{\S}\U_{\bar\S}^* = \U^*_{\S}$; if we look at the rows indexed by $\bar S$, we get $\U^*_{\bar\S} = \A^*_{\bar\S}\U^*_{\S}$. So
$$
\A^*_{\bar\S} = \U^*_{\bar\S} {\U^*_{\S}}^{-1},\quad \bar\A_{\S} = \U^*_{\S}{\U^*_{\bar\S}}^{-1},\quad \Longrightarrow \quad \A^*_{\bar\S} \bar\A_{\S} = \I_K.
$$
Since both $\A^*_{\bar\S}$ and $\bar\A_{\S}$ are nonnegative, $\A^*_{\bar\S} \bar\A_{\S} = \I_K$ implies that they must be generalized permutation matrices, each having exactly one nonzero entry in each row and each column. Since $\A^*_{\bar\S}, \bar\A_{\S}\in\{0,1\}^{K\times K}$, we obtain that $\A^*_{\bar\S}$ and $\bar\A_{\S}$ must be permutation matrices. This means $\bar S$ is also a complete index set of $K$ pure subjects under the parameter $\A^*$. Define
$$\bo\Pi = \bar\A_{\S} = \U^*_{\S}{\U^*_{\bar\S}}^{-1},$$
which is a $K\times K$ permutation matrix, so $\bo\Pi^{-1} = \bo\Pi^\top$. Then \eqref{eq-zzbar} implies that
\begin{align*}
\bar\A &=\A^*\U^*_{\S}{\U^*_{\bar\S}}^{-1} = \A^*\bo\Pi,
\\
\bo\Pi^{\top}{\bTheta^*}^\top &= \bo\Pi^{-1}{\bTheta^*}^\top = \U^*_{\bar\S} {\U^*_{\S}}^{-1}(\U^*_{\S}\bo\Lambda^*{\V^*}^\top)
= \U_{\bar\S}^* \bo\Lambda^*{\V^*}^\top = {{}\bar\bTheta}^\top,
\end{align*}
where the second line uses \eqref{eq-thetabar}.
This proves the earlier claim and establishes identifiability.
\end{proof}

\begin{proof}[Proof of Proposition \ref{prop-identifiability}]
Since $\bo\Theta^*\geq0$ entrywise and $\mb A^*$ contains a zero-profile row,
\[
d_j^*=\min_{i\in[N]}R^*_{ij},\qquad j\in[J].
\]
Thus $\mb d^*$ is determined by $\mb R^*$. Every alternative parameter triple satisfying the conditions of the proposition and producing the same mean matrix has the same componentwise minimum, and hence the same intercept. Subtracting this identified vector yields
\[
\mb R^*-\mb1_N\mb d^{*\top}
=\mb A^*\bo\Theta^{*\top}.
\]
The full column rank of $\bo\Theta^*$ and the presence of the $K$ pure profiles allow us to apply Proposition~\ref{prop-id-nointercept}. Therefore, $\mb A^*$ and $\bo\Theta^*$ are identifiable up to a common column permutation. This argument applies whether $\operatorname{rank}(\mb R^*)=K$ or $K+1$.

For completeness, the same zero profiles can be identified from the leading singular coordinate, as used by Algorithm~\ref{alg: score+spa with intercept}. Positivity of $\mb d^*$ and nonnegativity of the loadings make $\mb R^*$ entrywise positive. Orient its leading singular vectors $\mb u_1^*,\mb v_1^*$ to be positive. The singular-vector equation gives
\[
U^*_{i,1}
=\frac{\mb d^{*\top}\mb v_1^*}{\sigma_1^*}
+\frac{1}{\sigma_1^*}\sum_{k=1}^K A^*_{ik}\bo\theta_{:,k}^{*\top}\mb v_1^*.
\]
Each $\bo\theta_{:,k}^*$ is nonzero and nonnegative, so each inner product in the sum is strictly positive. The minimum leading coordinate is therefore attained exactly at the zero-profile rows. This identity uses only $\sigma_1^*>0$.
\end{proof}

\section{Singular Subspace Perturbation Results}
  \label{sec: perturbation theory}

We start with the singular subspace perturbation theory from \cite[Theorem~1]{chen2024generalized}. In this section, we slightly abuse notation and write $\mb U^*$, $\mb V^*$, and $\bo \Lambda^*$ for the population left and right singular vector matrices associated with the nonzero singular values and the singular value diagonal matrix, respectively, while their empirical counterparts are denoted by $\mb U$, $\mb V$, and $\bo \Lambda$. We further introduce the normalized rotations:
    \begin{align}
        & \mb R_{\mb U} \coloneqq \sf{sgn}(\mb U\t \mb U^*) , \\
        & \mb R_{\mb V} \coloneqq \sf{sgn}(\mb V\t \mb V^*),
    \end{align}
    where the operator $\sf{sgn}(\cdot)$ is defined as $\sf{sgn}(\mb X) = \mb L_{\mb X} \mb R_{\mb X}\t$ with a square matrix $\mb X$ decomposed as $\mb X = \mb L_{\mb X} \mb D_{\mb X} \mb R_{\mb X}\t$ via singular value decomposition.
  \begin{theorem}[Two-to-infinity Singular Subspace Perturbation]\label{theorem-bound (general r.v.)}
    Assume that Assumptions~\ref{assumption: signal strength} and~\ref{assumption: noise} hold, and that either $\sigma_{K+1}^* = 0$ or $\sigma_{K+1}^* / \sigma_K^* \gtrsim 1$. Then with probability at least $1- O((N\vee J)^{-10})$,
    \begin{align}
        & \norm{\U \U^{\top}\U^* - \U^*}_{2,\infty}  \vee \norm{\U \mathrm{sgn}(\U^{\top}\U^*) - \U^*}_{2,\infty} \notag \\
        \lesssim & \frac{\sigma \sqrt{N \log(N\vee J)}}{{\sigma^*_{\min}}} \sqrt{\frac{\mu_1 K}{N}} +  \frac{\kappa^* \sigma^2 J}{{\sigma^*_{\min}}^2}  \sqrt{\frac{\mu_1 K}{N}} + \frac{\sigma B\log(N \vee J) \sqrt{N \vee J}}{{\sigma_{\min}^*}^2} \sqrt{\frac{\mu_2 K}{J}} =: \xi_{U},\label{eq: general bound for U} \\
        & \norm{\U \mathbf \Lambda\V^{\top} - \U^*{\mathbf \Lambda}^*{\V^*}^{\top} }_\infty
        \lesssim  \kappa^* K \sigma \log (N \vee J) \sqrt{\mu_1\mu_2} \sqrt{\frac{1}{J} + \frac{1}{N}} \eqqcolon \xi_\infty. \label{eq: general bound for ULambdaV}
    \end{align}
    \end{theorem}
    \begin{remark}
    The conditions imposed in Assumptions~\ref{assumption: signal strength} and~\ref{assumption: noise} are strictly stronger than those in \cite[Theorem~1]{chen2024generalized} to simplify the proofs of Theorems~\ref{thm: recovery guarantee without intercept} and~\ref{thm: recovery guarantee for A with intercept}.
\end{remark}
    \begin{remark}
        The bound with $\mathrm{sgn}(\mb U^{\top}\mb U^*)$ follows from the decomposition below, using $\|\mb U\mb B\|_{2,\infty}\leq\|\mb U\|_{2,\infty}\|\mb B\|$, where the final norm is the spectral norm:
        $$
        \norm{\U \mathrm{sgn}(\U^{\top}\U^*) - \U^*}_{2,\infty} \leq \norm{\U \U^{\top}\U^* - \U^*}_{2,\infty} + \norm{\U}\ti \norm{\mathrm{sgn}(\U^{\top}\U^*) - \U^{\top}\U^* }
        $$
        This taken together with Eq.~(S.54) in \cite{chen2024generalized} results in the same bound as that for $\norm{\mb U\mb U\t \mb U^* - \mb U^*}\ti$.
    \end{remark}

If $\sigma_K^* /4 \geq \sigma_{K+1}^* >0$, we have the following corollary to characterize the top-$K$ singular subspace perturbation, whose proof is deferred to Section~\ref{subsec: proof of the variant of singular subspace theory}.
\begin{corollary}
    \label{corollary: top-K singular subspace perturbation theory when sigma_K+1 is small}
    Assume that Assumptions~\ref{assumption: signal strength}~and~\ref{assumption: noise} hold and $\sigma_K^* /4 \geq \sigma_{K+1}^* >0$. In this corollary, evaluate $\xi_U$ in \eqref{eq: general bound for U} with the retained singular-value scale $\sigma_K^*$ in place of $\sigma_{\min}^*$; $\xi_\infty$ is as in \eqref{eq: general bound for ULambdaV}. Then with probability at least $1- O((N\vee J)^{-10})$,
    \begin{align}
        & \norm{
\mb U_{:,1:K}\mb U_{:,1:K}^{\top}\mb U^*_{:,1:K}
-\mb U^*_{:,1:K}
}_{2,\infty}
\vee
\norm{
\mb U_{:,1:K}\mathrm{sgn}(\mb U_{:,1:K}^{\top}\mb U^*_{:,1:K})
-\mb U^*_{:,1:K}
}_{2,\infty} \lesssim \xi_{U}, \\
& \norm{
\mb U_{:,1:K}\bo \Lambda_{1:K,1:K}\mb V_{:,1:K}^{\top}
-
\mb U^*_{:,1:K}\bo \Lambda^*_{1:K,1:K}{\mb V^*_{:,1:K}}^{\top}
}_\infty\lesssim \xi_{\infty}.
    \end{align}
\end{corollary}

The following corollary extracts any contiguous block of singular vectors, including a singleton, from a controlled parent subspace.

\begin{corollary}[Selected Two-to-infinity Singular Subspace Perturbation]
\label{corollary: selected-subspace-bound (general r.v.)}
Under the assumptions of Theorem~\ref{theorem-bound (general r.v.)}, let $q=\operatorname{rank}(\mb R^*)\in\{K,K+1\}$ and take the empirical and population parent subspaces to have $q$ columns. Let $I=\{a,\ldots,b\}$ with $1\leq a\leq b\leq q$, and define
\[
\gamma_I=\min\{\sigma_{a-1}^*-\sigma_a^*,\,
                   \sigma_b^*-\sigma_{b+1}^*\},
\qquad \sigma_0^*=+\infty,\quad \sigma_{q+1}^*=0.
\]
If $\gamma_I\gg\sigma\sqrt{N+J}$, then, with probability at least $1-O((N\vee J)^{-10})$,
\begin{align*}
&\|\mb U_{:,I}\mb U_{:,I}^{\top}\mb U^*_{:,I}-\mb U^*_{:,I}\|_{2,\infty}\\
&\qquad\vee\|\mb U_{:,I}\sf{sgn}(\mb U_{:,I}^{\top}\mb U^*_{:,I})
                    -\mb U^*_{:,I}\|_{2,\infty}\\
&\quad\lesssim\xi_U+
\frac{\sigma\sqrt{N+J}}{\gamma_I}\sqrt{\frac{\mu_1K}{N}}.
\end{align*}
The same conclusion holds under Corollary~\ref{corollary: top-K singular subspace perturbation theory when sigma_K+1 is small} for $I\subseteq[K]$, using the top-$K$ parent subspace and the actual boundary singular value $\sigma_{K+1}^*$ when $b=K$.
\end{corollary}
\begin{proof}
Write $\mb U_P$ for the parent empirical subspace and let $I^c$ be the complement of $I$ within its column indices: $[q]\setminus I$ in the full-rank case and $[K]\setminus I$ in the top-$K$ case. The parent perturbation bound gives
\[
\|\mb U_P\mb U_P^\top\mb U^*_{:,I}-\mb U^*_{:,I}\|_{2,\infty}
\lesssim\xi_U,
\qquad
\|\mb U_P\|_{2,\infty}\lesssim\sqrt{\mu_1K/N}.
\]
On the event $\|\mb E\|\lesssim\sigma\sqrt{N+J}$, Wedin's theorem yields
\[
\|\mb U_{:,I^c}^{\top}\mb U^*_{:,I}\|
\leq\|(\mb I_N-\mb U_{:,I}\mb U_{:,I}^{\top})\mb U^*_{:,I}\|
\lesssim\alpha_I,
\qquad
\alpha_I\coloneqq\frac{\sigma\sqrt{N+J}}{\gamma_I}.
\]
For $I^c=\varnothing$, the leftmost norm is zero. The exact decomposition
\begin{align*}
\mb U_{:,I}\mb U_{:,I}^{\top}\mb U^*_{:,I}-\mb U^*_{:,I}
={}&\mb U_P\mb U_P^\top\mb U^*_{:,I}-\mb U^*_{:,I}\\
&-\mb U_{:,I^c}\mb U_{:,I^c}^{\top}\mb U^*_{:,I}
\end{align*}
gives the projected bound.

For the aligned bound, set $\mb X=\mb U_{:,I}^{\top}\mb U^*_{:,I}$ and $\mb O=\sf{sgn}(\mb X)$. Its singular values are the cosines of the principal angles, so
\[
\|\mb O-\mb X\|
\lesssim\|(\mb I_N-\mb U_{:,I}\mb U_{:,I}^{\top})\mb U^*_{:,I}\|^2
\lesssim\alpha_I^2.
\]
Adding $\mb U_{:,I}(\mb O-\mb X)$ to the projected error contributes at most $C\sqrt{\mu_1K/N}\,\alpha_I^2$. Since the gap condition makes $\alpha_I$ sufficiently small, this term is absorbed into the stated bound. The full-rank case uses Theorem~\ref{theorem-bound (general r.v.)} for the parent bound; the weak-$(K+1)$st-direction case uses Corollary~\ref{corollary: top-K singular subspace perturbation theory when sigma_K+1 is small}. All events have the stated probability.
\end{proof}

    To identify $S_0^*$ in the with-intercept model with the suggested $\psi_0$, we make use of the following alternative version singling out the effect of the linear term, which is proved by a combination of Proposition 1 and Lemma 5 in \cite{chen2024generalized}.
    \begin{theorem}\label{thm: higher order perturbation}
Consider the with-intercept models. Suppose that Assumption~\ref{assumption: signal strength} {holds and that, in addition,}
\begin{equation}
\sigma_K^* \gtrsim \sigma \mu_1 (\kappa^*)^2 K^{5/2} \kappa^2(\mb A^*)\sqrt{(N \vee (J^2 / N)) \log (N\vee J)}, \label{eq: strengthend assumption 1}
\end{equation} and that Assumption~\ref{assumption: noise} also holds. Then, with probability at least $1-O((N\vee J)^{-10})$, we have
        \begin{align*}
            & \norm{\mb U \mb R_{\mb U} - \mb U^* - \mb E\mb V^*{ \mb \Lambda^*}^{-1}}_{2,\infty} \\
            & \quad\lesssim \frac{\sigma {\sqrt{K\log(N\vee J)}}}{\sigma_K^*}\sqrt{\frac{\mu_1 K}{N}} + \frac{\kappa^*\sigma^2 (N + J )}{{\sigma_K^*}^2} \sqrt{\frac{\mu_1 K }{N}} \\
            & \qquad {+\frac{\sigma^2\sqrt{\mu_1K\log(N\vee J)(N+J)}}{(\sigma_K^*)^2}} \eqqcolon \zeta_{\mathsf{higher}}, \\
            & \qquad\text{~if $\sigma_{K+1}^* \geq \sigma_K^* /4 > 0$ or $\sigma_{K+1}^* = 0$}\label{eq: general bound for U higher-order}, \\
            & \norm{\mb U_{:,1:K} \mb R_{\mb U_{:,1:K}} - \mb U^*_{:,1:K} - \mb E{\mb V_{:,1:K}^*{ \mb \Lambda^*_{1:K,1:K}}^{-1}}}_{2,\infty} \lesssim  \zeta_{\mathsf{higher}}, \\
            & \qquad\text{if $0<\sigma_{K+1}^* < \sigma_K^* /4$}.
        \end{align*}
    \end{theorem}
    \begin{proof}
        The proof largely follows from (S.14), (S.45), and (S.53) in \cite{chen2024generalized}. Specifically, applying \cite[Theorem~1]{chen2024generalized} to $\mb V$ implies that, with probability at least $1- O((N\vee J)^{-10})$,
        \begin{align}
            & \norm{\V \V^{\top} \V^* - \V^*}_{2,\infty} \vee \norm{\mb V \mathrm{sgn}(\mb V\t \mb V^*)  - \mb V^*}\ti  \\
        \lesssim & \frac{\sigma \sqrt{J\log(N\vee J)}}{{\sigma_K^*}} \sqrt{\frac{\mu_2 K}{J}} + \frac{\kappa^* \sigma^2 N}{{\sigma^*_K}^2} \sqrt{\frac{\mu_2 K }{J}} + \frac{\sigma B\log(N\vee J) \sqrt{ N \vee J} }{{\sigma_K^*}^2} \sqrt{\frac{\mu_1 K}{N}}. \label{eq: general bound for V}
        \end{align}
        Thus, it follows from (S.45) in \cite{chen2024generalized} that
        \begin{align*}
            & \norm{\mb U \mb R_{\mb U} - \mb U^* - \mb E\mb V^*{ \mb \Lambda^*}^{-1}}_{2,\infty}  \\
            \lesssim & \norm{\mb U^*}\ti \norm{{{\mb U^*}^{\top}} \mb E \mb V^* {\bo \Lambda^*}^{-1}} + \norm{\mb U{\mb U}\t \mb U^* - \mb U^*}\ti \norm{\mb E \mb V^* {\bo \Lambda^*}^{-1}} \\
            & + \frac{\norm{\mb R\big(\mb V\mb V\t \mb V^* - \mb V^* \big)}\ti}{\sigma_K^*} \\
            \stackrel{\text{by (S.14)}}{\lesssim} &   \norm{\mb U^*}\ti \frac{\sigma \sqrt{K \log(N\vee J)}}{\sigma_K^*} + \norm{\mb U{\mb U}\t \mb U^* - \mb U^*}\ti\frac{\sigma \sqrt{N}}{\sigma_K^*}\\
            &+\frac{\sigma^2 \sqrt{K \log (N\vee J)(N+J)}}{(\sigma_K^*)^2}  \\
            & +  \frac{ B \log (N\vee J) }{\sigma_K^*} \norm{\mb V\mb V\t \mb V^* - \mb V^*}\ti
              + \frac{\sigma^2 J}{(\sigma_K^*)^2} \norm{\mb U \mb U\t \mb U^* - \mb U^*}\ti\\
              &  +
            \frac{\kappa^* \sigma^2 (N+J)}{(\sigma_K^*)^2} \norm{\mb U^*}\ti
             + \frac{\sigma B \log (N\vee J) \sqrt{J}}{(\sigma_K^*)^2} \norm{\mb V^*}\ti  \\
             \lesssim & \frac{\sigma \sqrt{K \log (N\vee J)}}{\sigma_K^*}  \sqrt{\frac{\mu_1 K}{N}}  + \frac{\kappa^* \sigma^2 (N+J)}{(\sigma_K^*)^2} \sqrt{\frac{\mu_1 K}{N}} \\
             & {+\frac{\sigma^2\sqrt{\mu_1K\log(N\vee J)(N+J)}}{(\sigma_K^*)^2}=\zeta_{\mathsf{higher}}}
        \end{align*}
        with probability at least $1 - O((N\vee J)^{-10})$, {where the last step uses \eqref{eq: general bound for U}, \eqref{eq: general bound for V}, and Assumption~\ref{assumption: noise}}.

        The second inequality in the statement follows from {the same argument with all singular-vector and inverse singular-value factors restricted to their top-$K$ blocks. The additional residual in \eqref{eq: residual term in partial singular subspace} is bounded by
        $\sqrt{\mu_1K/N}\{\sigma\sqrt{K\log(N\vee J)}/\sigma_K^*+\sigma^2(N+J)/(\sigma_K^*)^2\}\lesssim\zeta_{\mathsf{higher}}$ and is therefore absorbed into the bound.}
    \end{proof}

\subsection{Proof of Corollary~\ref{corollary: top-K singular subspace perturbation theory when sigma_K+1 is small}}
\label{subsec: proof of the variant of singular subspace theory}

The reconstruction bound follows from the subspace bound by the argument in \citet[Theorem~1]{chen2024generalized}. It therefore suffices to control
\[
\|\mb U_{:,1:K}\mb U_{:,1:K}^{\top}\mb U^*_{:,1:K}
       -\mb U^*_{:,1:K}\|_{2,\infty}.
\]
The proof has one additional term relative to that reference; we give its bound below.

A decomposition in the same spirit as \cite[Proposition~2]{chen2024generalized} yields
\begin{align}
    & \norm{\mb U_{:,1:K}\mb U_{:,1:K}^{\top}\mb U^*_{:,1:K}
-\mb U^*_{:,1:K}}_{2,\infty} \notag \\
& \leq \norm{\mb E {\mb V^*_{:,1:K} {\bo \Lambda^*_{1:K,1:K}}^{-1}}}_{2,\infty}
+ \norm{\mb U_{:,1:K}\mb U_{:,1:K}^{\top} \mb E {\mb V^*_{:,1:K}{\bo \Lambda^*_{1:K,1:K}}^{-1}}}_{2,\infty} \notag \\
& \qquad + \norm{\mb E\Big(
\mb V_{:,1:K}\mb V_{:,1:K}^{\top} \mb V^*_{:,1:K} {\bo \Lambda^*_{1:K,1:K}}^{-1}
- \mb V^*_{:,1:K} {\bo \Lambda^*_{1:K,1:K}}^{-1}
\Big)}_{2,\infty} \notag \\
& \qquad + \norm{\mb U^*_{:,1:K} \bo \Lambda^*_{1:K,1:K} {\mb V^*_{:,1:K}}^{\top}
\Big(
\mb V_{:,1:K}\mb V_{:,1:K}^{\top} \mb V^*_{:,1:K} {\bo \Lambda^*_{1:K,1:K}}^{-1}
- \mb V^*_{:,1:K} {\bo \Lambda^*_{1:K,1:K}}^{-1}
\Big)}_{2,\infty} \notag \\
& \qquad + \sigma_{K+1}^*
\norm{
\mb U^*_{:,K+1} {\mb V^*_{:,K+1}}^{\top}
\mb V_{:,1:K}\mb V_{:,1:K}^{\top}
\mb V^*_{:,1:K} {\bo \Lambda^*_{1:K,1:K}}^{-1}
}_{2,\infty}.
\end{align}
The last term is the only additional term relative to the proof of Theorem~\ref{theorem-bound (general r.v.)}. To control it, we use the decomposition of $\mb V_{:,1:K}\mb V_{:,1:K}^{\top}\mb V^*_{:,1:K} -\mb V^*_{:,1:K}$:
\begin{align*}
    & \sigma_{K+1}^*
    \norm{
    \mb U^*_{:,K+1} {\mb V^*_{:,K+1}}^{\top}
    \mb V_{:,1:K}\mb V_{:,1:K}^{\top}
    \mb V^*_{:,1:K} {\bo \Lambda^*_{1:K,1:K}}^{-1}
    }_{2,\infty} \\
    & \qquad \lesssim
    \frac{\sigma_{K+1}^*}{\sigma_K^*}
    \sqrt{\frac{\mu_1 K}{N}}
    \norm{
    {\mb V^*_{:,K+1}}^{\top}
    \Big(
    \mb V_{:,1:K}{\mb V_{:,1:K}}^{\top}
    - \mb V^*_{:,1:K}{\mb V^*_{:,1:K}}^{\top}
    \Big)
    }_2 .
\end{align*}
{
Moreover, the empirical singular equations give
\begin{align*}
    \sigma_K\norm{{\mb V^*_{:,K+1}}^{\top}\mb V_{:,1:K}}
    &\leq \sigma_{K+1}^*\norm{{\mb U^*_{:,K+1}}^{\top}\mb U_{:,1:K}}
    +\norm{{\mb V^*_{:,K+1}}^{\top}\mb E^{\top}\mb U_{:,1:K}},\\
    \sigma_K\norm{{\mb U^*_{:,K+1}}^{\top}\mb U_{:,1:K}}
    &\leq \sigma_{K+1}^*\norm{{\mb V^*_{:,K+1}}^{\top}\mb V_{:,1:K}}
    +\norm{{\mb U^*_{:,K+1}}^{\top}\mb E\mb V_{:,1:K}}.
\end{align*}
Projecting $\mb U_{:,1:K}$ and $\mb V_{:,1:K}$ onto their population top-$K$ subspaces, then applying fixed-projection concentration and Wedin's theorem to the orthogonal remainders, yields, with probability at least $1-O((N\vee J)^{-10})$,
}
\begin{align}
    &{\bignorm{{\mb V^*_{:,K+1}}^{\top}\mb V_{:,1:K}}_2}\\
    \leq &
    c_1 \frac{\sigma_K^* \sigma \sqrt{K\log(N\vee J)} + \sigma^2(N+\sqrt{NJ})}{(\sigma_K^*)^2}
    + {\frac{\sigma_{K+1}^*}{\sigma_K}}
    \norm{{\mb U^*_{:,K+1}}^{\top} \mb U_{:,1:K}},
    \label{eq: upper bound for V*K+1t V1:K}
\end{align}
for some constant $c_1>0$. Here we used the bounds
\begin{align*}
{\bignorm{{\mb V^*_{:,K+1}}^{\top}\mb E^{\top}\mb U^*_{:,1:K}}_2}
&\lesssim {\sigma\sqrt{K\log(N\vee J)}},\\
\norm{\mb E\mb V^*_{:,K+1}}_2&\lesssim\sigma\sqrt{N},\\
{\norm{(\mb I_N-\mb U^*_{:,1:K}{\mb U^*_{:,1:K}}^{\top})\mb U_{:,1:K}}}
&\lesssim\sigma\sqrt{N+J}/\sigma_K^*,
\end{align*}
all of which hold with probability at least $1-O((N\vee J)^{-10})$.

Applying the same argument to the left singular subspace gives, with probability at least $1-O((N\vee J)^{-10})$,
\begin{align}
    \bignorm{{\mb U^*_{:,K+1}}^{\top}\mb U_{:,1:K}}_2
    {\leq}
    c_2 \frac{\sigma_K^* \sigma \sqrt{K\log(N\vee J)}  + \sigma^2(J+\sqrt{NJ})}{(\sigma_K^*)^2}
    + {\frac{\sigma_{K+1}^*}{\sigma_K}}
    \bignorm{{\mb V^*_{:,K+1}}^{\top} \mb V_{:,1:K}},
    \label{eq: upper bound for U*K+1t U1:K}
\end{align}
for some constant $c_2>0$. {Weyl's inequality gives $\sigma_{K+1}^*/\sigma_K\leq1/3$ on the event $\norm{\mb E}\leq\sigma_K^*/4$.} Substituting \eqref{eq: upper bound for U*K+1t U1:K} into \eqref{eq: upper bound for V*K+1t V1:K} and rearranging the resulting inequality, we obtain
\begin{align}
    \norm{{\mb V^*_{:,K+1}}^{\top} \mb V_{:,1:K}}
    \lesssim
    \frac{\sigma_K^* \sigma \sqrt{K\log(N\vee J)}  + \sigma^2(N+J)}{(\sigma_K^*)^2}.
\end{align}
Consequently,
\begin{align}
    & \sigma_{K+1}^*
    \norm{
    \mb U^*_{:,K+1}{\mb V^*_{:,K+1}}^{\top}
    \mb V_{:,1:K}\mb V_{:,1:K}^{\top}
    \mb V^*_{:,1:K}{\bo \Lambda^*_{1:K,1:K}}^{-1}
    }_{2,\infty}\notag\\
    &\qquad\lesssim\sqrt{\frac{\mu_1 K}{N}}
    \frac{\sigma_K^* \sigma \sqrt{K\log(N\vee J)}  + \sigma^2(N+J)}{(\sigma_K^*)^2},\label{eq: residual term in partial singular subspace}
\end{align}
with probability at least $1-O((N\vee J)^{-10})$.

With this additional term controlled, the rest of the proof follows exactly as in \cite[Theorem~1]{chen2024generalized}, yielding the desired bound.

\section{Estimation Guarantees}
    \label{sec: algorithm theory}
In this section, we present the proofs for the with-intercept and without-intercept models. Both analyses rely on the consistency of the \emph{successive projection algorithm}, but additional care is required to handle the pre- and post-processing steps.

{
\begin{proposition}[Signal strength under a Bernoulli membership prior]
\label{prop: Bernoulli signal interpretation}
Fix $K\geq3$ and consider the intercept-free Bernoulli model
$\mb R^*=\mb A^*{\bo\Theta^*}^{\top}$.
As in the simulations, let $\mb A^*$ contain two copies of $\mb I_K$,
and generate its remaining rows independently with $\mathrm{Bernoulli}(1/2)$
entries, replacing each all-zero row by a uniformly chosen standard basis vector.
Let each row of $\bo\Theta^*$ have between one and three active entries,
equal to $L/s$ when the row has $s$ active entries, where $0<L\leq1$.
Suppose each attribute occurs alone in at least $c_0J$ loading rows
for a fixed $c_0>0$, as under the balanced single-feature templates.
Then, for all sufficiently large $N,J$, with probability at least
$1-Ce^{-cN}$ under this membership prior,
\[
\begin{gathered}
\sigma_K(\mb A^*)\asymp\sqrt N,\qquad
\sigma_K(\bo\Theta^*)\asymp L\sqrt J,\\
\kappa(\mb A^*),\ \kappa^*,\ \mu_1,\ \mu_2=O(1).
\end{gathered}
\]
Consequently, Assumption~\ref{assumption: signal strength} holds if
\[
(N\wedge J)L^2\geq C_1\sigma^2\log(N\vee J)
\]
for a sufficiently large $C_1$.
When $J=O(N)$, this reduces to
$JL^2\gtrsim\sigma^2\log(N\vee J)$.
\end{proposition}

\begin{proof}
For a randomly generated membership row $\mb a$ after zero-row replacement,
\[
\bb E(\mb a\mb a^\top)
=\left(\frac14+\frac{2^{-K}}K\right)\mb I_K
+\frac14\mb 1_K\mb 1_K^\top.
\]
Since $K$ is fixed and the entries are bounded, concentration of the
sample second moments gives
$cN\mb I_K\preceq{\mb A^*}^\top\mb A^*\preceq CN\mb I_K$
with probability at least $1-Ce^{-cN}$.
The single-feature loading rows and the common row sum imply
\[
c_0JL^2\mb I_K
\preceq{\bo\Theta^*}^\top\bo\Theta^*
\preceq JL^2\mb I_K.
\]
These Gram bounds give the singular-value and condition-number claims,
including $\kappa^*\leq\kappa(\mb A^*)\kappa(\bo\Theta^*)$.
The row-norm bounds
$\|\mb A^*\|_{2,\infty}\leq\sqrt K$ and
$\|\bo\Theta^*\|_{2,\infty}\leq L$, together with the same Gram bounds,
give $\mu_1,\mu_2=O(1)$.
Substituting these bounds into Assumption~\ref{assumption: signal strength}
gives the stated signal condition.
\end{proof}
}

{
\begin{proof}[Proof of Proposition~\ref{prop: spectral K selection}]
For the without-intercept model, $\mb M^*=\mb R^*=\mb A^*{\bo\Theta^*}^{\top}$ has rank $K$, because the pure rows make $\mb A^*$ full column rank and $\bo\Theta^*$ has full column rank by assumption.

For the with-intercept model,
$$
\mb M^*=\mb H_N\mb R^*=\mb H_N\mb A^*{\bo\Theta^*}^{\top}.
$$
We first verify that $\mb H_N\mb A^*$ has full column rank. If $\mb H_N\mb A^*\mb x=\mb 0$, then $\mb A^*\mb x=c\mb 1_N$ for some scalar $c$. Evaluating this identity at a zero-profile row gives $c=0$, and evaluating it at the $K$ pure-profile rows gives $x_k=0$ for every $k\in[K]$. Hence $\mb x=\mb 0$, so $\operatorname{rank}(\mb H_N\mb A^*)=K$ and therefore $\operatorname{rank}(\mb M^*)=K$.

Let $\mathcal E_{\eta}=\{\|\mb E\|\leq\eta_{N,J}\}$. In the without-intercept model the perturbation of $\mb M^*$ is $\mb E$, while in the intercept case it is $\mb H_N\mb E$. Since $\mb H_N$ is an orthogonal projection, $\|\mb H_N\mb E\|\leq\|\mb E\|$. Thus, on $\mathcal E_{\eta}$, Weyl's inequality gives
$$
\sigma_k(\mb M)
\geq\sigma_K(\mb M^*)-\eta_{N,J}>2\eta_{N,J},
\qquad k\leq K,
$$
whereas
$$
\sigma_k(\mb M)\leq\eta_{N,J}<2\eta_{N,J},
\qquad k>K.
$$
Consequently, the selector in Section~\ref{subsec: selecting K} returns exactly $K$ on $\mathcal E_{\eta}$. The stated probability follows immediately, and its specialization under Assumption~\ref{assumption: noise} follows from Lemma~\ref{lemma: spectral norm}.
\end{proof}
}

    \subsection{Without-Intercept Models}
    \label{subsec: estimation error without intercept}
    {
    We first state the complete recovery and loading-estimation results for the without-intercept model. They are collected here, together with their proofs, to streamline the theoretical development in the main text.

    \begin{theorem}[Exact recovery for the without-intercept model]
        \label{thm: recovery guarantee without intercept}
        Suppose that the model satisfies the conditions in Proposition~\ref{prop-id-nointercept} and that Assumptions~\ref{assumption: signal strength},~\ref{assumption: eigen-gap},~\ref{assumption: noise}, and~\ref{assumption: positivity} hold. Then
        \[
            \bb P\big[ \exists \bo \Pi \in \mathsf{perm}([K]) \text{~s.t.~} \hat{\mb A} \bo \Pi = \mb A^*\big] = 1 - O((N\vee J)^{-10}).
        \]
    \end{theorem}

    \begin{theorem}[$\bo \Theta^*$ estimation error for the without-intercept model]
        \label{thm: recovery guarantee for theta^* (without intercept)}
        Under the assumptions in Theorem~\ref{thm: recovery guarantee without intercept}, with probability at least $1 - O((N\vee J)^{-10})$, we have
        \begin{align}
            & \min_{\bo \Pi \in \sf{perm}([K])}\bignorm{\hat{\bo\Theta}\bo \Pi - \bo \Theta^*}
            = \bignorm{\mb E^\top {(\mb A^*)^{\dagger}}\t}
            \lesssim \frac{\sigma\sqrt{J}}{\sigma_{\min}(\mb A^*)},
            \label{eq: theta^* spectral norm estimation error (without intercept)}
            \\
            & \min_{\bo \Pi \in \sf{perm}([K])}\bignorm{\hat{\bo\Theta}\bo \Pi - \bo \Theta^*}_\infty
            = \bignorm{\mb E^\top {(\mb A^*)^{\dagger}}\t}_\infty
            \lesssim \frac{\sigma\sqrt{K\log (N\vee J)}}{\sigma_K(\mb A^*)}.
            \label{eq: theta^* infinity norm estimation error (without intercept)}
        \end{align}
    \end{theorem}

    Existing likelihood-based studies such as \cite{gu2023joint} mainly establish average consistency for the parameter estimator, which does not directly imply entrywise accuracy of $\bo\Theta^*$. By contrast, the $\ell_\infty$ bound above yields entrywise consistency, which is useful for plug-in estimation of downstream functionals such as covariance-type quantities.

}

    \subsubsection{Sufficient conditions for Assumption~\ref{assumption: positivity}.}
    We start with a useful observation that, letting $S^*$ denote an index set such that {$\mb A^*_{S^*,:}=\mb I_K$}, then the eigenvectors of ${\bo \Theta^*}\t \bo \Theta^* {\mb A^*}\t \mb A^*$ are equal to the columns of $\mb U_{S^*,:}^*$, since
    \begin{align}
        & \mb A^*_{S^*} {\bo \Theta^*}\t = \mb U_{S^*}^* \bo \Lambda^* {{\mb V^*}\t}, \quad \mb U^*= \mb A^* {\mb A^*_{S^*}}\t \mb U_{S^*,:}^* ~\Rightarrow ~{\bo \Theta^*}\t \bo \Theta^* {\mb A^*}\t \mb A^* =\mb U_{S^*,:}^* {\bo \Lambda^*}^2 (\mb U_{S^*,:}^*)^{-1}.
    \end{align}

The following lemma presents several sufficient conditions for {positivity and bounded ratios of the pure-profile coordinates, as implied by Assumption~\ref{assumption: positivity}}.

\begin{lemma}
    Suppose $\mb H \coloneqq \bo {\Theta^*}\t{\bo \Theta^*}$ is a positive matrix, and
    assume that at least one of the following conditions holds:
    \begin{enumerate}
        \item $\dfrac{\max_{1\leq i,j\leq K} H_{i,j}}{\min_{1\leq i, j \leq K} H_{i,j}} \leq c$ and $\dfrac{\max_{j \in [K]} \sum_{i\in[N]}  \|A^*_{i,:}\|_1 1\{A^*_{i,j} = 1\}}{\min_{j \in [K]}\sum_{i\in[N]}  \|A^*_{i,:}\|_1 1\{A^*_{i,j} = 1\} } \leq c$ for some constant $c$.
        \item Let $\mb G\coloneqq K \cdot {\mb A^*}\t \mb A^* / \norm{\bo\theta}_2^2$, where $\bo \theta = (\|\mb A^*_{i,:}\|_1)_{i\in[N]}$ . $K$ is fixed, $\min_{k\in[K]} G_{k,k} > c_1$ and {$\lambda_1(\mb H\mb G) \geq (1 + c_2) \lambda_2(\mb H \mb G)$} for some constants $c_1, c_2 >0$. For a fixed irreducible matrix $\mb H_0$, $\norm{\frac{(\mb H_0)_{1,1}}{H_{1,1}} \mb H - \mb H_0} \rightarrow 0$.
        \item $K$ is fixed, {$\max_{k\in[K]}H_{k,k}/\min_{k\in[K]}H_{k,k}\lesssim1$}, and {$\lambda_1(\mb H\mb G) \geq (1 + c) \lambda_2(\mb H \mb G)$} for some constant $c>0$. For a fixed irreducible matrix $G_0$, $\norm{\frac{(\mb G_0)_{1,1}}{G_{1,1}} \mb G - \mb G_0} \rightarrow 0$.
    \end{enumerate}
    {Here $\lambda_1(\mb H\mb G)\geq\lambda_2(\mb H\mb G)$ are the two largest eigenvalues of $\mb H\mb G$.}
    Then {the pure-profile coordinates $U^*_{S_k^*,1}$ are positive and have bounded ratios}.

    Specifically, assume that (i) $\frac{\max_{1\leq i,j\leq K} H_{i,j}}{\min_{1\leq i, j \leq K} H_{i,j}} \leq c$ and (ii) each row of $\mb A^*$ is independently sampled from a fixed distribution $\mc P$ on $\{0,1\}^K\setminus\{\mb0\}$ satisfying $\bb E_{\mc P}({\mb A_{i,:}^*}\t \mb A_{i,:}^*)$ is positive. Then Assumption~\ref{assumption: positivity} holds with probability $1 - o(1)$ as $N \rightarrow \infty$.
    \label{lemma: assumption 4 conditions}
\end{lemma}
\begin{proof}[Proof of Lemma~\ref{lemma: assumption 4 conditions}]
{We adapt the proof of Proposition~A.2 of \cite{jin2024mixed}}, by identifying ${\bo\Theta^*}^\top \bo\Theta^* $ with $\mb P$ therein and writing
$$
\mb A^*
=
\diag\bigl(\|\mb A^*_{i,:}\|_1\bigr)_{i\in[N]}
\left(
\diag\bigl(\|\mb A^*_{i,:}\|_1\bigr)_{i\in[N]}^{-1}\mb A^*
\right),
$$
which corresponds to $\bo\Theta\bo\Pi$ therein.
{For (2), the scalar-normalized $\mb H$ converges to a fixed irreducible matrix, while $\mb G$ is bounded since $\operatorname{tr}(\mb G)\leq K$ and its diagonal entries are bounded below. For (3), positive semidefiniteness gives $|H_{k,\ell}|\leq\sqrt{H_{k,k}H_{\ell,\ell}}$. The added diagonal-ratio bound therefore makes $\mb H/H_{1,1}$ bounded with diagonal entries bounded away from zero, while $\mb G/G_{1,1}$ converges to a fixed irreducible matrix. In either case, every subsequential limit of the scalar-normalized product is irreducible with positive diagonal entries. Perron's theorem and compactness then give a positive leading eigenvector with uniformly bounded coordinate ratios. Scalar normalization does not change eigenvectors. The i.i.d. assertion follows from (1) by the law of large numbers.}
\end{proof}

    \subsubsection{\texorpdfstring{Estimation for the Membership Matrix $\mb A^*$}{Estimation for the Membership Matrix A*}}
    \label{subsubsec: recovery of A*}
    We first present an auxiliary lemma in \cite{gillis2013fast}, which will be used to establish the guarantee for the \emph{Successive Projection Algorithm} (SPA) in Algorithm~\ref{alg: score+spa without intercept}.
    \begin{lemma}[Theorem~3 in \cite{gillis2013fast}{, specialized to SPA}]
        \label{lemma: spc guarantee}
        Let $\mb M' =\mb M + \mb N \in \bb R^{m \times n}$, where $\mb M = \mb W \mb Z = \mb W[\mb I_r \mid\mb Z']$, $\mb W \in \bb R^{m \times r}$ has rank $r$, $\mb Z \in {\bb R^{r\times n}_+}$, and {$\sum_{k=1}^r Z_{kj}' \leq 1$ for every $j$}, with $r\geq 2$. {Define $K(\mb W)\coloneqq\max_{k\in[r]}\|\mb W_{:,k}\|_2$, and suppose $\|\mb N_{:,j}\|_2\leq\xi$ for every $j$, where}
        \begin{align}
            & {\xi < \sigma_r(\mb W)\min \Big\{ \frac{1}{2\sqrt{r-1}}, \frac{1}{4}\Big\}
            \Big(1+80\frac{K(\mb W)^2}{\sigma_r^2(\mb W)}\Big)^{-1}}.
        \end{align}
        Let $J$ be the index set {of cardinality $r$} extracted by SPA. Then there exists a permutation $P$ of $[r]$ such that
        \begin{align}
            & {\max_{1\leq j \leq r} \norm{\mb M'_{:, J(j)} - \mb W_{:, P(j)}}_2
            \leq \bar\xi
            \coloneqq \xi\Big(1+80\frac{K(\mb W)^2}{\sigma_r^2(\mb W)}\Big)}.
        \end{align}
    \end{lemma}

{Before applying SPA to the empirical left singular vectors, it is useful to record the population SCORE identity that gives the separable convex-hull structure. Let $S^*$ be ordered so that $\mb A^*_{S^*,:}=\mb I_K$, and write}
$$
{
\mb g_k \coloneqq \frac{\mb U^*_{S_k^*,2:K}}{U^*_{S_k^*,1}},
\qquad k\in[K].
}
$$
{For any row $i$ with at least one active feature, the identity $\mb U_i^*=\sum_{k=1}^K a^*_{ik}\mb U^*_{S_k^*}$ implies}
$$
{
{\tilde{\mb U}_{i,:}^{*\top}}
=\frac{\mb U^*_{i,2:K}}{U^*_{i,1}}
=\sum_{k=1}^K\omega_{ik}\mb g_k,
\qquad
\omega_{ik}
=\frac{a^*_{ik}U^*_{S_k^*,1}}
{\sum_{\ell=1}^K a^*_{i\ell}U^*_{S_\ell^*,1}}.
}
$$
{Let $L_A\coloneqq\|\mb A^*\mb 1_K\|_2$, so that $\sqrt N\leq L_A\leq K\sqrt N$. Since every membership row is nonzero, Assumption~\ref{assumption: positivity} and $\|\mb u_1^*\|_2=1$ give
\[
U^*_{S_k^*,1}\asymp L_A^{-1},\qquad
U^*_{i,1}=\sum_{k=1}^K A^*_{ik}U^*_{S_k^*,1}\gtrsim L_A^{-1},\qquad i\in[N].
\]
} {{Thus} the denominators are bounded away from zero at the {$L_A^{-1}$} scale, and the weights $\omega_{ik}$ are nonnegative and sum to one over the active feature set. Hence the columns of $\tilde{\mb U}^{*\top}$ are convex combinations of the pure columns $(\tilde{\mb U}_{S^*,:}^{*})^\top$, while the pure rows themselves provide the anchor columns.} {To express this affine simplex in the linear separable form required by SPA, define
\[
\bar{\mb U}^*=[\mb 1_N,\tilde{\mb U}^*],
\qquad
\bar{\mb g}_k=(1,\mb g_k^\top)^\top.
\]
Then $\bar{\mb U}^{*\top}=\mb W\mb Z$, where
$\mb W=(\bar{\mb U}_{S^*,:}^*)^\top=[\bar{\mb g}_1,\ldots,\bar{\mb g}_K]\in\mathbb R^{K\times K}$ and, after ordering the anchor columns first, $\mb Z=[\mb I_K\mid\mb Z']$ with $\mb Z'\geq0$ and unit column sums. Thus SPA targets $\bar{\mb U}^{*\top}$ rather than the rank-$(K-1)$ matrix $\tilde{\mb U}^{*\top}$.} Unlike in mixed membership models, the convex weights are not the latent membership parameters but an artifact of the SCORE projection of the binary parallelotope.

{Applying the SPA to the empirical SCORE-normalized left singular vectors, we obtain the following guarantee.}

    \begin{lemma}\label{lemma: spc + score guarantee}
        Suppose Assumptions~\ref{assumption: signal strength},~\ref{assumption: eigen-gap},~\ref{assumption: noise},~and \ref{assumption: positivity} hold.
        Then with probability at least $1- O((N\vee J)^{-10})$ we have
        \begin{align}
            & \min_{\mb R \in \mc O(K), \bo \Pi \in \sf{perm}([K])} \norm{\bo \Pi \mb U_{\hat S,:}\mb R  - \mb U^*_{ S^*, :}}\ti \lesssim  K^{\frac12 }\kappa^2 (\mb A^*)\Big( \xi_{U} + \frac{\sigma \sqrt{N+ J}}{\triangle } \sqrt{\frac{\mu_1 K}{N}}\Big),
        \end{align}
        where $\mc O(r)$ denotes the collection of all $r$-by-$r$ orthogonal matrices.
    \end{lemma}
    \begin{proof}
        We begin by noting that the subsequent analysis essentially requires the condition
        \eq{
        \sqrt{\mu_1 N} K^2   \kappa^2 (\mb A^*)\big( \xi_{U} + \frac{\sigma \sqrt{N\vee J}}{\triangle } \sqrt{\frac{\mu_1 K}{N}}\big) \ll 1,
        \label{eq: simplified assumption}
        }
        {For the intercept-free SCORE--SPA step, we use the stronger sufficient condition
        \begin{equation}
        \sqrt{\mu_1 N}K^{5/2}\kappa^2(\mb A^*)
        \Big(\xi_U+\frac{\sigma\sqrt{N\vee J}}{\triangle}\sqrt{\frac{\mu_1K}{N}}\Big)\ll1.
        \label{eq: ratio-only score condition}
        \end{equation}}
        where $\xi_U$ is introduced in Theorem~\ref{theorem-bound (general r.v.)}. {Both conditions are} guaranteed by Assumptions~\ref{assumption: signal strength},~\ref{assumption: eigen-gap},~and~\ref{assumption: noise} by noticing that
        \begin{align*}
            & \sqrt{\mu_1 N} {K^{5/2}}   \kappa^2 (\mb A^*) \cdot \frac{\sigma \sqrt{N \log(N\vee J)}}{\sigma_K^*} \sqrt{\frac{\mu_1 K}{N}} \ll1\\ &\qquad\Longleftrightarrow \sigma_K^* \gg \sigma \mu_1 {K^3} \kappa^2(\mb A^*) \sqrt{N \log (N\vee J)}, \\
            & \sqrt{\mu_1 N} {K^{5/2}}   \kappa^2 (\mb A^*) \cdot \frac{\kappa^* \sigma^2 J}{(\sigma_K^*)^2} \sqrt{\frac{\mu_1 K}{N}} \ll1\\ &\qquad\Longleftrightarrow \sigma_{K}^* \gg \sigma (\mu_1 \kappa^*)^{\frac12} {K^{3/2}} \kappa(\mb A^*) \sqrt{J}, \\
            & \sqrt{\mu_1 N} {K^{5/2}}   \kappa^2 (\mb A^*) \cdot \frac{\sigma B \log(N\vee J) \sqrt{N\vee J}}{(\sigma_K^*)^2} \sqrt{\frac{\mu_2 K}{J}} {\ll1} \\
            & \qquad\Longleftarrow \begin{cases}
                 B\log(N\vee J) \sqrt{\frac{\mu_2 K}{J}} \lesssim \sigma
                \\
                \sigma_K^* \gg \sigma \mu_1^{\frac14} {K^{5/4}} \kappa(\mb A^*) \sqrt{N\vee J},
            \end{cases} \\
            & \sqrt{\mu_1 N} {K^{5/2}}   \kappa^2 (\mb A^*) \cdot \frac{\sigma \sqrt{N \vee J}}{\triangle} \sqrt{\frac{\mu_1 K}{N}} \ll1\\ &\qquad\Longleftarrow \triangle \gg \sigma \mu_1 {K^3} \kappa^2(\mb A^*) \sqrt{N\vee J}.
        \end{align*}

        To proceed, we invoke Corollary~\ref{corollary: selected-subspace-bound (general r.v.)} to yield that
        \begin{align}
            \label{eq: u_-1 bound}
            & \min_{\mb R\in \mc O(K-1)} \norm{\mb U_{:,2:K}\mb R - \mb U_{:,2:K}^*}\ti \lesssim \xi_{U} + \frac{\sigma \sqrt{N\vee J}}{\triangle } \sqrt{\frac{\mu_1 K}{N}}
        \end{align}
        with probability at least $1 - O((N\vee J)^{-10})$.

        Similarly, letting $\mb u_1$ and $\mb u_1^*$ be the first columns of $\mb U$ and $\mb U^*$, respectively, we can derive that, with probability at least $1 - O((N\vee J)^{-10})$,
        \begin{align}
            \label{eq: u_1 bound}
            & \min\big\{\norm{\mb u_1 - \mb u_1^*}_{\infty}, \norm{\mb u_1 + \mb u_1^*}_{\infty} \big\} \lesssim \xi_{U} + \frac{\sigma \sqrt{N+ J}}{\triangle } \sqrt{\frac{\mu_1 K}{N}}.
        \end{align}

        To control the estimation error for $\tilde{\mb U}$, define $\tilde{\mb U}^* = \diag(U^*_{i,1})_{i\in[N]}^{-1} \mb U_{:,-1}^*$. {Orient $\mb u_1$ so that $\mb u_1^\top\mb u_1^*>0$, choose $\hat{\mb R}_{-1}\in\mc O(K-1)$ attaining the bound in \eqref{eq: u_-1 bound}, and set $\hat{\mb R}_{\mb U}=\diag(1,\hat{\mb R}_{-1})$.} For this same rotation,
        \begin{align*}
            & {\norm{\tilde{\mb U}\hat{\mb R}_{-1} - \tilde{\mb U}^*}\ti}  \\
            \leq & \frac{{\norm{\mb u_1 - \mb u_1^*}_\infty}}{\min_{i\in[N]}|u_{1,i}| \min_{i\in[N]}|u_{1,i}^*|} \norm{\mb U_{:,-1}}\ti + \frac{{\norm{\mb U_{:,-1} \hat{\mb R}_{-1} - \mb U_{:,-1}^*}\ti}}{\min_{i\in[N]}|u_{1,i}^*|}   \\
            \lesssim & {L_A^2\sqrt{\frac{\mu_1 K}{N}}} \Big( \xi_{U} + \frac{\sigma \sqrt{N\vee J}}{\triangle } \sqrt{\frac{\mu_1 K}{N}}\Big)
            \coloneqq \xi_{\tilde{\mb U}}.
        \end{align*}
        This holds with probability at least $1 - O((N\vee J)^{-10})$, where we use
        \begin{equation}
        {\norm{\mb u_1 - \mb u_1^*}_\infty}\lesssim \xi_{U} + \frac{\sigma \sqrt{N\vee J}}{\triangle} \sqrt{\frac{\mu_1 K}{N}} \ll {\frac{1}{L_A}}. \label{eq: factor about u1}
        \end{equation}
        {Combining this bound with the population denominator bound above gives
        \[
        \min_{i\in[N]}|u_{1,i}|
        \geq \min_{i\in[N]}u_{1,i}^*-\|\mb u_1-\mb u_1^*\|_\infty
        \geq \tfrac12\min_{i\in[N]}u_{1,i}^*
        \gtrsim L_A^{-1}.
        \]
        Together with $\|\mb U_{:,-1}\|_{2,\infty}\lesssim\sqrt{\mu_1K/N}$, this justifies the preceding SCORE error bound.}

        Define {$\bar{\mb U}=[\mb 1_N,\tilde{\mb U}]$ and
        $\bar{\mb R}=\diag(1,\hat{\mb R}_{-1})=\hat{\mb R}_{\mb U}$}. To apply Lemma~\ref{lemma: spc guarantee}, identify
        \[
        {
        \mb M'=\bar{\mb R}^{\top}\bar{\mb U}^{\top},\qquad
        \mb M=\bar{\mb U}^{*\top},\qquad
        \mb W=(\bar{\mb U}_{S^*,:}^*)^{\top}.}
        \]
        Multiplication by $\bar{\mb R}^{\top}$ does not change the indices selected by SPA, and
        \[
        {
        \max_{i\in[N]}\|(\mb M'-\mb M)_{:,i}\|_2
        =\|\tilde{\mb U}\hat{\mb R}_{-1}-\tilde{\mb U}^*\|_{2,\infty}
        \leq\xi_{\tilde{\mb U}}.}
        \]
        Let $\mb D_S=\diag(\mb U^*_{S^*,1})$. Since
        $\mb W^{\top}=\mb D_S^{-1}\mb U^*_{S^*,:}$,
        $\mb U^*=\mb A^*\mb U^*_{S^*,:}$, and $\mb U^*$ has orthonormal columns,
        \[
        {
        \|\mb U^*_{S^*,:}\|=\frac{1}{\sigma_K(\mb A^*)},\qquad
        \sigma_K(\mb U^*_{S^*,:})=\frac{1}{\|\mb A^*\|},}
        \]
        {Assumption~\ref{assumption: positivity} and $\|\mb u_1^*\|_2=1$ give
        $\min_{k\in[K]}U^*_{S_k^*,1}\asymp\max_{k\in[K]}U^*_{S_k^*,1}\asymp L_A^{-1}$.
        Consequently,}
        \[
        {
        \sigma_K(\mb W)\gtrsim\frac{L_A}{\|\mb A^*\|},\qquad
        \frac{K(\mb W)}{\sigma_K(\mb W)}\lesssim\kappa(\mb A^*).}
        \]
        {Since $L_A\leq K\sqrt N$ and $\|\mb A^*\|\leq\sqrt{NK}$, condition~\eqref{eq: ratio-only score condition} gives
        \[
        \frac{\sqrt K\kappa^2(\mb A^*)\xi_{\tilde{\mb U}}}{\sigma_K(\mb W)}
        \lesssim\sqrt{\mu_1 N}K^{5/2}\kappa^2(\mb A^*)
        \Big(\xi_U+\frac{\sigma\sqrt{N\vee J}}{\triangle}\sqrt{\frac{\mu_1K}{N}}\Big)\ll1.
        \]
        Thus the noise requirement of Lemma~\ref{lemma: spc guarantee} holds and yields}
        \begin{align}
            &{\min_{\bo\Pi\in\sf{perm}([K])}
            \|\bo\Pi\bar{\mb U}_{\hat S,:}\bar{\mb R}-\bar{\mb U}_{S^*,:}^*\|_{2,\infty}
            \lesssim\kappa^2(\mb A^*)\xi_{\tilde{\mb U}}.}
            \label{eq: upper bound from applying SPA theorem}
        \end{align}
        {If row $i$ is not pure, bounded pure-profile ratios imply $\max_k\omega_{ik}\leq1-c$ for a constant $c>0$; hence, for every $k\in[K]$,
        \[
        \|\bar{\mb U}_{i,:}^*-\bar{\mb U}_{S_k^*,:}^*\|_2
        \geq\sigma_K(\mb W)\|\bo\omega_i-\mb e_k\|_2
        \gtrsim\sigma_K(\mb W).
        \]
        The SPA error satisfies $\kappa^2(\mb A^*)\xi_{\tilde{\mb U}}\ll\sigma_K(\mb W)$ by the preceding noise bound, so all selected population profiles are pure and distinct.} Consequently, for some $\hat{\bo\Pi}\in\sf{perm}([K])$,
        {$\hat{\bo\Pi}\mb U^*_{\hat S,:}=\mb U^*_{S^*,:}$}, and
        \[
        {
        \|\hat{\bo\Pi}\mb U_{\hat S,:}\hat{\mb R}_{\mb U}-\mb U^*_{S^*,:}\|_{2,\infty}
        \lesssim \xi_U+\frac{\sigma\sqrt{N+J}}{\triangle}
        \sqrt{\frac{\mu_1K}{N}}.}
        \]

    \end{proof}
   Combining the above lemma with the row-wise consistency of singular subspace estimation, we establish in the following that Algorithm~\ref{alg: score+spa without intercept} recovers the truth exactly with high probability.
    \begin{proof}[Proof of Theorem~\ref{thm: recovery guarantee without intercept}]
        {Let $\hat{\mb R}_{\mb U}$ and $\hat{\bo\Pi}$ be the common rotation and permutation constructed in Lemma~\ref{lemma: spc + score guarantee}.} Then, the error can be decomposed as follows:
        \begin{align}
            & \min_{\bo \Pi \in \sf{perm}([K])} \norm{\mb U \mb U_{\hat S,:}^{-1}\bo \Pi\t - \mb A^* }_\infty  \leq  \norm{\mb U \mb U_{\hat S,:}^{-1}\hat{\bo \Pi}\t - \mb A^* }_\infty \\
            \leq & \norm{\big(\mb U {\hat{\mb R}_{\mb U}} - \mb U^* \big) {\hat{\mb R}_{\mb U}}\t \mb U_{\hat S,:}^{-1} }_\infty + \norm{\mb U^*  \big( {\hat{\mb R}_{\mb U}}\t \mb U_{\hat S,:}^{-1} \hat{\bo \Pi}\t - \mb U_{S^*}^{*-1}\big)}_\infty. \label{eq: decomposition for exact recovery}
        \end{align}

        For the first term above, {the common rotation constructed from \eqref{eq: u_-1 bound} and \eqref{eq: u_1 bound}} yields that with probability at least $1- O((N\vee J)^{-10})$,
        \begin{equation}
        \begin{aligned}
        &\norm{(\mb U\hat{\mb R}_{\mb U}-\mb U^*)
                     \hat{\mb R}_{\mb U}^{\top}\mb U_{\hat S,:}^{-1}}_\infty\\
        &\quad\leq\norm{\mb U\hat{\mb R}_{\mb U}-\mb U^*}_{2,\infty}
                      \norm{\mb U_{\hat S,:}^{-1}}\\
        &\quad\lesssim\Big(\xi_U+\frac{\sigma\sqrt{N\vee J}}{\triangle}
                   \sqrt{\frac{\mu_1K}{N}}\Big)\norm{\mb A^*}\\
        &\quad\lesssim\Big(\xi_U+\frac{\sigma\sqrt{N\vee J}}{\triangle}
                   \sqrt{\frac{\mu_1K}{N}}\Big)\sqrt{NK}.
        \end{aligned}
        \end{equation}
        Here, the last inequality follows from the fact that
        \begin{align*}
            &\bignorm{\hat{\bo \Pi}\mb U_{\hat S, :} {\hat{\mb R}_{\mb U}} - \mb U^*_{S^*,:}} \leq \sqrt{K} \bignorm{\hat{\bo \Pi}\mb U_{\hat S, :} {\hat{\mb R}_{\mb U}} - \mb U^*_{S^*,:}}\ti \\
            \lesssim &  K \kappa^2(\mb A^*) \big(\xi_{U} + \frac{\sigma \sqrt{N \vee J}}{\triangle} \sqrt{\frac{\mu_1 K}{N}}\big)
            \ll\sigma_K(\mb U^*_{S^*,:}) = \frac{1}{\norm{\mb A^*}}
            \label{eq: upper bound the estimation error for U^*_S^*}
        \end{align*}
        holds with probability at least $1- O((N\vee J)^{-10})$ by Lemma~\ref{lemma: spc + score guarantee} and the assumption $\sqrt{N}K^{\frac{3}{2}} \kappa^2(\mb A^*) \big(\xi_{U} + \frac{\sigma \sqrt{N \vee J}}{\triangle} \sqrt{\frac{\mu_1 K}{N}}\big) \ll 1$.

        {For the second term in \eqref{eq: decomposition for exact recovery}, put
        \[
        \delta_U\coloneqq\xi_U+\frac{\sigma\sqrt{N+J}}{\triangle}
                       \sqrt{\frac{\mu_1K}{N}},
        \qquad
        \mb\Delta_S\coloneqq
        \hat{\bo\Pi}\mb U_{\hat S,:}\hat{\mb R}_{\mb U}-\mb U^*_{S^*,:}.
        \]
        The pure-anchor conclusion at the end of the proof of Lemma~\ref{lemma: spc + score guarantee} gives
        $\|\mb\Delta_S\|_{2,\infty}\lesssim\delta_U$ for the same rotation and permutation. Consequently,
        \[
        \|\mb\Delta_S\|\leq\sqrt K\,\|\mb\Delta_S\|_{2,\infty}
        \lesssim\sqrt K\,\delta_U.
        \]
        Using the inverse identity and the preceding inverse bound, we obtain, on the same event of probability at least $1-O((N\vee J)^{-10})$,}
        \begin{align}
            & \bignorm{\mb U^*  \big( {\hat{\mb R}_{\mb U}}\t \mb U_{\hat S,:}^{-1} \hat{\bo \Pi}\t - {(\mb U^*_{S^*,:})^{-1}}\big)}_\infty\\
            \leq & \norm{\mb U^*}\ti \bignorm{(\hat{\bo \Pi}\mb U_{\hat S, :} {\hat{\mb R}_{\mb U}} )^{-1}} \bignorm{(\mb U^*_{S^*,:})^{-1}} {\|\mb\Delta_S\|}
            \\
            \lesssim & {\sqrt{\frac{\mu_1K}{N}}\|\mb A^*\|^2\sqrt K\,\delta_U} \\
            \lesssim & {\sqrt{\mu_1N}K^2\delta_U
            \leq\sqrt{\mu_1N}K^2\kappa^2(\mb A^*)\delta_U},
        \end{align}
        since $\norm{\mb A^*}\lesssim \sqrt{KN}$.

        Finally, substituting these two bounds into \eqref{eq: decomposition for exact recovery} together with \eqref{eq: simplified assumption} leads to
        \begin{align}
            & \min_{\bo \Pi \in \sf{perm}([K])} \norm{\mb U \mb U_{\hat S,:}^{-1}\bo \Pi\t - \mb A^* }_\infty \lesssim \sqrt{\mu_1 N} K^2   \kappa^2 (\mb A^*)\big( \xi_{U} + \frac{\sigma \sqrt{N+ J}}{\triangle } \sqrt{\frac{\mu_1 K}{N}}\big) \ll 1
        \end{align}
        with probability at least $1 - O((N\vee J)^{-10})$.
    \end{proof}

    \subsubsection{\texorpdfstring{Estimation for the Latent Profile Matrix $\mb \Theta^*$}{Estimation for the Latent Profile Matrix Theta*}}
        \begin{proof}[Proof of Theorem~\ref{thm: recovery guarantee for theta^* (without intercept)}]
        Note that the column space of $\mb A^*$ coincides with that of $\mb R^*$, which implies
$
    \|({\mb A^*}^{\dagger})^{\top}\|_{2,\infty}
    \lesssim
    \frac{\sqrt{\mu_1 K}}{\sqrt{N}\,\sigma_K(\mb A^*)}$.  Therefore,
\begin{align}
    \|{\mb A^*}^{\dagger}\mb E\|
    \le
    \frac{\|{\mb U^*}^{\top}\mb E\|}{\sigma_K(\mb A^*)}
    \lesssim
    \frac{\sigma\sqrt{J}}{\sigma_K(\mb A^*)}
\end{align}
with probability at least $1 - O((N\vee J)^{-10})$, where the bound on $\|{\mb U^*}^{\top}\mb E\|$ follows from Eq.~(S.12) in \cite{chen2024generalized}.

        {For the entrywise bound in \eqref{eq: theta^* infinity norm estimation error (without intercept)}, write $d=N\vee J$ and $\mb L=(\mb A^*)^\dagger$. The loading-error matrix is $\mb E^\top\mb L^\top\in\mathbb R^{J\times K}$, and its $j$th row is $(\mb L\mb E_{:,j})^\top$. For each item, apply Lemma~\ref{lemma: matrix bernstein} to the independent vector summands $E_{ij}\mb L_{:,i}$. Their variance parameter is at most $\sigma^2\|\mb L\|_F^2\leq\sigma^2K/\sigma_K(\mb A^*)^2$, and their norm bound is at most $B\sqrt{\mu_1K/N}/\sigma_K(\mb A^*)$.

        Under the bounded-approximant alternative in Assumption~\ref{assumption: noise}, couple the entries independently using their individual joint laws. The centered approximants have variances at most $\sigma^2+O(B^2d^{-22})\lesssim\sigma^2$, and the two entire noise matrices agree with probability at least $1-O(d^{-20})$. Thus the same concentration bound transfers to the original noise. Taking a union bound over $j\in[J]$ gives, with probability at least $1-O(d^{-10})$,
        \begin{align*}
        \|\mb E^\top\mb L^\top\|_\infty
        &\leq\|\mb E^\top\mb L^\top\|_{2,\infty}
        =\max_{j\in[J]}\|\mb L\mb E_{:,j}\|_2\\
        &\lesssim
        \frac{\sigma\sqrt{K\log d}}{\sigma_K(\mb A^*)}
        +\frac{B\sqrt{\mu_1K/N}\log d}{\sigma_K(\mb A^*)}\\
        &\lesssim\frac{\sigma\sqrt{K\log d}}{\sigma_K(\mb A^*)}.
        \end{align*}
        The last step uses $B\sqrt{\mu_1K/N}\log^2d\lesssim\sigma$ from Assumption~\ref{assumption: noise}, which absorbs the Bernstein remainder. This proves the stated entrywise rate.}
    \end{proof}
    \subsection{With-Intercept Models}
	    In this section, we establish theoretical guarantees for the with-intercept model. Similar to the without-intercept model, we can relate the leading eigenspace of
        $$
        {\bo \Theta^{*,\sf{app}}}^{\top}\bo \Theta^{*,\sf{app}}
        {\mb A^{*,\sf{app}}}^{\top}\mb A^{*,\sf{app}}
        $$
        to the structure of $\mb U^*$. In particular, let $(\mb U^*,\bo\Lambda^*,\mb V^*)$ denote the leading $K_0$ singular components of $\mb R^*=\mb A^{*,\sf{app}}{\bo\Theta^{*,\sf{app}}}^{\top}$, with a slight abuse of notation\footnote{In this subsection, the population matrices are restricted to the same $K_0$ columns as the selected empirical embedding. The coherence parameters in the main text are defined using the full nonzero population singular subspace and also bound every such column restriction.}, and define {$\mb S^{\mathsf{app}}\coloneqq{\bo\Theta^{*,\mathsf{app}}}^{\top}\mb V^*{\bo\Lambda^*}^{\dagger}$}. It then follows that
    \[
    \mb U^*=\mb A^{*,\mathsf{app}}\mb S^{\mathsf{app}}.
    \]
{Writing $\bo\mu_0^{*\top}=(\mb S^{\mathsf{app}})_{1,:}$, $\mb B^*=(\mb S^{\mathsf{app}})_{2:K+1,:}$, and $\mathcal I_0^*=[N]\setminus S_0^*$, the centered population embedding satisfies
\[
\mb U^{*,\mathsf{prune}}
=\mb U^*_{\mathcal I_0^*,:}-\mb 1_{|\mathcal I_0^*|}\bo\mu_0^{*\top}
=\mb A^*_{\mathcal I_0^*,:}\mb B^*,
\qquad
\mb U^{*,\mathsf{prune}}_{S^*,:}=\mb B^*.
\]}
The separation-ratio condition in Assumption~\ref{assumption: intercept} therefore yields
\begin{equation}
\min_{\{i \in [N]: \mb A_{i,:}^* \neq \mb 0\}} U_{i,1}^*
-
\max_{\{i \in [N]: \mb A_{i,:}^* = \mb 0\}} U_{i,1}^*
\geq \frac{c}{\sqrt{N}}
\label{eq: separation consequence with intercept}
\end{equation}
for some constant $c>0$.

     { On the other hand, although the SCORE normalization remains applicable, ensuring the faithfulness of its empirical counterpart requires accounting for the spectral gap between $\sigma_K^*$ and $\sigma_{K+1}^*$. The choice of $K_0$ in Algorithm~\ref{alg: score+spa with intercept} is motivated by the following observation: with high probability, the selection rule yields $K_0=K+1$ when $\sigma_K^*-\sigma_{K+1}^*\leq \sigma_K^*/4$, and $K_0=K$ when $\sigma_K^*-\sigma_{K+1}^*\geq 3\sigma_K^*/4$. In the former case, the retained $(K+1)$st direction is separated from zero, whereas in the latter, the leading $K$-dimensional subspace is separated from the remaining directions. Thus, Wedin's theorem guarantees perturbation control of the selected empirical subspace in either case. In the intermediate regime, both choices of $K_0$ are possible, and the existing recovery argument accommodates either.}

    \begin{proof}[Proof of Theorem~\ref{thm: recovery guarantee for A with intercept}]
    As in the proof of Theorem~\ref{thm: recovery guarantee without intercept}, the assumed conditions readily yield the simplified condition~\ref{eq: simplified assumption} needed below.

    As discussed in the main text, there exist two admissible extreme cases corresponding to a large and a small $(K+1)$-th singular value, respectively.
    Thus, we define two events corresponding to two different choices of $K_0$ in Algorithm~\ref{alg: score+spa with intercept}:
        \begin{align}
            & \mc E_1 \coloneqq \big\{K_0 = K+1\big\}, \qquad \mc E_2 \coloneqq \big\{ K_0 = K \big\}.
        \end{align}

        It follows from Weyl's theorem and Lemma~\ref{lemma: spectral norm} that $\mc E_1$ occurs with probability at least $1 - O((N\vee J)^{-10})$ if $\sigma_K^* - \sigma_{K+1}^* \leq \frac{1}{4} \sigma_{K}^*$, whereas $\mc E_2$ occurs with probability at least $1 -O((N\vee J)^{-10})$  if $\sigma_{K}^* - \sigma_{K+1}^* \geq \frac{3}{4} \sigma_{K}^*$.
        We therefore consider the following two (partially overlapping) cases:
(i) $\mc E_1$ holds and $\sigma_K^* - \sigma_{K+1}^* < \frac{3}{4}\sigma_K^*$;
(ii) $\mc E_2$ holds and $\sigma_K^* - \sigma_{K+1}^* > \frac{1}{4}\sigma_K^*$. Since the arguments for the two cases are largely identical, we present the proof of case (i) {first}.

        \emph{Case (i). } Firstly, we note that the condition of Case (i) implies that $\sigma_{K+1}^* \geq \frac{1}{4} \sigma_{K}^*$.
        Invoking Corollary~\ref{corollary: selected-subspace-bound (general r.v.)}, one immediately has similar results to \eqref{eq: u_-1 bound} and \eqref{eq: u_1 bound} that
        \begin{align}
            &  \min_{\mb R\in \mc O(K)} \norm{\mb U_{:,2:K+1}\mb R - \mb U_{:,2:K+1}^*}\ti \lesssim \xi_{U} + \frac{\sigma \sqrt{N+ J}}{\triangle } \sqrt{\frac{\mu_1 K}{N}}, \label{eq: u_-1 bound with intercept}
             \\
            & \min\Big\{\norm{\mb u_1 - \mb u_1^*}_\infty, \norm{\mb u_1 + \mb u_1^*}_\infty \Big\} \lesssim \xi_{U} + \frac{\sigma \sqrt{N+ J}}{\triangle } \sqrt{\frac{\mu_1 K}{N}} \label{eq: u_1 bound with intercept}
        \end{align}
        holds with probability at least $1 - O((N\vee J)^{-10})$.

        Invoking the fact that $\xi_{U} + \frac{\sigma \sqrt{N+ J}}{\triangle } \sqrt{\frac{\mu_1 K}{N}} \ll \frac{1}{\sqrt{N}}$ together with \eqref{eq: separation consequence with intercept}, we conclude that $i_0 \in S_0^*$ with probability at least $1 - O((N \vee J)^{-10})$. Moreover, with a threshold $\psi_0$ satisfying
$$\xi_{U} + \frac{\sigma \sqrt{N+ J}}{\triangle } \sqrt{\frac{\mu_1 K}{N}} \ll \psi_0  \ll \frac{1}{\sqrt{N}},$$
the estimate $\hat S_0$ exactly recovers the true pure-intercept set $S_0^* = \{ i\in[N]: \mb A_{i,:}^* = \mb 0\}$ with probability $1- O((N\vee J)^{-10})$. Such a threshold is always feasible because $\xi_{U} + \frac{\sigma \sqrt{N+ J}}{\triangle } \sqrt{\frac{\mu_1 K}{N}} \ll \frac{1}{\sqrt{N}}$.

        Given the exact recovery of $S_0^*$, combining \eqref{eq: u_-1 bound with intercept} and \eqref{eq: u_1 bound with intercept} gives that
        \begin{align}\label{eq: concentration for K+1 columns of U}
            & \norm{\mb U^{\sf{prune}}_{:, 1} \mathrm{sign}((\mb U_{:, 1})\t \mb U^*_{:,1}) - {\mb U^{*,\sf{prune}}_{:,1}}}\ti \lesssim \xi_{U} + \frac{\sigma \sqrt{N+ J}}{\triangle } \sqrt{\frac{\mu_1 K}{N}} \ll \frac{1}{\sqrt{N}}, \\
            & \norm{\mb U^{\sf{prune}}_{:, 2:K+1}\mathrm{sgn}((\mb U_{:, 2:K+1})\t \mb U^*_{:,2:K+1}) - {\mb U^{*,\sf{prune}}_{:,2:K+1}}}\ti {\lesssim} \xi_{U} + \frac{\sigma \sqrt{N+ J}}{\triangle } \sqrt{\frac{\mu_1 K}{N}} \ll \frac{1}{\sqrt{N}}
        \end{align}
        hold with probability at least $1 - O((N\vee J)^{-10})$, where the operator $\mathrm{sgn}(\cdot)$ is defined at the beginning of Section~\ref{sec: perturbation theory}, while $\mathrm{sign}(\cdot)$ denotes the sign of a nonzero scalar. {For the event $K_0=K$, Corollary~\ref{corollary: top-K singular subspace perturbation theory when sigma_K+1 is small} covers $0<\sigma_{K+1}^*\leq\sigma_K^*/4$ (with $\sigma_{K+1}^*=0$ covered by Theorem~\ref{theorem-bound (general r.v.)}), while Corollary~\ref{corollary: selected-subspace-bound (general r.v.)} covers the complementary regime in which $\sigma_{K+1}^*/\sigma_K^*$ is bounded below. Together they give the analogous bound:}
        \begin{align}
            &  \norm{\mb U^{\sf{prune}}_{:, 2:K}\mathrm{sgn}((\mb U_{:, 2:K})\t \mb U^*_{:,2:K}) - {\mb U^{*,\sf{prune}}_{:,2:K}}}\ti {\lesssim} \xi_{U} + \frac{\sigma \sqrt{N+ J}}{\triangle } \sqrt{\frac{\mu_1 K}{N}} \ll \frac{1}{\sqrt{N}} .
            \label{eq: concentration for K columns of U}
        \end{align}

        Put
        {
        \[
        \begin{aligned}
        \delta_U&\coloneqq\xi_U+\frac{\sigma\sqrt{N+J}}{\triangle}\sqrt{\frac{\mu_1K}{N}},
        &\mb H&\coloneqq\mb I_N-N^{-1}\mb 1_N\mb 1_N^\top,\\
        \mb D^*&\coloneqq\diag(\mb B^*_{:,1}),
        &\mb W_0&\coloneqq{\mb B^*}^{\top}({\mb D^*})^{-1}.
        \end{aligned}
        \]
        }
        The two ratio conditions in Assumption~\ref{assumption: intercept} give
        {$\min_kD^*_{kk}\asymp\max_kD^*_{kk}\asymp N^{-1/2}$}. Moreover,
        {
        \[
        \mb B^*{\mb B^*}^{\top}=({\mb A^*}^{\top}\mb H\mb A^*)^{-1}
        \quad(K_0=K+1),
        \qquad
        {\mb B^*}^{\top}{\mb A^*}^{\top}\mb H\mb A^*\mb B^*
        ={\mb U^*_{:,1:K}}^{\top}\mb H\mb U^*_{:,1:K}
        \quad(K_0=K).
        \]
        }
        Hence the last two conditions in Assumption~\ref{assumption: intercept} imply
        {
        \[
        \sigma_K(\mb W_0)\gtrsim K^{-1/2},
        \qquad
        \frac{\max_{k\in[K]}\|(\mb W_0)_{:,k}\|_2}{\sigma_K(\mb W_0)}
        \lesssim\kappa(\mb A^*).
        \]
        }

        By the homogeneous-embedding argument in Lemma~\ref{lemma: spc + score guarantee}, applied to
        {$[\mb 1_{N-|S_0^*|},\tilde{\mb U}^{\sf{prune}}]$}, we obtain
        \begin{align}
            & \min_{\mb R \in \mc O({K_0}), \bo \Pi \in \sf{perm}([K])}
            \norm{\bo \Pi \mb U^{\sf{prune}}_{\hat S,:}\mb R-\mb U^{*,\sf{prune}}_{S^*,:}}\ti
            \lesssim {K^{\frac12}\kappa^2(\mb A^*)\delta_U}.
            \label{eq: spc + score guarantee with intercept}
        \end{align}
        {Indeed, every positive barycentric weight of a nonpure binary profile is at least $c/K$, so its homogeneous population profile is at distance at least $\sigma_K(\mb W_0)c/K\gtrsim K^{-3/2}$ from every anchor. By \eqref{eq: simplified assumption}, the SPA error is $\kappa^2(\mb A^*)\sqrt{\mu_1NK}\,\delta_U\ll K^{-3/2}$, and hence the selected population profiles are pure and distinct.} The same argument applies to both values of $K_0$.

        Finally, using the same arguments as in the proof of Theorem~\ref{thm: recovery guarantee without intercept}, {choose $\hat{\mb R}_0$ and $\hat{\bo\Pi}$ attaining the preceding bound and set
        \[
        \widehat{\mb B}=\hat{\bo\Pi}\mb U^{\sf{prune}}_{\hat S,:}\hat{\mb R}_0,
        \qquad
        \mb B=\mb U^{*,\sf{prune}}_{S^*,:}.
        \]
        The preceding bounds give $\sigma_K(\mb B)\gtrsim(NK)^{-1/2}$ and
        $\|\widehat{\mb B}^{\dagger}\|\lesssim\sqrt{NK}$. With
        $\mb E_U=\mb U^{\sf{prune}}\hat{\mb R}_0-\mb U^{*,\sf{prune}}$,
        \[
        \mb U^{\sf{prune}}(\mb U^{\sf{prune}}_{\hat S,:})^\dagger\hat{\bo\Pi}^{\top}
        -\mb A^*_{\mathcal I_0^*,:}
        =\mb E_U\widehat{\mb B}^{\dagger}
        +\mb A^*_{\mathcal I_0^*,:}(\mb B-\widehat{\mb B})\widehat{\mb B}^{\dagger}.
        \]
        Therefore,}
        \begin{align}
            & \min_{\bo \Pi \in \sf{perm}([K])}
            \norm{\mb U^{\sf{prune}}(\mb U_{\hat S,:}^{\mathsf{prune}})^\dagger
            \bo \Pi\t-\mb A^*_{\mathcal I_0^*,:}}_\infty
            \lesssim {\sqrt{\mu_1N}\,K^2\kappa^2(\mb A^*)\delta_U}\ll1.
        \end{align}
        with probability at least $1-O((N\vee J)^{-10})$. {Algorithm~\ref{alg: score+spa with intercept} then restores the zero rows on $S_0^*$, completing exact recovery of $\mb A^*$.}
    \end{proof}

    \begin{remark}
    {
        In particular, if
        $\frac{\mu_1 K(1 + J /N)(\sigma_1^*)^2}{\triangle^2} \lesssim \log(N\vee J)$, {$\mu_1(\kappa^*)^2K^2\ll N$,} and \eqref{eq: strengthend assumption 1} {hold},
        then it suffices to use $\psi_0 = C  \frac{\sigma\sqrt{\log (N\vee J)}}{\sigma_1}  $ with some sufficiently large constant $C$, since $\psi_0 \gg \sigma \sqrt{\log (N\vee J)} / \sigma_1^*$ with high probability by Weyl's lemma. We justify this claim as follows:}
        {In this argument, restrict the singular-vector and singular-value matrices to their first $r$ components, where $r=K+1$ if $\sigma_{K+1}^*\geq\sigma_K^*/4>0$ and $r=K$ otherwise.} Firstly, we invoke Theorem~\ref{thm: higher order perturbation} to yield that
        \begin{align}
            & \norm{\mb U \mb R_{\mb U} - \mb U^* - \mb E \mb V^*{\bo \Lambda^*}^{-1}}\ti \lesssim \zeta_{\mathsf{higher}} \ll \sigma \sqrt{\log (N\vee J)} / \sigma_1^*
        \end{align}
        with probability at least $1- O((N\vee J)^{-10})$.

        {The comparison for $\zeta_{\mathsf{higher}}$ follows from $\kappa^*K\sqrt{\mu_1/N}\ll1$ and \eqref{eq: strengthend assumption 1}. The polar-alignment correction is bounded by $\sqrt{\mu_1K/N}\,\sigma^2(N+J)/(\sigma_K^*)^2\lesssim\zeta_{\mathsf{higher}}$, so the same bound holds with $\mb U\mb R_{\mb U}$ replaced by $\mb U\mb U^{\top}\mb U^*$.} Regarding the linear approximation term $\mb E \mb V_{:,1}^* / \sigma_1^*$, applying the Bernstein inequality to all rows of $\mb E\mb V^*$ yields that
        \begin{align}
            & \norm{\mb E_{i,:} \mb V_{:,1}^* / \sigma_1^*} \lesssim \sigma \sqrt{\log (N\vee J)} / \sigma_1^*
        \end{align}
        uniformly holds for every $i \in {[N]}$ with probability at least $1 - O((N\vee J)^{-10})$. Hence, it holds with probability at least $1- O((N\vee J)^{-10})$ that
        \begin{align*}
        & \norm{\mb U_{:,1} \mathrm{sign}(\mb U_{:,1}\t \mb U^*_{:,1}) - \mb U^*_{:,1}}_\infty \\
        \leq &   \norm{\mb U_{:,1} (\mathrm{sign}(\mb U_{:,1}\t \mb U^*_{:,1}) - \mb U_{:,1}\t \mb U^*_{:,1})}_{\infty}  + \norm{\mb U (\mb U\t \mb U^*)_{:,1}  - \mb U^*_{:,1}}_\infty + \norm{\mb U_{:,2:{r}} (\mb U\t \mb U^*)_{2:{r},1}}_\infty \\
        \lesssim & \sigma \sqrt{\log (N\vee J)} / \sigma_1^* + \sqrt{\frac{\mu_1 K}{N}} \frac{\sigma \sqrt{N+ J}}{\triangle} \\
        \lesssim & \sigma \sqrt{\log (N\vee J) +  \frac{\mu_1 K(1 + J /N)(\sigma_1^*)^2}{\triangle^2}}  / \sigma_1^* \lesssim \sigma \sqrt{\log(N\vee J)} / \sigma_1^* \lesssim \sigma \sqrt{\log(N\vee J)} / \sigma_1.
        \end{align*}
It immediately implies that, by choosing $\psi_0 = C  \frac{\sigma\sqrt{\log (N\vee J)}}{\sigma_1}$ with some sufficiently large $C$,
the estimate $\hat S_0$ exactly recovers the true pure-intercept set $S_0^* = \{ i\in[N]: \mb A_{i,:}^* = \mb 0\}$ with probability $1- O((N\vee J)^{-10})$.
    \end{remark}

    \begin{proof}[Proof of Theorem~\ref{theorem: estimation error of Theta^* with intercepts}]
        {
        Put $m\coloneqq |S_0^*|$ and define
        \[
        \mb H\coloneqq \mb I_N-N^{-1}\mb 1_N\mb 1_N\t,
        \qquad
        \mb L^*\coloneqq
        ({\mb A^*}\t\mb H\mb A^*)^{-1}{\mb A^*}\t\mb H,
        \qquad
        {\mb q^*}\t\coloneqq
        N^{-1}\mb 1_N\t(\mb I_N-\mb A^*\mb L^*).
        \]
        Since $S_0^*$ is nonempty and $\mb A^*$ has full column rank,
        $\mb A^{*,\mathsf{app}}=[\mb 1_N,\mb A^*]$ has full column rank.
        Here $\mb L^*=(\mb H\mb A^*)^\dagger$. Taking the pseudoinverse of $\mb A^{*,\mathsf{app}}$ gives
        \begin{equation}
        (\mb A^{*,\mathsf{app}})^\dagger
        =
        \begin{pmatrix}
        {\mb q^*}\t\\
        \mb L^*
        \end{pmatrix}.
        \label{eq: representation of A*app dagger}
        \end{equation}
        }

        {
        Hence, on the event $\hat{\mb A}\hat{\bo\Pi}=\mb A^*$,
        \begin{equation}
        \hat{\mb d}-\mb d^*=\mb E\t\mb q^*,
        \qquad
        \hat{\bo\Theta}\hat{\bo\Pi}-\bo\Theta^*
        =\mb E\t{\mb L^*}\t.
        \label{eq: joint least squares errors with intercept}
        \end{equation}

        Let
        $\mb M_{\mb A^*}=\mb I_N-\mb A^*({\mb A^*}\t\mb A^*)^{-1}{\mb A^*}\t$.
        Equivalently,
        \[
        \mb q^*=\frac{\mb M_{\mb A^*}\mb 1_N}
        {\mb 1_N\t\mb M_{\mb A^*}\mb 1_N},
        \qquad
        \|\mb q^*\|_2^2
        =\frac{1}{\mb 1_N\t\mb M_{\mb A^*}\mb 1_N}
        \leq \frac1m,
        \]
        because
        $\mb 1_N\t\mb M_{\mb A^*}\mb 1_N
        =\min_{\mb b}\|\mb 1_N-\mb A^*\mb b\|_2^2\geq m$.
        For $\mb F=\mb H\mb U^*_{:,1:K}$, Assumption~\ref{assumption: intercept} gives
        $\sigma_K(\mb F)\gtrsim1$, $\mathrm{col}(\mb F)=\mathrm{col}(\mb H\mb A^*)$, and
        $\|\mb F\|_{2,\infty}\lesssim\sqrt{\mu_1K/N}$.
        Hence the leverage scores of $[\mb 1_N,\mb A^*]$ are bounded by
        $N^{-1}+C\mu_1K/N$. Since $\mb q^*$ belongs to its column space,
        $\|\mb q^*\|_\infty\lesssim
        \sqrt{\mu_1K/(Nm)}$.
        The concentration bound in \citet[Corollary~2.15]{brailovskaya2024universality}, Bernstein's inequality, and Assumption~\ref{assumption: noise} therefore yield, with probability at least $1-O((N\vee J)^{-10})$,
        \begin{align}
        \|\hat{\mb d}-\mb d^*\|_2
        &\lesssim \frac{\sigma\sqrt J}{\sqrt m},
        \label{eq: intercept spectral joint LS}\\
        \|\hat{\mb d}-\mb d^*\|_\infty
        &\lesssim
        \sigma\|\mb q^*\|_2\sqrt{\log(N\vee J)}
        +B\|\mb q^*\|_\infty\log(N\vee J)\notag\\
        &\lesssim
        \frac{\sigma\sqrt{m\log(N\vee J)}+B\log(N\vee J)}{m}.
        \label{eq: intercept infinity joint LS}
        \end{align}

        Here Assumption~\ref{assumption: noise} absorbs the Bernstein remainder into the variance term.
        Write the rank-$K$ singular value decomposition as
        $\mb H\mb A^*=\mb U_H\bo\Lambda_H\mb V_H\t$. Then
        \[
        \mb L^*=\mb V_H\bo\Lambda_H^{-1}\mb U_H\t,
        \qquad
        \|\mb U_H\|_{2,\infty}\lesssim\sqrt{\mu_1K/N}
        \]
        by Assumption~\ref{assumption: intercept}.
        The concentration bounds used above and the matrix Bernstein inequality imply, on the same event,
        \begin{align}
        \|\hat{\bo\Theta}\hat{\bo\Pi}-\bo\Theta^*\|
        &\lesssim
        \frac{\sigma\sqrt J}{\sigma_K(\mb H\mb A^*)},
        \label{eq: theta spectral joint LS intercept}\\
        \|\hat{\bo\Theta}\hat{\bo\Pi}-\bo\Theta^*\|\ti
        &\lesssim
        \frac{\sigma\sqrt{K\log(N\vee J)}}
        {\sigma_K(\mb H\mb A^*)}.
        \label{eq: theta infinity joint LS intercept}
        \end{align}
        These are the corresponding bounds for the joint least-squares estimator in Algorithm~\ref{alg: score+spa with intercept}.}

    \end{proof}

    \section{Distributional Guarantees}
    \label{sec: distributional guarantees}
    \subsection{\texorpdfstring{Asymptotic Normality of $\bo \Theta^*$}{Asymptotic Normality of Theta*}}
    \begin{proof}[Proof of Theorem~\ref{thm: asymptotic normality for theta^* with/without intercept}]
{Let $v_{\min}\coloneqq\min_{i,j}\mathrm{Var}(E_{i,j})>0$. The convergence conditions in the theorem imply $K\kappa(\mb A^*)^2\xi_\infty/v_{\min}\to0$.
The additional third-moment condition applies directly to $E_{i,j}$, not merely to a bounded approximant. Thus the oracle normal approximation below uses the original independent noise and its actual covariance; high-probability agreement with bounded noise is not used to transfer third moments or covariances.
Let $\mathcal E_A$ be the exact-recovery event, with $\bb P(\mathcal E_A^c)=O((N\vee J)^{-10})$, and use the measurable alignment $\hat{\bo\Pi}$ from the theorem. On $\mathcal E_A$, the aligned loading error equals its oracle linear noise expression. We compare these two random vectors unconditionally; their disagreement on $\mathcal E_A^c$ contributes at most $\bb P(\mathcal E_A^c)$ to each distributional bound below.}

    For the without-intercept models, the covariance of ${\mb A^*}^{\dagger} \mb E_{:,j}$ coincides with the matrix $\bo \Sigma_j = {\mb A^*}^{\dagger}\mathsf{diag}\big(g(R^*_{i,j}) \big)_{i\in[N]} {\mb A^*}^{\dagger\top} $. {Regarding the with-intercept models, let $\mb D_j^*\coloneqq\mathsf{diag}\big(g(R^*_{i,j})\big)_{i\in[N]}$. By \eqref{eq: joint least squares errors with intercept},
    \begin{equation}
        \mathrm{Cov}(\mb L^*\mb E_{:,j})
        =\mb L^*\mb D_j^*{\mb L^*}\t
        =\bo\Sigma_j.
        \label{eq: joint least squares covariance with intercept}
    \end{equation}}

   Let $\mathfrak C^d$ denote the class of convex Borel subsets of $\mathbb R^d$. For the without-intercept model,
          invoking Lemma~\ref{lem:raivc2019multivariate} and the exact recovery of the membership matrix in Theorem~\ref{thm: recovery guarantee without intercept} implies that
        \begin{align}
            & \sup_{C \in \mathfrak C^K}
            \Big|\bb P\big[ \big(\hat{\bo \Theta}_{j,:} \hat{\bo \Pi} - \bo \Theta_{j,:}^* \big)\in C\big] -  \bb P_{\mc N(\mb 0, \mb I_K)}[\bo \Sigma_j^{\frac12}\mb X \in C]\Big|  \\
            {\leq} & \sup_{C \in \mathfrak C^K}
            \Big|\bb P\big[\bo \Sigma_j^{-\frac12}{\mb A^*}^{\dagger} \mb E_{:,j} \in  C\big] -  \bb P_{\mc N(\mb 0, \mb I_K)}[\mb X \in C]\Big| + O((N\vee J)^{-10}) \\
            \leq &  \frac{CK^{\frac74}\mu_1^{\frac12}  B}{\sqrt{N \min_{i\in[N], j\in[J]}\textrm{Var}(R_{i,j})}}  + C(N \vee J)^{-10}
            \label{eq: distributional error with oracle cov}
        \end{align}
        for some constant $C$, where we used
        $
        \bo \Sigma_j^{-\frac12}{\mb A^*}^{\dagger} \mb E_{:,j}
        =
        \sum_{i\in[N]} \bo \Sigma_j^{-\frac12}({\mb A^*}^{\dagger} )_{:,i} E_{i,j}
        \eqqcolon \sum_{i\in[N]} \bo \xi_i
        $
        {and, writing $\mb a_i=\bo\Sigma_j^{-1/2}((\mb A^*)^\dagger)_{:,i}$,
        \[
        \begin{aligned}
        \sum_{i\in[N]}\bb E\|\bo\xi_i\|_2^3
        &=\sum_{i\in[N]}\|\mb a_i\|_2^3\mathbb E|E_{i,j}|^3\\
        &\leq C_{\mathsf{mom}}B\max_i\|\mb a_i\|_2
        \sum_{i\in[N]}\mathrm{Var}(E_{i,j})\|\mb a_i\|_2^2\\
        &=C_{\mathsf{mom}}BK\max_i\|\mb a_i\|_2
        \lesssim KB\sqrt{\frac{\mu_1K}{Nv_{\min}}}.
        \end{aligned}
        \]
        Here the inequality uses the theorem's third-moment condition; the equality uses the variance identity $\sum_i\mathrm{Var}(E_{i,j})\|\mb a_i\|_2^2=K$. We also use the leverage bound
        $\|\mb a_i\|_2^2\leq v_{\min}^{-1}(\mb U^*{\mb U^*}\t)_{i,i}$.
        } {For the with-intercept model, \eqref{eq: joint least squares errors with intercept} and Lemma~\ref{lem:raivc2019multivariate} give
        \begin{align}
            & \sup_{C \in \mathfrak C^K}
            \Big|\bb P\big[\big(\hat{\bo\Theta}_{j,:}\hat{\bo\Pi}-\bo\Theta_{j,:}^*\big)\in C\big]
            -\bb P_{\mc N(\mb 0,\mb I_K)}[\bo\Sigma_j^{\frac12}\mb X\in C]\Big|\notag\\
            \leq{}&\sup_{C \in \mathfrak C^K}
            \Big|\bb P\big[\bo\Sigma_j^{-\frac12}\mb L^*\mb E_{:,j}\in C\big]
            -\bb P_{\mc N(\mb 0,\mb I_K)}[\mb X\in C]\Big|
            +O((N\vee J)^{-10})\notag\\
            \lesssim{}&
            \frac{K^{\frac74}\mu_1^{\frac12}B}
            {\sqrt{|S_0^*|\min_{i\in[N],j\in[J]}\mathrm{Var}(R_{i,j})}}
            +(N\vee J)^{-10}.
            \label{eq: distributional error with oracle cov intercept}
        \end{align}
        Indeed, since $\bo\Sigma_j\succeq
        \min_{i,j}\mathrm{Var}(R_{i,j})\,\mb L^*{\mb L^*}\t$,
        \[
        {\mb L^*}\t\bo\Sigma_j^{-1}\mb L^*
        \preceq
        \frac{1}{\min_{i,j}\mathrm{Var}(R_{i,j})}\,
        \mb P_{\mb H\mb A^*},
        \qquad
        \mb P_{\mb H\mb A^*}
        \coloneqq
        \mb H\mb A^*({\mb A^*}\t\mb H\mb A^*)^{-1}{\mb A^*}\t\mb H.
        \]
        Under the rank-$(K+1)$ condition,
        $\mb P_{\mb H\mb A^*}=\mb U^*{\mb U^*}\t-N^{-1}\mb 1_N\mb 1_N\t$; hence
        $\max_i(\mb P_{\mb H\mb A^*})_{i,i}\lesssim\mu_1K/N
        \leq\mu_1K/|S_0^*|$. Applying the same third-moment condition to the coefficients $\bo\Sigma_j^{-1/2}\mb L^*_{:,i}$ therefore yields \eqref{eq: distributional error with oracle cov intercept}.}

        Next, we turn to evaluating the plug-in counterparts. We first employ the entrywise estimation error bound in Theorem~\ref{theorem-bound (general r.v.)} together with the Lipschitz-ness of the covariance function $g(\cdot)$ to derive that, with probability at least $1-O((N\vee J)^{-10})$,
        {
        \[
            \|\hat{\mb D}_j-\mb D_j^*\|\lesssim\xi_\infty.
        \]
        Let $\mb L=(\mb A^*)^\dagger$ without an intercept and $\mb L=\mb L^*$ with an intercept.
        On the intersection $\mathcal E$ of this reconstruction event and $\mathcal E_A$,
        \[
            \hat{\bo\Sigma}_j^{\mathsf{al}}
            =\mb L\hat{\mb D}_j\mb L\t,
            \qquad
            \bo\Sigma_j=\mb L\mb D_j^*\mb L\t.
        \]
        Consequently,
        \[
            \|\hat{\bo\Sigma}_j^{\mathsf{al}}-\bo\Sigma_j\|
            \lesssim\xi_\infty\|\mb L\|^2,
            \qquad
            \lambda_{\min}(\bo\Sigma_j)\geq v_{\min}\sigma_K(\mb L)^2.
        \]
        In particular, without an intercept the latter lower bound is
        $v_{\min}/\sigma_1(\mb A^*)^2$.
        By Assumption~\ref{assumption: intercept} in the with-intercept case, both models therefore satisfy
        \[
            \frac{\|\hat{\bo\Sigma}_j^{\mathsf{al}}-\bo\Sigma_j\|}
            {\lambda_{\min}(\bo\Sigma_j)}
            \leq\delta,
            \qquad
            \delta\coloneqq
            C\kappa(\mb A^*)^2\xi_\infty/v_{\min},
        \]
        for a sufficiently large fixed $C$. The variance conditions in the theorem ensure $K\delta\to0$.
        The square-root perturbation bound then gives, on $\mathcal E$,
        \[
            \|(\hat{\bo\Sigma}_j^{\mathsf{al}})^{-1/2}\bo\Sigma_j^{1/2}-\mb I_K\|
            \lesssim\delta.
        \]
        Indeed, for positive definite $\mb S,\mb T$,
        $\|\mb S^{1/2}-\mb T^{1/2}\|
        \leq\|\mb S-\mb T\|/(\sqrt{\lambda_{\min}(\mb S)}+\sqrt{\lambda_{\min}(\mb T)})$;
        apply this with $\mb S=\bo\Sigma_j$ and $\mb T=\hat{\bo\Sigma}_j^{\mathsf{al}}$.

        Let $\mb Z_j=\bo\Sigma_j^{-1/2}\mb L\mb E_{:,j}$ denote the unconditional oracle vector and set
        \[
            \mb T_j=(\hat{\bo\Sigma}_j^{\mathsf{al}})^{-1/2}
            (\hat{\bo\Theta}_{j,:}\hat{\bo\Pi}-\bo\Theta_{j,:}^*)\t.
        \]
        Define $\mb T_j$ arbitrarily if the covariance estimate is not positive definite.
        On $\mathcal E$, $\|\mb T_j-\mb Z_j\|_2\lesssim\delta\|\mb Z_j\|_2$.
        Since $\bb E\|\mb Z_j\|_2^2=K$, Markov's inequality gives
        \[
            \bb P(\|\mb T_j-\mb Z_j\|_2>\epsilon)
            \lesssim (N\vee J)^{-10}+\delta^2K/\epsilon^2.
        \]
        Write $\beta$ for the first term in the applicable oracle bound
        \eqref{eq: distributional error with oracle cov} or \eqref{eq: distributional error with oracle cov intercept}.
        Comparing expanded and contracted convex sets and using the Gaussian boundary bound in \citet[Theorem~1.2]{raivc2019multivariate} yields
        \begin{align*}
            \sup_{\mb z\in\bb R^K}
            \big|\bb P(\mb T_j\leq\mb z)-\Phi(\mb z)\big|
            &\lesssim\beta+(N\vee J)^{-10}
            +K^{1/4}\epsilon+\delta^2K/\epsilon^2\\
            &\lesssim\beta+(N\vee J)^{-10}+\delta^{2/3}K^{1/2}
            =o(1),
        \end{align*}
        where we take $\epsilon=\delta^{2/3}K^{1/4}$. To verify the rates explicitly, let $n_{\mathsf{eff}}=N$ without an intercept and $n_{\mathsf{eff}}=|S_0^*|$ with an intercept. The oracle remainder satisfies
        \[
        \beta^2\lesssim
        \frac{K^{7/2}\mu_1B^2}{n_{\mathsf{eff}}v_{\min}}=o(1)
        \]
        by the first variance condition in the theorem. The second condition gives $K\delta=o(1)$, so
        $\delta^{2/3}K^{1/2}=(K\delta)^{2/3}K^{-1/6}=o(1)$.
        Since $C_{\mathsf{mom}}$ is fixed, it only changes the constants in these bounds. No additional dimension, noise-scale, or logarithmic factor is introduced. This proves the stated studentized normal approximation without conditioning the noise on recovery.
        }
    \end{proof}

{
\paragraph{Verification of the third-moment condition.}
If $|E_{i,j}|\leq B$ almost surely, then
$\mathbb E|E_{i,j}|^3\leq B\mathbb E E_{i,j}^2
=B\operatorname{Var}(E_{i,j})$.
In particular, for $X\sim\mathrm{Bernoulli}(p)$,
\[
\mathbb E|X-p|^3
=p(1-p)\{(1-p)^2+p^2\}\leq p(1-p),
\]
so the condition holds with $B=1$ and $C_{\mathsf{mom}}=1$.
The theorem still requires its minimum-variance conditions, which exclude degenerate entries.

For $X\sim\mathrm{Poisson}(\lambda)$, the centered cumulant generating function is
$\log\mathbb E e^{t(X-\lambda)}=\lambda(e^t-1-t)$.
Consequently,
$\mathbb E(X-\lambda)^2=\lambda$ and
$\mathbb E(X-\lambda)^4=\lambda+3\lambda^2$.
Cauchy--Schwarz gives
\[
\mathbb E|X-\lambda|^3
\leq\{\mathbb E(X-\lambda)^2\,\mathbb E(X-\lambda)^4\}^{1/2}
=\lambda\sqrt{1+3\lambda}.
\]
Thus, for heterogeneous Poisson means $\lambda_{i,j}=R^*_{i,j}$, the condition holds uniformly if
$B\gtrsim\sqrt{1+\lambda_{\max}}$, where $\lambda_{\max}=\max_{i,j}\lambda_{i,j}$.

For example, a Poisson envelope of order
$\sqrt{\lambda_{\max}\log(N\vee J)}+\log(N\vee J)$
already dominates this moment scale for $N\vee J\geq e$.
The same $B$ must jointly satisfy Assumption~\ref{assumption: noise}, the third-moment bound, and the displayed inference conditions in Theorem~\ref{thm: asymptotic normality for theta^* with/without intercept}.
For such an admissible envelope, the additional condition changes only the constants in the oracle approximation, preserving the stated rates.
}

\subsection{Implemented Spectral Covariance and Fixed-Dimension Inference}
\label{sec: implemented spectral covariance}
{
The intercept-free inference experiments use the unthresholded least-squares loading estimator, but compute its covariance from the empirical singular vectors and averaged pure-profile rows. We distinguish this implemented covariance from the regression-based plug-in covariance in the main theorem. The following result gives a deterministic comparison; the subsequent corollary justifies the implementation for fixed latent dimension.

\begin{lemma}[Spectral and regression covariance comparison]
\label{lem: spectral regression covariance}
Let $\mb A=\mb A^*\in\{0,1\}^{N\times K}$ have full column rank and nonempty pure groups $S_k=\{i:\mb A_{i,:}=\mb e_k^\top\}$ for every $k$. Define $\mb T\in\mathbb R^{N\times K}$ by $T_{ik}=\mathbbm1\{i\in S_k\}/|S_k|$, and put $m=\min_k|S_k|$. Let $\mb U^*$ be an orthonormal basis of $\operatorname{col}(\mb A)$ and $\hat{\mb U}$ the empirical rank-$K$ left singular vectors. Work on exact recovery and align the estimated features with $\mb A$. The implemented coefficient map and the regression coefficient map are
\[
\hat{\mb M}=\hat{\mb U}(\mb T^\top\hat{\mb U})^\top,
\qquad \mb L=\mb A^\dagger.
\]
For an orthogonal alignment $\mb O$, set $\mb F=\hat{\mb U}\mb O-\mb U^*$, $t=\|\mb F\|$, $\xi=\|\mb F\|_{2,\infty}$, $a=\sigma_K(\mb A)$, and
\[
r=t+a\min\{\sqrt K\,\xi,t/\sqrt m\}.
\]
For an item $j$, suppose $\mb D_j=\operatorname{diag}\{\operatorname{Var}(E_{i,j})\}$ satisfies $v_j=\min_i D_{j,ii}>0$, and write $s_j^2=\max_i D_{j,ii}$ and $\varepsilon_j=\|\hat{\mb D}_j-\mb D_j\|$. Define
\[
\bo\Sigma_j=\mb L\mb D_j\mb L^\top,\quad
\hat{\bo\Sigma}_j^{\mathsf{reg}}=\mb L\hat{\mb D}_j\mb L^\top,\quad
\hat{\bo\Sigma}_j^{\mathsf{sp}}=\hat{\mb M}^\top\hat{\mb D}_j\hat{\mb M}.
\]
Then $a\|\hat{\mb M}-\mb L^\top\|\leq r$, and
\begin{align*}
\frac{\|\hat{\bo\Sigma}_j^{\mathsf{sp}}-\hat{\bo\Sigma}_j^{\mathsf{reg}}\|}{\lambda_{\min}(\bo\Sigma_j)}
&\leq\kappa(\mb A)^2\frac{s_j^2+\varepsilon_j}{v_j}(2r+r^2),\\
\frac{\|\hat{\bo\Sigma}_j^{\mathsf{sp}}-\bo\Sigma_j\|}{\lambda_{\min}(\bo\Sigma_j)}
&\leq\frac{\kappa(\mb A)^2}{v_j}
\{\varepsilon_j+(s_j^2+\varepsilon_j)(2r+r^2)\}.
\end{align*}
\end{lemma}
\begin{proof}
Let $\mb P=\mb U^*\mb U^{*\top}$ and $\hat{\mb P}=\hat{\mb U}\hat{\mb U}^\top$. Since $\mb T^\top\mb A=\mb I_K$,
\[
\mb P\mb T=\mb A(\mb A^\top\mb A)^{-1}=\mb L^\top,
\qquad \hat{\mb M}=\hat{\mb P}\mb T.
\]
Put $\mb C=\mb T^\top\mb U^*$. Then $\mb U^*=\mb A\mb C$, $\|\mb C\|=1/a$, and
\[
\hat{\mb M}-\mb L^\top
=\mb F\mb C^\top+(\hat{\mb U}\mb O)(\mb T^\top\mb F)^\top.
\]
Each row of $\mb T^\top\mb F$ is an average of rows of $\mb F$, so its spectral norm is at most $\sqrt K\,\xi$. Also $\mb T^\top\mb T=\operatorname{diag}(|S_k|^{-1})$, giving the alternative bound $t/\sqrt m$. These prove the coefficient-map inequality. Writing $\mb G=\hat{\mb M}-\mb L^\top$ and expanding the covariance difference gives
\[
\|\hat{\bo\Sigma}_j^{\mathsf{sp}}-\hat{\bo\Sigma}_j^{\mathsf{reg}}\|
\leq(s_j^2+\varepsilon_j)(2\|\mb L\|\|\mb G\|+\|\mb G\|^2)
\leq\frac{s_j^2+\varepsilon_j}{a^2}(2r+r^2).
\]
Now use $\lambda_{\min}(\bo\Sigma_j)\geq v_j/\sigma_1(\mb A)^2$ and $\|\hat{\bo\Sigma}_j^{\mathsf{reg}}-\bo\Sigma_j\|\leq\varepsilon_j/a^2$.
\end{proof}

\begin{corollary}[Fixed-$K$ validity of the implemented covariance]
\label{cor: implemented covariance fixed K}
Consider the intercept-free model with fixed $K$ and $N\asymp J\asymp n\to\infty$. Suppose that exact membership recovery up to permutation has probability $1-o(1)$, that $\sigma_K(\mb A^*)\asymp\sqrt n$, $\kappa(\mb A^*)=O(1)$, and $\max_i(\mb U^*\mb U^{*\top})_{ii}=O(n^{-1})$. Suppose the aligned subspace errors obey $t+\sqrt n\,\xi=o_{\mathbb P}(1)$. For each item in a fixed finite set of tested items, assume $0<c\leq v_j\leq s_j^2\leq C<\infty$, $\varepsilon_j=o_{\mathbb P}(1)$, and $\max_i\mathbb E|E_{i,j}|^3\leq C$. Conditional on the design, noise entries are independent and centered. Then the spectral and regression covariances are relatively asymptotically equivalent, and
\[
(\hat{\bo\Sigma}_j^{\mathsf{sp}})^{-1/2}
(\hat{\bo\Theta}_{j,:}\hat{\bo\Pi}-\bo\Theta^*_{j,:})^\top
\ \Longrightarrow\ \mathcal N(\mb0,\mb I_K),
\]
where $\hat{\bo\Theta}^\top=\hat{\mb A}^\dagger\mb R$ is unthresholded. For any fixed nonempty coordinate subset, the corresponding Wald statistic has its usual chi-square null limit. Statistics may be defined arbitrarily on recovery failure or covariance singularity.
\end{corollary}
\begin{proof}
The lemma gives $r=o_{\mathbb P}(1)$ and both relative covariance errors tend to zero. For the oracle vector $\bo\Sigma_j^{-1/2}\mb L\mb E_{:,j}$, the leverage bound gives $\max_i\|\bo\Sigma_j^{-1/2}\mb L_{:,i}\|=O(n^{-1/2})$. The bounded third moments and $v_j\geq c$ therefore give an $O(n^{-1/2})$ multivariate Berry--Esseen bound by Lemma~\ref{lem:raivc2019multivariate}. On exact recovery the aligned least-squares loading error equals $\mb L\mb E_{:,j}$. The unconditional comparison adds only the recovery-failure probability. The square-root perturbation argument in Section~S.4.1, now with fixed $K$, transfers the oracle limit to the implemented covariance. Principal submatrices have the same relative-error control, so the same argument proves the subset Wald conclusion. The argument also holds for random designs on design events with probability tending to one. It requires a lower variance bound only for the tested items, not for all background items.
\end{proof}

\paragraph{Verification for the inference simulation designs.}
We verify the asymptotic design sequences corresponding to the supplied generators, with $N=J=n$ and $K=3$ or $5$ fixed. At each size, a design is generated and held fixed across response replications. The following assertions hold with probability tending to one over design generation; they are not certifications of exact recovery at each finite sample size or for every fixed seed.

Outside the fixed number of planted identity rows, a membership row has independent $\mathrm{Bernoulli}(1/2)$ coordinates, with an all-zero draw replaced by a uniformly selected basis vector. Consequently,
\[
\mathbb E(\mb a\mb a^\top)
=\left(\frac14+\frac{2^{-K}}K\right)\mb I_K+\frac14\mb1_K\mb1_K^\top,
\qquad
\Pr(\mb a=\mb e_k)=2^{-K}(1+1/K)>0.
\]
The law of large numbers gives $\sigma_K(\mb A^*)\asymp\sqrt n$, bounded condition number and row coherence, and $|S_k|\asymp n$. Planting two rather than five identity copies changes none of these asymptotic conclusions.

Bernoulli background loadings are $0.8\mb W/(\mb1^\top\mb W)$ with independent $W_k\sim\mathrm{Uniform}(0,1)$. Their second-moment matrix is positive definite: variation within the simplex gives positive variance on every contrast direction, and the nonzero constant row sum gives a positive eigenvalue in the all-ones direction. Poisson background loadings have independent $0.2+\mathrm{Exp}(1)$ entries, with second-moment matrix $\mb I_K+1.2^2\mb1_K\mb1_K^\top$. Both matrices have positive off-diagonal entries and are exchangeable across coordinates. Together with the membership second moments, these facts give $\sigma_K(\mb R^*)\asymp n$, $\kappa^*=O(1)$, and a leading singular-value gap of order $n$. The pure-profile leading coordinates are balanced and positive. Replacing three or four loading rows by the specified testing rows does not change these limits.

For Bernoulli noise, $B=1$, $\sigma=O(1)$, and $\mu_1,\mu_2=O(1)$. For Poisson noise, the maximum background loading is $O(\log n)$ with high probability, so $\sigma^2=O(\log n)$, $\mu_1=O(1)$, and $\mu_2=O(\log^2 n)$. A bounded centered approximant with envelope $B=O(\log n)$ is obtained by retaining each centered Poisson entry below a sufficiently large absolute cutoff of order $\log n$ and replacing the tail by its conditional mean. Poisson exponential tails make the disagreement probability $O(n^{-22})$, and the tail conditional mean is also of order $\log n$. Thus the signal, gap, positivity, and noise conditions for exact membership recovery hold asymptotically in both designs. The perturbation bounds in Section~S.2 give the conservative orders
\[
\begin{array}{c|ccc}
 &t&\xi&\varepsilon_j\\\hline
\text{Bernoulli}&O_{\mathbb P}(n^{-1/2})&O_{\mathbb P}(\sqrt{\log n}/n)&O_{\mathbb P}(\log n/\sqrt n)\\
\text{Poisson}&O_{\mathbb P}(\sqrt{\log n/n})&O_{\mathbb P}(\log n/n)&O_{\mathbb P}(\log^{5/2}n/\sqrt n)
\end{array}
\]
for the fixed tested items. In the Bernoulli case, the polynomial variance function is Lipschitz on a neighborhood of the tested means, which suffices for this reconstruction bound.

The Bernoulli tested rows are $(0.1,0.4,0.4)$, $(0.1,0.3,0.3)$, and $(0.1,0.3,0.4)$. Since all membership rows are nonzero, their means lie in $[0.1,0.9]$, giving $v_j\geq0.09$. The Poisson tested rows in the $K=3$ and $K=5$ studies have means in $[0.1,1.7]$, giving $v_j\geq0.1$, bounded upper variances, and bounded third moments. Random Bernoulli background items need not satisfy a uniform lower variance bound; Corollary~\ref{cor: implemented covariance fixed K} deliberately uses only tested-item variances.

It follows that $r=O_{\mathbb P}(\sqrt{\log n/n})$ for Bernoulli and $r=O_{\mathbb P}(\log n/\sqrt n)$ for Poisson. The extra spectral-covariance error is therefore no larger in order than the corresponding regression-covariance reconstruction bound displayed above. This establishes the fixed-$K$ corollary for these asymptotic designs without altering the implemented covariance or the reported results. The $10^{-10}$ floor in the $K=5$ Poisson covariance is inactive with probability tending to one because the tested means are at least $0.1$ and reconstruction is uniformly consistent. The oracle-covariance comparison uses $\mb A^{*\dagger}\mb D_j\mb A^{*\dagger\top}$ directly.

This justification concerns the statistical procedures and the fixed-$K$ design sequences. As with other singular-vector asymptotics, numerical zero tolerances must be negligible relative to the $n^{-1/2}$ coordinate scale; the fixed $10^{-7}$ safeguard in the supplied SCORE routine is a numerical convention, not a uniform asymptotic rule at arbitrarily large $n$. The additional vanishing cutoff used to screen zero rows in the intercept-free routines is of order $\sqrt{\log n}/n^2$, whereas the population leading coordinates are of order $n^{-1/2}$, so that screening is asymptotically inactive. The small-$N$ experiment deliberately includes recovery failures, for which the asymptotic argument does not promise nominal finite-sample size. No growing-$K$ equivalence or intercept-covariance implementation claim is made here.
}

    \section{Auxiliary Lemmas}
    \label{sec: auxiliary lemmas}
    \begin{lemma}[Matrix Bernstein inequality]
        \label{lemma: matrix bernstein}
        We use Corollary~3.3 of \citet{chen2021spectral}. Let $\{\mb X_i\}_{1\leq i \leq m}$ be a set of independent real random matrices with dimension $n_1 \times n_2$. Suppose that
        \begin{align}
            & \bb E[\mb X_i] = \mb 0, \quad \norm{\mb X_i} \leq L, \qquad \text{for all $i$}.
        \end{align}
        Set $n \coloneqq \max\{n_1, n_2\}$, and
        \begin{align}
            v = & \max\Big\{\Big\|\sum_{i =1}^m \bb E\big[(\mb X_i - \bb E[X_i])(\mb X_i - \bb E[X_i])\t \big]\Big\|, \\
            & \qquad \Big\|\sum_{i =1}^m \bb E\big[(\mb X_i - \bb E[X_i])\t(\mb X_i - \bb E[X_i]) \big]\Big\|\Big\}.
        \end{align}
            Then for any $a \geq 2$, with probability exceeding $1 - 2n ^{-a +1}$ one has
        \begin{align}
            & \norm{\sum_{i=1}^m \mb X_i} \leq \sqrt{2 a v \log n} + \frac{2a}{3} L \log n.
        \end{align}
    \end{lemma}

\begin{lemma}[Spectral norm bound for $\mb E$]
\label{lemma: spectral norm}
    Suppose the noise matrix $\mb E$ satisfies Assumption~\ref{assumption: noise}. Then, with probability at least $1 - O((N \vee J)^{-10})$,
    $        \norm{\mb E} \lesssim \sigma \sqrt{N \vee J}$.
\end{lemma}

\begin{proof}
    By Corollary 3.12 and Remark 3.13 of \cite{bandeira2016sharp}, with probability at least $1 - O((N \vee J)^{-10})$,
        \begin{equation}
            \norm{\mb E} \lesssim \sigma \sqrt{N \vee J} + B\sqrt{\log(N\vee J)} \lesssim \sigma \sqrt{N \vee J}.
        \end{equation}
    \end{proof}

We collect several auxiliary lemmas needed for the distributional guarantees. The following lemma follows from \citet[Theorem~3.7]{chen2010normal}.
\begin{lemma} \label{lem:chen2010normal}
    Let $\xi_1, \cdots, \xi_n$ be independent random variables with zero means, satisfying $\sum_{i\in[N]} \mathrm{Var}(\xi_i) = 1$. Then $W = \sum_{i\in[N]} \xi_i$ satisfies
    \begin{align}
        & \sup_{z\in \bb R^n} \big| \bb P[W \leq z] - \Phi(z) \big| \leq 10\gamma, \text{ \quad where $\gamma\coloneqq \sum_{i\in[N]} \bb E[|\xi_i|^3]$.} \label{eq:chen2010normal}
    \end{align}
\end{lemma}

The next lemma can be viewed as a generalization of Lemma~\ref{lem:chen2010normal} to the multivariate case. See \citet[Theorem~1.1]{raivc2019multivariate}.
\begin{lemma} \label{lem:raivc2019multivariate}
    Let $\boldsymbol \xi_1, \cdots, \boldsymbol \xi_n$ be independent, $\bb R^d$-valued random vectors with zero means. Let $\mb W = \sum_{i\in[N]}\boldsymbol \xi_i$ and assume $\mb \Sigma = \mathrm{Cov}(\mb W)$ is invertible. Let $\mb Z$ be a $d$-dimensional Gaussian random vector with zero mean and covariance matrix $\mb \Sigma$. Then we have
    \begin{align}
        & \sup_{C \in \mathfrak C^d }\big| \bb P[\mb W \in C] - \bb P[\mb Z \in C] \big| \leq \big( 42 d^{\frac14} + 16) \gamma , \text{ \quad where $\gamma\coloneqq \sum_{i\in[N]} \bb E\big[\|\mb \Sigma^{-\frac12}\boldsymbol \xi_i\|_2 ^3\big]$.} \label{eq:raivc2019multivariate}
    \end{align}
\end{lemma}

The third auxiliary lemma is to bound the total variation distance between two multivariate Gaussian distributions, which is from \citet[Theorem~1.1]{devroye2018total}.
\begin{lemma}\label{lemma: total variation distance}
    Let $\boldsymbol \mu\in \bb R^d$, $\mb \Sigma_1$ and $\mb \Sigma_2$ be positive definite $d\times d$ matrices. Then the total-variation distance between $\mc N(\boldsymbol \mu, \mb \Sigma_1)$ and $\mc N(\boldsymbol \mu, \mb \Sigma_2)$ satisfies
    \begin{align}
        & \frac{1}{100} \leq \frac{\mathrm{TV}(\mathcal N(\boldsymbol \mu, \mb \Sigma_1), \mathcal N(\boldsymbol\mu, \mb \Sigma_2))}{\min\big\{ 1 , \bignorm{\mb \Sigma_1^{-\frac12} \mb \Sigma_2 \mb \Sigma_1^{-\frac12} - \mb I_d}_F\big\}}\leq \frac32. \label{eq:total_variation_distance}
    \end{align}
\end{lemma}

\section{Method Diagnostics}
\label{sec: additional method diagnostics}
The following figures provide diagnostics referenced in the main text for the SCORE geometry, intercept threshold, and positivity condition.

\subsection{SCORE Geometry}
The SCORE-normalized geometry used by CRYSTAL is illustrated in Figure~\ref{fig:score_projection} of the main paper.

\subsection{Intercept Threshold Diagnostic}

\begin{figure}[h!]
    \centering
    \includegraphics[width=0.6\linewidth]{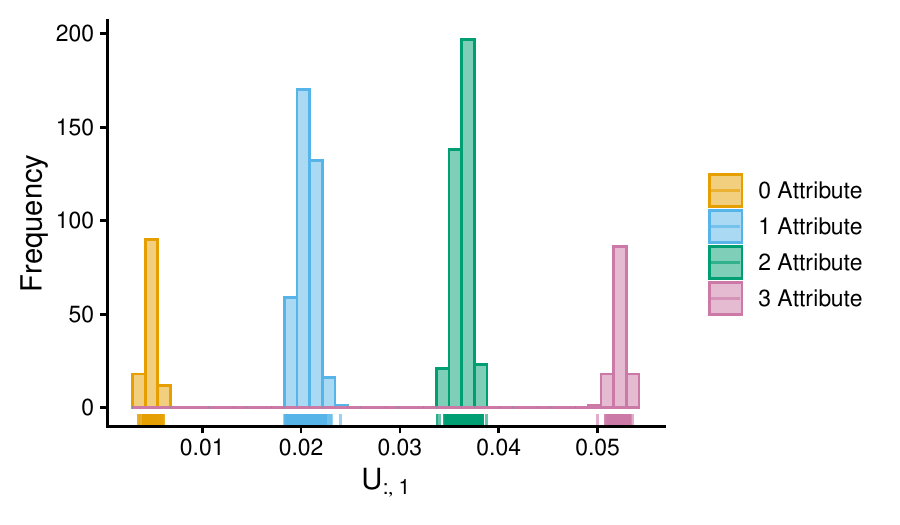}
    \caption{Distribution of $\mathbf{U}_{:,1}$ from the response data. Individual observations are shown by the rug plot at the base of the figure, with colors indicating the row sums of $\mathbf{A}$. The histogram shows separation between subjects with zero attributes and those possessing one or more.}
    \label{fig:distribution_U1}
\end{figure}

Figure~\ref{fig:distribution_U1} illustrates the empirical thresholding step used to estimate the pure-intercept set in the with-intercept model. The plot shows the first left singular-vector coordinate together with the row sums of the simulated overlapping clustering matrix, providing a diagnostic view of the separation between zero-feature rows and rows with at least one active feature.

\subsection{Bounded-Ratio Diagnostic}

\begin{figure}[h!]
    \centering
    \includegraphics[width=0.4\linewidth]{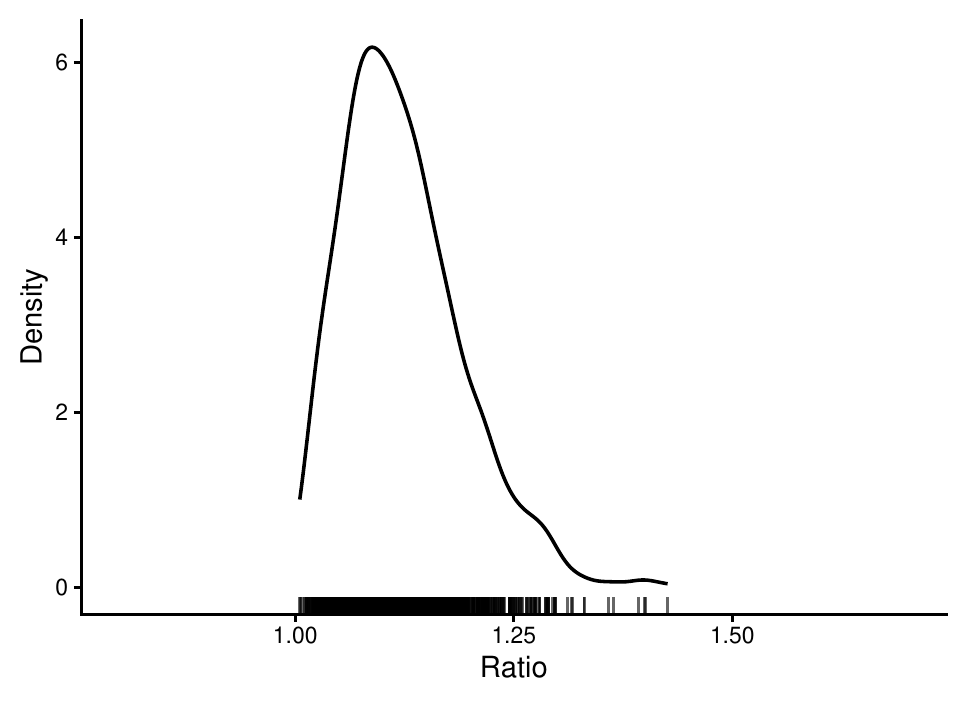}
    \caption{Density of the maximum ratio in the leading eigenvector across 1000 simulations with Bernoulli-generated $\mb A$ and uniformly generated $\mb \Theta$. The diagnostic is consistent with the bounded-ratio {consequence of} Assumption~\ref{assumption: positivity} for this data-generating regime.}
    \label{fig:density_ratio}
\end{figure}

Figure~\ref{fig:density_ratio} reports a simulation diagnostic for the bounded-ratio condition used in the recovery theory. For each replicate, we compute the ratio between the largest and smallest entries of the relevant leading eigenvector; the displayed density summarizes the stability of this quantity under the simulation design.

\subsection{Implementation Details for Intercept Experiments}
\label{sec: intercept implementation variants}
{
Algorithm~\ref{alg: score+spa with intercept} specifies the reference procedure analyzed in Section~\ref{sec: algorithm theory}. It retains $K_0\in\{K,K+1\}$ singular coordinates, centers all of them using the estimated zero-profile rows, applies homogeneous SPA with target rank $K$, and jointly estimates intercepts and loadings by least squares. The archived routines likewise remove the baseline, recover memberships, and estimate coefficients. We record the centering, threshold calibration, and sparsification settings used in each study.

\paragraph{Zero-profile selection and numerical conventions.}
Write $d_{N,J}=N\vee J$ and $\widehat{\mb R}=\mb U\bo\Lambda\mb V^\top$ for the rank-$K_0$ fitted response matrix. The implementations use the minimum leading-coordinate row $i_0$ and the variance estimate
\[
\widehat s_{i_0}^{\,2}
=\sum_{j=1}^J\widehat v_{i_0j}(V_{j1}/\sigma_1)^2,
\qquad
\widehat v_{ij}=
\begin{cases}
\widehat R_{ij}(1-\widehat R_{ij}),&\text{Bernoulli},\\
\widehat R_{ij},&\text{Poisson}.
\end{cases}
\]
They select $\widehat S_0=\{i:U_{i1}\leq U_{i_0,1}+\psi_{\rm emp}\}$. The main Poisson intercept experiment uses $\psi_{\rm emp}=\widehat s_{i_0}\log d_{N,J}$; the standard Bernoulli, TIMSS, and dense correlated-loading intercept routines use $2\widehat s_{i_0}\log d_{N,J}$; the blockwise local-dependence intercept experiment uses $2\widehat s_{i_0}\sqrt{\log d_{N,J}}$. These study-specific cutoffs scale the estimated leading-coordinate standard deviation by a logarithmic factor. The variance calculation uses a diagonal working variance, including in the local-dependence experiment.

For a nonnegative leading singular vector, minimizing its coordinate agrees with minimizing its absolute value, and the one-sided cutoff above agrees with the absolute-difference cutoff in Algorithm~\ref{alg: score+spa with intercept}. The routines reverse the SVD sign when all leading coordinates are nonpositive up to a numerical tolerance. The shared SCORE routine normalizes the entire row, retaining a leading coordinate equal to one, so its SPA step uses the homogeneous embedding. It excludes rows whose denominator is at most $10^{-7}$. TIMSS additionally adds $10^{-7}$ to the denominator in its mixed-membership reconstruction. The idealized spectral analysis treats these numerical tolerances as negligible at the singular-coordinate scale.

\paragraph{Membership coordinates.}
The standard Bernoulli and dense correlated-Poisson intercept routines center all $K_0$ retained coordinates, as in Algorithm~\ref{alg: score+spa with intercept}. The main Poisson routine, \texttt{CRYSTAL\_poisson.R}, instead centers $\mb U_{:,1:K}$ even when $K_0=K+1$. Thus, the main Poisson experiment uses a $K$-coordinate embedding for membership recovery, while its initial baseline selection uses the rank-$K_0$ reconstruction. When $K_0=K$, this centering step is the one in Algorithm~\ref{alg: score+spa with intercept}. The correlated-loading experiment uses its separate dense branch, which retains all $K_0$ coordinates. In each case, SPA selects $K$ pure-profile anchors and membership reconstruction uses the corresponding centered embedding.

\paragraph{Local-dependence variant.}
The active sparse branch in the blockwise local-dependence intercept study first estimates $\widehat S_0$ and forms
\[
\widehat{\mb d}_{\rm center}^{\top}
=|\widehat S_0|^{-1}\sum_{i\in\widehat S_0}\widehat{\mb R}_{i,:},
\qquad
\mb R_{\rm center}
=\big[\widehat{\mb R}-\mb 1_N\widehat{\mb d}_{\rm center}^{\top}\big]_+,
\]
where $[\cdot]_+$ clips negative entries to zero. It then computes a new rank-$K$ SVD of $\mb R_{\rm center}$ and applies SCORE/SPA to its nonzero-profile rows. This construction works directly with the fitted response matrix. Its motivation is the population identity $\mb R^*-\mb 1_N\mb d^{*\top}=\mb A^*\bo\Theta^{*\top}$: after baseline removal, the additive signal is nonnegative and has rank $K$. Clipping enforces this nonnegativity, and the second SVD produces a $K$-dimensional embedding for SCORE/SPA. Section~\ref{sec: local dependence simulation} evaluates this construction under blockwise dependent noise.

\paragraph{Final coefficient estimation and sparsification.}
The active standard Bernoulli, main Poisson, dense correlated-Poisson, and local-dependence intercept routines all fit the original response matrix jointly on $[\mb 1_N,\widehat{\mb A}]$. The baseline $\widehat{\mb d}_{\rm center}$ in the preceding paragraph is an intermediate quantity for membership recovery; the reported intercept is obtained from the final joint regression. In the sparse routines, the reported loadings are subsequently thresholded using a spectral working-variance calculation; the fitted intercept is left at its joint least-squares value. This postprocessing produces a sparse loading estimate and an estimated Q-matrix, with entries indicating positive retained loadings. The estimation theorem concerns the unthresholded joint least-squares estimator; the sparse experiments report the estimates after this additional thresholding step.

TIMSS retains all $K_0$ coordinates but uses the simplex projection and rescaling in Algorithm~\ref{alg: score+spa with intercept adapted}. Its final itemwise regression includes an intercept and only the loadings permitted by the known $\mb Q$-matrix, as specified in the application algorithms. The projection uses the simplex geometry of the normalized embedding, and the itemwise regression incorporates the prespecified support information.
}

\section{Simulation Data Generation}
\label{sec: simulation settings}

\subsection{Comparison with MMLE}
\label{sec: simulation mmle setting}

{To ensure identifiability, the binary feature matrix $\mathbf{A}$ contains 2 identity matrices.} The remaining entries are generated from a Bernoulli distribution with $p=0.5$. To prevent null attribute profiles, any row generated as a zero vector is replaced by a standard basis vector $\{\mb e_k\}_{k=1}^K$ with uniform probability $1/K$. The two identity copies guarantee two planted pure rows per feature; the random rows can contribute additional pure profiles. In fact, a random row after zero-row replacement equals a particular basis vector with probability $2^{-K}(1+1/K)$.
The $\mb Q$-matrix is constructed to represent varying item complexities. Specifically, $J/2$ items load on a single attribute, while $J/4$ items load on two and three attributes, respectively.
Based on $\mb Q$, the item parameters in $\mathbf{\Theta}$ are generated so that the nonzero entries in each row are equal and sum to $0.8$.

\subsection{Poisson Estimation with Sparse and Dense Loadings}
\label{sec: simulation poisson setting}

In the sparse setting, $\mathbf{A}$ and $\mathbf{Q}$ follow the generation process for the Bernoulli case, while the nonzero entries of $\mathbf{\Theta}$ are set to $\theta_{jk} = 1.5 + \varepsilon_{jk}$, with $\varepsilon_{jk} \sim \mathrm{Exp}(1)$. In the dense setting, every entry of $\mathbf{\Theta}$ is independently drawn from $\mathrm{Exp}(1)$.

\subsection{Poisson Estimation with Intercepts}
\label{sec: simulation intercept setting}

The attribute matrix $\mathbf{A}$ is constructed such that $\lceil N/(2(K+1))\rceil$ rows are zero vectors, {and includes 2 identity matrices}, and the remaining entries are generated independently from a $\mathrm{Bernoulli}(0.5)$ distribution. The matrices $\mathbf{Q}$ and $\mathbf{\Theta}$ follow the same generation process as the sparse Poisson case without the intercept.

\subsection{Bernoulli and Poisson Statistical Inference}
\label{sec: simulation inference setting}

For these inference simulations, $\mathbf{A}$ contains five copies of the identity matrix; its remaining rows are generated as in Section~\ref{sec: simulation mmle setting}. {For Bernoulli observations, we generate each background loading row from independent $\mathrm{Uniform}(0,1)$ weights and normalize it to sum to $0.8$. For Poisson observations, background loading entries are independently drawn from $0.2+\mathrm{Exp}(1)$. In both cases, with $K=3$, the first three loading rows are replaced by $(0.1,0.4,0.4)$, $(0.1,0.3,0.3)$, and $(0.1,0.3,0.4)$, respectively. We test the third coordinate of the first row singly and its second and third coordinates jointly against the null value $0.4$; the second and third rows provide the corresponding joint-test alternatives. At each matrix size, the membership and loading matrices are held fixed across the 1,000 independent response realizations.}

\section{Additional Simulation Results}
\label{sec: additional simulation results}
This section collects additional simulation results and sensitivity figures that support the representative settings reported in the main text.

\subsection{Number of Generated Overlapping Profiles}

Table~\ref{tab:diff_A} summarizes the diversity of overlapping latent profiles generated under the simulation design. This diagnostic helps contextualize the large-$K$ settings by showing that the simulated overlapping clustering matrices contain many distinct row patterns rather than only a small subset of possible profiles.

\begin{table}[h!]
\centering
\renewcommand{\arraystretch}{1.5}
\begin{tabular}{c|cccc}
\hline
K\textbackslash{}N & 500  & 1000 & 1500  & 2000  \\ \hline
20                 & 480. & 979. & 1479. & 1978. \\
25                 & 475. & 975. & 1475. & 1975. \\
30                 & 470. & 970. & 1470. & 1970. \\ \hline
\end{tabular}
\caption{Number of distinct overlapping clustering structures in $\mathbf{A}$ for different $N$ and $K$ under the two-identity-copy estimation design. Each entry is averaged over 100 independent replicates.}
\label{tab:diff_A}
\end{table}

\subsection{Bernoulli Aspect-Ratio Figures}

\begin{figure}[h!]
    \centering
    \includegraphics[width=0.95\linewidth]{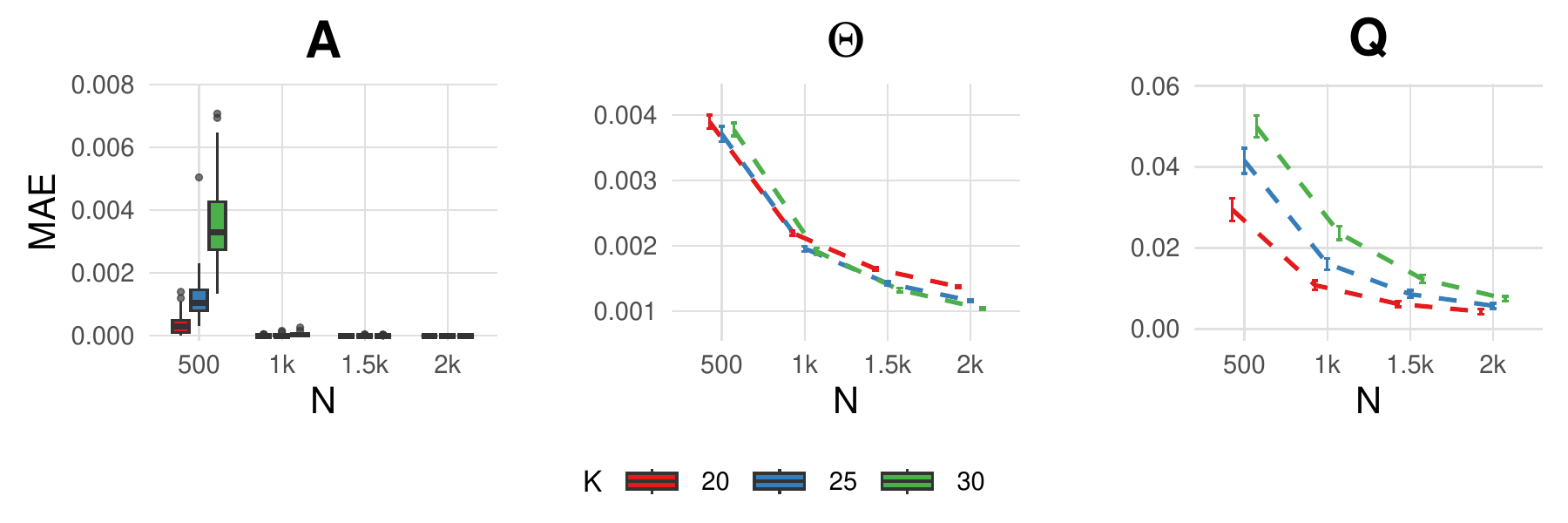}
    \caption{Bernoulli simulations with sparse loadings and $N=J$. Each panel reports mean absolute error versus $N$; curves denote $K$, and error bars mark the 25th and 75th percentiles across replicates.}
    \label{fig:sim_sp_bern}
\end{figure}

\begin{figure}[h!]
    \centering
    \includegraphics[width=0.98\linewidth]{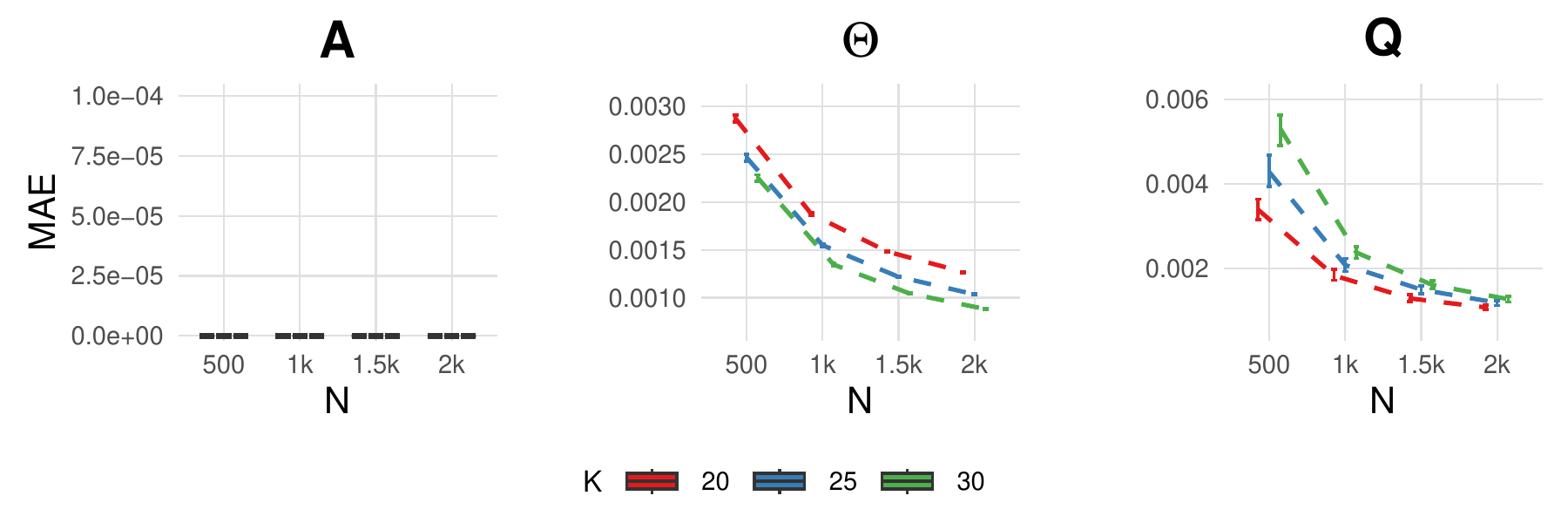}
    \caption{Bernoulli simulations with sparse loadings and $J=5N$. Each panel reports mean absolute error versus $N$; curves denote $K$, and error bars mark the 25th and 75th percentiles across replicates.}
    \label{fig:sim_sp_5NJ}
\end{figure}

\begin{figure}[h!]
    \centering
    \includegraphics[width=0.98\linewidth]{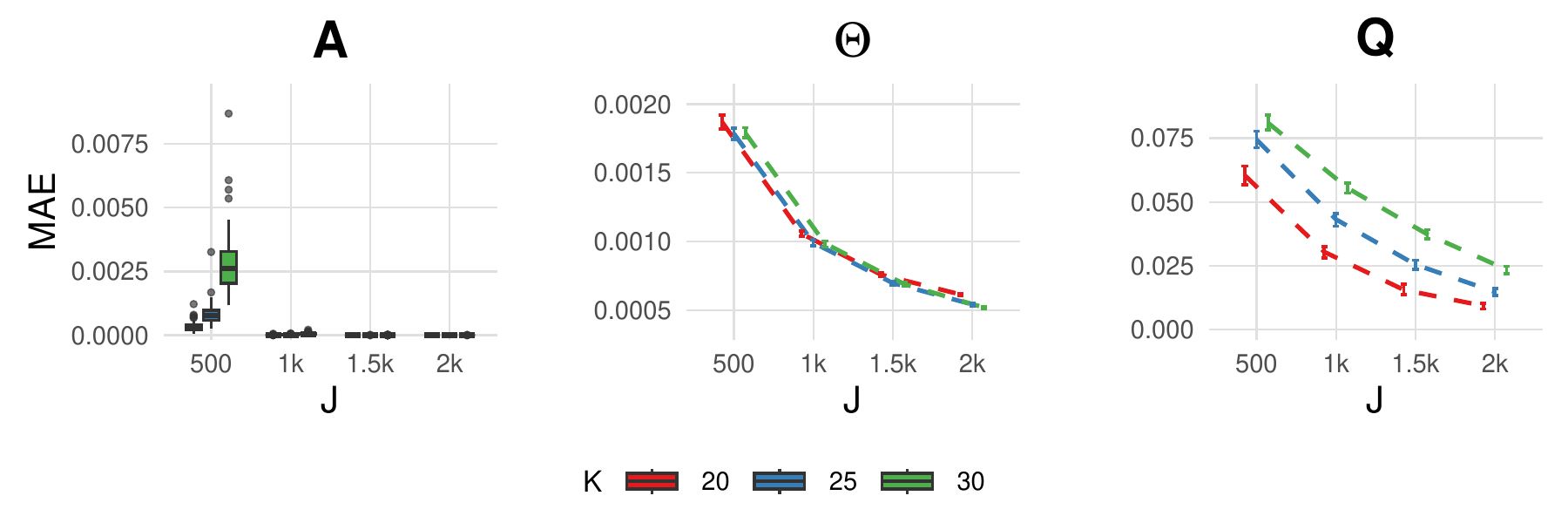}
    \caption{Bernoulli simulations with sparse loadings and $N=5J$. Each panel reports mean absolute error versus $N$; curves denote $K$, and error bars mark the 25th and 75th percentiles across replicates.}
    \label{fig:sim_sp_N5J}
\end{figure}

Figures~\ref{fig:sim_sp_5NJ} and~\ref{fig:sim_sp_N5J} complement the balanced Bernoulli setting in Figure~\ref{fig:sim_sp_bern} by varying the aspect ratio between the number of subjects and the number of items. These results assess whether the qualitative estimation patterns remain stable when the data matrix is rectangular.

\subsection{Poisson Sparse and Dense Figures}

\begin{figure}[h!]
    \centering
    \includegraphics[width=0.98\linewidth]{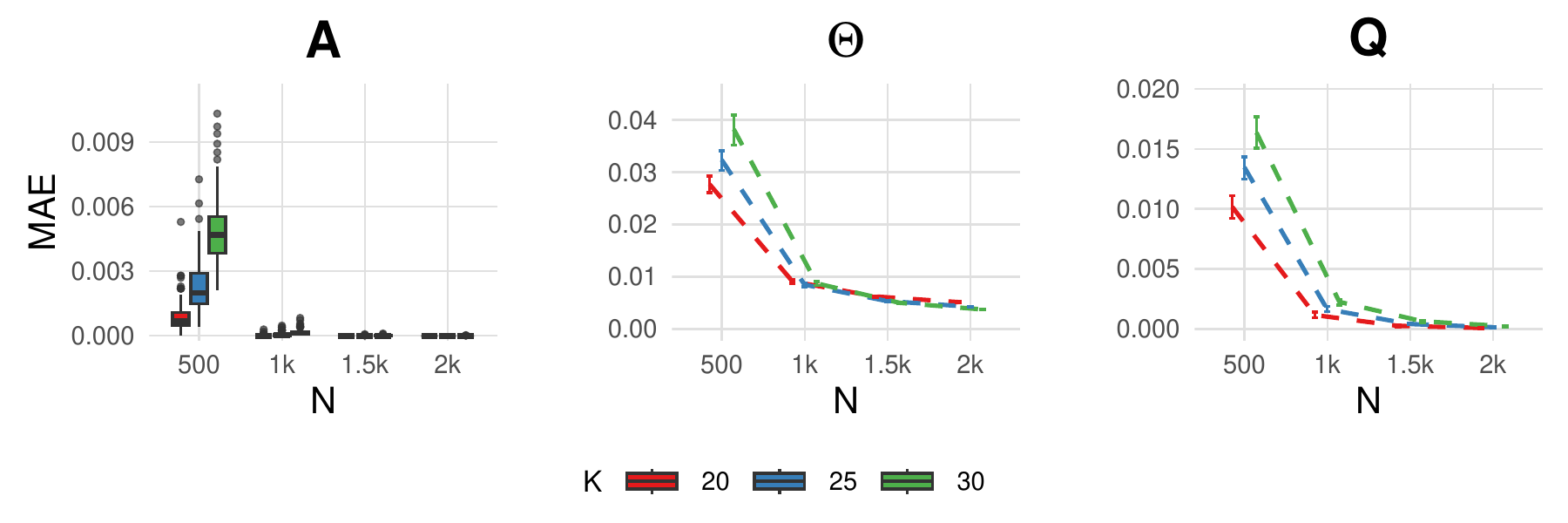}
    \caption{Poisson simulations with sparse loadings and $N=J$. Each panel reports mean absolute error versus $N$; curves denote $K$, and error bars mark the 25th and 75th percentiles across replicates.}
    \label{fig:sim_sp_pois}
\end{figure}

\begin{figure}[h!]
    \centering
    \includegraphics[width=0.8\linewidth]{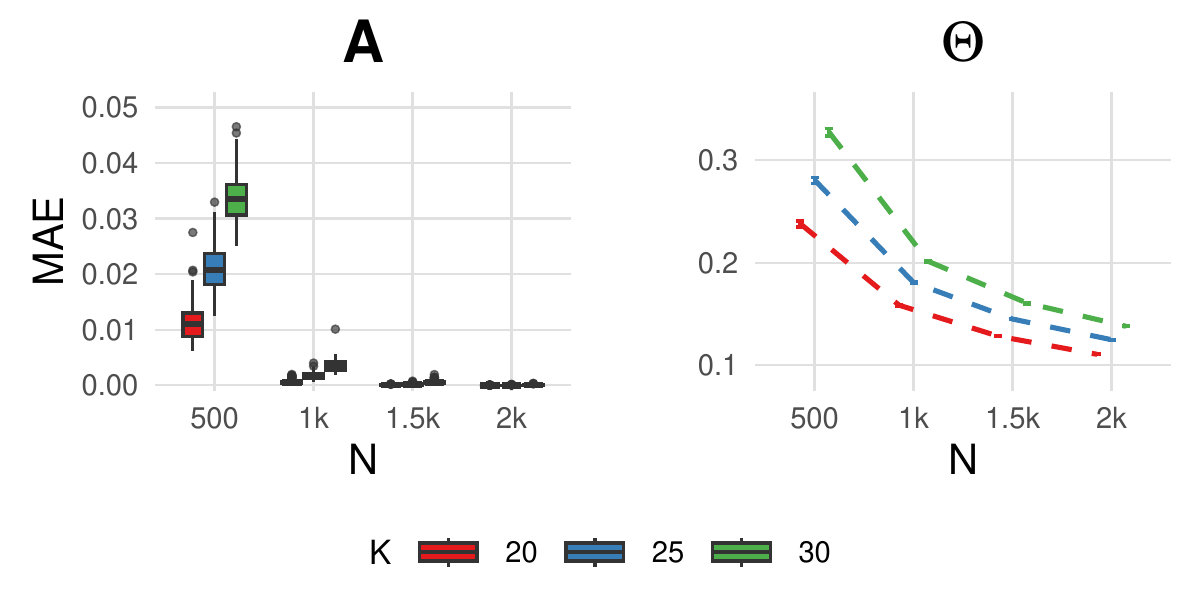}
    \caption{Poisson simulations without sparse loadings and $N=J$. Each panel reports mean absolute error versus $N$; curves denote $K$, and error bars mark the 25th and 75th percentiles across replicates.}
    \label{fig:sim_dense}
\end{figure}

Figures~\ref{fig:sim_sp_pois} and~\ref{fig:sim_dense} provide additional Poisson simulation results beyond the representative cases shown in the main text. The sparse-loading setting matches the structured item-parameter design used for interpretability, while the dense-loading setting assesses performance when this sparsity structure is absent.

\subsection{Q-Q Plots for Inference}

\begin{figure}[h!]
    \centering
    \subfigure[N=500]{
    \centering
    \includegraphics[width=0.4\linewidth]{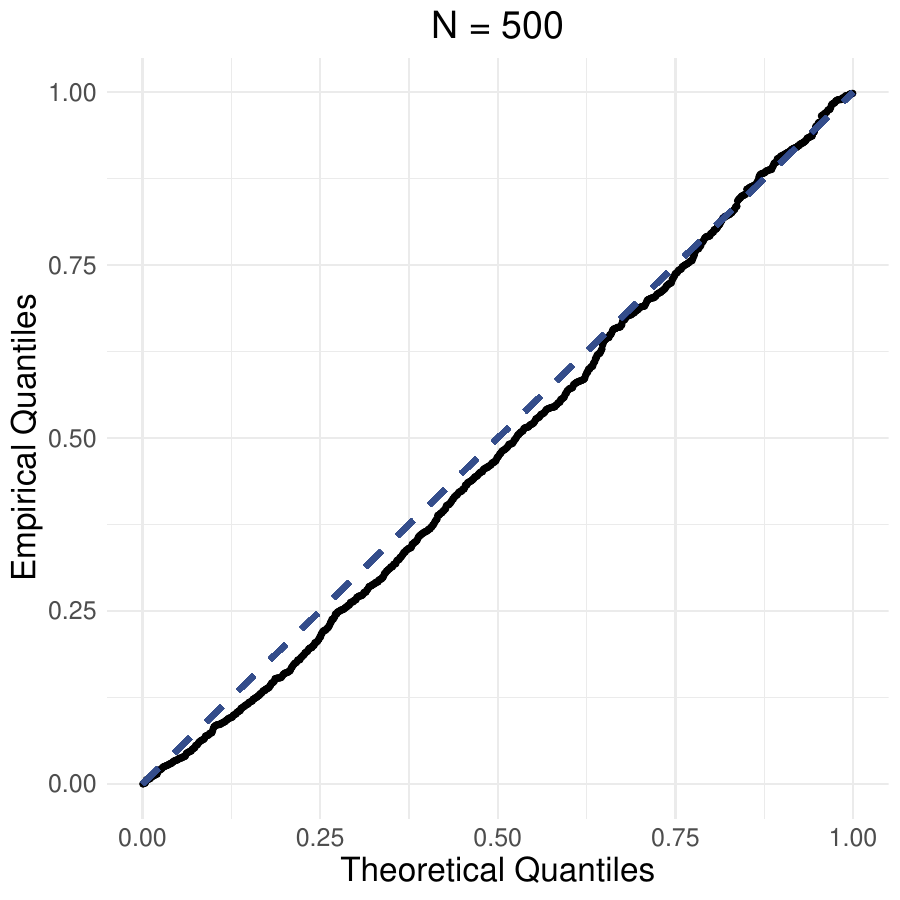}
    \label{fig:sim_inf_N500}
    }
    \hfill
    \subfigure[N=2000]{
    \centering
    \includegraphics[width=0.4\linewidth]{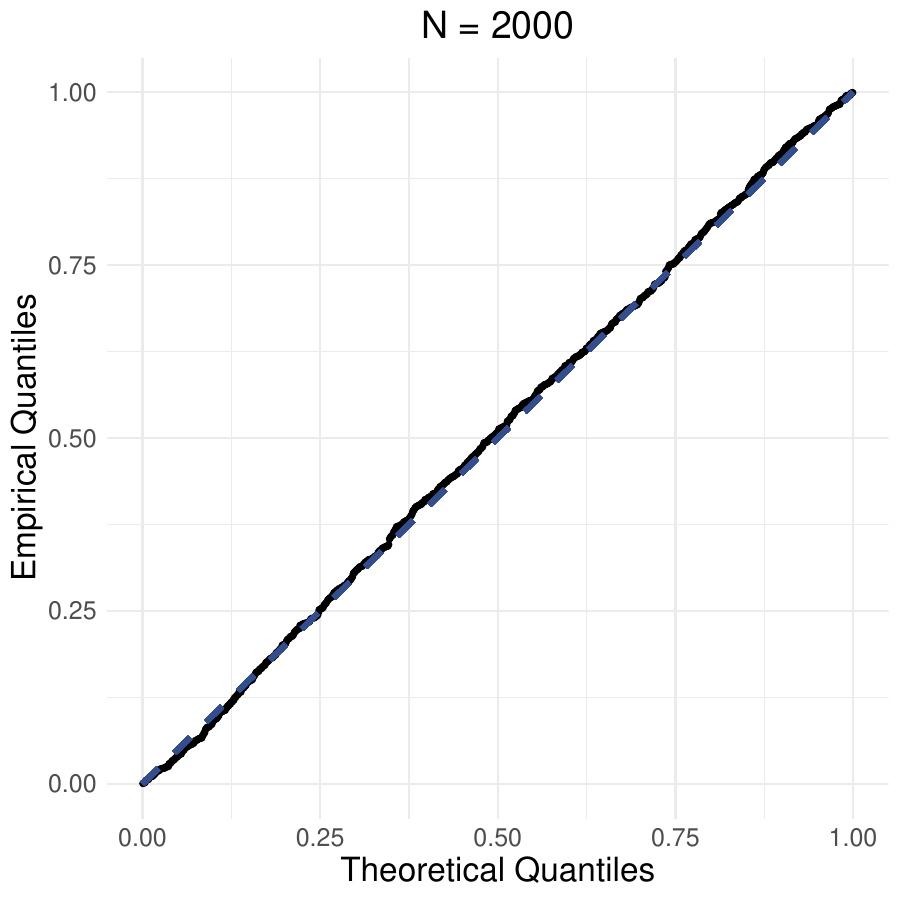}
    \label{fig:sim_inf_N2000}
    }
    \caption{{Q-Q plots for Bernoulli joint tests that two loading entries both equal $0.4$. The panels show $N=500$ and $N=2000$; larger samples are closer to the identity line.}}
    \label{fig:sim_inf_Bern}
\end{figure}

\begin{figure}[h!]
    \centering
    \subfigure[Single Entry]{
    \centering
    \includegraphics[width=0.4\linewidth]{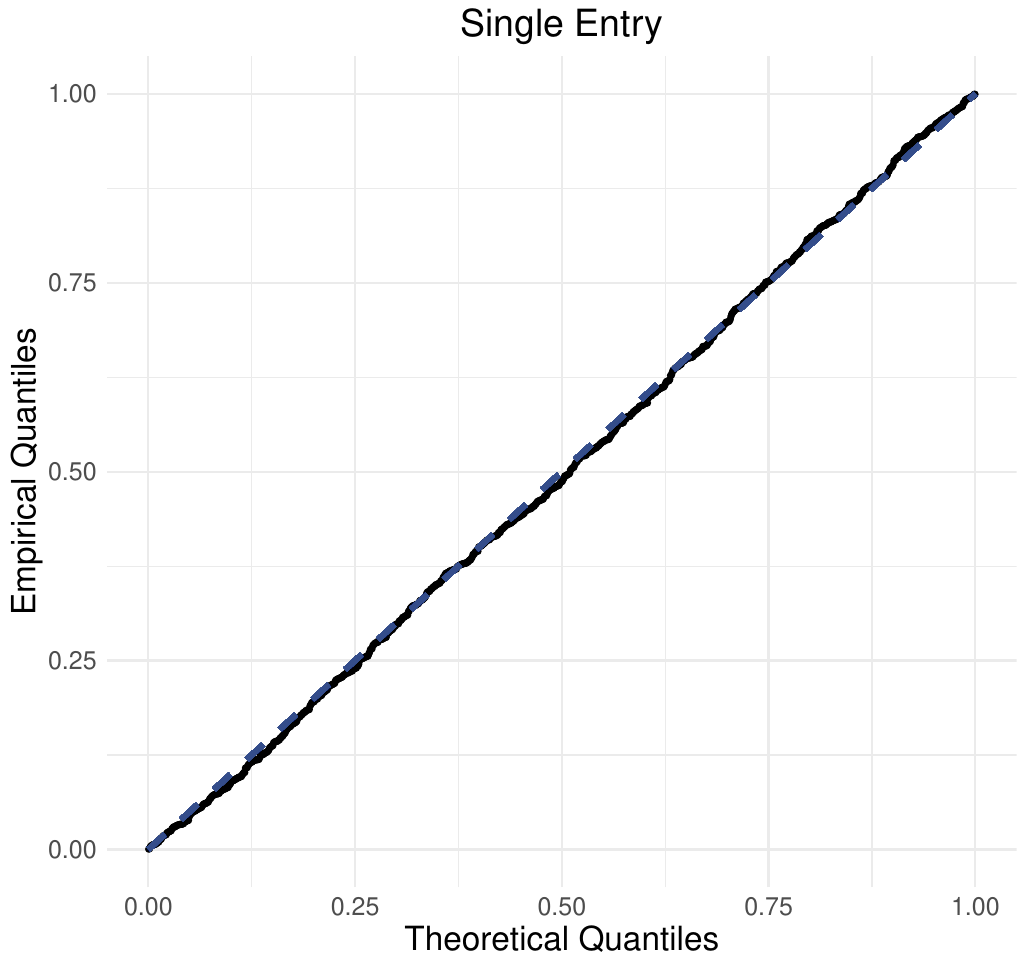}
    \label{fig:sim_inf_mar}
    }
    \hfill
    \subfigure[Multiple Entries]{
    \centering
    \includegraphics[width=0.4\linewidth]{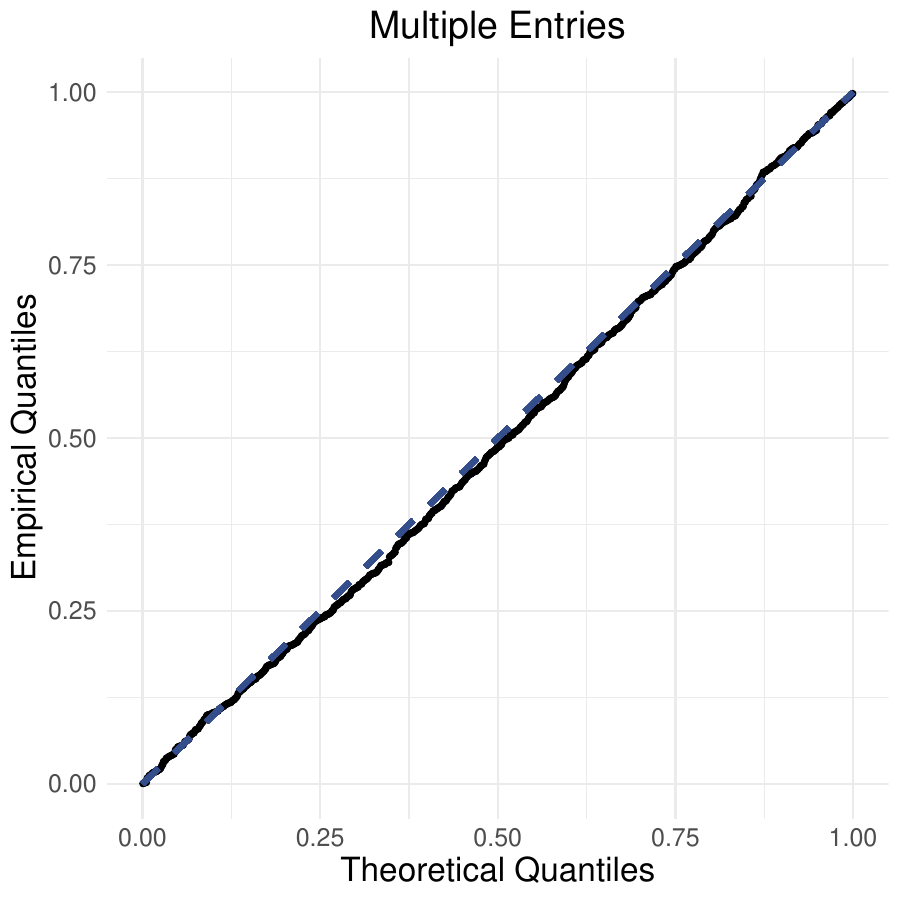}
    \label{fig:sim_inf_cov}
    }
    \caption{{Q-Q plots for Poisson tests with $N=500$. The left panel tests that one loading entry equals $0.4$, and the right panel tests that two loading entries both equal $0.4$.}}
    \label{fig:sim_inf_pois}
\end{figure}

Figures~\ref{fig:sim_inf_Bern} and~\ref{fig:sim_inf_pois} provide Q-Q diagnostics for the normal and chi-square approximations underlying the inference procedures. These plots supplement the Bernoulli rejection rates in the main text and the Poisson rejection rates in Table~\ref{tab:inf_pois} by showing the distributional calibration of the test statistics in representative Bernoulli and Poisson settings.

\section{Application Details}
\label{sec: application details}
    \subsection{TIMSS Application-Adapted Algorithms}
    \label{sec: timss application algorithms}

To enhance robustness in real-world data, we introduce modifications detailed in Algorithm S.1. In this adapted algorithm, we utilize the SCORE-normalized singular vectors to obtain $\tilde{\mb A}^{\sf{mixed}}$. At the population level, each row of this matrix lies within a $K$-dimensional unit simplex. To enforce this geometric constraint, we project every row of $\tilde{\mb A}^{\sf{mixed}}$ onto the unit simplex. The algorithm for such projection is well-studied and computationally efficient. Specifically, we implement the sorting-based Algorithm 1 from \citet{condat2016fast}. Following the projection, we recover the final latent feature matrix by rescaling the estimates with the first singular vector. The remaining membership-recovery steps follow Algorithm~\ref{alg: score+spa with intercept}. Algorithm~\ref{alg: score+spa with intercept adapted} returns the binary membership estimate, and Algorithm~\ref{alg:Theta_est_given_Q} jointly estimates each item's intercept and loadings subject to the specified Q-matrix support.

The above modification is motivated by possible substantial noise in empirical studies. Under significant noise, empirical data may lie outside of the population parallelotope and its corresponding projected simplex. Projecting these out-of-bound points back onto the unit simplex regularizes the empirical embedding. Conceptually, this projection relates to the pruning procedure introduced by \citet{mao2021mm}, but it constrains all points to reside within the simplex boundaries rather than discarding outliers with sparse neighborhoods.

Algorithms~\ref{alg: score+spa with intercept adapted} and~\ref{alg:Theta_est_given_Q} record the application-specific implementation used for the TIMSS analysis in the main text. Algorithm~\ref{alg: score+spa with intercept adapted} applies the intercept version of CRYSTAL with the simplex-projection stabilization described in Section~\ref{sec: timss application algorithms}. Algorithm~\ref{alg:Theta_est_given_Q} then estimates item parameters using the prespecified TIMSS Q-matrix support.

    \begin{algorithm}[h!]
    \caption{Application-adapted CRYSTAL for the with-intercept model.}
    \label{alg: score+spa with intercept adapted}
    \textbf{Input: }Data matrix $\mb R$, number of latent features $K$, thresholding level $\psi_0$\;
    \textbf{Output: } Overlapping clustering matrix estimate $\hat{\mb A}$. \;
    Compute the top $K+1$ singular values of $\mb R$ and denote them by $\sigma_1 \geq \sigma_2 \geq \cdots \geq \sigma_{K+1}$\;
    \If{$\sigma_{K} - \sigma_{K+1} \leq \frac{1}{2} \sigma_{ K}$}{
        Set $K_0 = K+1$\;
    }
    \Else{
        Set $K_0 = K$\;
    }
    Perform top-$K_0$ SVD to $\mb R$ and obtain $(\mb U, \bo\Lambda, \mb V)$\;
    $i_0 \coloneqq \arg\min_{i \in[N]} |(\mb u_1)_i|$\;
    $\hat S_0 \coloneqq \big\{
    i\in[N]: |{ U_{i,1} - U_{i_0,1}}| \leq \psi_0
    \big\}$\;
    $\mb U^{\sf{prune}} \coloneqq \mb U_{-\hat S_0,:} - \mb 1_{N- |\hat S_0|} \cdot  |\hat S_0|^{-1} \sum_{i\in \hat S_0}\mb U_{i,:}$\;
    $\tilde{\mb U}^{\sf{prune}} = \diag\big((\mb U^{\sf{prune}})_{:,1} \big)^{-1} (\mb U^{\sf{prune}})_{:,2:{K_0}} $\;
    Apply the SPA to {the columns of $[\mb 1_{N-|\hat S_0|},\tilde{\mb U}^{\sf{prune}}]^\top$ with target rank $K$} to obtain an estimate $\hat S$ for the single-feature indices\;
    Continuous latent feature estimation: $\tilde{\mb A}^{\sf{mixed}} = {[\mb 1_{N-|\hat S_0|},\tilde{\mb U}^{\sf{prune}}]\bigl[\mb 1_K,\tilde{\mb U}^{\sf{prune}}_{\hat{S},:}\bigr]^{\dagger}}$.\\
    Calibration: project each row of $\tilde{\mb A}^{\sf{mixed}}$ onto $\Delta^K$ to obtain $\hat{\mb A}^{\sf{mixed}}$.\\
    Latent feature rescaling: $\tilde{\mb A} = \diag\bigl((\mb U^{\sf{prune}} )_{:,1}\bigr)\hat{\mb A}^{\sf{mixed}}\diag\bigl((\mb U^{\sf{prune}} )_{\hat{S},1}\bigr)^{-1}$\;
    Binarize $\tilde{\mb A}$ to obtain $\check{A}_{ij} = \mathbbm{1}(\tilde{A}_{ij} > 0.5)$. \\
    Let $\hat{\mb A}\in \{0,1\}^{N\times K}$ with $\hat{\mb A}_{[N]\setminus \hat S_0} = \check{\mb A}$, and $\hat{\mb A}_{\hat S_0}=\mb{0}_{|\hat S_0|\times K}$. \\
    Estimate the intercept and loading parameters using Algorithm~\ref{alg:Theta_est_given_Q} when the Q-matrix support is supplied.
\end{algorithm}

\begin{algorithm}[h!]
    \caption{Joint intercept and item-parameter estimation with prespecified Q-matrix.}
    \label{alg:Theta_est_given_Q}
    \textbf{Input: } Data matrix $\mb R$, overlapping clustering matrix estimate $\hat{\mb A}$, sparsity matrix $\mb Q$.\\
    \textbf{Output: } Intercept estimate $\hat{\mb d}$ and item-parameter estimate $\hat{\mb \Theta}$.\\
    Initialize $\hat{\mb \Theta} = \mb 0_{J\times K}$.\\
    \For{$j$ in $1:J$}
    {Let $Q_j=\{k:q_{jk}=1\}$ and $\hat{\mb X}_j=[\mb 1_N\mid\hat{\mb A}_{:,Q_j}]$\;
    $\begin{pmatrix}\hat d_j\\ \hat{\mb\Theta}_{j,Q_j}^{\top}\end{pmatrix}
    =\hat{\mb X}_j^\dagger\mb R_{:,j}$\;
    }
\end{algorithm}

\subsection{TIMSS and Ecology Diagnostic Scatterplots}

This subsection reports additional diagnostic scatterplots for the two real-data applications. The plots are intended as descriptive checks of the fitted latent-feature summaries.

\begin{figure}[h!]
    \centering
    \includegraphics[width=0.4\linewidth]{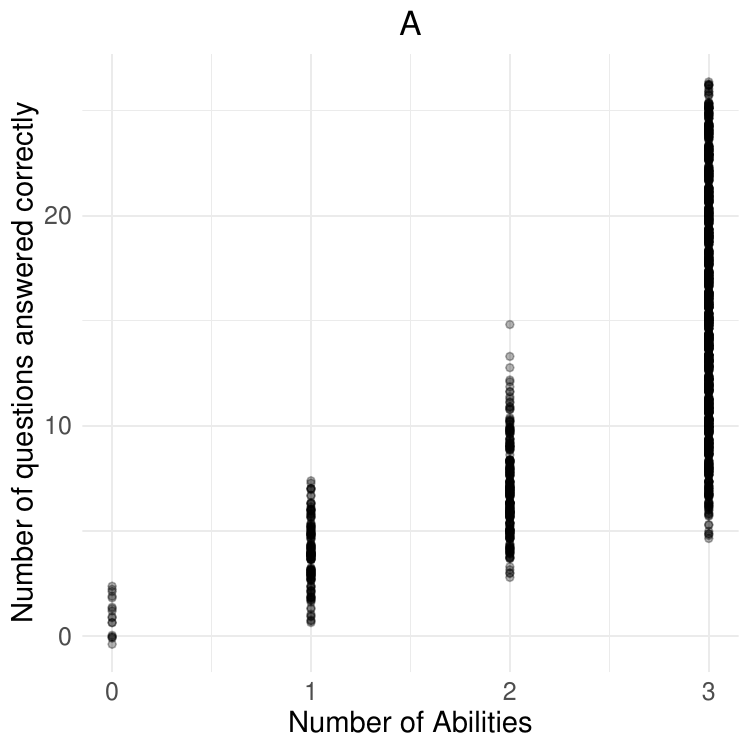}
    \caption{Correctly answered TIMSS questions plotted against the number of fitted latent attributes acquired by each student. The positive association is consistent with the fitted latent-feature interpretation.}
    \label{fig:timss_A_struc}
\end{figure}

For the TIMSS data application, Figure~\ref{fig:timss_A_struc} presents a scatter plot of correctly answered questions against the estimated number of attributes mastered by each student. The observed positive association is consistent with the fitted latent-feature interpretation.

\begin{figure}[h!]
    \centering
    \includegraphics[width=0.7\linewidth]{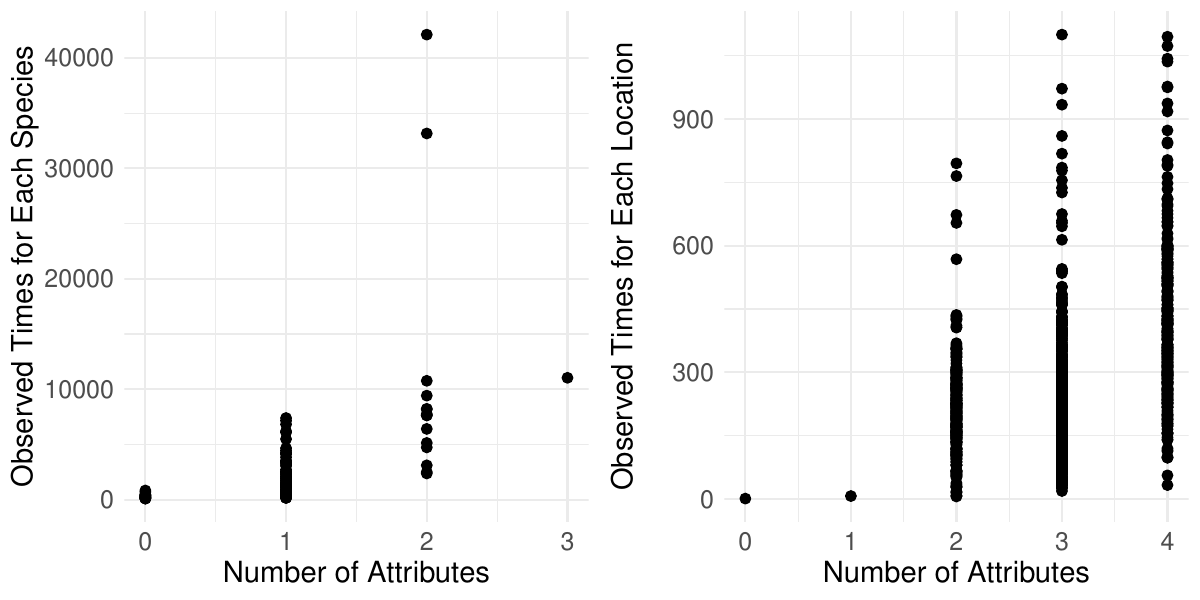}
    \caption{Observation counts plotted against the number of fitted attributes for species and locations. The positive associations are consistent with the fitted latent-feature summaries.}
    \label{fig:eco_pos_corr}
\end{figure}

For the ecology application, Figure~\ref{fig:eco_pos_corr} presents scatter plots of the observation counts against the number of assigned attributes for species and locations, respectively. The observed positive associations are consistent with the fitted latent-feature summaries.

\subsection{Additional Application Results for TIMSS}
\begin{figure}[h!]
    \centering
    \includegraphics[width=0.50\linewidth]{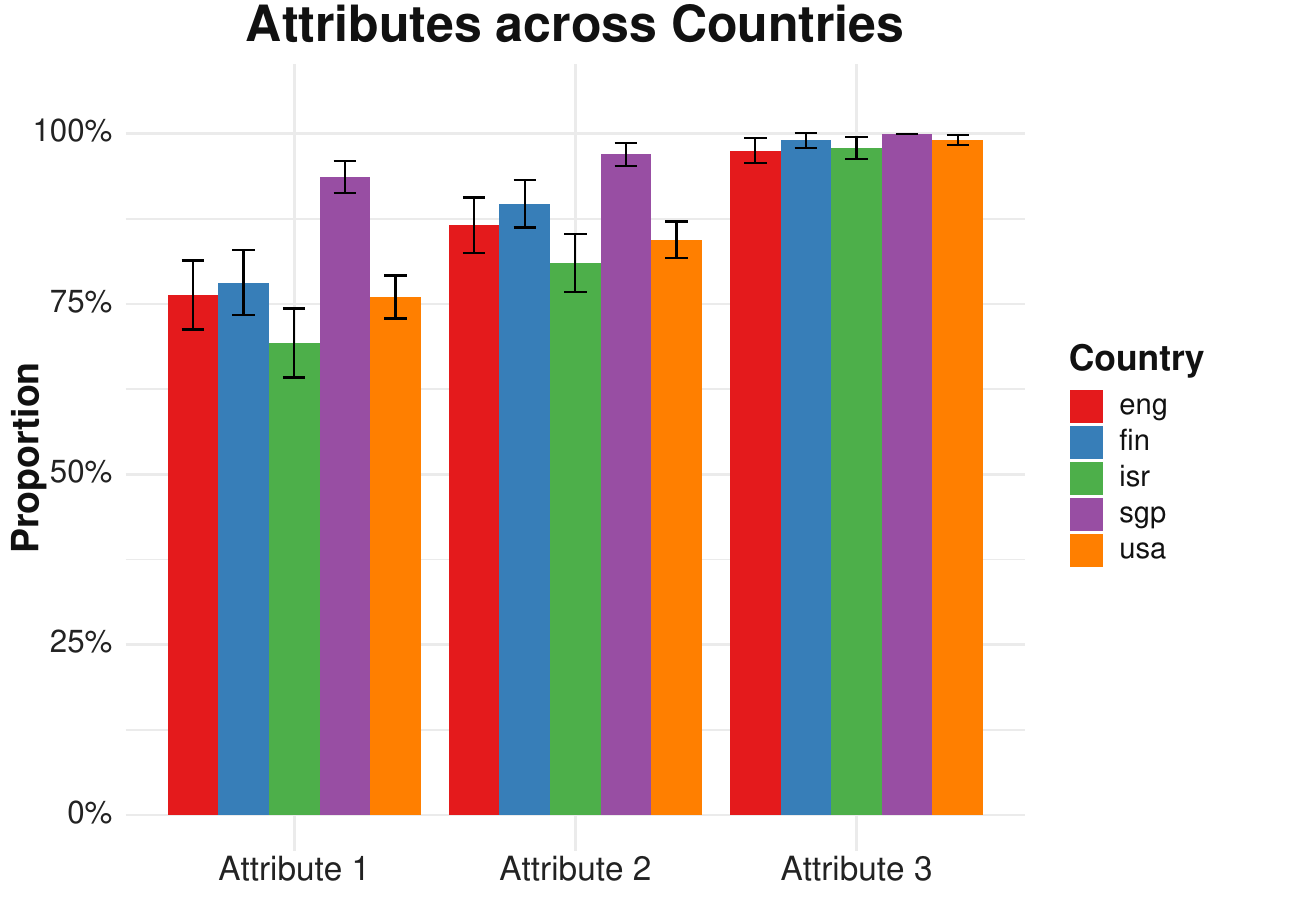}
    \caption{Proportion of participants possessing each latent attribute, stratified by country. Error bars represent $\pm 2$ standard errors. \texttt{eng} stands for England, \texttt{fin} stands for Finland, \texttt{isr} stands for Israel, \texttt{sgp} stands for Singapore, and \texttt{usa} stands for USA.
    }
    \label{fig:timss_ct}
\end{figure}

Figure~\ref{fig:timss_ct} summarizes the fitted attribute proportions by country. {Each plotted value is the country-specific average of the corresponding column in the estimated binary latent-feature submatrix.} Under the fitted model, the USA, England, and Finland show broadly similar attribute possessions. Israel has lower fitted proportions for Reasoning and Applying, whereas Singapore has the highest fitted proportions across all three skill attributes. Since all fitted proportions exceed 50\%, lower proportions correspond to greater variance in the binary latent attributes, suggesting greater heterogeneity among students. This pattern is consistent with official findings from the PISA 2022 technical report, which report relatively large between-student variation in Israel among developed economies \citep{OECD2023pisa}.

\subsection{Residual Dependence and Variance Calibration for Ecology Data}
\label{sec: ecology calibration}

\begin{figure}[h!]
  \centering
  \includegraphics[width=0.8\linewidth]{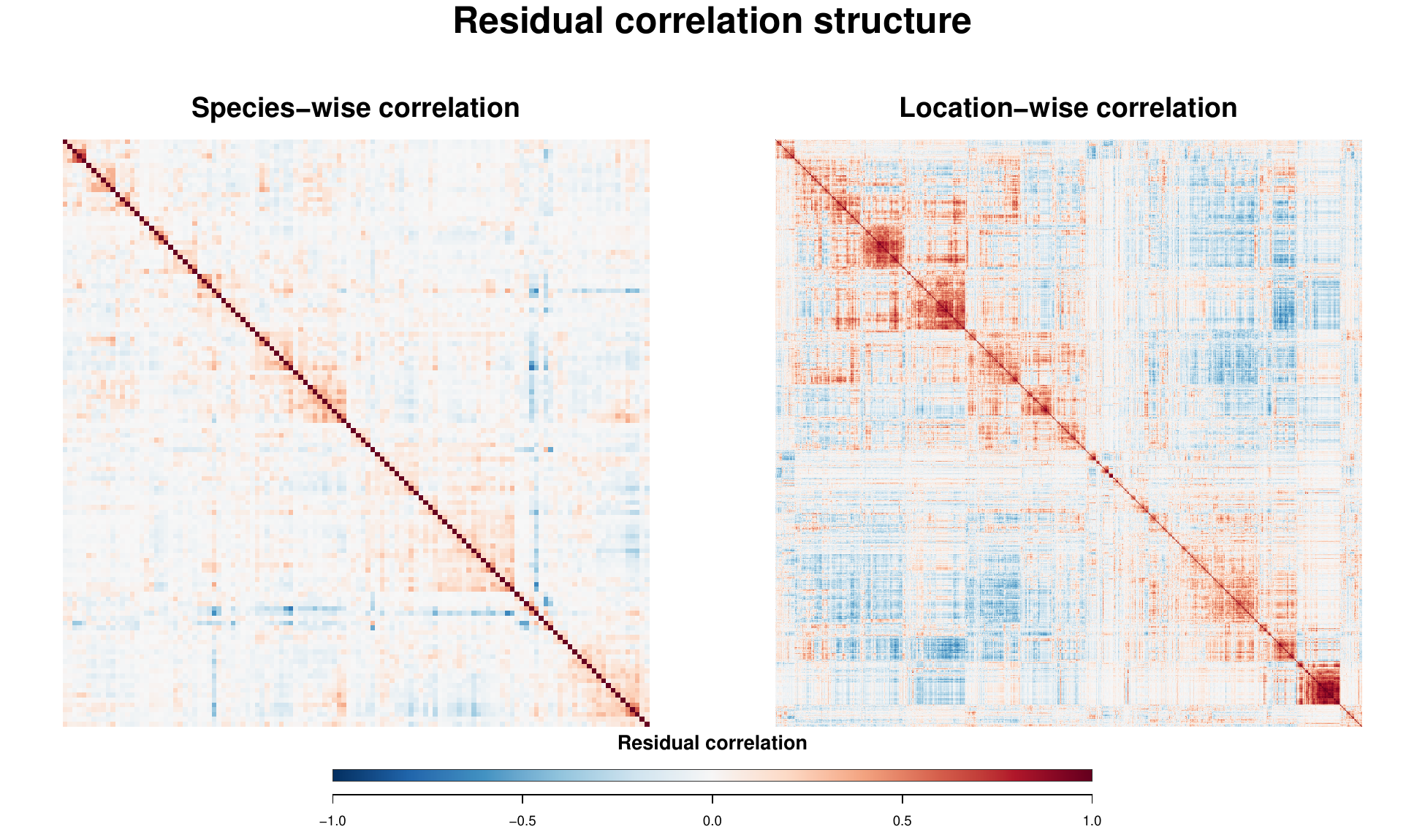}
  \caption{Heatmap of local dependence structure among covariates in the ecology application.}
  \label{fig:ecology_local_dependence}
\end{figure}

\paragraph{Residual dependence diagnostic.}
Spatial dependence is a common feature of ecological abundance data and motivates models such as joint species distribution models \citep{ovaskainen2020joint}. To examine residual association after removing dominant spectral structure, we subtract a rank-5 SVD reconstruction from the species-by-location response matrix:
\[
\mb E^{\mathsf{diag}}=\mb R-\widehat{\mb R}^{(5)}.
\]
We compute Pearson correlations between rows of $\mb E^{\mathsf{diag}}$ for species and between its columns for locations. The resulting heatmaps are shown in Figure~\ref{fig:ecology_local_dependence}. This diagnostic uses five spectral components; the reported species memberships and spatial support come from the $K=4$ CRYSTAL fit in the main text.

The residual correlations among species are relatively weak, whereas locations exhibit blockwise dependence. The weaker residual correlations among species support placing the overlapping clustering structure on species. Complementing this diagnostic, Section~\ref{sec: local dependence simulation} evaluates recovery and estimation under blockwise dependence, using the intercept implementation described in Section~\ref{sec: intercept implementation variants}. Together, these analyses provide empirical information about performance in the presence of dependence. Extending the independent-noise theory to locally dependent noise, following work such as \citet{chen2024generalized}, remains a direction for future research.

\paragraph{Loading support and variance calibration.}
The ecology fit first estimates the loadings by least squares, $\widetilde{\bo\Theta}^{\top}=\widehat{\mb A}^{\dagger}\mb R$, and then applies a spectral variance-scaled threshold to obtain a sparse spatial support map. Let $\widehat{\mb R}=\mb U\bo\Lambda\mb V^\top$ be the rank-$K$ reconstruction used by that fit, $\widehat S=(\widehat S_1,\ldots,\widehat S_K)$ its selected pure-profile rows, $\mb P_V=\mb V\mb V^\top$, and $\mb M=\mb U\mb U_{\widehat S,:}^{\top}$. The implemented working variance and threshold are
\[
\begin{aligned}
\widehat v^{\mathsf{work}}_{jk}
&=\sum_{\ell=1}^J\widehat R_{\widehat S_k,\ell}(P_V)_{\ell j}^2
  +\sum_{i=1}^N\widehat R_{ij}M_{ik}^2,\\
\tau_{jk}&=2\sqrt{\max\{\widehat v^{\mathsf{work}}_{jk},0\}}
                   \sqrt{\log(N\vee J)},\\
\widehat\Theta_{jk}
&=\widetilde\Theta_{jk}\mathbbm1\{\widetilde\Theta_{jk}\geq\tau_{jk}\},
\qquad \widehat Q_{jk}=\mathbbm1\{\widehat\Theta_{jk}>0\}.
\end{aligned}
\]
These formulas specify the sparsification used for the reported ecology figures. The estimated mean supplies the Poisson working variance in each sum, and the logarithmic multiplier scales the threshold across the loading matrix.

\paragraph{Overdispersion.}
The spectral mean model and least-squares fit separate mean estimation from variance calibration. The recovery and estimation theory accommodates noise satisfying its stated signal, independence, and tail conditions. The ecology threshold above uses the Poisson relation $\operatorname{Var}(R_{ij})=R^*_{ij}$. To accommodate overdispersion, a natural extension is to replace the mean-based weights in both sums by estimates of the corresponding entry variances. For example, a mean--variance relation $v(\lambda)=\lambda+\phi\lambda^2$ with estimated dispersion $\phi$ would provide an overdispersion-adjusted calibration. This extension concerns the variance weights in the support-selection step; the reported analysis uses the displayed Poisson calibration.

\subsection{Ecology Species-by-Feature Assignments}
\label{sec: ecology assignments}

\begin{figure}[h!]
    \centering
    \includegraphics[width=0.7\linewidth]{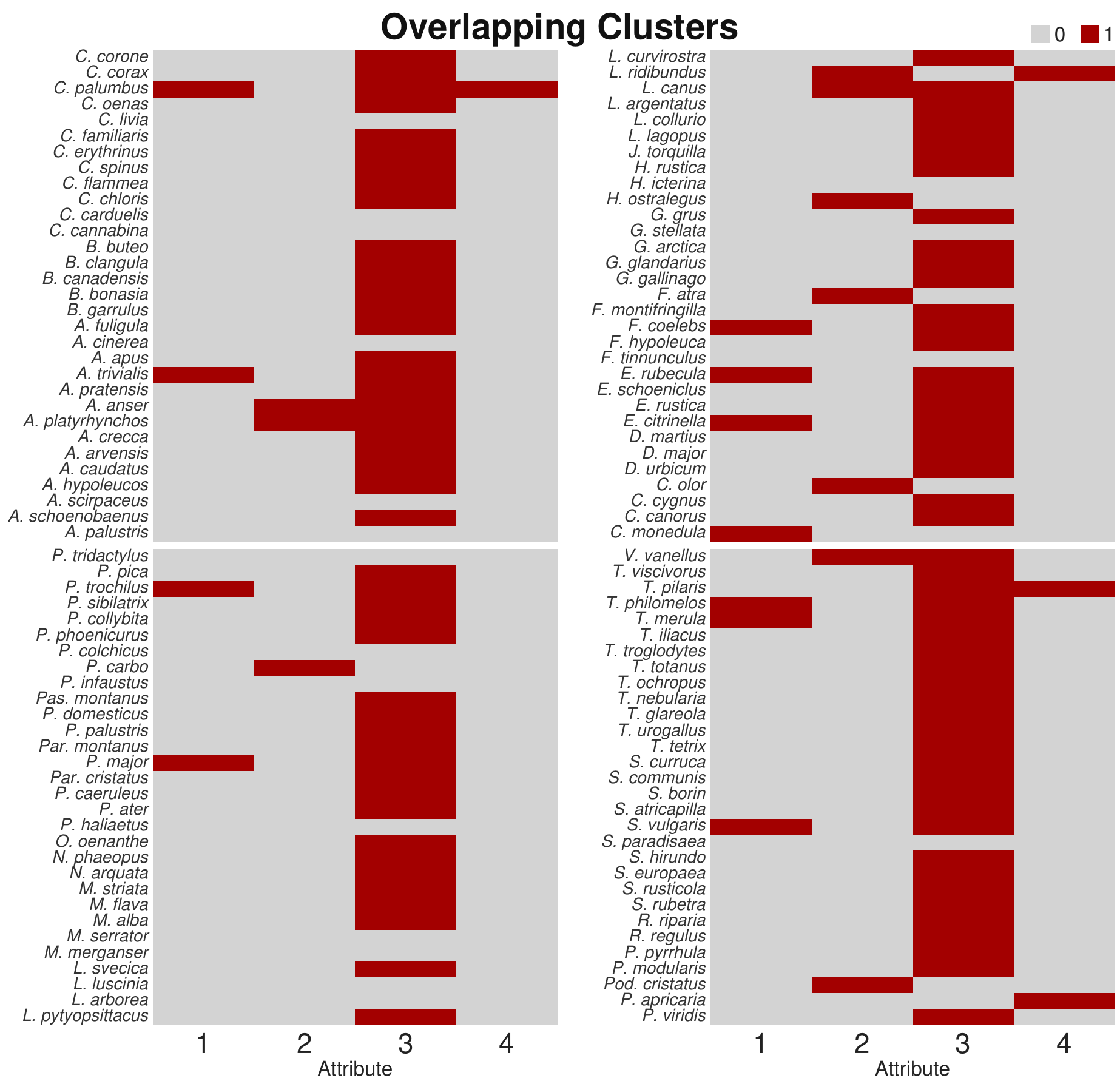}
    \caption{Estimated ecology species-by-feature assignment matrix. Red entries indicate species assigned to a recovered feature; grey entries indicate no assignment.}
    \label{fig:eco_A}
\end{figure}

Figure~\ref{fig:eco_A} gives the full species-by-feature assignment matrix for the $K=4$ ecology fit discussed in Section~7.2 of the main text.

\FloatBarrier

\section{Extensions: Identifiability and Algorithms}
\label{sec:general theta}

\subsection{Identifiability beyond non-negativity}

In this section, we first provide an identifiability condition beyond the non-negativity constraints. As shown in Proposition 1, identifiability of the without-intercept model does not require non-negativity. For the with-intercept model, a more general identifiability condition is as follows.

\begin{proposition}
    \label{prop:beyond_nonnegative_identifiability}
    Assume (i) $\bo \Theta^*$ has full column rank $K$; (ii) the rows of $\mb A^*$ contain $\{0, \mb e_1, \ldots, \mb e_K\}$; and (iii) $\mb d^{*\top}\bo \theta_k^* > 0$ for $k\in[K]$. Then, $(\mb A^*, \mb d^*, \bo \Theta^*)$ is identifiable.
\end{proposition}

\begingroup
\begin{proof}
Let $\mb a_i^*=(a_{i1}^*,\ldots,a_{iK}^*)^\top$, so that
$(\mb R_{i,:}^*)^\top=\mb d^*+\bo\Theta^*\mb a_i^*$.
For any nonzero binary profile $\mb a_i^*$,
\begin{align*}
\|\mb R_{i,:}^*\|_2^2-\|\mb d^*\|_2^2
&=2\mb d^{*\top}\bo\Theta^*\mb a_i^*
  +\|\bo\Theta^*\mb a_i^*\|_2^2\\
&=2\sum_{k=1}^K a_{ik}^*\mb d^{*\top}\bo\theta_k^*
  +\|\bo\Theta^*\mb a_i^*\|_2^2>0,
\end{align*}
where the strict inequality follows from condition~(iii) and the existence of at least one active feature. By condition~(ii), at least one zero-profile row is present, and every such row equals $\mb d^{*\top}$. Thus, $\mb d^{*\top}$ is the unique response vector of minimum Euclidean norm among the rows of $\mb R^*$, although it may occur at multiple row indices. This identifies $\mb d^*$ directly from $\mb R^*$ without prior knowledge of $\mb d^*$.

Any alternative parameter triple satisfying conditions~(i)--(iii) and producing the same $\mb R^*$ must therefore have the same intercept. Subtracting this identified intercept gives
\[
\mb R^*-\mb 1_N\mb d^{*\top}
=\mb A^*\bo\Theta^{*\top}.
\]
Conditions~(i)--(ii) imply that the centered model satisfies the assumptions of Proposition~\ref{prop-id-nointercept}. Hence, $\mb A^*$ and $\bo\Theta^*$ are identifiable up to a simultaneous permutation of their columns, completing the proof.
\end{proof}
\endgroup

\begin{figure}[h!]
    \centering
    \includegraphics[width=0.6\linewidth]{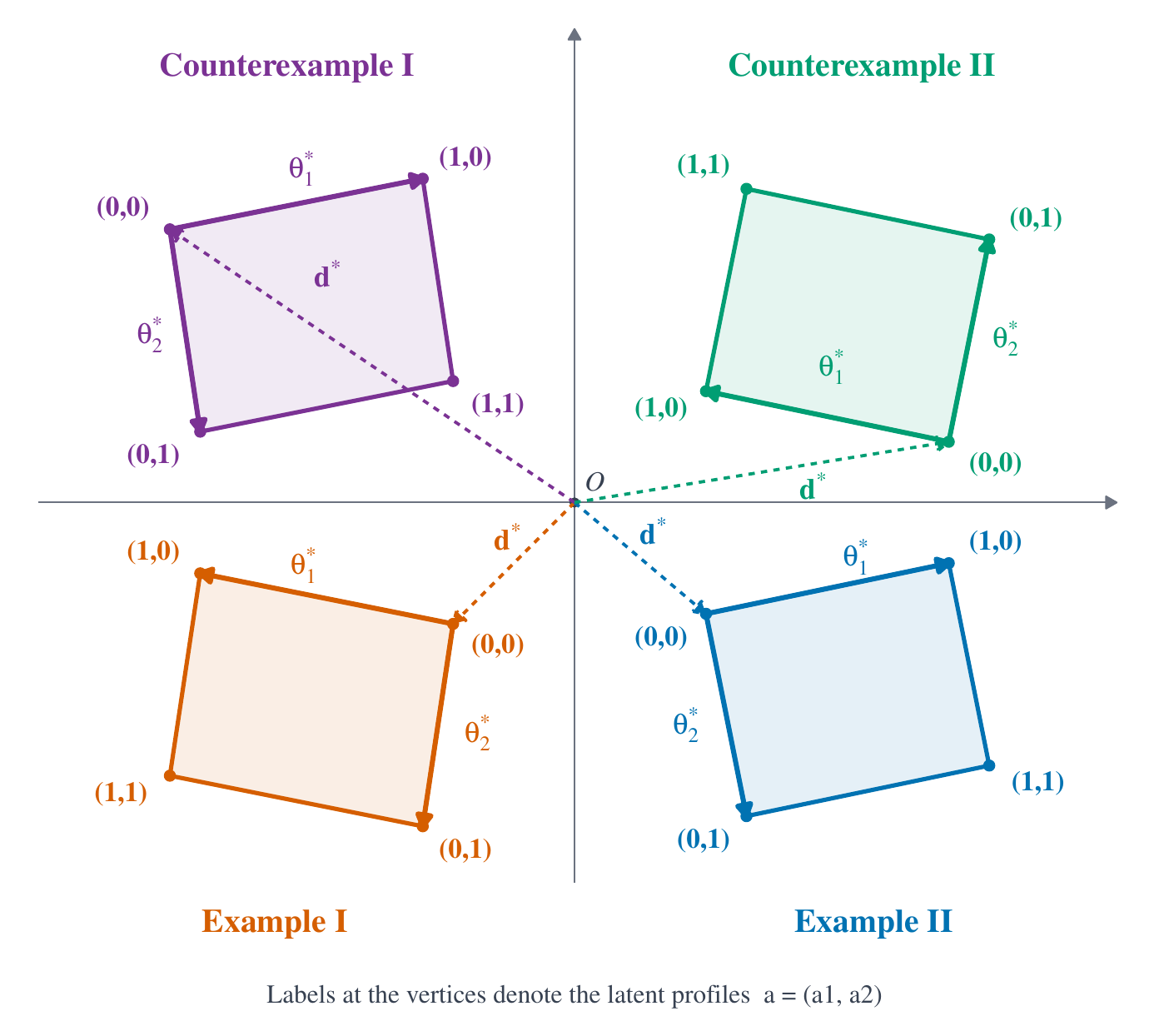}
    \caption{Illustration of Proposition~\ref{prop:beyond_nonnegative_identifiability}. Examples I (orange) and II (blue) satisfy the identifiability conditions while allowing negative entries in $\bo\Theta^*$. Counterexamples I (purple) and II (green) illustrate two types of vertex permutations that lead to non-identifiability when the inner-product condition is absent.}
    \label{fig:general_theta_identifiability}
\end{figure}

Compared with Proposition 2, we relax the non-negativity constraint on $\bo \Theta^*$, but require the additional assumption that $\mb d^{*\top}\bo \theta_k^* > 0$ for $k\in[K]$. This assumption is essential: without it, arbitrary permutations of the vertices of the parallelogram are allowed. Figure~\ref{fig:general_theta_identifiability} illustrates identifiability through two counterexamples and two examples where Proposition~\ref{prop:beyond_nonnegative_identifiability} holds. The two counterexamples show two types of vertex permutations that make the model unidentifiable without the additional inner-product assumption. The two identifiable examples show that this condition covers more scenarios than the non-negativity constraint and allows $\bo \Theta^*$ to have negative entries.

\subsection{Algorithm for the with-intercept model with general loadings}
\label{sec: general loading algorithm}

Proposition~\ref{prop:beyond_nonnegative_identifiability} motivates an extension of CRYSTAL to general item parameters. As illustrated in the preceding subsection, there is no identifiability difficulty for the without-intercept model, and thus the intercept-free algorithm is identical to Algorithm~1 in the main paper.

For the with-intercept model with general $\bo\Theta$, entry-wise recovery guarantees for the denoised response matrix suggest that a theoretically justified cutoff can be derived under the new identifiability condition \citep{chen2021spectral}. We leave the derivation of such a cutoff for future work. In the simulations, we instead use Hierarchical Density-Based Spatial Clustering of Applications with Noise \citep[HDBSCAN;][]{campello2013density, campello2015hierarchical} to identify the all-zero row cluster. HDBSCAN estimates the number of clusters from the empirical density and performs well empirically in our experiments.

\begin{algorithm}[h!]
\caption{General $\bo\Theta$ CRYSTAL for the with-intercept model}
\label{alg: general theta with intercept}
\textbf{Input: }Data matrix $\mb R$, latent dimension $K$\;
\textbf{Output: }Latent feature estimate $\hat{\mb A}$, intercept estimate $\hat{\mb d}$, and item parameter estimate $\hat{\bo\Theta}$\;
Compute the top-$(K+1)$ singular values of $\mb R$ and denote them by $\sigma_1\ge\sigma_2\ge\cdots\ge\sigma_{K+1}$\;
\If{$\sigma_{K} - \sigma_{K+1} \leq \sigma_{ K}/2 $}{
        Set $K_0 = K+1$\;
    }
    \Else{
        Set $K_0 = K$\;
    }
Perform top-$(K+1)$ SVD of $\mb R$ and obtain $(\check{\mb U},\check{\bo\Lambda},\check{\mb V})$, and let $\check{\mb R} = \check{\mb U} \check{\bo\Lambda} \check{\mb V}^\top$\;
Compute $l_i = \|\check{\mb R}_{i,:}\|_2$ for $i\in[N]$\;
Perform HDBSCAN clustering on $\{l_i\}_{i=1}^N$, and let $\hat{S}_0$ be the cluster with the smallest mean\;
Let $\mb U = \check{\mb U}_{:,1:K_0}$, $\bo\Lambda = \check{\bo\Lambda}_{1:K_0,1:K_0}$, and $\mb V = \check{\mb V}_{:,1:K_0}$\;
$\mb U^{\sf{prune}} \coloneqq \mb U_{-\hat S_0,:} - \mb 1_{N- |\hat S_0|}  \cdot  \sum_{i\in \hat S_0}\mb U_{i,:} / |\hat S_0|$\;
    $\tilde{\mb U}^{\sf{prune}} = \diag\big((\mb U^{\sf{prune}})_{:,1}\big)^{-1}(\mb U^{\sf{prune}})_{:,2:K_0}$\;
    Apply SPA to the columns of $[\mathbf{1}_{N-|\hat S_0|},\tilde{\mb U}^{\sf{prune}}]^\top$ with target rank $K$ to obtain the pure-profile indices $\hat S$\;
    Latent feature estimation: $\tilde{\mb A} \coloneqq \mb U^{\sf{prune}} {\mb U^{\mathsf{prune}}_{\hat S,:}}^{\dagger}$\;
    Binarize $\tilde{\mb A}$ to obtain $\check{A}_{ij} = \mathbbm{1}(\tilde{A}_{ij} > 0.5)$. \\
    Let $\hat{\mb A}\in \{0,1\}^{N\times K}$ with $\hat{\mb A}_{[N]\setminus \hat S_0} = \check{\mb A}$, and $\hat{\mb A}_{\hat S_0}=\mb{0}_{|\hat S_0|\times K}$. \\
    We define $\hat{\mb A}^{\mathsf{app}}=[\mb 1_N\mid \hat{\mb A}]$.
    $\begin{pmatrix}\hat{\mb d}^{\top}\\ \hat{\bo\Theta}^{\top}\end{pmatrix} = (\hat{\mb A}^{\mathsf{app}})^{\dagger}\mb R$\;
\end{algorithm}

\subsection{Algorithms for nonlinear links}
\label{sec:nonlinear crystal}

For a monotone, invertible response function $g$ with range $(0,1)$, we adopt a double-SVD initialization motivated by \citet{zhang2020note}. The first SVD denoises the response matrix before application of the inverse link, and the second recovers the latent structure from the transformed matrix. We leave theoretical analysis for these algorithms for future work.

The procedures below use HDBSCAN on the reconstructed row norms to identify the zero-profile cluster when an intercept is present, as in the general-loading procedure of Section~\ref{sec: general loading algorithm}. The nonlinear intercept procedure uses $K$ singular coordinates for membership recovery and retains the rank-$(K+1)$ transformed reconstruction for zero-profile detection and joint coefficient estimation. In the implementation, HDBSCAN selects the non-noise cluster with the smallest mean row norm, and SPA operates on rows with a positive SCORE denominator exceeding the numerical tolerance. The other steps follow from the CRYSTAL framework described in the main text.

\begin{algorithm}[h!]
\caption{Nonlinear CRYSTAL for the without-intercept model}
\label{alg: nonlinear theta without intercept}
\textbf{Input: }Data matrix $\mb R$, latent dimension $K$, link function $g$, clipping level $\delta$\;
\textbf{Output: }Latent feature estimate $\hat{\mb A}$, loading estimate $\hat{\bo\Theta}$, and fitted response $\hat{\mb R}$\;
Perform SVD on $\mb R$ and keep
top-$r_1=\min\{N,J,\max\{K+1,\sum_\ell\mathbbm 1(\sigma_\ell(\mb R)>1.01\sqrt N)\}\}$ components to obtain $(\check{\mb U}, \check{\bo \Lambda}, \check{\mb V})$\;
Let $\check{\mb R}=\check{\mb U}\check{\bo \Lambda}\check{\mb V}^\top$ and set
\begin{equation*}
    \tilde{R}_{ij} = \left\{
    \begin{aligned}
        &1 - \delta, \text{ if } \check{R}_{ij} > 1 - \delta,\\
        &\check{R}_{ij}, \text{ if } \delta \leq \check{R}_{ij} \leq 1 -  \delta,\\
        &\delta, \text{ otherwise. }
    \end{aligned}
    \right.
\end{equation*}\\
Perform top-$K$ SVD on $\tilde{\mb L}=g^{-1}\{\tilde{\mb R}\}$ to obtain $(\mb U,\bo\Lambda,\mb V)$\;
Compute the SCORE-normalized matrix $\tilde{\mb U}=\diag(\mb U_{:,1})^{-1}\mb U_{:,2:K}$\;
Apply SPA to the columns of $[\mathbf{1}_N,\tilde{\mb U}]^\top$ with target rank $K$ to obtain the pure-profile indices $\hat S$\;
Latent feature estimation: $\tilde{\mb A}=\mb U\mb U_{\hat{S},:}^{\dagger}$\;
Binarize $\tilde{\mb A}$ to obtain $\hat{\mb A}$ with entries $\hat A_{ik}=\mathbbm 1\{\tilde A_{ik}\ge 0.5\}$\;
Estimate the loadings by $\hat{\bo\Theta}^\top=\hat{\mb A}^{\dagger}\mb U\bo\Lambda\mb V^\top$\;
Set $\hat{\mb R}=g(\hat{\mb A}\hat{\bo\Theta}^{\top})$, applying $g$ entrywise\;
\end{algorithm}

\begin{algorithm}[h!]
\caption{Nonlinear CRYSTAL for the with-intercept model}
\label{alg: nonlinear theta with intercept}
\textbf{Input: }Data matrix $\mb R$, latent dimension $K$, link function $g$, clipping level $\delta$\;
\textbf{Output: }Latent feature estimate $\hat{\mb A}$, intercept estimate $\hat{\mb d}$, loading estimate $\hat{\bo\Theta}$\;
Perform SVD on $\mb R$ and keep
top-$r_1=\min\{N,J,\max\{K+2,\sum_\ell\mathbbm 1(\sigma_\ell(\mb R)>1.01\sqrt N)\}\}$ components to obtain $(\tilde{\mb U}, \tilde{\bo \Lambda}, \tilde{\mb V})$\;
Let $\check{\mb R}=\tilde{\mb U}\tilde{\bo \Lambda}\tilde{\mb V}^\top$ and set
\begin{equation*}
    \tilde{R}_{ij} = \left\{
    \begin{aligned}
        &1 - \delta, \text{ if } \check{R}_{ij} > 1 - \delta,\\
        &\check{R}_{ij}, \text{ if } \delta \leq \check{R}_{ij} \leq 1 -  \delta,\\
        &\delta, \text{ otherwise. }
    \end{aligned}
    \right.
\end{equation*}\\

Perform top-$(K+1)$ SVD on $\tilde{\mb L}=g^{-1}\{\tilde{\mb R}\}$ to obtain $(\check{\mb U},\check{\bo\Lambda},\check{\mb V})$\;
Let $l_i=\|\check{\mb U}_{i,:}\check{\bo \Lambda} \check{\mb V}^\top\|_2$ for $i\in[N]$\;
Perform HDBSCAN clustering on $\{l_i\}_{i=1}^N$, and let $\hat{S}_0$ be the cluster with the smallest mean\;
Set $K_0=K$ for membership recovery, and let $\mb U=\check{\mb U}_{:,1:K_0}$\;
$\mb U^{\sf{prune}} \coloneqq \mb U_{-\hat S_0,:} - \mb 1_{N- |\hat S_0|}  \cdot  \sum_{i\in \hat S_0}\mb U_{i,:} / |\hat S_0|$\;
    $\tilde{\mb U}^{\sf{prune}} = \diag\big((\mb U^{\sf{prune}})_{:,1}\big)^{-1}(\mb U^{\sf{prune}})_{:,2:K_0}$\;
    Apply SPA to the columns of $[\mathbf{1}_{N-|\hat S_0|},\tilde{\mb U}^{\sf{prune}}]^\top$ with target rank $K$ to obtain the pure-profile indices $\hat S$\;
    Latent feature estimation: $\tilde{\mb A} \coloneqq \mb U^{\sf{prune}} {\mb U^{\mathsf{prune}}_{\hat S,:}}^{\dagger}$\;
    Binarize $\tilde{\mb A}$ to obtain $\check{A}_{ij} = \mathbbm{1}(\tilde{A}_{ij} > 0.5)$. \\
    Let $\hat{\mb A}\in \{0,1\}^{N\times K}$ with $\hat{\mb A}_{[N]\setminus \hat S_0} = \check{\mb A}$, and $\hat{\mb A}_{\hat S_0}=\mb{0}_{|\hat S_0|\times K}$. \\
    Define $\hat{\mb A}^{\mathsf{app}}=[\mb 1_N\mid \hat{\mb A}]$.
    $\begin{pmatrix}\hat{\mb d}^{\top}\\ \hat{\bo\Theta}^{\top}\end{pmatrix} \coloneqq (\hat{\mb A}^{\mathsf{app}})^{\dagger}\check{\mb U}\check{\bo \Lambda} \check{\mb V}^\top$\;
\end{algorithm}

\FloatBarrier
\section{Simulations for General Loadings and Nonlinear Links}
\label{sec: extension simulations}

\subsection{Linear models with general loadings}
\label{sec: general theta simulation design}

We generate data according to
\begin{equation*}
R_{ij}\mid \mb A,\bo\Theta,\mb d
\sim N\!\left(d_j+\mb A_{i,:}\bo\Theta_{j,:}^{\top},1\right),
\qquad i\in[N],\ j\in[J].
\end{equation*}
In the without-intercept model, $d_j=0$ for every $j\in[J]$; in the with-intercept model, the entries are generated independently as $d_j\sim\mathcal N(0,1)$. In both regimes, the entries $\theta_{jk}$ are independently drawn from $N(0,3^2)$. In the with-intercept model, for each column $k\in[K]$ satisfying $\mb d^{*\top}\bo\theta_k^*<0$, we reverse the sign of $\bo\theta_k^*$ to enforce the identifying condition $\mb d^{*\top}\bo\theta_k^*>0$. The matrix $\mb A\in\{0,\allowbreak 1\}^{N\times K}$ contains two exact copies of $\mb I_K$. All remaining entries are initially generated independently from $\mathrm{Bernoulli}(0.45)$. In the without-intercept model, all-zero rows are replaced by randomly generated overlapping profiles. In the with-intercept model, $\lfloor0.12N+0.5\rfloor$ rows are fixed at zero, and any additional all-zero rows arising from the remaining draws are retained.

We examine increasing matrix and latent dimensions, using 100 independent replications per configuration. For increasing matrix dimension, we fix $K=15$ and vary $N=J\in\{500,\allowbreak 1000,\allowbreak 2000,\allowbreak 5000\}$. For increasing latent dimension, we fix $N=J=1000$ and vary $K\in\{10,\allowbreak 20,\allowbreak 30\}$.

\begin{figure}[h!]
    \centering
    \includegraphics[width=\linewidth]{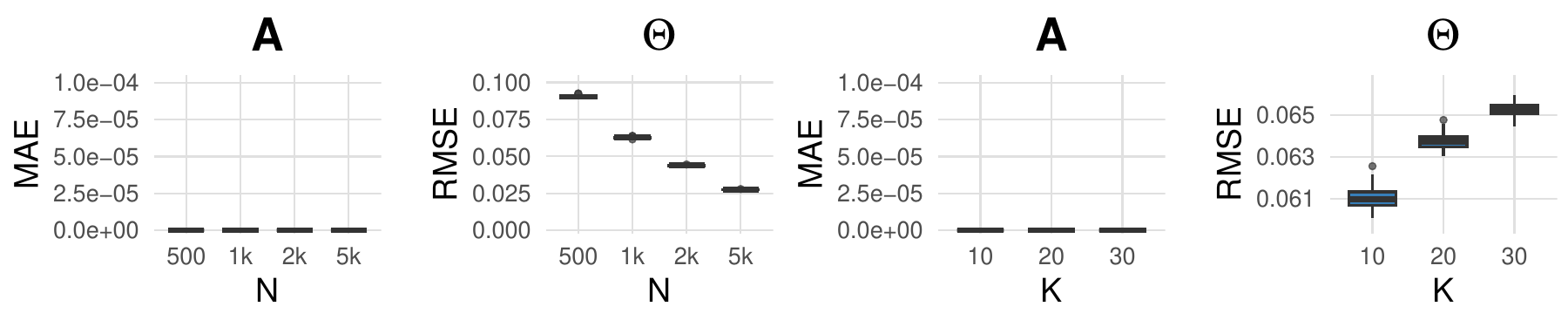}
    \caption{Estimation errors for the general linear-$\bo\Theta$ without-intercept model. The first two panels fix $K=15$ and vary $N=J\in\{500,\allowbreak 1000,\allowbreak 2000,\allowbreak 5000\}$; the last two panels fix $N=J=1000$ and vary $K\in\{10,\allowbreak 20,\allowbreak 30\}$. Within each pair, the panels report the mean absolute error for $\mb A$ and the root mean squared error for $\bo\Theta$.}
    \label{fig:linear general theta no intercept errors}
\end{figure}

\begin{figure}[h!]
    \centering
    \includegraphics[width=0.9\linewidth]{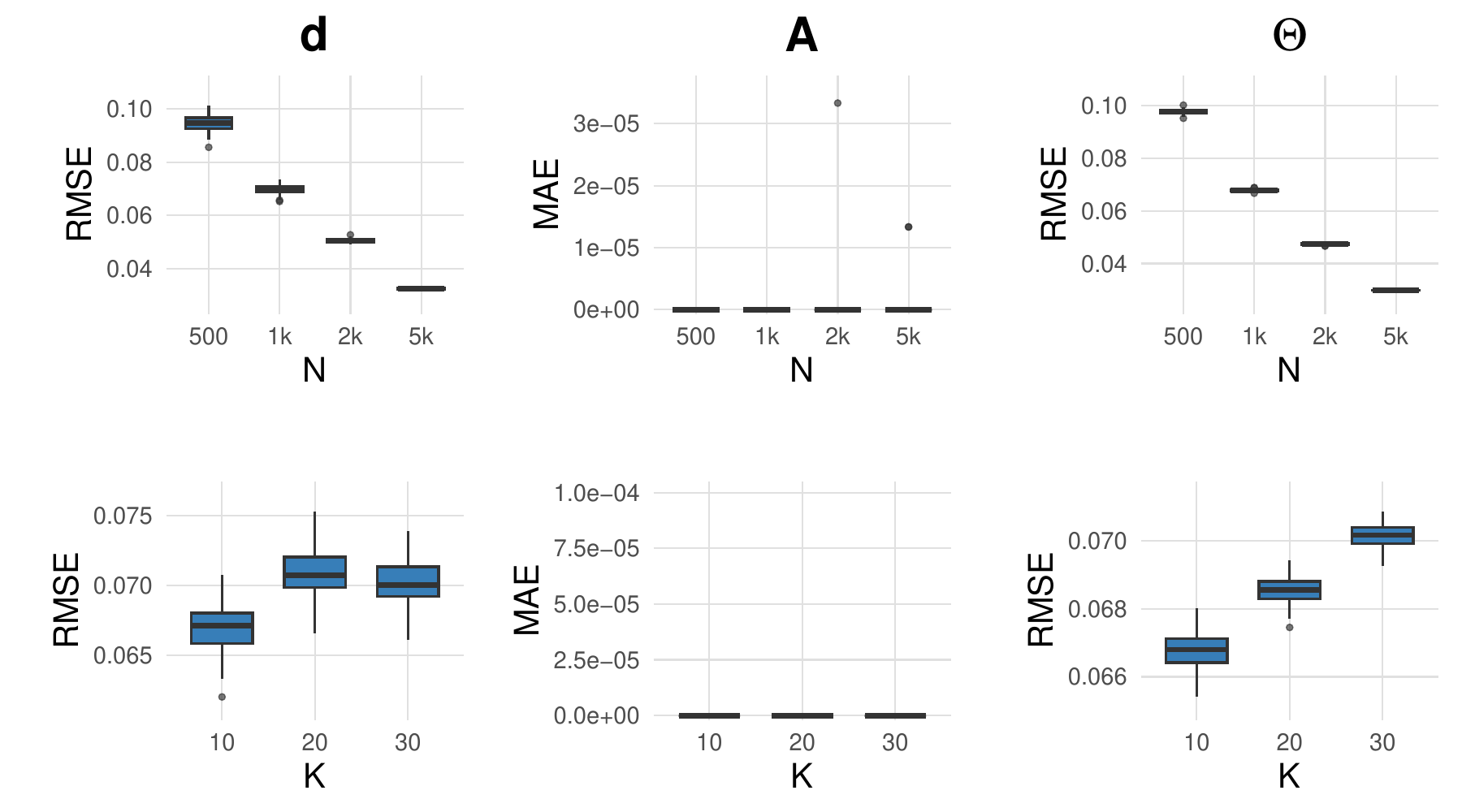}
    \caption{Estimation errors for the general linear-$\bo\Theta$ with-intercept model. The top row fixes $K=15$ and varies $N=J\in\{500,\allowbreak 1000,\allowbreak 2000,\allowbreak 5000\}$; the bottom row fixes $N=J=1000$ and varies $K\in\{10,\allowbreak 20,\allowbreak 30\}$. Columns report the root mean squared error for $\mb d$, the mean absolute error for $\mb A$, and the root mean squared error for $\bo\Theta$.}
    \label{fig:linear general theta with intercept errors}
\end{figure}

Figures~\ref{fig:linear general theta no intercept errors} and~\ref{fig:linear general theta with intercept errors} show the estimation-error boxplots. For the without-intercept model, the first two panels vary $N=J$ with $K=15$ fixed, while the last two vary $K$ with $N=J=1000$ fixed. For the with-intercept model, the top and bottom rows vary $N=J$ and $K$, respectively. The panels report the entrywise error for $\mb A$ and the root mean squared errors for $\mb d$ (when present) and $\bo\Theta$.

Estimation error decreases with matrix dimension for all estimated parameters. As $K$ increases, $\mb A$ remains exactly recovered in this simulation, whereas the error for $\bo\Theta$ increases because the number of loading parameters grows while the sample size remains fixed. These results indicate that CRYSTAL accurately recovers the overlapping clustering matrix and estimates the item parameters under the general linear model.

\subsection{Nonlinear models}
\label{sec: nonlinear simulation design}

We consider conditionally independent Bernoulli observations under a logistic link:
\begin{equation*}
R_{ij}\mid \mb A,\bo\Theta,\mb d
\sim \mathrm{Bernoulli}\!\left[
\operatorname{logit}^{-1}\!\left\{d_j+\mb A_{i,:}\bo\Theta_{j,:}^{\top}\right\}
\right],
\qquad i\in[N],\ j\in[J],
\end{equation*}
where $d_j=0$ in the without-intercept model. We construct $\mb Q\in\{0,\allowbreak 1\}^{J\times K}$ to encode the sparsity pattern of $\bo\Theta$, with $\theta_{jk}=0$ whenever $q_{jk}=0$. The first $3/4$ of the rows of $\mb Q$ contain one active entry, the next $1/8$ contain two, and the remaining $1/8$ contain three; the active coordinates cycle across columns to form diagonal bands. In the without-intercept model, each active entry is drawn as $\theta_{jk}\stackrel{\mathrm{iid}}{\sim}N(0,3^2)$; in the with-intercept model, $\theta_{jk}\stackrel{\mathrm{iid}}{\sim}N(1,2^2)$. In the with-intercept model, we draw $d_j\stackrel{\mathrm{iid}}{\sim}N(0,0.5^2)$ and reverse the sign of any column of $\bo\Theta$ having a negative inner product with $\mb d$, thereby enforcing $\mb d^\top\bo\theta_k>0$. For the without-intercept model, $\mb A$ contains two copies of the identity matrix. The remaining entries are generated independently from $\mathrm{Bernoulli}(0.45)$, and all-zero rows are replaced by randomly generated overlapping profiles. For the with-intercept model, $\mb A$ contains 10 copies of the identity matrix, $\lfloor0.12N+0.5\rfloor$ rows are set to zero, and any additional all-zero rows arising from the Bernoulli draws are retained.

\begin{figure}[h!]
    \centering
    \includegraphics[width=0.6\linewidth]{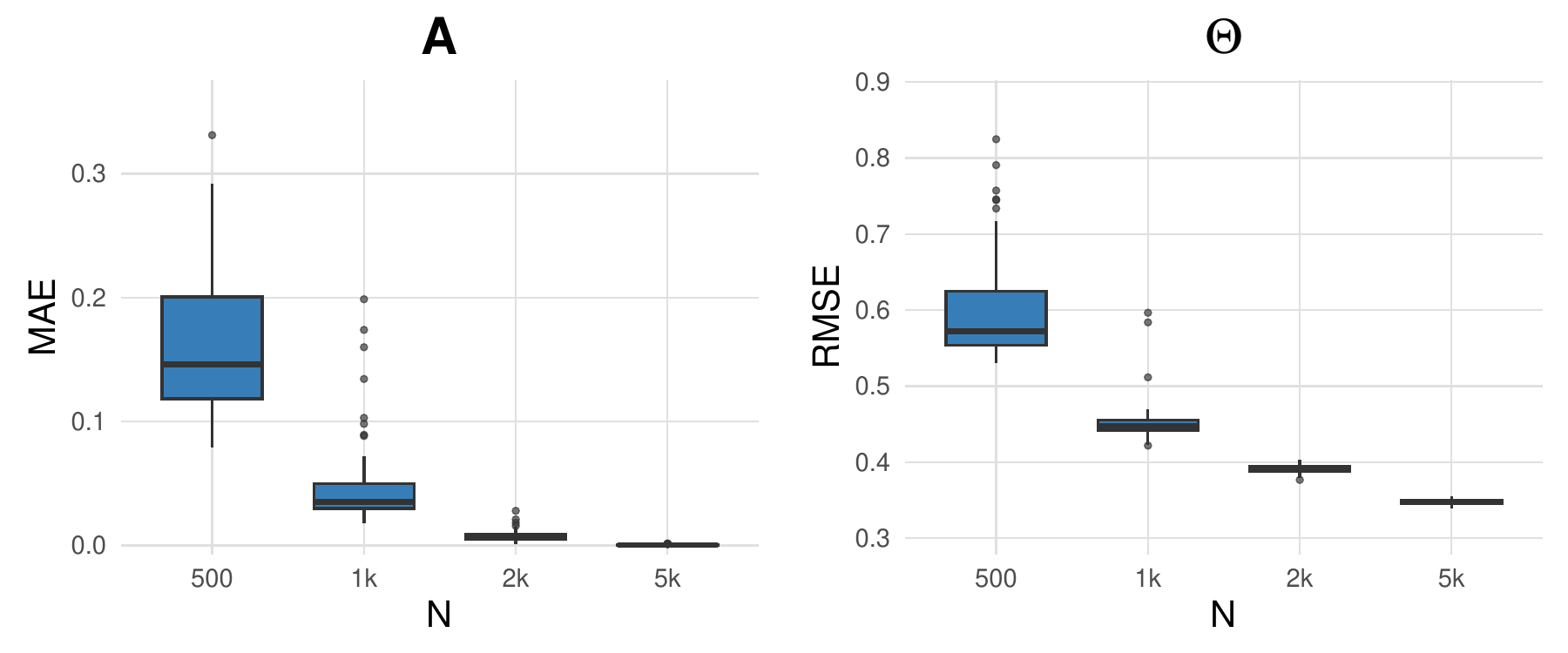}
    \caption{Estimation errors of nonlinear CRYSTAL under the without-intercept model, based on 100 replications. The panels report the mean absolute error for $\mb A$ and the root mean squared error for $\bo\Theta$, with $K=15$ and $N=J\in\{500,\allowbreak 1000,\allowbreak 2000,\allowbreak 5000\}$.}
    \label{fig:nonlinear general theta no intercept errors}
\end{figure}

\begin{figure}[h!]
    \centering
    \includegraphics[width=0.9\linewidth]{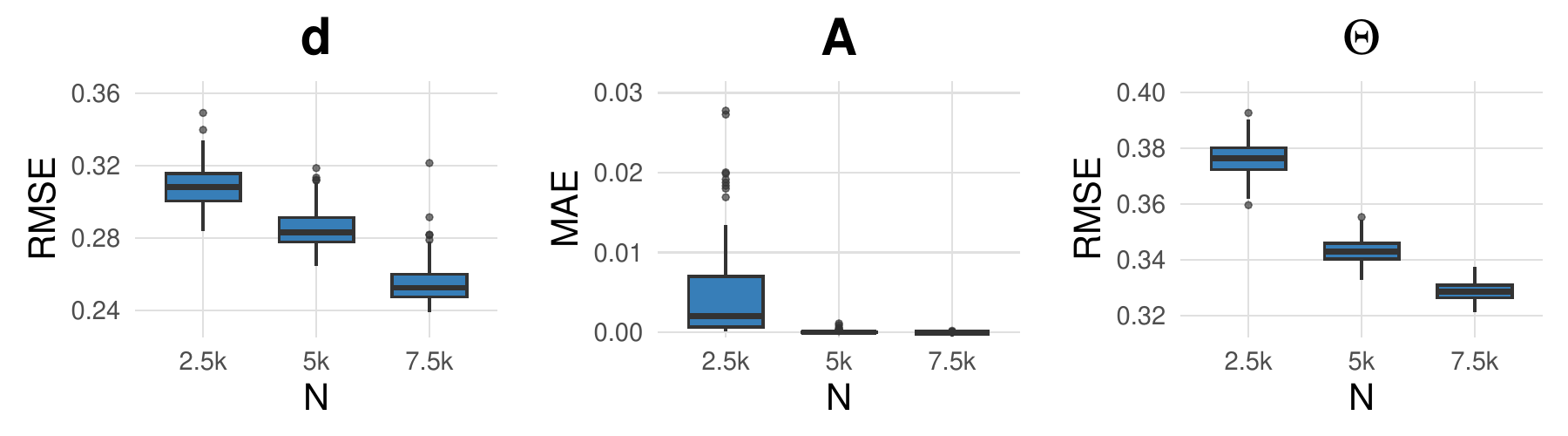}
    \caption{Estimation errors of nonlinear CRYSTAL under the with-intercept model, based on 100 replications. The panels report the root mean squared error for $\mb d$, the mean absolute error for $\mb A$, and the root mean squared error for $\bo\Theta$, with $K=10$ and $N=J\in\{2500,\allowbreak 5000,\allowbreak 7500\}$.}
    \label{fig:nonlinear general theta with intercept errors}
\end{figure}

We hold $K$ fixed and increase the response-matrix dimensions. For the without-intercept model, we set $K=15$ and vary $N=J\in\{500,\allowbreak 1000,\allowbreak 2000,\allowbreak 5000\}$. For the with-intercept model, we set $K=10$ and vary $N=J\in\{2500,\allowbreak 5000,\allowbreak 7500\}$. Each configuration is independently replicated 100 times. Figures~\ref{fig:nonlinear general theta no intercept errors} and~\ref{fig:nonlinear general theta with intercept errors} report the corresponding estimation errors. As the sample size increases, estimation errors decrease for all parameters. These results indicate that CRYSTAL can recover the parameters under the nonlinear link in these settings.

\section{Robustness Against Misspecification}
\label{sec: robustness simulations}

This section examines the robustness of CRYSTAL to interaction misspecification and blockwise local dependence. The first study introduces interactions among latent attributes into the Bernoulli mean structure and evaluates recovery of the overlapping clustering matrix, followed by estimation of the main and interaction effects. This simulation is motivated by the Generalized Deterministic Inputs, Noisy “And” gate model \citep[GDINA;][]{Ma2020GDINA}, which is widely used in cognitive diagnosis. In GDINA, interaction effects are greatly valued, and we show in the following simulation that following the CRYSTAL framework, interaction effects can be well-recovered. The second study introduces blockwise dependence among responses to examine performance when the conditional independence assumption is violated. Both studies consider the with-intercept and without-intercept models and examine estimation errors as the matrix dimensions and the number of latent attributes vary.

\subsection{Interaction misspecification}
\label{sec: misspecified interaction simulation}
Interactions among latent attributes are commonly used in GDINA models to represent conjunctive relationships. Although the inner-product structure is essential to our spectral method, the additional experiments show that CRYSTAL is robust to interaction misspecification. We consider two series of Bernoulli simulations based on the identity-link, multi-parameter GDINA formulation inspired by Example~3 of \citet{gu2023joint}.

Given $\mathbf A$ and $\mathbf Q$ (sparsity pattern of $\bo \Theta$), the responses are conditionally independent with $R_{ij}\sim\mathrm{Bernoulli}(p_{ij})$. Writing
$\mathcal K_j=\{k:q_{jk}=1\}$, we generate
\begin{equation*}
\begin{alignedat}{2}
&p_{ij}
= \mu_{j,\emptyset}
   + \sum_{\emptyset \ne S \subseteq \mathcal K_j}
     \mu_{j,S}\prod_{k\in S} a_{ik},
\qquad
\mu_{j,\emptyset}
= b,\\
&\sum_{S\subseteq\mathcal K_j}\mu_{j,S}
= 0.8,
\qquad
\mu_{j,S}
= \frac{0.8-b}{2^{|\mathcal K_j|}-1},
\quad \emptyset \ne S\subseteq\mathcal K_j.
\end{alignedat}
\end{equation*}
This construction includes all main and interaction effects among the attributes required by
item $j$.

After recovering the overlapping clustering matrix, we replace the additive loading regression in the
original CRYSTAL procedure with a joint regression containing main and interaction effects. Algorithms~\ref{alg:interaction-effect-estimation-no-intercept} and~\ref{alg:interaction-effect-estimation-with-intercept} give the general estimation steps. In particular, the interaction design is constructed from
$\widehat{\mathbf A}$ rather than the unknown $\mathbf A$. In the simulation, due to the exponential number of interaction terms, we restrict the regression to include only main effects and interactions up to order three. This matches the maximum interaction order in the data-generating design.

\begin{algorithm}[h!]
\small
\SetAlgoNlRelativeSize{-1}
  \caption{Main and interaction effect estimation for the without-intercept model}
  \label{alg:interaction-effect-estimation-no-intercept}

  \textbf{Input: }Response matrix $\mathbf R\in\mathbb R^{N\times J}$, latent dimension $K$\;

    \textbf{Output: } $\widehat{\boldsymbol\Theta}\in\mathbb R^{J\times (2^K-1)}$\;

  Apply Algorithm 1 in the main paper to obtain
  $\hat{\mathbf A}\in\{0,\allowbreak 1\}^{N\times K}$\;

  Define the set of main and interaction effects $
    \mathcal S_K
    =
    \{S\subseteq[K]:1\leq |S|\leq K\}$\;

  Construct $\widehat{\mathbf X}\in\mathbb R^{N\times (2^K-1)}$ with one column for every
  $S\in\mathcal S_K$ and
  $
    \widehat X_{i,S}
    =
    \prod_{k\in S}\widehat a_{ik};
  $

  Let $\widehat{\mathbf \Theta}^\top=\widehat{\mathbf X}^{\dagger}\mathbf R;$
\end{algorithm}

\begin{algorithm}[h!]
\small
\SetAlgoNlRelativeSize{-1}
  \caption{Main and interaction effect estimation for the with-intercept model}
  \label{alg:interaction-effect-estimation-with-intercept}

  \textbf{Input: }Response matrix $\mathbf R\in\mathbb R^{N\times J}$, latent dimension $K$\;

\textbf{Output: }$\widehat{\mathbf d}\in \mathbb{R}^J $,
  $\widehat{\boldsymbol\Theta}\in\mathbb R^{J\times (2^K-1)}$\;

  Apply Algorithm 2 in the main paper to obtain
  $\widehat{\mathbf A}\in\{0,\allowbreak 1\}^{N\times K}$\;

  Define the set of main and interaction effects $\mathcal S_K = \{S\subseteq[K]:1\leq |S|\leq K\}$\;

  Construct $\widehat{\mathbf X}\in\mathbb R^{N\times (2^K-1)}$ with one column for every
  $S\in\mathcal S_K$ and $\widehat X_{i,S} = \prod_{k\in S}\widehat a_{ik}$\;

Set $\widehat{\mathbf Z} = [\mathbf 1_N\mid\widehat{\mathbf X}]$ and $\begin{pmatrix}\hat{\mathbf d}^{\top}\\ \hat{\boldsymbol \Theta}^{\top}\end{pmatrix} = (\hat{\mathbf Z})^{\dagger}\mathbf R$.
\end{algorithm}

The matrix $\mathbf A$ contains two enforced copies of the identity matrix in both regimes. In the
without-intercept model, the remaining entries are generated independently from
$\mathrm{Bernoulli}(0.5)$, and each all-zero profile is replaced by a uniformly selected pure
profile. In the with-intercept model, we additionally retain
$\lceil N/\{2(K+1)\}\rceil$ all-zero profiles, together with any all-zero profiles generated in
the random part. We construct $\mathbf Q$ so that $J/2$ items load on one attribute, $J/4$ load
on two attributes, and $J/4$ load on three attributes. The loading patterns cycle through
consecutive attributes. We set $b=0$ under the without-intercept model and $b=0.1$ under the with-intercept model, so the
full-mastery probability is $0.8$ for every item. The fitted regression includes interactions only
through order three, matching the maximum item complexity in the data-generating design. We
treat this maximum interaction order as known to avoid the exponential number of terms in a
fully saturated model.

We consider two simulation series. The first fixes $K=5$ and varies
$N=J\in\{200,\allowbreak 500,\allowbreak 1000,\allowbreak 2000\}$ for the without-intercept model and
$N=J\in\{500,\allowbreak 1000,\allowbreak 2000,\allowbreak 5000\}$ for the with-intercept model. The second fixes $N=J=1000$
and varies $K\in\{3,\allowbreak 5,\allowbreak 8,\allowbreak 10\}$ in both regimes. Each configuration is independently replicated
100 times.

\begin{figure}[h!]
  \centering
  \includegraphics[width=\linewidth]{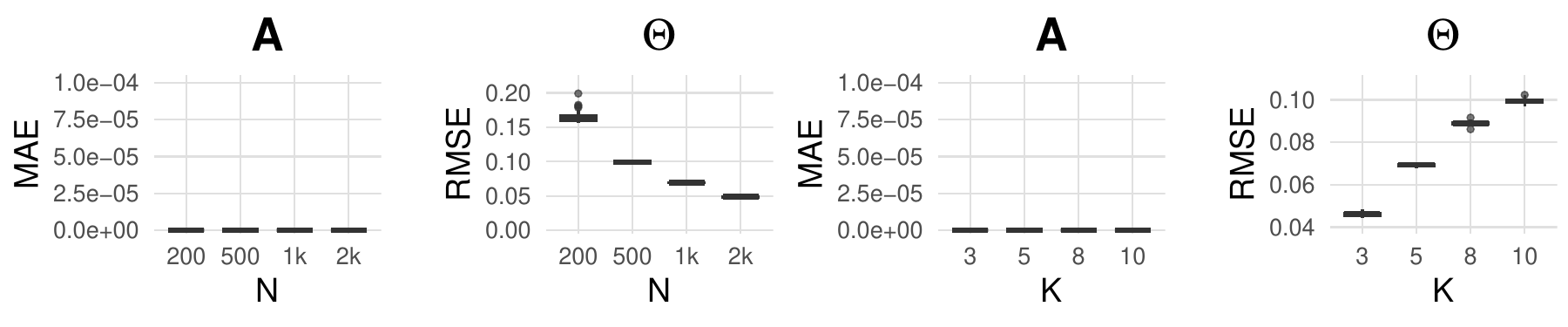}
  \caption{Estimation errors for the without-intercept model under interaction misspecification, based on 100 replications. The first two panels fix $K=5$ and vary $N=J\in\{200,\allowbreak 500,\allowbreak 1000,\allowbreak 2000\}$; the last two panels fix $N=J=1000$ and vary $K\in\{3,\allowbreak 5,\allowbreak 8,\allowbreak 10\}$. Within each pair, the panels report the mean absolute error for $\mb A$ and the root mean squared error for $\bo\Theta$.}
  \label{fig:interaction-no-intercept}
\end{figure}

\begin{figure}[h!]
  \centering
  \includegraphics[width=0.8\linewidth]{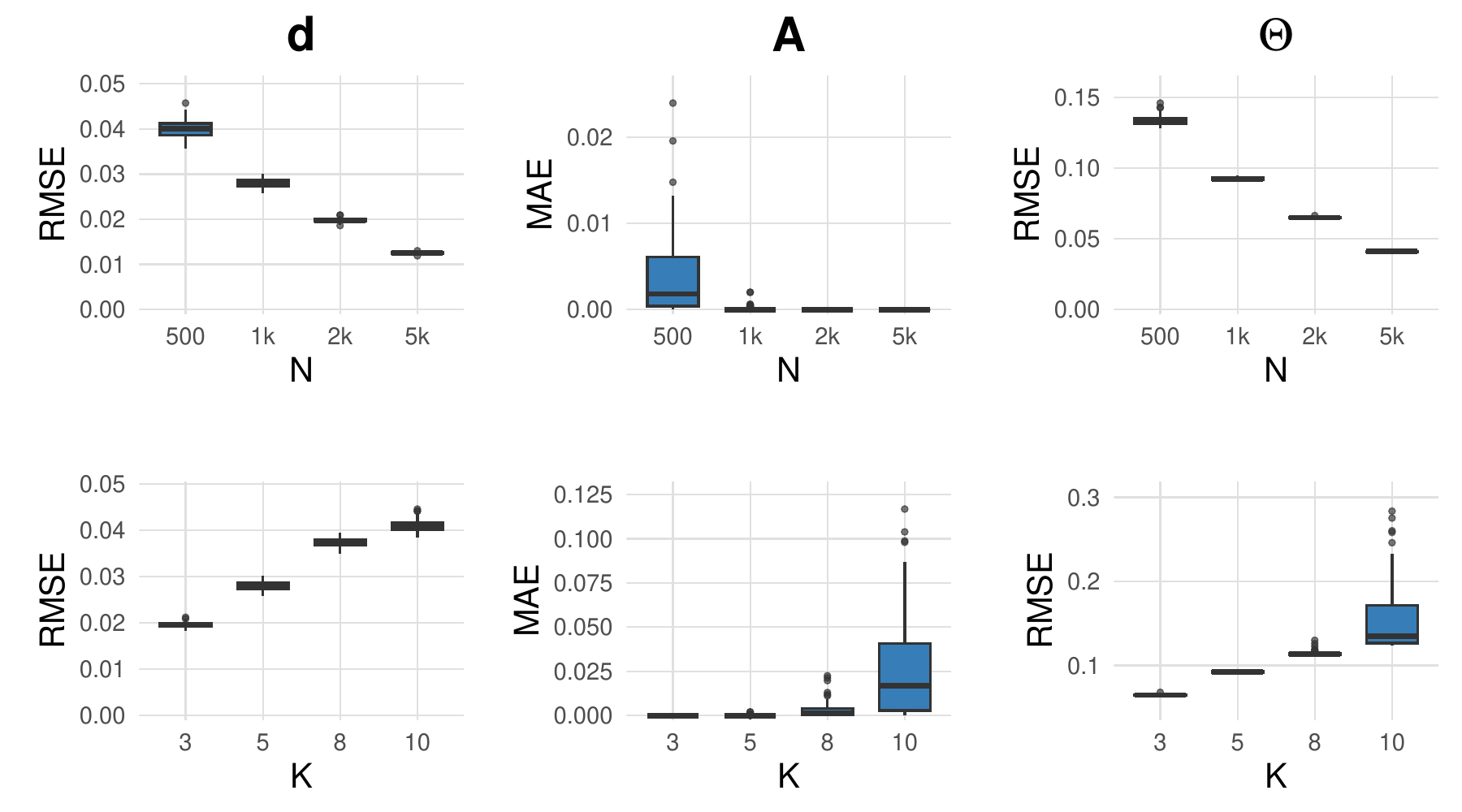}
  \caption{Estimation errors for the with-intercept model under interaction misspecification, based on 100 replications. The top row fixes $K=5$ and varies $N=J\in\{500,\allowbreak 1000,\allowbreak 2000,\allowbreak 5000\}$; the bottom row fixes $N=J=1000$ and varies $K\in\{3,\allowbreak 5,\allowbreak 8,\allowbreak 10\}$. Columns report the root mean squared error for $\mb d$, the mean absolute error for $\mb A$, and the root mean squared error for $\bo\Theta$.}
  \label{fig:interaction-with-intercept}
  \label{fig:interaction_misspecification_with_intercept}
\end{figure}

{
Figures~\ref{fig:interaction-no-intercept} and~\ref{fig:interaction-with-intercept} present the results. When $K$ is held fixed, estimation errors generally decrease as $N$ and $J$ increase. With $N=J=1000$ fixed, the membership-error boxplots remain at zero across the tested latent dimensions in the intercept-free model. In the model with an intercept, membership-estimation error increases at larger $K$, particularly at $K=10$. Loading-estimation error increases with $K$ in both models, and intercept-estimation error also increases in the intercept model. Nevertheless, latent-feature recovery remains accurate across these experiments: even at $K=10$, the median membership MAE in the intercept model is approximately $0.02$. The increased estimation difficulty at larger $K$ is consistent with the growing complexity of the latent profiles and the larger number of regression coefficients estimated from the same sample size. Overall, these experiments provide encouraging evidence that CRYSTAL can recover the overlapping latent structure despite interaction misspecification and support parameter estimation through the subsequent regression incorporating interaction terms.
}

\subsection{Blockwise local dependence}
\label{sec: local dependence simulation}
The with-intercept results in this subsection use the response-centering, nonnegative clipping, and second-SVD variant described in Section~\ref{sec: intercept implementation variants}, followed by joint least squares and loading sparsification. This study assesses membership recovery and coefficient estimation when the responses exhibit local dependence.

We conduct simulations to evaluate CRYSTAL under blockwise local dependence, following a design similar to that of \citet{chen2024generalized}. We consider Bernoulli responses for both the with-intercept and without-intercept models. To generate dependence with block size $M$, we first draw $\boldsymbol{\eta}_i\sim N(\mathbf{0},\boldsymbol{\Sigma})$. Here, $\boldsymbol{\Sigma}$ is block diagonal with $J/M$ copies of an $M\times M$ matrix $\boldsymbol{\Sigma}_0$, where $\boldsymbol{\Sigma}_{0,ij}=\rho^{|i-j|}$. For each $(i,j)$, define
\[
p_{ij}=d_j+\mathbf A_{i,:}\boldsymbol{\Theta}_{j,:}^{\top},
\qquad
R_{ij}=\mathbbm{1}\{\eta_{ij}<\Phi^{-1}(p_{ij})\},
\]
where $\Phi$ is the standard normal distribution function. We set $M=10$ and $\rho=0.5$, representing moderately sized dependence blocks with local correlation.

For the without-intercept model, set $d_j=0$ for all $j$; $\mathbf A$ contains five copies of the identity matrix, and the remaining entries are generated independently from $\mathrm{Bernoulli}(0.5)$. Each all-zero profile is replaced by a randomly selected pure profile. The $\mathbf Q$-matrix, which determines the sparsity pattern of $\boldsymbol{\Theta}$, contains $J/2$ rows loading on one factor, $J/4$ rows loading on two factors, and $J/4$ rows loading on three factors. Within each row, a total loading of $0.8$ is divided equally among the active entries. For the with-intercept model, $\mathbf A$ contains $\lceil N/[2(K+1)]\rceil$ prescribed all-zero profiles and five copies of the identity matrix. Its remaining entries are generated independently from $\mathrm{Bernoulli}(0.5)$; any accidental all-zero row in this random portion is replaced by a uniformly selected pure profile. The matrices $\mathbf Q$ and $\boldsymbol{\Theta}$ follow the same design as in the without-intercept model, and the intercept vector is a random permutation of $J$ equally spaced values from $0.05$ to $0.15$. Thus, every replication has $\min_j d_j=0.05$, $\frac{1}{J}\sum_{j=1}^Jd_j=0.10$, and $\max_j d_j=0.15$. Since each row of $\boldsymbol{\Theta}$ sums to $0.8$, the Bernoulli probabilities satisfy $0.05\leq p_{ij}\leq 0.95$.

For the without-intercept model, we conduct two sets of experiments. The first fixes $K=20$ and varies $N=J$ over $\{500,\allowbreak 1000,\allowbreak 1500,\allowbreak 2000\}$. The second fixes $N=J=1000$ and varies $K$ over $\{20,\allowbreak 25,\allowbreak 30\}$. For the with-intercept model, the first experiment fixes $K=12$ and varies $N=J$ over $\{1000,\allowbreak 1500,\allowbreak 2000,\allowbreak 4000\}$. The second fixes $N=J=1500$ and varies $K$ over $\{10,\allowbreak 12,\allowbreak 15\}$.

\begin{figure}[h!]
  \centering
  \includegraphics[width=\linewidth]{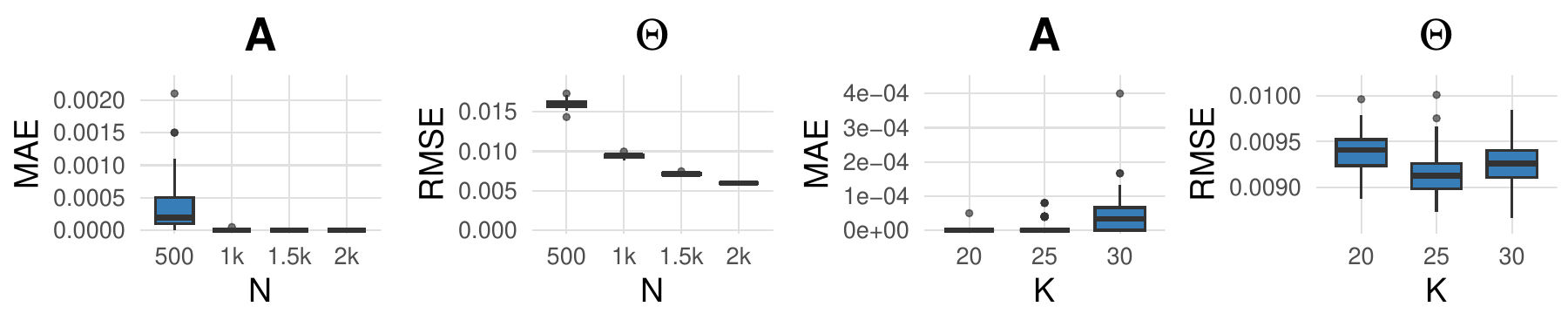}
  \caption{Estimation errors for the without-intercept model under blockwise local dependence. The first two panels fix $K=20$ and vary $N=J\in\{500,\allowbreak 1000,\allowbreak 1500,\allowbreak 2000\}$; the last two panels fix $N=J=1000$ and vary $K\in\{20,\allowbreak 25,\allowbreak 30\}$.}
  \label{fig:block_dependent_no_intercept}
\end{figure}

\begin{figure}[h!]
  \centering
  \includegraphics[width=0.8\linewidth]{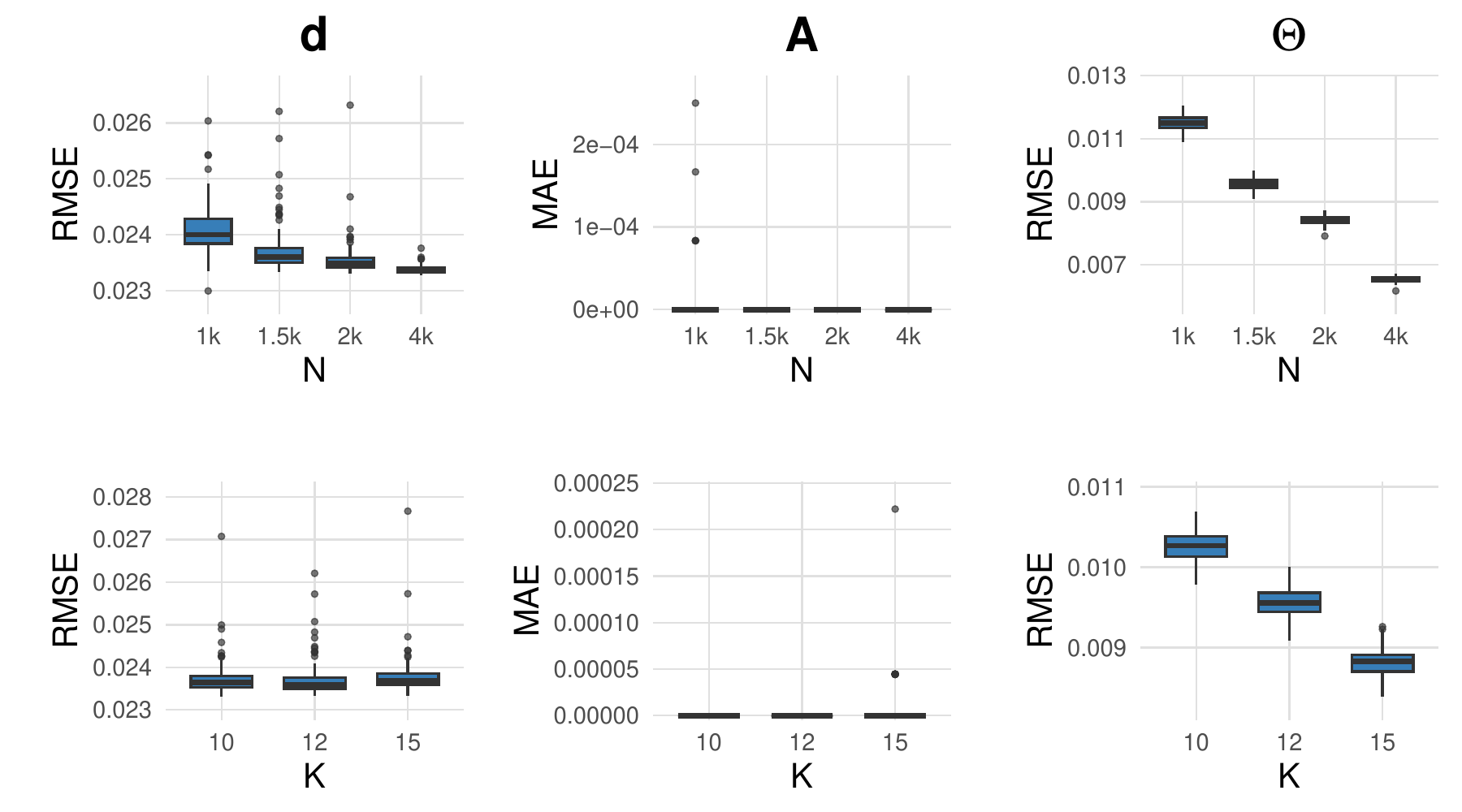}
  \caption{Estimation errors for the with-intercept model under blockwise local dependence. The top row fixes $K=12$ and varies $N=J\in\{1000,\allowbreak 1500,\allowbreak 2000,\allowbreak 4000\}$; the bottom row fixes $N=J=1500$ and varies $K\in\{10,\allowbreak 12,\allowbreak 15\}$.}
  \label{fig:block_dependent_with_intercept}
\end{figure}

Figures~\ref{fig:block_dependent_no_intercept} and~\ref{fig:block_dependent_with_intercept} summarize the results. As $N$ and $J$ increase, the estimation errors of all parameters decrease. As $K$ increases, the estimation error of $\mb d$ remains similar, whereas the estimation error of $\mb A$ increases. This increase occurs because the number of possible overlapping profiles grows, making the more complex binary structure harder to recover when $N$ and $J$ are fixed. In contrast, the entrywise estimation error of $\bo\Theta$ decreases as $K$ increases. Under the fixed $\mb Q$-matrix design, each item loads on at most three attributes. Thus, the number of non-zero entries in $\bo\Theta$ remains constant with respect to $K$. The growing fraction of zero entries lowers the error averaged over all entries.

\section{Weaker Signals and Correlated Loadings}
\label{sec: signal and loading simulations}

This section evaluates CRYSTAL under weaker signals using two Poisson simulation studies. The first study reduces the loading magnitudes in the without-intercept model to examine how signal strength affects recovery of the overlapping clustering matrix and estimation of the item parameters. The second study uses dense, correlated loadings in both the with-intercept and without-intercept models to assess performance when the loading vectors are less well separated. This results in a larger condition number for the item parameter matrix, and lead to weaker signal.

\subsection{Weaker signals}
\label{sec: weaker signals}
To characterize the signal required by CRYSTAL, we conduct a Poisson simulation under the without-intercept model across several signal levels. We generate each $\theta_{jk}$ independently from $\mathrm{Exp}(1)/s$, with $s\in\{1,\allowbreak 2,\allowbreak 5,\allowbreak 10\}$. Because $\mathbf R^{*}_{i,:}=\sum_k a_{ik}\boldsymbol{\theta}_k$, larger values of $s$ produce weaker signals. The matrix $\mathbf A$ contains two copies of the identity matrix, and its remaining entries are generated independently from $\mathrm{Bernoulli}(0.5)$. Each all-zero row is replaced by a uniformly selected standard basis vector. We conduct 100 independent replications with $K=15$ and $N=J=1000$. We calculate the relative RMSE of $\boldsymbol{\Theta}$ as
\begin{equation*}
  \text{RelativeRMSE}(\hat{\boldsymbol{\Theta}}) = \frac{\|\hat{\boldsymbol{\Theta}}-\boldsymbol{\Theta}^*\|_F}{\|\boldsymbol{\Theta}^*\|_F}.
\end{equation*}

\begin{figure}[h!]
  \centering
  \includegraphics[width=0.6\linewidth]{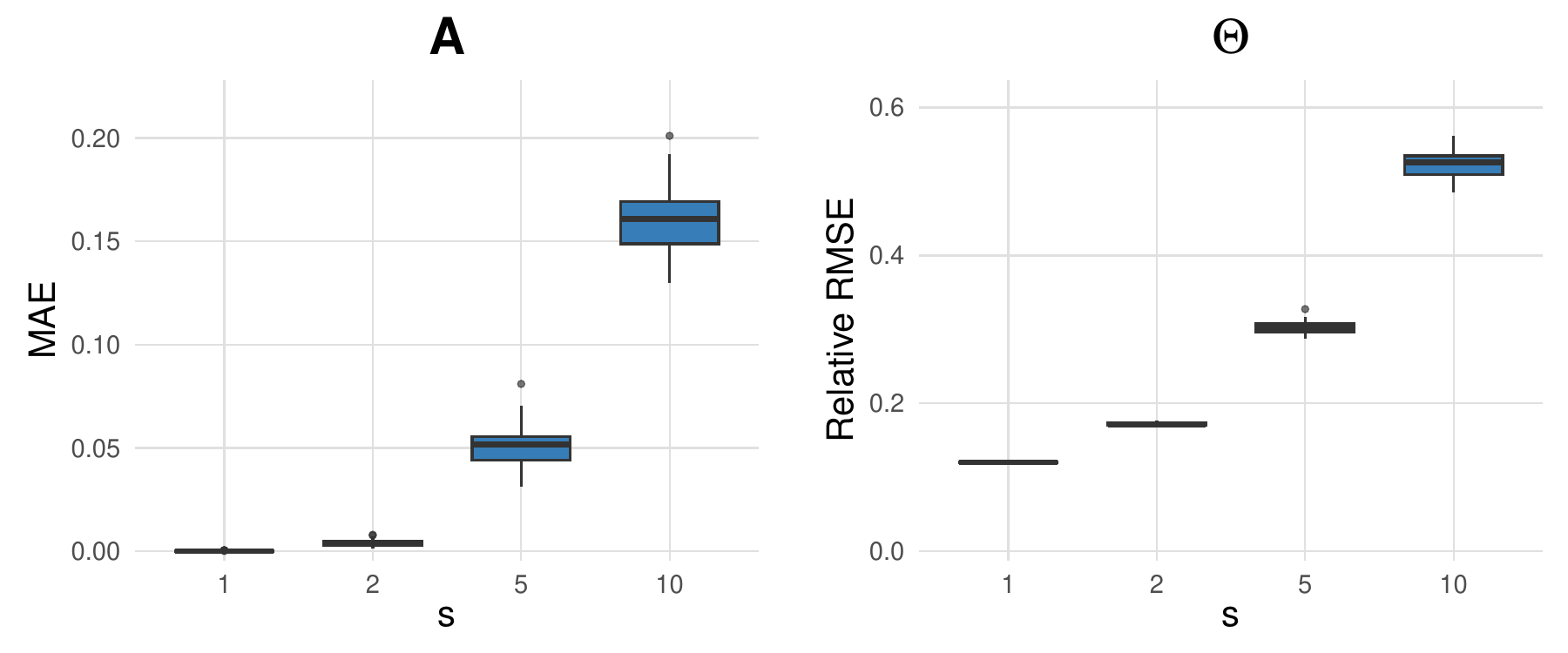}
  \caption{Estimation errors for the without-intercept Poisson model at different signal strengths, with $K=15$ and $N=J=1000$.}
  \label{fig:signal_strength}
\end{figure}

Figure~\ref{fig:signal_strength} summarizes the results.
CRYSTAL continues to recover the latent structure at relatively weak signal levels, although its performance deteriorates as the signal decreases. As the signal strength decreases, the relative estimation error of $\boldsymbol{\Theta}$ increases, but remains controlled.

\subsection{Correlated loadings}
\label{sec: correlated loadings}
We conduct a Poisson simulation for both the with-intercept and without-intercept models, using a dense loading matrix with substantial correlation among its columns. The loading vectors are deliberately similar and not well separated, which produces a large condition number for $\bo\Theta$. Specifically, we generate
$\theta_{jk}=\sqrt{\rho}z_j+\sqrt{1-\rho}x_{jk}$, where $z_j$ and $x_{jk}$ are independent $\mathrm{Exp}(1)$ variables. Under this construction, $\mathrm{corr}(\boldsymbol\theta_k,\boldsymbol\theta_l)=\rho$ for every $k\ne l$. We set $\rho=0.3$ to represent moderate correlation among the item parameters. In the without-intercept model, $\mathbf A$ contains five copies of the identity matrix, and the remaining entries are generated independently from $\mathrm{Bernoulli}(0.5)$. Each all-zero profile is replaced by a randomly selected pure profile. For the with-intercept model, we construct a unit vector $\mathbf u\in\mathbb R^J$ orthogonal to $[\mathbf 1_J\mid\boldsymbol\Theta]$ and set $\mathbf d=0.5\mathbf 1_J+0.45\mathbf u$. This construction ensures that the intercept has a component outside the column space of $\boldsymbol\Theta$, providing sufficient separation in $\sigma_{K+1}(\mathbf R^*)$ for intercept estimation. The matrix $\mathbf A$ contains $\lceil N/[2(K+1)]\rceil$ all-zero profiles and $\lceil N/(3K)\rceil$ copies of the identity matrix. Its remaining entries are generated independently from $\mathrm{Bernoulli}(0.5)$.

We consider two settings. The first fixes $K=15$ and varies $N=J$ over $\{1000,\allowbreak 1500,\allowbreak 2000,\allowbreak 5000\}$. The second fixes $N=J=2000$ and varies $K$ over $\{10,\allowbreak 15,\allowbreak 20\}$. Each configuration is replicated independently 100 times.

\begin{figure}[h!]
  \centering
  \includegraphics[width=\linewidth]{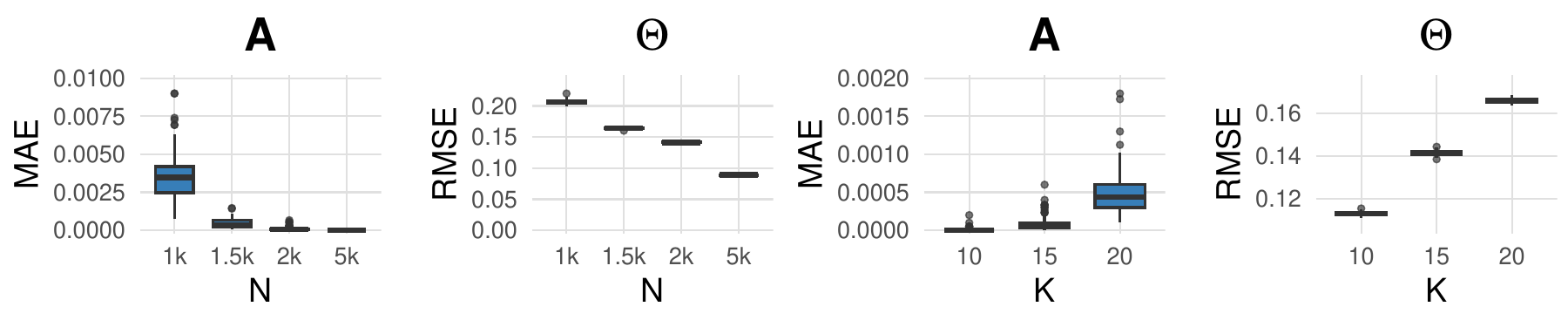}
  \caption{Estimation errors for the dense, correlated Poisson loading design under the without-intercept model. The first two panels fix $K=15$ and vary $N=J\in\{1000,\allowbreak 1500,\allowbreak 2000,\allowbreak 5000\}$; the last two panels fix $N=J=2000$ and vary $K\in\{10,\allowbreak 15,\allowbreak 20\}$.}
  \label{fig:correlate_theta_no_intercept}
\end{figure}

\begin{figure}[h!]
  \centering
  \includegraphics[width=0.8\linewidth]{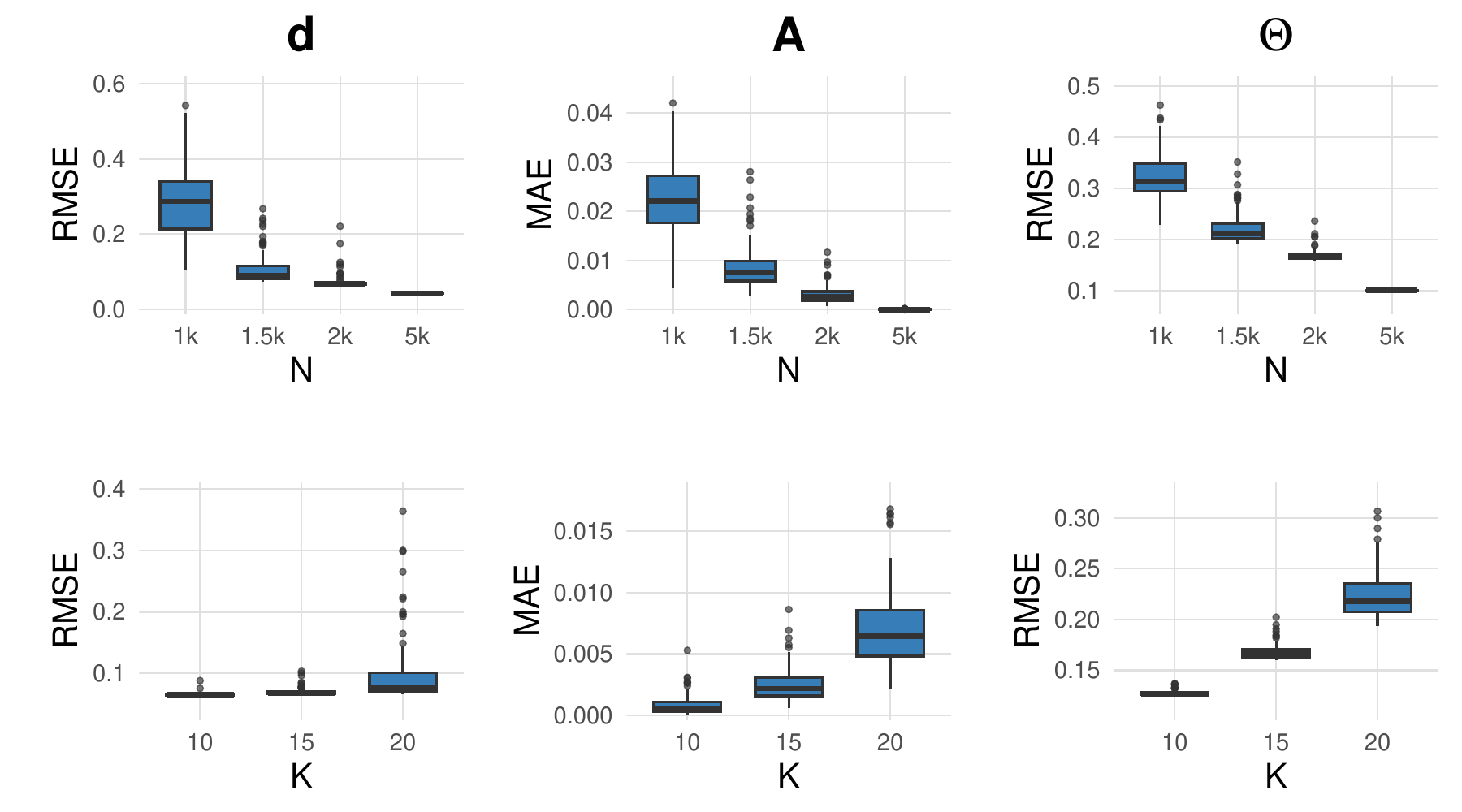}
  \caption{Estimation errors for the dense, correlated Poisson loading design under the with-intercept model. The top row fixes $K=15$ and varies $N=J\in\{1000,\allowbreak 1500,\allowbreak 2000,\allowbreak 5000\}$; the bottom row fixes $N=J=2000$ and varies $K\in\{10,\allowbreak 15,\allowbreak 20\}$.}
  \label{fig:correlate_theta_with_intercept}
\end{figure}

Figures~\ref{fig:correlate_theta_no_intercept} and~\ref{fig:correlate_theta_with_intercept} summarize the results. Estimation is substantially more difficult under this correlated, poorly separated loading design. Nevertheless, the estimation errors remain well controlled and decrease as $N$ and $J$ increase. As $K$ increases, the error for $\mb A$ increases because the overlapping structure becomes more complex. In the with-intercept model, the prescribed number of all-zero rows decreases with $K$, increasing the errors for both $\mb d$ and $\bo\Theta$. The larger number of loading parameters further increases the estimation error for $\bo\Theta$ in both regimes. Overall, these results show that CRYSTAL continues to recover the overlapping structure accurately under moderate correlation among the loading vectors.

\section{Additional Inference Simulations}
\label{sec: additional inference simulations}

\paragraph{Poisson inference under the main simulation design.}
Table~\ref{tab:inf_pois} reports the Poisson type-I error rates for the design in Section~\ref{sec: simulation inference setting}, complementing the Bernoulli rejection rates in Table~\ref{tab:inf_ber} of the main text.

\begin{table}[h!]
\centering

\resizebox{0.65\textwidth}{!}{%
\begin{tabular}{cccccc}
\toprule
\multirow{2}{*}{$H_0$}
& \multirow{2}{*}{$H_1$}
& \multicolumn{4}{c}{Sample Size ($N=J$)} \\
\cmidrule(lr){3-6}
& & 500 & 1000 & 2000 & 4000 \\
\midrule
$0.4$ & $\neq 0.4$ & 0.054 & 0.066 & 0.053 & 0.055 \\
$(0.4,0.4)$ & $\neq(0.4,0.4)$ & 0.047 & 0.052 & 0.057 & 0.046 \\
\bottomrule
\end{tabular}%
}
\caption{{Empirical type-I error rates over 1000 replications for Poisson data at significance level $\alpha=0.05$.}}
\label{tab:inf_pois}
\end{table}

\subsection{Inference under imperfect latent-feature recovery}
We consider Poisson observations with mean $\mathbf A_{i,:}\boldsymbol{\Theta}_{j,:}^{\top}$ and assess the robustness of the inference result when $\mathbf A$ is not always exactly recovered. We include two identity matrices in $\mathbf A$ and generate the remaining entries independently from $\mathrm{Bernoulli}(0.5)$. We replace each all-zero profile row with a uniformly selected standard basis vector. For $\boldsymbol{\Theta}$, we generate each active entry independently from $\mathrm{Exp}(1) + 0.2$. The first three loading rows and tested coordinates are set as in Section~\ref{sec: simulation inference setting}, with null value $0.4$.

We conducted 1,000 simulation replicates with $K=3$ for each setting $N=J\in\{100,\allowbreak 150,\allowbreak 200\}$. At significance level $\alpha=0.05$, we tested the null hypotheses that a single entry equals $0.4$ or that two entries both equal $0.4$. We recorded the rejection rate for each setting. We also report the proportion of replicates with exact recovery of $\mathbf A$ and the mean entrywise absolute error of the estimated overlapping clustering structure.

Table~\ref{tab:inf_pois_type1_recovery_mae} summarizes the results. At an exact-recovery proportion of 88.6\%, the empirical type-I error rates are 0.052 and 0.063 for the single-entry and simultaneous tests, respectively. Both are close to the nominal level of 0.05. Type-I error increases as the exact-recovery proportion decreases. For the single-entry test, it remains below 0.1 even when exact recovery occurs in only 49.5\% of replicates. The simultaneous test exhibits greater inflation than the single-entry test, but its type-I error remains below 0.1. The mean entrywise absolute error of the estimated overlapping clustering structure remains small, even at $N=J=100$.

\begin{table}[h!]
\centering
\renewcommand{\arraystretch}{1}
\resizebox{0.80\textwidth}{!}{%
\begin{tabular}{c|cc|c|c}
\hline
\multirow{2}{*}{$N$}
& \multicolumn{2}{c|}{Type-I Error}
& \multirow{2}{*}{Exact Recovery}
& \multirow{2}{*}{MAE $/10^{-3}$} \\
\cline{2-3}
& Single Entry & Multiple Entries & & \\
\hline
100 & 0.072 & 0.086 & 0.495 & 3.097 \\
150 & 0.071 & 0.073 & 0.762 & 0.782 \\
200 & 0.052 & 0.063 & 0.886 & 0.250 \\
\hline
\end{tabular}%
}
\caption{Empirical type-I error rates, exact-recovery proportions, and mean absolute errors for $\mathbf A$ over 1,000 Poisson simulations with $K=3$. The final column reports the mean entrywise absolute error of the column-aligned estimate of $\mathbf A$, averaged over repetitions.}
\label{tab:inf_pois_type1_recovery_mae}
\end{table}

\subsection{Simultaneous tests with \texorpdfstring{$K=5$}{K=5}}
To assess simultaneous hypothesis testing over larger coordinate sets, we also consider a Poisson setting with $K=5$. We include five identity matrices in $\mathbf A$ and generate the remaining entries independently from $\mathrm{Bernoulli}(0.5)$. We replace each all-zero profile row with a uniformly selected standard basis vector. For $\boldsymbol{\Theta}$, we generate each active entry independently from $\mathrm{Exp}(1) + 0.2$. The rows tested are replaced by the corresponding null hypothesis or alternative hypothesis values.

We evaluate type-I error and power using 1,000 independent simulation replicates per setting, with significance level $\alpha=0.05$ and $N=J\in\{500,\allowbreak 1000,\allowbreak 2000,\allowbreak 5000\}$. We test sets of one to four entries and record the rejection rate for each setting.

Table~\ref{tab:inf_pois_k5_est_sigma} presents the results. Type-I error converges to the nominal level of 0.05 across all simulation settings. Especially, starting from $N=J=1000$, the empirical type-I error rates are close to 0.05 for all tests, including the simultaneous test of four entries. The empirical power increases with sample size and is close to 1 when $N=J=5000$. These results demonstrate that the proposed inference procedure can perform simultaneous testing for multiple entries and enjoys good power.

\begin{table}[h!]
\centering
\renewcommand{\arraystretch}{1}
\resizebox{0.72\textwidth}{!}{
\begin{tabular}{ccccccc}
\toprule
\multirow{2}{*}{Setting}
& \multirow{2}{*}{$H_0$}
& \multirow{2}{*}{$H_1$}
& \multicolumn{4}{c}{Sample Size ($N=J$)} \\
\cmidrule(lr){4-7}
& & & 500 & 1000 & 2000 & 5000 \\
\midrule
\multirow{4}{*}{$H_0$ is true} & $0.4$ & $\neq 0.4$ & 0.061 & 0.041 & 0.041 & 0.047 \\
 & $0.4\,\mathbf{1}_2$ & $\neq 0.4\,\mathbf{1}_2$ & 0.059 & 0.048 & 0.048 & 0.054 \\
 & $0.4\,\mathbf{1}_3$ & $\neq 0.4\,\mathbf{1}_3$ & 0.062 & 0.046 & 0.052 & 0.041 \\
 & $0.4\,\mathbf{1}_4$ & $\neq 0.4\,\mathbf{1}_4$ & 0.067 & 0.050 & 0.045 & 0.043 \\
\addlinespace
\multirow{3}{*}{$H_1$ is true} & $0.4\,\mathbf{1}_4$ & $(0.3,0.4,0.4,0.4)$ & 0.262 & 0.369 & 0.654 & 0.977 \\
 & $0.4\,\mathbf{1}_3$ & $(0.3,0.4,0.4)$ & 0.267 & 0.443 & 0.719 & 0.984 \\
 & $0.4\,\mathbf{1}_4$ & $(0.3,0.3,0.4,0.4)$ & 0.570 & 0.788 & 0.980 & 1.000 \\
\bottomrule
\end{tabular}}
\caption{Average rejection rates over 1000 independent replicates for the
$K=5$ Poisson simulation using the estimated covariance matrix
$\hat{\boldsymbol{\Sigma}}_j$. The top block reports type I error, and the bottom
block reports empirical power under the listed alternatives. The
significance level is $\alpha=0.05$.}
\label{tab:inf_pois_k5_est_sigma}
\end{table}

\section{Comparison with the Indian Buffet Process}
\label{sec: ibp comparison}

We compare CRYSTAL with the linear Gaussian Indian buffet process (IBP) model of \citet{ghahramani2005infinite}. The observations are generated as
\begin{equation}
R_{ij}=\mb A_{i,:}{\bo\Theta}_{j,:}^{\top}+\varepsilon_{ij},
\qquad
\varepsilon_{ij}\stackrel{\mathrm{iid}}{\sim} N(0,1),
\qquad i\in[N],\ j\in[J],
\label{eq: ibp comparison model}
\end{equation}
with no intercept, centering, or rescaling. Here, we fix the noise to be standard normal, though more general noise structures can also be accommodated.

For each replicate, entries of $\mb A\in\{0,\allowbreak 1\}^{N\times K^*}$ are initially drawn independently from $\mathrm{Bernoulli}(0.45)$. To ensure the pure profile assumption, we overwrite the first 30 rows with 10 identity matrices. If any remaining row is full-zero, we set its first entry to one. Entries of $\bo\Theta\in\mathbb R^{J\times K^*}$ are drawn independently from $N(0,1)$. We fix $K^*=3$, vary $N=J\in\{200,\allowbreak 500,\allowbreak 1000,\allowbreak 1500\}$, and generate 100 independent replicates for each size. Both methods are evaluated on identical realizations of $\mb A$, $\bo\Theta$, and noise in each replicate.

We implement the IBP sampler by modifying the Generalized Latent Feature Models codebase \citep[GLFM,][]{valera2020general}. Specifically, we disable its automatic column centering and rescaling and supply the observed Gaussian matrix directly, ensuring that the fitted likelihood matches \eqref{eq: ibp comparison model}.

CRYSTAL is supplied with the true value $K=3$ and fitted using the default intercept-free general-$\bo\Theta$ procedure (Algorithm~1 in the main text). The IBP-based model treats the number of active features as unknown. We fix its concentration parameter at $\alpha=K^*/H_N$, where $H_N=\sum_{i=1}^N i^{-1}$, and impose the computational cap $K_{\max}=2K^*=6$. These settings use the true latent dimension to calibrate the prior parameter and computational cap, while the sampler estimates the active feature count. The remaining settings follow the defaults in the GLFM codebase. Specifically, each fit uses 1000 MCMC iterations, with loading and noise variances sampled under $\operatorname{Gamma}(1,1)$ shape-rate priors. The reported $\bo\Theta$ estimate is the analytic Gaussian conditional-posterior estimate.

Because feature labels are arbitrary and the IBP feature count is unknown, we pad the true and estimated $\mb A$ and $\bo\Theta$ with zero columns to $K_{\mathrm{pad}}=\max(K^*,\widehat K)$. We then use the Hungarian algorithm to find the column assignment that minimizes the total binary discrepancy in $\mb A$, and apply the same assignment to $\bo\Theta$. The padded errors are
\[
\operatorname{MAE}_{\mb A}
=\frac{\|\widehat{\mb A}_{\mathrm{pad}}-\mb A_{\mathrm{pad}}\|_0}
{N K_{\mathrm{pad}}},
\qquad
\operatorname{RMSE}_{\bo\Theta}
=\frac{\|\widehat{\bo\Theta}_{\mathrm{pad}}-\bo\Theta_{\mathrm{pad}}\|_{\mathrm F}}
{\sqrt{J K_{\mathrm{pad}}}}.
\]

Each repetition is fitted with a single core. The CRYSTAL and IBP jobs are run using R~4.5.3 on Intel Xeon Gold 6226 2.9 GHz CPUs.

\begin{figure}[h!]
    \centering
    \includegraphics[width=0.80\linewidth]{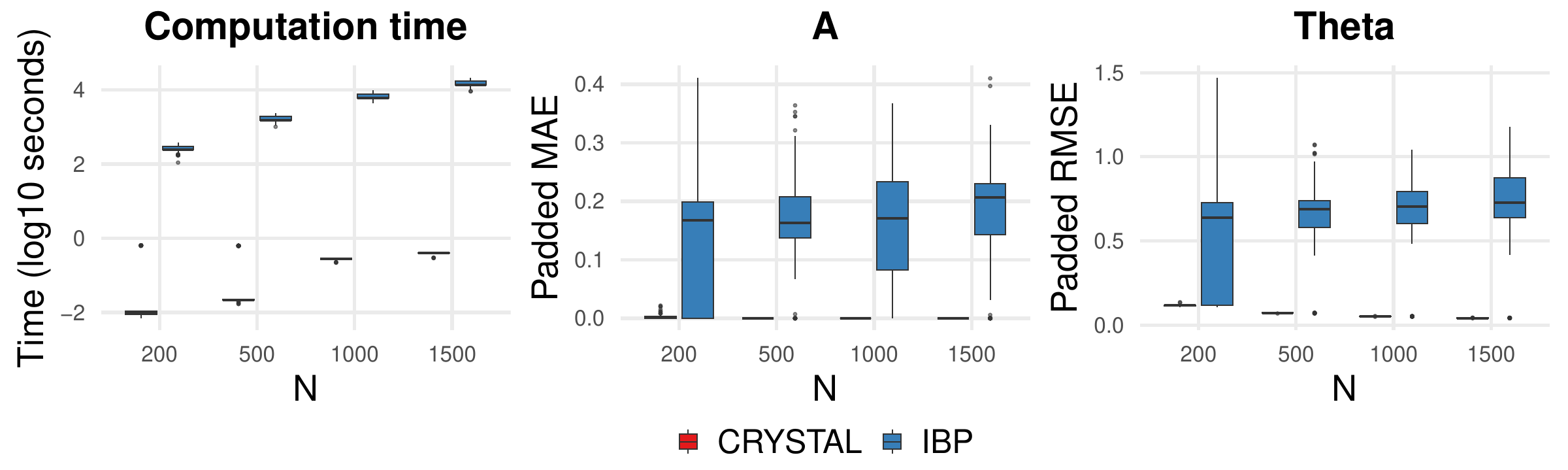}
    \caption{Comparison of CRYSTAL and the IBP-based sampler under the without-intercept linear Gaussian model~\eqref{eq: ibp comparison model}. Each boxplot summarizes 100 completed replicates with $K^*=3$ and $N=J\in\{200,\allowbreak 500,\allowbreak 1000,\allowbreak 1500\}$. The panels report base-10 log fit time in seconds, padded membership-matrix MAE, and padded loading-matrix RMSE. CRYSTAL is supplied with $K^*=3$, whereas the IBP fit infers its active feature count subject to $K_{\max}=6$.}
    \label{fig: ibp crystal comparison}
\end{figure}

The results are summarized in Figure~\ref{fig: ibp crystal comparison}. Across the 100 completed replications at each size, CRYSTAL has shorter fit times by approximately $10^2$--$10^4$ and lower padded membership and loading errors under the stated settings. CRYSTAL is supplied with $K^*=3$, whereas the IBP sampler estimates its active feature count within the specified cap. The comparison therefore reports the accuracy and computational cost of these two fully specified fitting procedures on identical datasets.

The fitted IBP feature count tends to exceed $K^*$ in this experiment, and the padded metrics include discrepancies from additional features. The estimates are evaluated after 1,000 iterations under the documented prior and feature cap. The reported errors, feature counts, and fit times provide a reproducible comparison of the specified fitting procedures; the spectral procedure delivers accurate estimates with substantially shorter fit times in this linear Gaussian benchmark.

\color{black}

\singlespacing

\end{document}